%% file: lock_jcp_draft.tex
\documentclass[aip,jcp,reprint,longbibliography,floatfix]{revtex4-2}
\usepackage{amsmath,amssymb,mathtools,bm}
\usepackage{booktabs}
\usepackage{array}
\usepackage{graphicx}
\graphicspath{{figures/}{docs/papers/lock_jcp/figures/}}
\usepackage{hyperref}
\usepackage{xcolor}
\usepackage{tikz}
\usetikzlibrary{arrows.meta,positioning,shapes.geometric,calc}
\usepackage{placeins}
\hypersetup{colorlinks=true,linkcolor=blue!55!black,citecolor=blue!55!black,urlcolor=blue!55!black}

\newcommand{\LOCK}{\textsc{LOCK}}

\newcommand{\MHz}{\,\mathrm{MHz}}
\newcommand{\cm}{\,\mathrm{cm}^{-1}}

\begin{document}
\title{LOCK: A Common Contracted Basis for Rotational, Large-Amplitude, Spin, and Transition Operators}
\author{Vincenzo Barone}
\email{vincebarone52@gmail.com}
\affiliation{National Interuniversity Consortium for Materials Science and Technology (INSTM), via G. Giusti 9, 50121 Firenze, Italy}
\date{December 6, 2026}

\begin{abstract}
A rotational spectrum can be fitted precisely even when the underlying
molecular quantities are poorly determined. To connect the fit to
molecular structure and dynamics, LOCK (Large-amplitude and
Overall-rotation Coupled Kinetics) uses the same internal wavefunctions
to calculate spectroscopic parameters, predict lines and refine the
Hamiltonian. Calculations under matched conditions reproduce reference
frequencies and fit residuals from established spectroscopy programs.

In 1,3-propanediol, a calculation with four internal coordinates yields
grid-stable tunneling splittings within 1.6~MHz of experiment.
Double-hybrid vibrational corrections lower the root-mean-square
(RMS) errors on the calculated rotational constants from 6.87 to
3.42~MHz for conformer I and from 6.57 to 0.82~MHz for II. The
84-line RMS before refinement falls from 44.57 to 7.78~MHz.
Both refinements give 0.964~MHz. All six constants lie within their
prescribed intervals with the double hybrid, compared with three
of six with the hybrid. At fixed molecular field, accounting
for the dependence of tunneling on rotation lowers the RMS on excluded
lines to 12.45~kHz, compared with 27.67~kHz for independent splittings
and 15.83~kHz for the 29-parameter Watson model on the same partitions.
In 2-methylfuran, extending the fit from 53 to 99 lines lowers the
residuals in the excited torsional state. The frequencies remain
sensitive to nearly the same combination of methyl barrier and inverse
inertia. Measuring transitions between torsional states would give
the fit a new source of information about both quantities.
\end{abstract}
\keywords{rotational spectroscopy, large-amplitude motion, effective Hamiltonians, quantum chemistry, hyperfine structure}
\maketitle

\section{Introduction}

A rotational spectrum records how a molecule turns, bends and, in
some cases, tunnels between equivalent structures. Line frequencies
measure differences between energy levels, while intensities help
identify the states involved. For a nearly rigid molecule, the
principal rotational constants $A$, $B$ and $C$ are inversely
proportional to the principal moments of inertia. We denote their
equilibrium and vibrational ground-state values by subscripts $e$
and $0$, respectively. As rotation becomes faster, centrifugal
distortion changes the level spacings. In a molecule with a methyl
rotor, tunneling can split a line into closely spaced components.
A higher torsional barrier and a change in the rotor inertia can
have compensating effects on these splittings, leaving both quantities
uncertain even in a precise fit.

Electronic structure gives a separate way to estimate these quantities.
The equilibrium geometry fixes the rigid-rotor inertia, and the force
field and its coupling to rotation determine the vibrational and
centrifugal corrections. In a flexible molecule, the potential and
kinetic energy along the soft coordinates also determine the
tunneling states. A model must capture both effects. An error in
the equilibrium structure shifts several rotational constants together,
while a missing interaction can drive similar shifts when those
constants are fitted. Electron and nuclear spin provide further
tests of the model. The spectra of OH and HO$_2$ resolve
spin and hyperfine interactions, and acetyl also probes the
coupling of electron spin to torsional momentum.
\cite{Drouin2013,Chance1995,Coudert2025}
In CCN, bending and electronic angular momentum couple through the
Renner--Teller interaction.\cite{Allen2000}

Established spectroscopic programs fit effective rotational Hamiltonians,
treat internal rotors and simulate line intensities. Variational methods
compute spectra from molecular fields.\cite{Pickett1991,Groner2012,Western2017,Yurchenko2007}
The Theoretical ROVibrational Energies program (TROVE) works with
selected vibrational states and can refine its potential against
experimental energies.\cite{Yurchenko2011Refinement,TROVEDocumentation}
Other Hamiltonians account for coupled spin and torsional
motion.\cite{Westerfield2024} WMS-Rot uses calculated transition
lists and constraints to guide assignment and local
refinement.\cite{LazzariBaroneWMSRot2026}
Semiexperimental structure determinations already combine measured
rotational constants with weighted theoretical information, and
line fits can hold weakly determined coefficients at calculated
values.\cite{Vogt2016MixedEstimation,BaroneMORPHEUS2026,Lattanzi2025HNSO}
For centrifugal distortion, the tensor formulation CeDiTT relates
coefficients written in different molecular axes and Watson
reductions, which are conventional forms of the same effective
Hamiltonian.\cite{BaroneCeDiTT2026} Effective constants can also be
obtained by fitting a Watson Hamiltonian to variational rovibrational
levels.\cite{Dinu2022SpectroscopicConstants}

Here we use the same internal wavefunctions to calculate molecular
operators, predict and assign spectral lines, and refine the
Hamiltonian. Evaluating the rotational, internal-motion, spin and
transition operators in a smaller set of physically relevant functions
is called contraction. We construct these operators from the
equilibrium structure and a force field expressed in internal
coordinates. The coordinates can be linear displacements or can
follow changes in angles and torsions. For centrifugal distortion,
the calculation combines the anharmonic potential, the change in
inverse inertia and the Coriolis coupling between rotation and
internal motion. It yields the quartic, sextic and octic constants
for individual vibrational states, corresponding to fourth, sixth
and eighth degree in angular momentum. The Supporting Information
(SI) gives the operator construction.

We distinguish two uses of fitting. In a flexible molecule, we first
fit a continuous potential to the electronic energies and, when
available, their derivatives (Sec.~\ref{sec:qm-surface-construction}).
The potential, kinetic tensors and molecular properties then give
the internal states, rotational levels and transitions. When assigned
lines are available, a spectroscopic fit refines selected parameters
of the same Hamiltonian. We use calculated quantities as weighted
quantum-mechanical (QM) constraints, called predicates. The response
of the lines to each parameter shows which combinations the
measurements determine. The calculated intervals help assess whether
the fitted values are physically plausible, and residuals on excluded
lines can reveal missing interactions.

Figure~\ref{fig:lock-nano-matrix} shows how LOCK works within
nano-MATRIX. ORACLE establishes the molecular topology and
symmetry.\cite{BaroneORACLE2026} SMITH constructs extended
symmetry-adapted local coordinates (ESALCs), a nonredundant set of
combinations of bond, angle and torsion coordinates.\cite{BaroneESALC2026}
The Level-aware Internal-coordinate Network (LINK) obtains energies,
derivatives and properties from electronic-structure programs at
specified Cartesian geometries.\cite{BaroneLINK2026} TRINITY uses
these quantities to build anharmonic vibrational Hamiltonians and
property operators.\cite{BaroneTRINITY2026} LOCK solves the
Hamiltonian for rotation and spin coupled to internal motion. From
the resulting levels and wavefunctions it calculates spectroscopic
parameters, line frequencies and intensities. For propanediol, for
example, the four-coordinate wavefunctions supply both the
tunneling splittings and the rotation--tunneling operators used in
the line fit.

\input{sections/lock_nano_matrix_workflow.tex}

We begin with closed-shell semirigid molecules, where indene
tests the role of the equilibrium geometry and H$_2$S probes
centrifugal distortion in two vibrational states. We then consider
molecules with unpaired electrons and molecules with appreciable
internal motion. The reference comparisons in
Table~\ref{tab:capabilities} verify the treatment of specified
interactions under matched conditions. The experimental comparisons
test which aspects of the molecular calculation are needed to
describe the observed spectra.

\input{sections/lock_capabilities.tex}

\section{From molecular fields to spectroscopic parameters}
\label{sec:common-basis}

\subsection{Molecular inputs and the rotational calculation}

The molecular input consists of geometries, electronic energies and
derivatives, and properties such as dipoles and spin tensors. The
symmetry and kinetic tensors follow from the choice of internal
coordinates. We first
solve the internal-motion Hamiltonian at zero overall rotation ($J=0$
in the spin-free problem). Vibrational configuration interaction (VCI)
expands the internal wavefunctions in products of one-coordinate
functions. Selected products can be treated variationally and the
effect of the remaining products included perturbatively.
\cite{Bowman1986,BaroneTRINITY2026}
A discrete-variable representation (DVR) represents wavefunctions on
grid points, and Fourier functions span periodic angles. The examples
include direct solutions in a Fourier--sine basis for methoxyacetaldehyde
and on a four-coordinate DVR grid for propanediol.

\LOCK{} can use supplied internal functions or solve for them in a
DVR, Fourier or mixed basis. Matrix elements in these functions give
the vibrationally averaged rotational constants and the effects of
Coriolis and property couplings. When the necessary derivatives are
available, the same construction gives the centrifugal distortion
constants. For finite overall rotation,
\LOCK{} combines the internal functions with the symmetric-top functions
$\lvert N K M_N\rangle$. Here $N$ is the rotational angular momentum
excluding spin and $K$ and $M_N$ are its body-fixed and space-fixed
projections. These functions also span the rotational states of
an asymmetric top. \LOCK{} assembles and diagonalizes the coupled
Hamiltonian in the resulting basis.\cite{Watson1977,BrownCarrington2003,Groner2012,Bowman1986}

For an isolated electronic state with electron spin $S$, the
Hund's case (b) basis couples $\bm N$ and $\bm S$ to total angular
momentum $\bm J$ excluding nuclear spin. The nuclear spins are
coupled successively to $\bm I$, retaining the intermediate angular
momenta, and $\bm J$ and $\bm I$ are then coupled to the total
angular momentum $\bm F$. For a closed shell, $S=0$ and $J=N$.
When the electronic orbital angular momentum is retained, \LOCK{}
also provides a parity-adapted Hund's case (a) representation that
uses the projections of orbital and spin angular momentum onto the
molecular axis.
Energy differences and transition moments from the coupled
eigenstates give line positions and strengths. The same calculation
supplies predictions at each trial set of parameters in a fit.

\subsection{From electronic points to an internal potential}
\label{sec:qm-surface-construction}

For large-amplitude motion, we fit an analytic force field to
electronic energies at selected geometries. Where available, gradients
and Hessians constrain its slopes and curvatures. In a relaxed scan, the rest of the molecule is optimized at each
fixed value of the selected coordinates. The scan records how those
coordinates distort the surrounding structure. For periodic angles, Fourier terms enforce periodicity,
and products that involve more than one angle describe coupling
between motions. The propanediol surface uses molecular symmetry and
a penalty on high Fourier harmonics to control the shape between
the calculated points.

We evaluate the fitted potential, the geometry-dependent kinetic
tensor and, when supplied, the dipole on the nuclear-motion grid.
The potential can include the zero-point energy of the remaining
vibrations, which we call passive modes. The
resulting molecular Hamiltonian supplies the internal states and
the matrices used for overall rotation and transition moments.
Energies at geometries withheld from the surface fit test the
interpolation. The measured transitions provide a separate check
of the completed spectroscopic model. The propanediol archive supplies
the Fourier coefficients and instructions for evaluating the fitted
potential.

\subsection{One projection for the molecular operators}
We describe the large-amplitude motions (LAMs) retained in the model,
such as a torsion, an inversion or a proton transfer, by coordinates
$\bm q$ and their momenta $p_\mu=-i\partial/\partial q_\mu$. We divide
the Hamiltonian by Planck's constant $h$ to express energies in
frequency units, and express angular momenta in units of $\hbar$.
The internal Hamiltonian is
\begin{equation}
 H_{\rm LAM}=\sum_{\mu\nu}p_\mu F_{\mu\nu}(\bm q)p_\nu
             +V_{\rm eff}(\bm q)+V_{\rm geom}(\bm q).
 \label{eq:hlam}
\end{equation}
The inverse-mass matrix $F(\bm q)$ describes how the geometry and atomic
masses govern the kinetic energy of the retained coordinates. It includes
the conversion to frequency units. The scalar term $V_{\rm geom}$ accounts
for writing the wavefunction with a uniform integration measure in
$\bm q$. The effective potential $V_{\rm eff}$ may include the zero-point
energy of the vibrations outside the explicitly treated space. We refer
to these as passive or spectator modes.

The columns of $U$ are the retained internal wavefunctions, made
orthonormal with the numerical integration weights. We evaluate each
operator in these same functions using the projection
\begin{equation}
 A^{\rm c}(\bm p)=U(\bm p)^\dagger A(\bm p)U(\bm p).
 \label{eq:contract}
\end{equation}
The molecular parameter vector $\bm p$ can change both the field $A$ and
its internal functions. For the rotational problem this gives
\begin{equation}
\begin{aligned}
 H_N^{\rm c}={}&H_{\rm LAM}^{\rm c}+\sum_a L_a^{\rm c}N_a
 +\tfrac12\sum_{ab}Q_{ab}^{\rm c}\{N_a,N_b\}\\
 &+\sum_{r\ge2,k}C_{rk}^{\rm c}O_k^{(2r)}.
\end{aligned}
\label{eq:lamrot}
\end{equation}
$N_a$ is the component of rotational angular momentum along molecular
axis $a$, excluding electron and nuclear spin. Braces denote the
anticommutator $\{X,Y\}=XY+YX$. The matrices $L_a^{\rm c}$ couple
rotation to internal momentum, $Q_{ab}^{\rm c}$ describe the inverse
inertia, and $C_{rk}^{\rm c}$ multiply the centrifugal-distortion
operators $O_k^{(2r)}$ of angular-momentum degree $2r$. Internal
kinetic terms, linear couplings and the rotational metric are derived from
one molecular kinetic model to avoid counting the same contribution twice.
Additional symmetry-allowed operators are included according to the chosen
spectroscopic Hamiltonian.

A spin tensor is projected component by component with the same $U$.
Momentum-dependent interactions require differential operators; for example,
\begin{equation}
 H_{S\mathrm{-LAM}}=\tfrac12\sum_{\mu a}
                  \{e_{\mu a}(\bm q),p_\mu\}S_a.
 \label{eq:spinlam}
\end{equation}
Here $S_a$ is the electron-spin component and $e_{\mu a}$ is the
coordinate-dependent coupling. This term allows internal momentum to
change the electron-spin interaction.\cite{Coudert2025} Rotation, spin, hyperfine and transition operators
are recoupled only after their common internal contraction.

\subsection{Symmetry, retained coordinates and controlled reduction}
Angles that repeat after a full turn can be represented by Fourier
functions. For confined displacements we use a DVR, in which the potential is
sampled on a grid, or sine functions that vanish at the interval
boundaries.\cite{ColbertMiller1992} Mixed representations retain couplings
in the potential and kinetic energy. Symmetry operations can translate
a periodic angle, permute identical nuclei or invert the molecular
coordinates. These operations determine the state labels and the allowed
nuclear-spin weights. The contraction keeps complete sets of degenerate
states and applies the same symmetry rules to every operator.

We can first solve each coordinate along a one-dimensional cut of the
potential and select products of these functions by their summed
excitation energies. The full coupled calculation then uses the
original potential and inverse-mass matrix in this smaller basis. We
check convergence separately with the number of products, the integration
grid and the number of retained states. A further optional reduction
selects rotational functions within each symmetry block. We use $J$ for
total angular momentum excluding nuclear spin and $K$ for a body-axis
projection label in the rotational basis. We test this second reduction
against calculations with the full rotational basis.

Small displacements with weak, nonresonant couplings can be treated
perturbatively. Strongly coupled companion modes can enter explicitly or
through vibrational self-consistent-field functions, which describe each
mode in the average field of the others. Explicit modes replace their
perturbative contributions. A wave-operator correction can also account
for products outside the retained space by perturbation theory, using
the same order for the Hamiltonian and dipole. We check the resulting
energies and transition amplitudes as that order increases. With one
isolated internal state, the contraction gives the familiar semirigid
Hamiltonian. With several interacting states, it carries the matrix
elements that connect them.

\subsection{Transition moments from the mixed states}
If $C_l$ and $C_u$ are eigenvectors of the coupled blocks, a transition
amplitude is obtained from the contracted dipole and the angular recoupling,
\begin{equation}
 M_{ul}^{(q)}=C_u^\dagger\mathcal R_q[\mu^{\rm c}]C_l,
 \qquad S_{ul}=\sum_q|M_{ul}^{(q)}|^2.
 \label{eq:mixed-strength}
\end{equation}
The labels $l$ and $u$ denote the lower and upper levels.
$\mathcal R_q$ supplies the angular-momentum matrix elements for light
polarized along laboratory component $q$, and $S_{ul}$ is the line
strength. When the Hamiltonian mixes internal or spin states, a weak
transition can acquire strength from an allowed one. The mixed
eigenvectors account for this intensity borrowing.
For field-free reduced moments, the equivalent sum over magnetic components
is evaluated by standard Wigner algebra.\cite{BrownCarrington2003,Western2017}

At temperature $T$, absorption weights are proportional to
\begin{equation}
 I_{lu}\propto S_{lu}\nu_{lu}\frac{g_l e^{-h(E_l-E_0)/k_BT}}{Q(T)}
                    [1-e^{-h\nu_{lu}/k_BT}].
 \label{eq:intensity}
\end{equation}
Here $\nu_{lu}$ is the transition frequency, $E_0$ is the energy origin,
$k_B$ is Boltzmann's constant, and $g_l$ and $Q(T)$ are the lower-state
statistical weight and the partition function. The last factor accounts
for stimulated emission. We include degeneracy and nuclear-spin weights
once.
Numerical convergence of frequencies and strengths is tested separately;
exactly degenerate strengths are compared as complete subspace sums.

\subsection{Equilibrium and vibrationally averaged rotational constants}
\label{sec:qm-rotation-protocol}

The composite protocol assigns a level of theory to each molecular
quantity. L0 denotes a hybrid density functional. L1 denotes a
double-hybrid density functional and supplies the harmonic force field.
Anharmonic corrections use L0 for semirigid molecules and L1 for
flexible systems with coupled soft motions, such as the
hydrogen-bonded conformers of 1,3-propanediol. The equilibrium geometry
uses either BL1, a double-hybrid structure with empirical bond-length
corrections, or L2, a coupled-cluster structure. The Pisa Composite
Schemes (PCS) provide examples of both. DPCS3 is the double-hybrid
variant, BDPCS3 is its bond-corrected form (BL1), and PCS2 uses
coupled cluster (L2).\cite{BaroneLazzari2023BDPCS,Barone2023Rotational}
Here the Becke three-parameter Lee--Yang--Parr hybrid (B3LYP) and
the revised dispersion-corrected, spin-component-scaled double hybrid
(revDSD) serve as examples of L0 and L1, respectively.
\cite{Becke1993,LeeYangParr1988,Santra2019revDSD}
Relative electronic energies and barriers use L2 or a higher level.
\cite{BaroneLazzari2023BDPCS,Barone2023Rotational,Uribe2025Norcamphor,Mendolicchio2025FastDvib}
The specific functional and basis set may be chosen for the molecule,
as may the coupled-cluster formulation, including explicitly
correlated F12, frozen natural orbitals or domain-based local pair
natural orbitals. In this protocol, explicitly correlated
coupled-cluster singles and doubles with perturbative triples
[CCSD(T)-F12] provide one route to the L2 energies.
\cite{Knizia2009F12}

The equilibrium inverse inertia gives the rigid-rotor constants.
Vibrational averaging shifts these constants. For a semirigid molecule,
the ground-state rotational tensor is
\begin{equation}
 \mathbf B_0 = \mathbf B_e^{\mathrm{BL1\ or\ L2}}
        + \Delta_{\mathrm{vib}}\mathbf B ,
 \qquad
 \Delta_{\mathrm{vib}}\mathbf B \equiv \mathbf B_0-\mathbf B_e .
 \label{eq:composite-rotational-constants}
\end{equation}
When the vibrational correction is partitioned between perturbation
theory and explicit large-amplitude motion, the perturbative part
contains only the passive modes. The contracted internal Hamiltonian
supplies the explicit contribution. The tensors are combined in a
common molecular frame.

\subsection{Implementation of state-dependent centrifugal distortion}
\label{sec:qm-centrifugal-pipeline}

The calculation begins with derivatives of the potential and of the
inverse kinetic metric $G$ at the reference geometry. The latter is the
matrix that gives the coefficients of nuclear momenta and angular
momenta in the kinetic energy. Its internal, mixed and rotational blocks
give the vibrational kinetic terms, the Coriolis interaction and the
inverse inertia, respectively. In the dimensionless coordinate and
frequency convention of the SI, the molecular Hamiltonian has the form
\begin{equation}
\begin{aligned}
H={}&V(\bm q)+V_{\rm geom}(\bm q)+\tfrac12\sum_{ij}p_iG_{ij}p_j\\
   &+\tfrac12\sum_{ia}\{p_i,G_{ia}\}N_a
     +\tfrac14\sum_{ab}G_{ab}\{N_a,N_b\}.
\end{aligned}
\label{eq:molecular-distortion-source}
\end{equation}
Here $V$ is the potential and $V_{\rm geom}$ is the scalar correction
for the chosen integration measure. At equilibrium the rotational block
in principal axes is $\mathbf G_{\rm rot}(0)=2\operatorname{diag}(A_e,B_e,C_e)$.
For curvilinear coordinates we transform the potential, all kinetic blocks
and the scalar correction together.

The implementation converts the supplied derivatives into vibrational
operators and contracts them for a specified vibrational state. This
step includes virtual changes of vibrational state, whose energy
denominators determine the response to rotation. For example, the
linear change of inverse inertia with a vibrational displacement couples
vibrational states with a term quadratic in angular momentum. Two
applications of that term contribute to quartic distortion. The
calculation retains vibrational expansion order and angular-momentum
degree as separate cutoffs and uses the derivatives supplied at the
requested orders.

The resulting angular operators are put in a common order and reduced
to the Watson $A$ convention using contact transformations that remove
redundant operators at the retained degree. This stage returns five
quartic, seven sextic and nine octic coefficients. Applying the same
procedure to two vibrational states gives their excitation-induced
changes. The coefficients go directly into the rotational Hamiltonian
used to calculate line frequencies. A separate refinement can vary
those same coefficients or use them as predicate centers.

\subsection{Molecular refinement and response of the contracted space}
The same representation accepts fitted effective constants or parameters of
molecular fields. The latter alter the potential, metric, rotation--internal
couplings and, when supplied, property tensors together. For a parameter
$p_k$, differentiating Eq.~(\ref{eq:contract}) gives
\begin{equation}
\begin{aligned}
 \partial_k A^{\rm c}={}&U^\dagger(\partial_k A)U
 +(\partial_k U)^\dagger AU\\
 &+U^\dagger A(\partial_k U).
\end{aligned}
\label{eq:common-response}
\end{equation}
The derivative contains both the direct change in the operator and the
change in the internal wavefunctions used to represent it. For the
internal basis we account for coupling to discarded functions and check
convergence with the number of such functions. A fixed additional
rotational contraction permits Hellmann--Feynman derivatives, which
evaluate the energy derivative from the Hamiltonian derivative in the
current state. When that space changes during the fit, its response
must also be included.

We fit assigned frequencies by weighted least squares. The residual for
each measured line is its calculated minus observed frequency divided
by its experimental uncertainty. A QM predicate contributes a residual of
$(p_k-p_k^{\rm QM})/\sigma_k$, where $p_k^{\rm QM}$ is the calculated
value and $\sigma_k$ is the Gaussian scale. A smaller scale gives the
calculated value more weight. We use independent benchmarks where
available and use differences between electronic levels or explicit
sensitivity tests to assess other choices.

For an internal rotor, $F$ is the torsional kinetic coefficient.
It multiplies the square of the torsional angular momentum in units of
$\hbar$ and is inversely proportional to the effective moment of inertia
for internal rotation. In a coupled model, $F/F_{\rm QM}$ scales the
diagonal element of the kinetic matrix for the rotor, with the mixed
terms transformed using the same scaling. The default Gaussian
predicate has center $F/F_{\rm QM}=1$ and interval half-width $0.10$.

The tabulated interval is $p_k^{\rm QM}\pm\Delta_k$, with
$\Delta_k=2\sigma_k$. This convention also applies to the absolute
floors. The a priori weight is $4\kappa_k/\Delta_k^2$, with
$\kappa_k=1$ by default. A stiffness multiplier $\kappa_k$ gives an
effective Gaussian scale $\sigma_k/\sqrt{\kappa_k}$ and leaves
the prescribed interval unchanged.

Table~\ref{tab:lock-composite-prescription} brings together the
electronic levels of Sec.~\ref{sec:qm-rotation-protocol} and the
compatibility intervals prescribed before refinement. The rotational
predicates use ground-state constants obtained with all-mode
second-order vibrational perturbation theory (VPT2).\cite{Barone2005VPT2}
When tunneling
is described explicitly in that fit, these centers set the common
rotational shift and the contracted operator supplies the
tunneling-state dependence. The $10\%$ semirigid quartic interval covers 46 of 50
coefficients in the independent revDSD benchmark with either
triple-zeta basis tested. The SI reports the coverage by molecule
and identifies the electronic levels of each benchmark.

\begin{table*}[t]
\caption{Composite electronic levels and a priori predicate intervals.
The half-width is $\Delta_k=2\sigma_k$ and the weight is
$4\kappa_k/\Delta_k^2$. The default is $\kappa_k=1$.}
\label{tab:lock-composite-prescription}
\small
\begin{tabular}{@{}llll@{}}
\toprule
\parbox[t]{0.20\textwidth}{\raggedright Quantity\strut} & \parbox[t]{0.34\textwidth}{\raggedright Electronic input or predicate center\strut} & \parbox[t]{0.19\textwidth}{\raggedright Interval half-width $2\sigma_k$\strut} & \parbox[t]{0.19\textwidth}{\raggedright Gaussian scale $\sigma_k$\strut}\\
\midrule
\multicolumn{4}{@{}l}{\textit{Molecular input}}\\
\parbox[t]{0.20\textwidth}{\raggedright Equilibrium geometry\strut} & \parbox[t]{0.34\textwidth}{\raggedright BL1 (L1 with empirical bond-length corrections) or L2 (coupled cluster)\strut} &  & \\
\parbox[t]{0.20\textwidth}{\raggedright Harmonic force field\strut} & \parbox[t]{0.34\textwidth}{\raggedright L1 (double hybrid)\strut} &  & \\
\parbox[t]{0.20\textwidth}{\raggedright Anharmonic corrections\strut} & \parbox[t]{0.34\textwidth}{\raggedright L0 (hybrid), or L1 for flexible systems with coupled soft motions such as hydrogen-bonded conformers\strut} &  & \\
\parbox[t]{0.20\textwidth}{\raggedright Relative energies and barriers\strut} & \parbox[t]{0.34\textwidth}{\raggedright L2 or higher\strut} &  & \\
\addlinespace
\multicolumn{4}{@{}l}{\textit{Spectroscopic predicates}}\\
\parbox[t]{0.20\textwidth}{\raggedright Principal $A_0,B_0,C_0$\strut} & \parbox[t]{0.34\textwidth}{\raggedright $B_e$ at BL1 or L2 with the all-mode VPT2 shift\strut} & \parbox[t]{0.19\textwidth}{\raggedright 0.15\% (BL1), 0.10\% (L2)\strut} & \parbox[t]{0.19\textwidth}{\raggedright 0.075\% (BL1), 0.050\% (L2)\strut}\\
\parbox[t]{0.20\textwidth}{\raggedright Semirigid quartic distortion\strut} & \parbox[t]{0.34\textwidth}{\raggedright Calculated quartic coefficient\strut} & \parbox[t]{0.19\textwidth}{\raggedright 10\%\strut} & \parbox[t]{0.19\textwidth}{\raggedright 5\%\strut}\\
\parbox[t]{0.20\textwidth}{\raggedright Projected passive quartics\strut} & \parbox[t]{0.34\textwidth}{\raggedright Calculated projected coefficient. Additive corrections are centered at zero.\strut} & \parbox[t]{0.19\textwidth}{\raggedright 30\%, floor 0.10~kHz\strut} & \parbox[t]{0.19\textwidth}{\raggedright 15\%, floor 0.05~kHz\strut}\\
\parbox[t]{0.20\textwidth}{\raggedright Sextic and octic distortion\strut} & \parbox[t]{0.34\textwidth}{\raggedright Calculated coefficient\strut} & \parbox[t]{0.19\textwidth}{\raggedright 20\%, floors $10^{-8}$ and $10^{-10}$~cm$^{-1}$\strut} & \parbox[t]{0.19\textwidth}{\raggedright 10\%, floors $5\times10^{-9}$ and $5\times10^{-11}$~cm$^{-1}$\strut}\\
\parbox[t]{0.20\textwidth}{\raggedright Torsional barriers\strut} & \parbox[t]{0.34\textwidth}{\raggedright CCSD(T)-F12 or comparable coupled-cluster energies on L1 geometries, including transverse zero-point correction when modeled\strut} & \parbox[t]{0.19\textwidth}{\raggedright 10~cm$^{-1}$\strut} & \parbox[t]{0.19\textwidth}{\raggedright 5~cm$^{-1}$\strut}\\
\parbox[t]{0.20\textwidth}{\raggedright Torsional kinetic coefficient $F$\strut} & \parbox[t]{0.34\textwidth}{\raggedright $F_{\rm QM}$ from the calculated kinetic matrix\strut} & \parbox[t]{0.19\textwidth}{\raggedright 10\%\strut} & \parbox[t]{0.19\textwidth}{\raggedright 5\%\strut}\\
\parbox[t]{0.20\textwidth}{\raggedright Nuclear quadrupole coupling\strut} & \parbox[t]{0.34\textwidth}{\raggedright revDSD coupling coefficient\strut} & \parbox[t]{0.19\textwidth}{\raggedright 10\%\strut} & \parbox[t]{0.19\textwidth}{\raggedright 5\%\strut}\\
\parbox[t]{0.20\textwidth}{\raggedright Permanent electric dipole\strut} & \parbox[t]{0.34\textwidth}{\raggedright Symmetry-allowed revDSD component in a fit to calibrated intensities or Stark data\strut} & \parbox[t]{0.19\textwidth}{\raggedright 5\%, floor 0.05~debye\strut} & \parbox[t]{0.19\textwidth}{\raggedright 2.5\%, floor 0.025~debye\strut}\\
\bottomrule
\end{tabular}
\end{table*}

Components forbidden by symmetry are fixed at zero. Relative
half-widths and Gaussian scales use coefficient magnitudes.

To assess a parameter, we compare the fit with the estimate obtained
after omitting its predicate and retaining the other fit settings. We
use the prescribed half-width $\Delta_k=2\sigma_k$ for this check.
For calibration we report coverage through $3\sigma_{\rm QM}$, with
the class-specific screening rule given in
Table~\ref{tab:qm-scale-calibration}. The table summarizes the independent reference
sets for rotational constants, methyl barriers and semirigid quartics.
The rotational reference scales, 0.0761\% for the bond-corrected Pisa
composite scheme (BPCS) equilibrium
constants and 0.0484\% for the BDPCS3 composite ground-state comparison,
assess different observables in the bond-corrected family. These scales
come from separate reference sets. The coverage counts in
Table~\ref{tab:qm-scale-calibration} describe the assessment sets. The 0.10\%
half-width for L2 is an a priori transfer from these comparisons and
serves as a working interval for PCS2. The 10~cm$^{-1}$ half-width
for coupled-cluster barriers is an operational choice. The barrier
benchmarks in Table~\ref{tab:qm-scale-calibration} apply to B3LYP and
the Gaussian-3 composite theory (G3).\cite{Curtiss1998G3}
The comparisons between electronic levels for 2-methylfuran sample
one molecule.
The semirigid quartic benchmark uses the Scuola Normale double-zeta
basis (SNSD).\cite{Barone2020QuarticBenchmark,SNSDBasis}
For barriers and quartics, the SI estimates a width from the RMS
discrepancy on other molecules and tests its coverage on each excluded
molecule or scaffold. The frequency-response matrix, or data Jacobian, contains the derivative of
each weighted frequency residual with respect to each parameter.
Nearly proportional columns indicate that the measured lines respond
mainly to a combination of parameters. Systematic residual patterns on
excluded lines can indicate missing interactions once numerical
convergence is established. Applying the empirical widths to an individual fit requires matching the
electronic level and the definition of the spectroscopic parameter.

During refinement, we follow states by the overlap of their
wavefunctions and by the transitions that link them. We report
separately the number of independent parameter directions supported by
the measured lines and by the combined line and predicate data.
Local covariance describes curvature near the penalized solution,
conditional on the Hamiltonian and weights. It cannot independently
establish the reliability of those weights. An assessment of prediction
uses observations kept separate from both fitting and model selection.

\begin{table*}[t]
\caption{Calibration of QM widths against independent spectroscopic references.
For the rotational rows, parentheses give molecule counts.
Barrier and quartic coverage on excluded molecules is detailed in the SI.}
\label{tab:qm-scale-calibration}
\small
\setlength{\tabcolsep}{2.5pt}
\begin{ruledtabular}
\begin{tabular}{@{}llcccccccl@{}}
Parameter & \shortstack[l]{Assessment\\molecules} & $N$ & $\sigma_{\rm QM}$ &
\shortstack{Median\\$|z|$} & $|z|\le1$ & $|z|\le2$ & $|z|\le3$ &
$k_c$ & \shortstack[l]{Reference\\constants}\\
\hline
$A_e,B_e,C_e$ (BPCS) &
\shortstack[l]{Six bicyclic\\monoterpenes} &
18 (6) & 0.0761\% & 0.738 & \shortstack{11/18\\(3/6)} & \shortstack{17/18\\(5/6)} & \shortstack{18/18\\(6/6)} & 1.163 &
Semiexperimental\cite{Uribe2024Bicyclic}\\
\shortstack[l]{$A_0,B_0,C_0$\\(BDPCS3 composite)} &
\shortstack[l]{Indene,\\1$H$-phenalene} &
6 (2) & 0.0484\% & 0.431 & \shortstack{6/6\\(2/2)} & \shortstack{6/6\\(2/2)} & \shortstack{6/6\\(2/2)} & 0.518 &
\shortstack[l]{Spectroscopic\\fits\cite{Burkhardt2021Indene,Cabezas2025Phenalene}}\\
Semirigid quartics & \multicolumn{9}{l}{B3LYP-D3/SNSD: 9.89\% pooled (50 constants, 10 molecules)}\\
Semirigid quartics & \multicolumn{9}{l}{revDSD-D3: 6.54\% (jun-cc-pVTZ), 6.97\% (aug-cc-pVTZ), same molecules}\\
Methyl barrier $V_3$ & \multicolumn{9}{l}{B3LYP/aug-cc-pVTZ: 21.58~cm$^{-1}$ (6); G3 with zero-point energies: 76.87~cm$^{-1}$ (17)}\\
Inverse inertia $F$ and $\rho$ & \multicolumn{9}{l}{Uncalibrated}\\
$V_6$ and higher terms & \multicolumn{9}{l}{Uncalibrated}\\
Torsion--rotation and tunneling & \multicolumn{9}{l}{Uncalibrated}\\
Spin and hyperfine terms & \multicolumn{9}{l}{Uncalibrated}\\
\end{tabular}
\end{ruledtabular}
\begin{minipage}{\textwidth}\footnotesize\raggedright
BPCS is the bond-corrected Pisa composite scheme.
$z=(p_{\rm ref}-p_{\rm QM})/\sigma_{\rm QM}$. The relative widths are
root-mean-square discrepancies estimated on separate molecules, expressed
as percentages of $|p_{\rm QM}|$. Because constants of the same molecule
are correlated, the molecule counts are the relevant sample sizes for
assessing transfer. The references are independent of the LOCK predicate
fits. Reference errors, including uncertainty in the semiexperimental
values, contribute to the empirical discrepancies and are not separated
from the QM error. The reported $k_c=\sqrt{\langle z^2\rangle}$ describes
the residual scale and does not guarantee $3\sigma$ coverage.
If a class factor is used for screening, we apply
$3\max(1,k_c)\sigma_{\rm QM}$ to avoid tightening the declared interval.
The fits reported here use their original widths.
\end{minipage}
\end{table*}

\section{Assignment, refinement and numerical checks}

We start the assignment from a predicted line list. For a nearly rigid
molecule, the positions depend chiefly on the equilibrium structure
and vibrational corrections. A flexible molecule may also need a
potential and kinetic energy along one or more internal coordinates.
Dipoles determine line strengths, and spin interactions can split the
lines further. One-, two-, three- and four-dimensional models (1D, 2D, 3D and
4D) differ in the number of internal coordinates treated explicitly.

The initial assignment uses a simpler Hamiltonian and a search window
set by the uncertainty of the molecular prediction. Observed peaks
can remain unassigned when several candidates are plausible. We check
groups of assignments using combination differences, which are sums
or differences of measured transitions that share energy levels. We
then refine an initial set of parameters, introduce further interactions
as the data warrant and follow the wavefunctions as the basis changes.
Search tolerances used for assignment are separate from line
uncertainties and predicate widths in the fit.

In the quantitative fit we enlarge the internal and rotational bases
and the integration grids until the predicted frequencies and strengths
meet their respective tolerances. We fit within the measured range and,
where data permit, test lines at higher rotational excitation. Independent
symmetry blocks permit direct diagonalization for small blocks and
iterative matrix--vector methods for larger ones. Numerical settings,
convergence tests and timings for all comparisons are collected in the SI.

\section{Results}

\begin{figure*}[tp]
\centering
\includegraphics[width=.96\textwidth,height=.86\textheight,keepaspectratio]{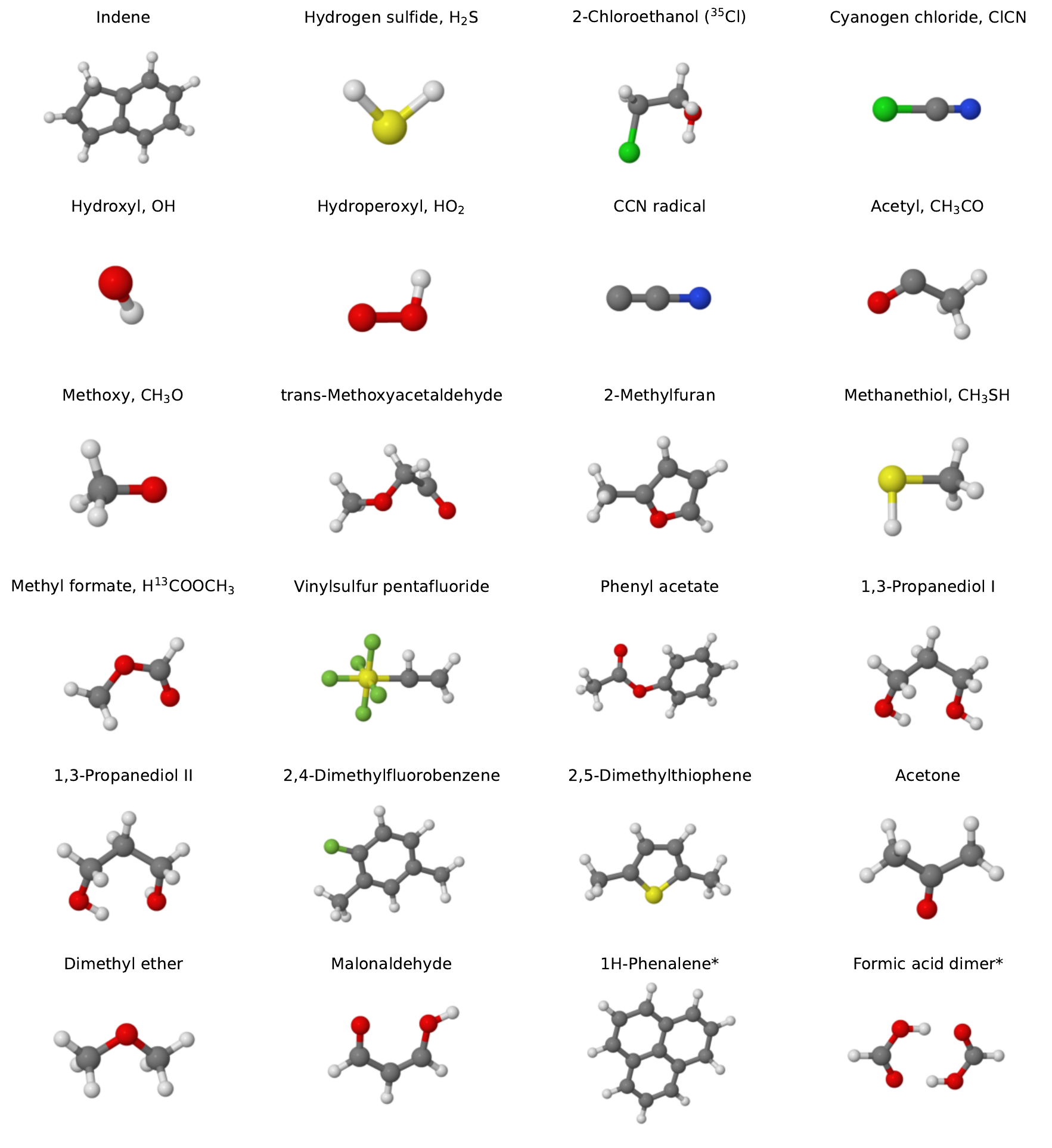}
\caption{Molecular structures used in the spectroscopic examples. Both conformers
of 1,3-propanediol are shown. Asterisks identify supplementary examples.
Structures are drawn with Jmol.\cite{Hanson2010Jmol}}
\label{fig:molecular-gallery}
\end{figure*}

The systems in Fig.~\ref{fig:molecular-gallery} introduce the
spectroscopic effects in turn. Vibrations in a semirigid molecule
sample the vicinity of one equilibrium structure. In the closed-shell
examples, the lines probe inertia, centrifugal distortion and nuclear
quadrupole coupling. Unpaired electrons add a further source of
splitting. In flexible molecules, the internal wavefunction can span
several structures and change both the rotational constants and the
transition strengths. Where the data allow, we compare the molecular
prediction directly with the spectral refinement.

\subsection{Closed-shell semirigid molecules}

\subsubsection{Standard semirigid spectrum: indene}
\label{sec:indene-multilevel}

The semirigid spectrum tests the molecular input through the ground-state
moments of inertia and centrifugal distortion. For indene, L0 denotes the
B3LYP level, with 6-31G(d) used for these vibrational corrections and quartic
constants. L1 denotes the double-hybrid DPCS3 geometry, including D4
dispersion in this case.\cite{Caldeweyher2019D4} BL1 is the corresponding BDPCS3 structure, with
bond-length corrections that estimate core--valence and residual valence
effects.\cite{Mendolicchio2025FastDvib} The geometry determines the
equilibrium rotational constants; the L0 correction converts them to
ground-state constants. Both structures use the same L0 corrections
and quartics in a Watson asymmetric-top Hamiltonian.

This division of the calculation between a bond-corrected double-hybrid
geometry and economical vibrational corrections has been tested across
semirigid molecules. Related Pisa composite schemes have been benchmarked
on 20 bicyclic monoterpenes and monoterpenoids and on azulene and its
nitrogen-containing derivatives.\cite{Uribe2024Bicyclic,Uribe2024Azulene}
For substituted aromatic nitriles, the bond-corrected geometries with
vibrational averaging give ground-state rotational constants with typical
deviations below 0.1\%.\cite{Uribe2026AromaticNitriles} Indene tests how
this structural accuracy carries over to assigned line positions in the
semirigid limit of the LOCK Hamiltonian.

\begin{figure}[tbp]
\centering
\includegraphics[width=\columnwidth]{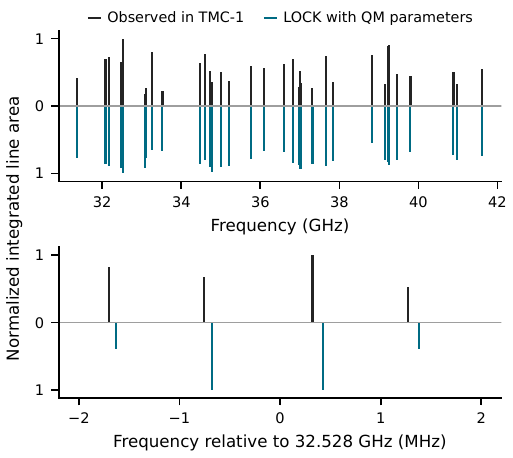}
\caption{Observed and calculated rotational lines of indene in TMC-1.
The inset shows four of the 39 isolated assignments. Line areas for each
spectrum are normalized to their own maximum. The calculation assumes
optically thin emission at 10~K in local thermodynamic equilibrium.}
\label{fig:indene-spectrum}
\end{figure}

On 39 isolated lines observed toward Taurus Molecular Cloud 1 (TMC-1),
with upper-state $J=11$--20,
the RMS frequency error drops from 115.014~MHz with L1 to 1.661~MHz with
BL1, with a maximum absolute deviation of 4.449~MHz.\cite{Cernicharo2021Indene} The BL1 ground-state constants
$(A_0,B_0,C_0)$ differ from the spectroscopic reference by 0.033\%,
0.0020\% and 0.0016\%, respectively.\cite{Burkhardt2021Indene}
Figure~\ref{fig:indene-spectrum} compares the measured line positions
and areas with the spectrum calculated directly in \LOCK{} from the
BL1 structure, the L0 vibrational corrections and quartics, and the
molecular dipole. \LOCK{} diagonalizes the rotational Hamiltonian
and evaluates the transition strengths from its eigenstates. The
calculated line positions use molecular parameters without spectral
refinement. The common vibrational and centrifugal corrections isolate
the contribution of the structural model. At fixed measured rotational constants, substituting the
laboratory quartics reduces the line RMS from 1.269 to 0.023~MHz.
This comparison isolates the effect of the quartics on the assigned
lines at fixed BL1 geometry. The 1,3-propanediol example
(Sec.~\ref{sec:propanediol-workflow}) follows the same prediction step
back to the fitted electronic potential and forward to a refinement of
the measured rotational lines.

\subsubsection{Centrifugal distortion and rotational excitation: H$_2$S}

\label{sec:reference-results}

At high rotational excitation, small sextic and octic coefficients
can make appreciable contributions to the line frequencies.
H$_2$S lets us test these contributions for a semirigid asymmetric
top in both its ground and bending-excited states. From the
force-field and kinetic tensors we obtain five quartic, seven
sextic and nine octic constants in each coordinate representation.
For both rectilinear and curvilinear coordinates, two constructions
from the same tensors agree within 0.05~Hz at the tested angular
momenta through $J=10$. The comparison with spectroscopy uses the rectilinear field
and octic constants compiled from independent spectroscopic fits by
Krasnoshchekov \textit{et al.}\cite{Krasnoshchekov2024Distortion}
Higher-order dressing gives relative coefficient-vector discrepancies
of 6.3\% for the ground state and 11.3\% for the bending fundamental.
This norm is weighted by coefficient magnitude. Second-order dressing
increases the ground-state discrepancy to 58.4\%, from 49.2\% for
direct perturbative contraction.
Setting all octic coefficients to zero would give 100\% in the same
norm, while direct perturbative contraction gives 49.2\% and 77.3\%.
The largest absolute discrepancies for the dressed results occur in
ground-state $l_{KJ}$ ($3.06\times10^{-10}$~cm$^{-1}$) and bending-state
$L_K$ ($1.34\times10^{-9}$~cm$^{-1}$). The ground-state $l_{KJ}$
discrepancy is 101\% of the fitted magnitude. Fitted coefficients
can be correlated, and the norm comparison does not propagate their
covariance. We extract the QM octic centers from calculated levels
through $J=6$.

To assess extrapolation, we fit rotational transitions from the
Active Rotational--Vibrational Energy Levels (MARVEL) input archive
through $J_{\max}=12$. Here $J_{\max}$ is the larger angular momentum
of the two states connected by a line.\cite{Furtenbacher2007MARVEL,Chubb2018H2SMARVELData} All three
fits vary the lower-order constants. The octics are free, constrained
around their QM values, or fixed at zero. On the same 429 excluded
ground-state lines with $J_{\max}=13$--20, the respective RMS errors are
780.43, 780.44 and 3001.32~MHz. The octic terms reduce the ground-state
error, and all three errors remain far above the measurement
uncertainties. The data through $J_{\max}=12$ are therefore insufficient
for accurate prediction of this next block with the tested Hamiltonians.
In both vibrational states, every free-fit octic falls within one
assumed Gaussian scale of its QM center. These widths are sensitivity
settings. Table~\ref{tab:qm-scale-calibration} lists empirical scales
for other classes of parameters.

For the bending state, one of the 38 excluded lines dominates the RMS.
The primary comparison retains it and gives 7147.78, 7230.00 and
5146.03~MHz, respectively. A paired sensitivity check omitting that same
line from the assessment gives 298.31, 305.35 and 1112.31~MHz without
refitting. Neither assessment shows an RMS improvement from the tested
QM predicates over the free fit. The role of the predicates is to
restrain physically implausible parameter departures. The excluded lines
separately assess predictive accuracy. Section~\ref{sec:2mf-quartic-refinement} illustrates the
use of the calculated quartic tensor in the 2-methylfuran fit.

\subsubsection{Rotational reduction and truncation in 2-chloroethanol}
\label{sec:chloroethanol-reductions}

In the ground-state spectrum of $^{35}$Cl 2-chloroethanol, some
chlorine quadrupole components are resolved and others contribute to
one measured feature. This spectrum lets us compare two standard
forms of the rotational Hamiltonian using the same measurements.\cite{Bunn2026Chloroethanol} We used the same 5,292 measured
centers and their assigned blend components in both programs.\cite{Pickett1991} We
compared spectra in the Watson $A$ and $S$ reductions, both in the
$I^r$ axis representation, through eighth degree in angular momentum
and with one additional tenth-degree contribution. At shared parameter
vectors, the four comparisons give frequency differences of
2.86--2.88~Hz RMS, at the resolution of the SPFIT frequency listing.
Independent fits using the same assigned centers and measurement
uncertainties give residual RMS values of 57.38 and 57.09~kHz
in $A$, and 57.58 and 57.37~kHz in $S$, before and after the
tenth-degree extension. These values agree with the corresponding
SPFIT results to within 0.98~Hz.

In the $A$ reduction, the fitted octic constant $l_K$ changes from
\(+24.4\) to \(-30.3\)~$\mu$Hz when the tenth-degree term is
included. In the $S$ reduction, all nine octics retain their signs
and change by at most 8.1\% under the matched extension.
The line residuals change by less than 0.3~kHz RMS in either
reduction. A discrepancy between a calculated octic and a fitted
value can therefore motivate a check of the reduction and
truncation, even when both fits reproduce the measured frequencies
similarly. The SI gives the operator conventions, blend handling
and fitted parameters.

\subsubsection{Nuclear quadrupole structure: $^{35}$ClCN}

A nucleus with a quadrupole moment interacts with the electric field
gradient produced by the rest of the molecule. This interaction splits
rotational lines even when the electrons are paired. The published
$^{35}$ClCN constants are
$B=5970.820(10)\MHz$, $eQq(^{35}\mathrm{Cl})=-83.26(4)\MHz$, and
$eQq(^{14}\mathrm{N})=-3.60(8)\MHz$, with $eQq$ the quadrupole
coupling constant.\cite{Cogley1979} Coupling the rotational and nuclear
angular momenta gives five tested values of the total angular momentum
$F$ and 603 allowed transitions. As a numerical check,
reversing the order of the two inequivalent nuclei changes the eigenvalues by
at most $2.8\times10^{-9}\MHz$ at the published constants. In a separate
fit to 20 resolved $J=2$--1 components, the chlorine-only model gives
an RMS of 491~kHz on six excluded $J=1$--0 lines. Including the nitrogen
quadrupole lowers it to 52~kHz. The two-quadrupole fit gives $-83.2821$ and $-3.6184$~MHz,
respectively, for chlorine and nitrogen. This comparison uses
spectroscopic input constants.

\subsection{Open-shell semirigid molecules}

Electron spin introduces fine structure and additional couplings to
the nuclear spins. The resolved components test the spin operators
and assignments along with the rotational constants.

The SI includes an OH term-value reconstruction from calculated Jet Propulsion Laboratory (JPL)
catalog frequencies\cite{Pickett1998JPL} as a numerical check on the assignment
procedure.\cite{Drouin2013}

\subsubsection{Spin--rotation and hyperfine refinement in HO$_2$}

Six measured components of the $1_{01}\leftarrow0_{00}$ transition reported by
Chance \textit{et al.}\cite{Chance1995} were calculated directly from their
fitted rotational, distortion, spin--rotation, and proton hyperfine constants.
No parameter was adjusted by \LOCK{} in this prediction.  The RMS deviation is
$0.072878\MHz$ and the maximum absolute deviation is below $0.20\MHz$.

A second test fits the complete 34-line Saito subset distributed in the JPL
HO$_2$ spectral-analysis archive.\cite{Saito1977}  This fit yields an RMS
residual of $0.141066\MHz$ when $B$, $C$, five quartic constants, and eight
spin/hyperfine constants are varied.  This independent comparison with the JPL
SPFIT/SPCAT archive has no $4\sigma$ outliers; propagated intervals cover
94.1\% of the observations at $2\sigma$ and all observations at $3\sigma$.

On the 28/6 split of the same archive, the full spin and hyperfine fit
gives an excluded-line RMS of 0.21058~MHz. Adding the calculated
$B$ and $C$ predicates gives 0.20814~MHz at the narrowest tested
Gaussian scale (50~MHz). The three tested scales give similar
excluded-line errors.

\subsection{Flexible molecules}

A large-amplitude coordinate can span several equivalent molecular
structures. Quantum tunneling between them splits internal levels.
For a methyl rotor, the tunneling components usually carry the labels
A and E, which distinguish their symmetry under cyclic permutation of
the three methyl hydrogens. The splitting depends on the potential,
the geometry-dependent kinetic energy and the coupling to overall
rotation. The examples progress
from a methyl rotor coupled to a skeletal motion to pairs of internal
rotors, proton transfer and systems with coupled electronic angular
momentum.

\subsubsection{A methyl rotor coupled to a skeletal torsion: methoxyacetaldehyde}

In methoxyacetaldehyde, we ask whether methyl rotation alone accounts
for the observed doublets or whether a soft motion of the skeleton
must also be quantized. The molecular reference uses the
dispersion-corrected, spin-component-scaled double hybrid (DSD),
in its DSD-PBEP86-D3(BJ) form
with the 3F12$^{-}$ basis.\cite{Santra2019revDSD,Grimme2011Damping,LazzariMendolicchioBarone2024,LazzariBaroneRotTun2026} Holding the
framework fixed or approximating the methyl group as a rigid top gives
16.3 and 29.1~kHz RMS errors for three resolved A/E
line separations measured by Kolesn\'ikov\'a and co-workers.\cite{Kolesnikova2018Methoxy}
Allowing the framework to relax along the methyl path gives
182.3~kHz in that reference comparison. Our dimensionality test uses
the relaxed path of the coupled surface as its one-coordinate baseline.
This path includes the minimum-energy skeletal geometry at each methyl angle.
The two-coordinate calculation also resolves quantum motion about it. Near the barrier flank,
a soft skeletal mode at about 85~cm$^{-1}$ involves the C--O--C--C
dihedral and provides a second tunneling direction.

The 2D coordinates are the methyl phase $q$ and the skeletal displacement
$x$ relative to its value on the relaxed scan at that $q$. The model
retains the DSD centerline geometries and barrier, with off-path energies,
curvatures and geometry increments from B3LYP-D3(BJ)/6-31G(d).
Differentiation of the two-coordinate geometry supplies the full
internal metric and rotation--LAM coupling. The effective potential
includes the harmonic zero-point energy of the 25 spectator modes
and the geometric scalar. Both explicit coordinates are excluded
from that spectator sum.

The relaxed one-coordinate model already allows the framework to deform as
the methyl group rotates. The 2D model also lets
the skeletal torsion fluctuate about that path and couple dynamically to
the methyl rotor. At fixed surface this changes the $J=0$ A/E gap from
4.42 to 7.05~MHz and lowers the three-doublet RMS from 216.2 to 53.6~kHz.
With the full spectator and geometric corrections, the DSD
profile gives a 7.226~MHz gap and a 43.0~kHz RMS
(Table~\ref{tab:methyl-refinement-stages}). This RMS is about three
times the 14.1~kHz uncertainty of a separation, obtained by propagating
the independent component errors, so the model accounts for only part
of the observed splitting pattern.

\begin{figure*}[t]
\centering
\includegraphics[width=.96\textwidth]{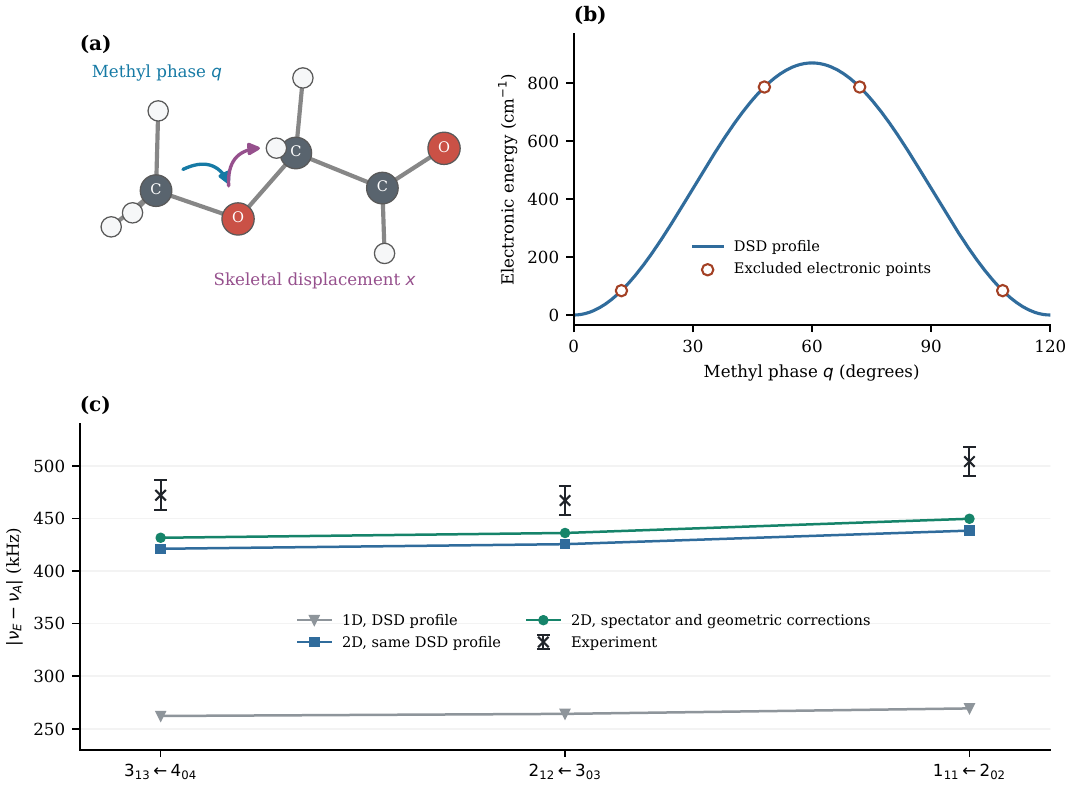}
\caption{Methoxyacetaldehyde. (a) Retained methyl phase $q$ and skeletal
displacement $x$. (b) The relaxed DSD electronic profile and the points
excluded from the profile comparison. The line uses the full scan.
(c) Resolved A/E separations with the same DSD profile in all three
models. Error bars assume independent 10~kHz component uncertainties.}
\label{fig:methyl-summary}
\end{figure*}

We select the torsional profile from the electronic energies
before comparing the splittings. On the same DSD barrier scale, we
fit three-harmonic profiles to four torsional phases from the DSD
and B3LYP scans. The RMS errors on four excluded DSD energies are
0.059 and 2.83~cm$^{-1}$, respectively. We therefore reconstruct
the DSD profile from its complete scan and use it to predict the
three measured doublets (Fig.~\ref{fig:methyl-summary}). The SI gives
the separate retrospective tests in which the doublets inform the
choice of hybrid profile or barrier.

\begin{table}[tbp]
\caption{Three-doublet RMS for methoxyacetaldehyde using the DSD electronic profile throughout.}
\label{tab:methyl-refinement-stages}
\centering
\small
\begin{tabular}{@{}l@{\hspace{0.8em}}r@{}}
\toprule
Molecular model & RMS (kHz)\\
\midrule
\parbox[t]{0.70\columnwidth}{Adiabatically eliminated skeletal motion\strut} & 216.2\\
\parbox[t]{0.70\columnwidth}{Coupled methyl and skeletal motion, same surface\strut} & 53.6\\
With spectator and geometric corrections & 43.0\\
\bottomrule
\end{tabular}
\end{table}

\subsubsection{A stiffer transverse coordinate: 2-methylfuran}
\label{sec:2mf-quartic-refinement}

\begin{figure*}[tbp]
 \centering
 \includegraphics[width=\linewidth]{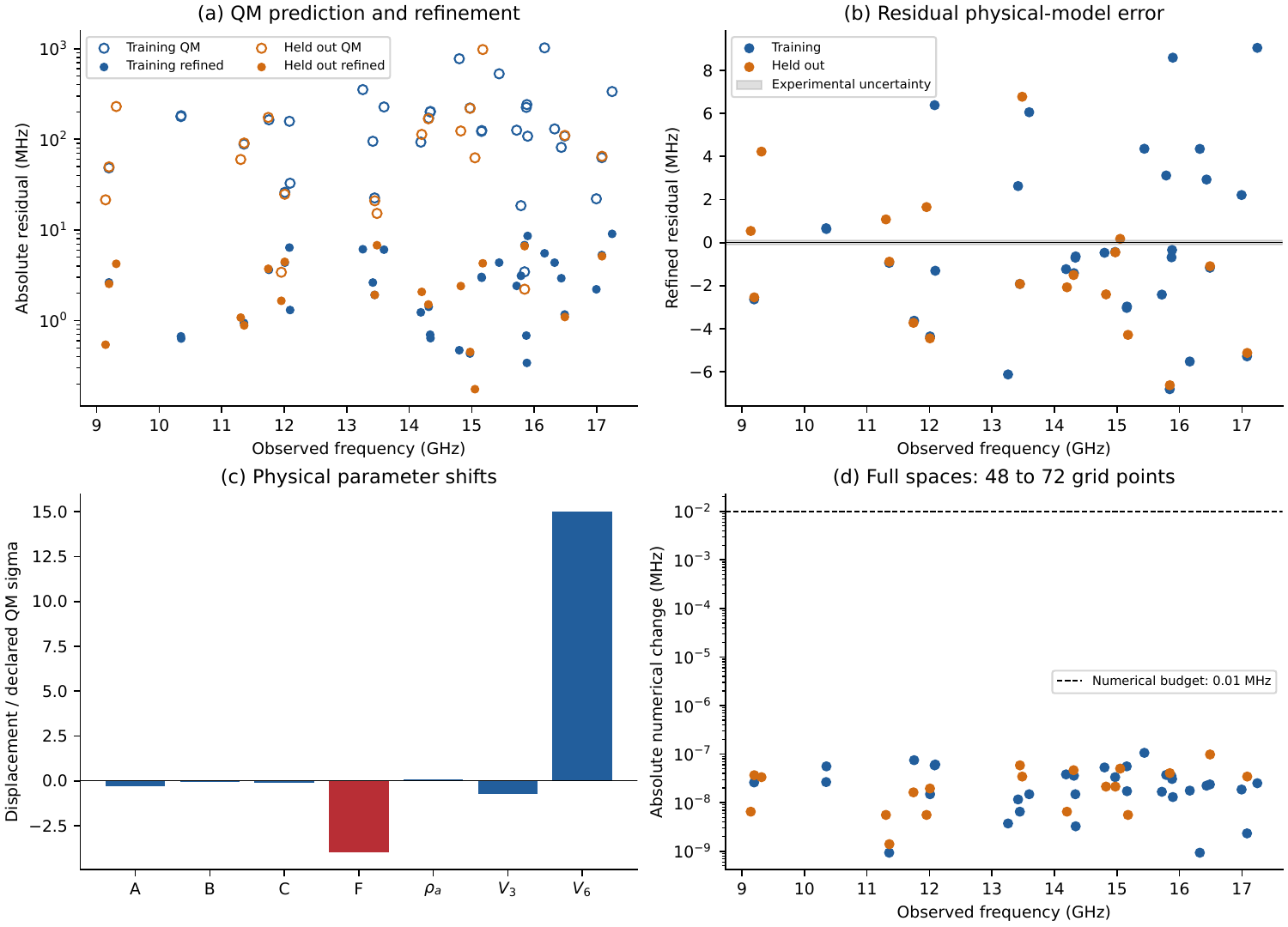}
 \caption{Reduced 2-methylfuran model. (a) Absolute residuals before
 and after fitting. (b) Signed fit residuals and experimental uncertainty.
 (c) Parameter shifts in predicate widths, with the active bound on $F$
 marked in red. (d) Frequency changes under numerical refinement.}
 \label{fig:final-molecular-closure}
\end{figure*}

The reduced constant-metric 2-methylfuran model uses the B3LYP/aug-cc-pVTZ constants
and torsional scan reported by Bruckhuisen \textit{et al.}\cite{Bruckhuisen2022}
The seven physical parameters are assessed against a fixed partition of
34 training and 19 excluded frequencies
(Fig.~\ref{fig:final-molecular-closure}).
Published inertia constants, the internal-axis direction and the Fourier
potential supply the molecular input. The complete Fourier representation
is numerically converged with respect to the basis and grid.
Training RMS decreases from 283.025 to 3.911~MHz and the excluded-line RMS
from 249.210 to 3.361~MHz.

This numerically converged compact model still misses the $0.1\MHz$
experimental uncertainty. The torsional kinetic coefficient $F$, proportional to the inverse
torsional inertia, reaches its lower bound of 80\% of the QM value.
The sixth Fourier harmonic of the potential, $V_6$, moves by about
15 predicate widths. Their refinement partly compensates model
incompleteness and cannot be interpreted as an independent accurate
redetermination of the electronic surface. Conditional covariance in the
six free directions separates experimental and QM information, but its
95\% intervals cover none of the 19 held-out frequencies: missing
physical-model error dominates the numerical and local parameter errors.
This reduced-model refinement is separate from the coupled-coordinate
multilevel calculation below. The SI evaluates a separate model of the residuals.
Panel (d) compares representations with 48 and 72 points and the
$0.01\MHz$ numerical tolerance.

A complementary fixed-field calculation couples methyl rotation to the
243~cm$^{-1}$ out-of-plane skeletal mode of 2-methylfuran. A single
B3LYP/aug-cc-pVTZ potential and dipole surface supplies both models.
We fit the surfaces and the response of the passive coordinates
to twelve constrained electronic optimizations. Four geometries
excluded from this fit give maximum differences of 2.62~cm$^{-1}$
for the energy and 0.00274 atomic units for the dipole. The fitted
surfaces and kinetic tensor then supply the internal Hamiltonian and
the rotational and transition operators. The one-channel model retains the moving transverse ground
function; the two-coordinate model also retains its couplings to excited
transverse functions. Both use the full molecular kinetic metric and
consistently dressed rotational and dipole operators, without fitting
experimental frequencies.

The molecular comparison combines an archived L0 field with higher-level structural and barrier inputs. BL1 (BDPCS3)
provides the equilibrium structure and rotational constants; level L1
(DPCS3, here revDSD-PBEP86-D3BJ/3F12red) supplies the electronic
torsional barrier. Level L0 denotes
B3LYP with its stated basis set and supplies the harmonic and anharmonic
fields, passive-mode corrections and the shape of the coupled internal
potential. The passive field uses L0/6-31+G(d), while the acquired
2D potential and molecular path use L0/aug-cc-pVTZ.
The threefold barrier is 376.98~cm$^{-1}$ on the L0 section at zero
skeletal displacement and 399.57~cm$^{-1}$ from the relaxed L1
minimum and torsional maximum. Single points on those same L1 geometries
with explicitly correlated coupled-cluster singles and doubles with scaled perturbative
triples [CCSD(T$^*$)-F12c/cc-pVDZ-F12, level L2] in Molpro give
407.20~cm$^{-1}$, within 7.63~cm$^{-1}$ of L1.
\cite{Knizia2009F12,WernerMolpro2020}
The transverse zero-point increment of 9.77~cm$^{-1}$ from the 28
passive modes gives 386.75, 409.34 and 416.97~cm$^{-1}$, respectively.
The spectroscopic references are 416.21~cm$^{-1}$ from the
microwave A/E splittings\cite{NorrisKrisher1969} and 420.32~cm$^{-1}$
from the global fit.\cite{Bruckhuisen2022} L1 lies 6.87 and
10.98~cm$^{-1}$ below these values, respectively. L2 lies
0.76~cm$^{-1}$ above the first and 3.35~cm$^{-1}$ below the second.
At fixed geometries and basis, using unscaled perturbative triples
raises the corrected coupled-cluster barrier to 420.15~cm$^{-1}$.
The shift of 3.18~cm$^{-1}$ measures sensitivity to the triples
treatment. This shift and the L1 discrepancies are case-specific
error scales. An uncertainty estimate for the composite barrier
would also require assessing the basis and the transverse
zero-point contribution. Both explicit motions are excluded
from the passive vibrational corrections.

Table~\ref{tab:2mf-fixed-field} compares predictions on the same 53
assigned rotational lines through $J=8$. Replacing the L0 equilibrium
reference and electronic barrier by BL1 and L1 reduces the RMS by 69.1\%
in one channel and 83.0\% in two coordinates. The passive corrections,
kinetic representation and acquired coupled-field shape are common to
both electronic models. These predictions use hybrid and double-hybrid
density-functional calculations without adjustment to line frequencies.

In the 2D Hamiltonian, the composite energy difference between the
relaxed minimum and maximum supplies a target for $V_3$, the threefold
Fourier coefficient at zero skeletal displacement. The fit changes
this component by adding $\Delta V_3[1-\cos(3\alpha)]/2$ at every
skeletal displacement, where $\alpha$ is the methyl angle.
The mixed potential terms and the underlying field retain their
calculated shapes. The fit can also adjust the rotational offsets, the inverse-inertia
coefficient $F$, the dimensionless rotation--torsion coupling $\rho$,
and the sixth harmonic $V_6$.

The full QM quartic tensor of the passive modes remains in the
Hamiltonian. The fit adds five independent corrections along the
Watson A operators $\Delta_J$, $\Delta_{JK}$, $\Delta_K$, $\delta_J$
and $\delta_K$. A zero correction recovers the calculated tensor.
The prescribed zero-centered predicates have interval half-widths of
30\% of the projected QM coefficient magnitude with a 0.10~kHz floor,
so their Gaussian scales are 15\% with a 0.05~kHz floor. The barrier
scan uses the broader quartic scales of 30\% with a 0.10~kHz floor.
The contracted Hamiltonian treats the two explicit motions.

The two-coordinate fits with quartic predicates in
Table~\ref{tab:2mf-fixed-field} use all 53 lines. The lines connect rotational levels
within individual torsional states. After accounting for the other fit
directions, the weighted responses to $\log F$ and $V_3$ have a cosine
of $-0.99990$. The data therefore constrain essentially a combination
of the inverse inertia and the threefold potential coefficient.

At the prescribed weights, the fit gives $F/F_{\rm QM}=0.4948$,
$V_3=172.24$~cm$^{-1}$ and a line RMS of 1.046~MHz. The departures
are $10.1\sigma_F$ and $48.9\sigma_{V_3}$ below the calculated centers.
A tight barrier constraint with $\sigma_{V_3}=0.2$~cm$^{-1}$ brings
$F/F_{\rm QM}$ close to unity and raises the RMS to 1.522~MHz.
That Gaussian scale is far smaller than the 7.63~cm$^{-1}$ difference
between L1 and L2 electronic barriers.

\begin{figure}[tbp]
\centering
\includegraphics[width=\columnwidth]{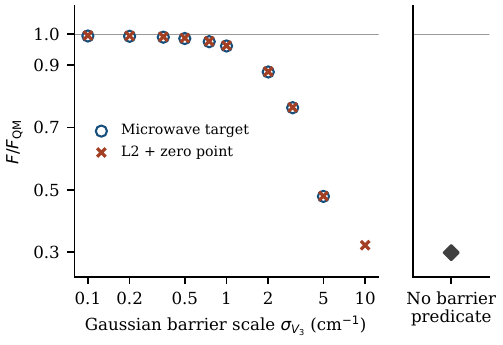}
\caption{Sensitivity of the fitted torsional inverse inertia to the
barrier weight in 2-methylfuran. All points use the same 53 lines and quartic predicates, with $F$
free. The 10~cm$^{-1}$ point uses the coupled-cluster target.}
\label{fig:barrier-weight-2mf}
\end{figure}

At a broad barrier scale of 10~cm$^{-1}$, the fit approaches the
quartic-only result (Fig.~\ref{fig:barrier-weight-2mf}). Adding an
equally broad $F$ constraint with $\sigma_F=10\%$ leaves $F$ and $V_3$
below their centers by 6.8 and 32 times the respective half-widths in
Table~\ref{tab:lock-composite-prescription}. The low RMS of this fit
reflects the compensation between the two parameters. The independent
barrier benchmarks measure discrepancies for B3LYP and G3 at their
respective levels (Table~\ref{tab:qm-scale-calibration}).

The two tests with a stronger $F$ constraint are given in
Table~\ref{tab:2mf-fixed-field} and compared in detail in the SI.
With $\kappa_F=2500$ and the prescribed barrier and quartic scales,
four quartic corrections are within their prescribed intervals.
The $\delta_J$ correction is $-0.159$~kHz for a half-width of
0.100~kHz. Section~\ref{sec:lock-constraint-discussion} identifies the
lines responsible for this departure.

The original 53 lines include 22 from the first excited torsional
state ($v_t=1$). The fitted model predicts 46 additional $v_t=1$
frequencies through $J=15$ with an RMS error of 3.501~MHz.\cite{Bruckhuisen2022}
With $F$ free and the barrier and quartic predicates held at the
same weights, enlarging the fit from 53 to 99 lines shifts
$F/F_{\rm QM}$ from 0.4805 to 0.5414 and $V_3$ from 165.86 to
192.67~cm$^{-1}$. The 99-line RMS is 0.986~MHz. Within that fit,
the 46 added lines give 0.719~MHz and the original 53 give
1.169~MHz, compared with 1.034~MHz in the fit to those 53 alone.
The SI gives the fitted parameters and individual residuals.

These results complement methoxyacetaldehyde: its soft skeletal motion
strongly changes the methyl doublets, whereas the stiffer coordinate in
2-methylfuran has a smaller effect on the internal band and a measurable
virtual contribution to resolved rotation.

\begin{table}[tbp]
\caption{Fits and predictions for the same 53 lines of 2-methylfuran.
For the projected-quartic tests, scales are listed as
$\sigma_{V_3}$ (cm$^{-1}$), effective $\sigma_F$ (\%), and quartic scale
(\%). A dash denotes an absent predicate. The 30\% and 15\% quartic
scales have floors of 0.10 and 0.05~kHz, respectively. The barrier
center in these tests is 416.97~cm$^{-1}$.}
\label{tab:2mf-fixed-field}
\centering\footnotesize
\setlength{\tabcolsep}{2pt}
\begin{tabular}{@{}lcrrrr@{}}
\toprule
Model & Scales & RMS & Max. & $F/F_{\rm QM}$ & $V_3$\\
 & & \multicolumn{2}{c}{(MHz)} & & (cm$^{-1}$)\\
\midrule
L0, 1D & & 179.829 & 706.874 & &\\
Multilevel, 1D & & 55.620 & 245.079 & &\\
L0, 2D & & 146.970 & 548.172 & &\\
Multilevel, 2D & & 25.050 & 108.057 & &\\
QM fit, 1D & & 2.364 & 8.002 & &\\
QM fit, 2D & & 1.320 & 3.096 & &\\
\addlinespace
\multicolumn{6}{@{}l}{Projected-quartic tests, 2D}\\
Quartic only & --/--/30 & 0.928 & 3.172 & 0.2978 & 88.68\\
Tight barrier & 0.2/--/30 & 1.522 & 3.595 & 0.9948 & 416.26\\
Broad barrier & 10/--/30 & 0.931 & 3.198 & 0.3214 & 98.16\\
Prescribed scales & 5/5/15 & 1.046 & 3.245 & 0.4948 & 172.24\\
Stronger $F$ & 10/0.20/30 & 1.488 & 3.504 & 0.9652 & 400.85\\
$\kappa_F=2500$ & 5/0.10/15 & 1.5185 & 3.588 & 0.9908 & 414.15\\
\addlinespace
Global fit (21 par.) & & 0.04705 & 0.20281 & &\\
\bottomrule
\end{tabular}
\end{table}

The ground-state rotational constants provide a complementary measure of
the molecular reference (Table~\ref{tab:2mf-B0}). With the multilevel model,
the two-coordinate values differ from experiment by 0.0467\%, 0.0171\%
and 0.0648\% for $A_0$, $B_0$ and $C_0$, respectively. These unfitted
constants include the passive correction and explicit molecular response.
Resolved line frequencies additionally probe tunneling and torsion--rotation
interactions, explaining their stronger sensitivity to the internal model.

\begin{table}[tbp]
\caption{Unfitted ground-state rotational constants of 2-methylfuran
(MHz). Experimental values are from the ERHAM $v_t=0$ analysis in
Ref.~\citenum{Bruckhuisen2022}; calculated values include passive and
explicit vibrational contributions.}
\label{tab:2mf-B0}
\centering\footnotesize
\setlength{\tabcolsep}{3pt}
\begin{tabular}{@{}lrrr@{}}
\toprule
Reference & $A_0$ & $B_0$ & $C_0$\\
\midrule
Experiment & 8791.54486 & 3543.32180 & 2565.60324\\
L0, two coordinates & 8805.42528 & 3528.79187 & 2560.07709\\
Multilevel, one channel & 8795.10771 & 3543.94946 & 2567.27655\\
Multilevel, two coordinates & 8795.65343 & 3543.92683 & 2567.26532\\
\midrule
2D relative error (\%) & $+0.0467$ & $+0.0171$ & $+0.0648$\\
\bottomrule
\end{tabular}
\end{table}

The high-$J$ comparison for 2-methylfuran uses the rho-axis method
(RAM), which chooses a molecular axis along the dominant
rotation--torsion coupling. We refit all 17,894 observed components
through $J=70$ with \LOCK{} and an established rho-axis program, using identical
Hamiltonian terms, starting coefficients and weights. Both programs
vary the same 21 parameters with $F$ fixed. The calculated frequencies
at the common starting coefficients agree to 0.025~Hz RMS, and the
two refinements yield an RMS residual of 108.824~kHz against the
observations. The median single-thread times for two refinement
steps are 33.57~s for \LOCK{} and 56.81~s for the
reference, a factor of 1.69. The SI identifies the reference program
and gives the complete timing conditions.

\subsubsection{Reference Hamiltonians and torsion--rotation benchmarks}

In the principal-axis method (PAM), the rotational tensors are
referred to the molecular inertia axes. The geometry-dependent
WMS-Rot calculations provide the molecular fields and reference fits for
Table~\ref{tab:wms-lock-cases}.\cite{LazzariBaroneRotTun2026}
Vinylsulfur pentafluoride extends the comparison to a fourfold heavy
internal rotor. For its eight measured component differences, frozen,
rigid-metric and relaxed-path descriptions give RMS errors of 1.579,
0.598 and 0.225~MHz.

In phenyl acetate, phenyl and methyl torsions give two measured skeletal
gaps at $J=0$.\cite{Ferres2022} A restricted additive surface leaves a
1.35--1.38~GHz error in the E gap. Coupled surfaces with minimized-profile
barriers of 20.65, 26.71 and 68~cm$^{-1}$ all reproduce both gaps within
their experimental uncertainties. Changing the weight on mixed terms
can reverse the sign of the selected coupling while retaining gap
agreement. The two gaps thus constrain combinations of barrier shape and
coupling. Rotational transitions beyond these two gaps offer a way to
distinguish the compatible surfaces.

In 1,3-propanediol, the two terminal OH torsions define two conformer
pairs with different chiral tunneling gaps.\cite{Smirnov2013} A correlated
surface reproduces both gaps and passes the local-state assignment
checks. Enlarging the additive family beyond the original two adjustable
directions also brings both numerical gaps close to experiment. The
expanded search yields no additive candidate that passes the assignment
checks for both conformers. At fixed potential, enlarging the Fourier
basis and refining the kinetic quadrature changes the gaps by at most
0.53~Hz per refinement and preserves these assignments.

\begin{table*}[t]
\centering\footnotesize
\renewcommand{\arraystretch}{1.12}
\caption{Geometry-dependent tunneling cases transferred from the WMS-Rot
rotational-tunneling study.\cite{LazzariBaroneRotTun2026} The diagnostics motivate the checks used
with LOCK. The fixed-field Fourier--sine verification in LOCK is reported
above for methoxyacetaldehyde.}
\label{tab:wms-lock-cases}
\begin{tabular}{@{}l@{\hspace{1em}}l@{\hspace{1em}}l@{\hspace{1em}}l@{}}
\toprule
\parbox[t]{0.18\textwidth}{\raggedright System\strut} & \parbox[t]{0.17\textwidth}{\raggedright Coordinates\strut} & \parbox[t]{0.31\textwidth}{\raggedright Diagnostic\strut} & \parbox[t]{0.27\textwidth}{\raggedright Consequence for LOCK\strut}\\[0.8ex]
\midrule
\parbox[t]{0.18\textwidth}{\raggedright trans-Methoxy\-acetaldehyde\strut} & \parbox[t]{0.17\textwidth}{\raggedright methyl phase and skeletal torsion\strut} & \parbox[t]{0.31\textwidth}{\raggedright 216.2 to 53.6~kHz at fixed DSD profile; 43.0~kHz with spectator and geometric corrections\strut} & \parbox[t]{0.27\textwidth}{\raggedright Retain the soft transverse motion and converge products and rotational contraction separately\strut}\\[0.8ex]
\parbox[t]{0.18\textwidth}{\raggedright Vinylsulfur pentafluoride\strut} & \parbox[t]{0.17\textwidth}{\raggedright one fourfold SF$_5$ torsion\strut} & \parbox[t]{0.31\textwidth}{\raggedright 1.579/0.598/0.225~MHz across the same hierarchy\strut} & \parbox[t]{0.27\textwidth}{\raggedright Support arbitrary periodicity and coordinate-dependent inertia, rather than a methyl-only model\strut}\\[0.8ex]
\parbox[t]{0.18\textwidth}{\raggedright Phenyl acetate\strut} & \parbox[t]{0.17\textwidth}{\raggedright coupled phenyl and methyl torsions\strut} & \parbox[t]{0.31\textwidth}{\raggedright restricted additive fit misses the E gap by 1.35--1.38~GHz. Coupled profiles with different barriers match both gaps\strut} & \parbox[t]{0.27\textwidth}{\raggedright Compare compatible surface families using more than the fitted gaps\strut}\\[0.8ex]
\parbox[t]{0.18\textwidth}{\raggedright 1,3-Propanediol\strut} & \parbox[t]{0.17\textwidth}{\raggedright two coupled OH torsions\strut} & \parbox[t]{0.31\textwidth}{\raggedright expanded additive fits approach both gaps. The correlated fit passes both assignment checks\strut} & \parbox[t]{0.27\textwidth}{\raggedright Track localized states as well as the gaps during refinement\strut}\\[0.8ex]
\bottomrule
\end{tabular}
\end{table*}

The two approaches share a potential, an inverse-mass matrix, a
rotation--torsion coupling and an inverse-inertia tensor derived from
the molecular geometries. WMS-Rot provides a setting for analysing
one or two periodic internal rotations and fitting selected
splittings. In \LOCK{}, the same physics can be combined with confined
coordinates, other vibrations, spin couplings and transition intensities.
These cases also show why a relaxed path requires a kinetic model
consistent with its geometry and why a few splittings can be reproduced
by several distinct potential surfaces.

For CH$_3$SH, we check the full set of published operators of the
RAM36 rho-axis program through $J=61$. Refinement uses the distributed
calculated frequencies and the printed parameters. The 20\% set of
reference frequencies excluded from the reconstruction gives a
0.117~MHz RMS difference.

An independent intensity test uses the public H$^{13}$COOCH$_3$ archive of
Carvajal \textit{et al.}\cite{Carvajal2010}  For 213 unblended, explicitly
assigned $v_t=0$ A-species transitions with $J\leq12$, calculated principal-axis
line strengths have a log-strength correlation of 0.999987 with the published
BELGI/RAM values.  The median LOCK/reference normalization ratio is 1.00057;
after reporting this convention diagnostic without fitting it, the median and
95th-percentile absolute relative differences are 0.138\% and 0.994\%.

\subsubsection{Dimensionality of tunneling in 1,3-propanediol}
\label{sec:propanediol-workflow}

The measured ground-state splittings of 1,3-propanediol are
5.423 and 39.224~MHz for conformers I and II, respectively.
\cite{Smirnov2013} Table~\ref{tab:propanediol-qm} compares these gaps with
predictions from molecular fields built with second-order
M{\o}ller--Plesset theory (MP2) with the jun-cc-pVTZ basis.
\cite{MollerPlesset1934,PapajakTruhlar2011}
The two-dimensional (2D) model quantizes the terminal OH torsions on
a relaxed, periodic Fourier potential. The four-dimensional (4D) model
includes both combinations of the two skeletal dihedrals explicitly.
The three-dimensional (3D) model projects the same 4D Hamiltonian onto
the local ground function of the symmetric skeletal coordinate. The
3D--4D pair therefore tests dimensionality on a shared field. The
relaxed 2D result is a separate molecular model.
The 4D Fourier potential uses calculated energies, gradients and
Hessians around minima and saddles, with additional electronic points
constraining the paths between wells. On 14 electronic energies along
the reaction path that were withheld from the fit, the surface has
a 3.34~cm$^{-1}$ RMS error. Figure~\ref{fig:propanediol-workflow}
shows how the four-coordinate model connects the electronic field to
the spectrum. The DVR yields the zero-rotation tunneling states.
Their energies and wavefunctions enter the rotational calculation
together with the molecular kinetic tensors.

\input{sections/lock_propanediol_workflow.tex}

\begin{table}[t]
\centering
\caption{Ground-state tunneling gaps at $J=0$ in 1,3-propanediol (MHz).
The 3D and 4D columns use the same molecular field and grid. The 2D
calculation uses a separately fitted relaxed surface.}
\label{tab:propanediol-qm}
\begin{ruledtabular}
\begin{tabular}{lrrrr}
Conformer & 2D & 3D & 4D & Experiment \\
\hline
I  & 6.963 & 5.812 & 6.015 & 5.423 \\
II & 30.438 & 32.862 & 37.350 & 39.224 \\
\hline
RMS error & 6.308 & 4.507 & 1.390 & --- \\
\end{tabular}
\end{ruledtabular}
\end{table}

The relaxed 2D calculation gives an economical QM reference for
the concerted OH motion. It uses a Fourier basis, a constant
kinetic metric, and the zero-point contribution of the 31
transverse modes. The calculated gaps of 6.963 and 30.438~MHz
differ from experiment by $+1.540$ and $-8.786$~MHz. Enlarging the
Fourier basis changes both gaps by less than 0.03~Hz. Changing
the constant metric moves the gap for II across
29.41--31.50~MHz. The 2D calculation therefore identifies the
larger splitting of II and quantifies the accuracy obtained
when the skeletal coordinates respond only through relaxation
and the passive zero-point correction.

The 3D and 4D DVR calculations use the same molecular field and
grid. Their difference measures the effect of quantizing the
symmetric skeletal coordinate explicitly, with all molecular
parameters kept fixed. The gap RMS error decreases from 4.51~MHz
in 3D to 1.39~MHz in 4D. The relaxed 2D calculation gives
6.31~MHz with its own potential and kinetic metric.

The effect depends on the conformer. For I, the 3D and 4D gaps
(5.812 and 6.015~MHz) differ by about 0.2~MHz, comparable to the respective
changes of 0.11 and 0.30~MHz between the two finest shared grids.
The effect is within the numerical sensitivity of the comparison.
For II, the absolute error falls from 6.36~MHz in 3D to 1.87~MHz in
4D. This reduction is more than an order of magnitude larger than the
change on the final 4D grid enlargement. The 3D gap for II still changes
by 4.94~MHz between its last two grids. The finest 3D calculation gives
a gap RMS of 2.06~MHz.

The finer 4D calculation gives gaps of 6.240 and 37.639~MHz before any
line refinement. The final grid enlargement changes the 4D gaps by
about 0.08~MHz for I and 0.13~MHz for II, well below the residual errors
of $+0.82$ and $-1.59$~MHz. The 4D gaps are numerically stable over the
final grid enlargement. The remaining discrepancies reflect the molecular
model, including the electronic potential, the kinetic metric and the
passive-mode treatment.

The two microwave studies determine effective tunneling splittings
from rotational transitions. Plusquellic \textit{et al.}\cite{Plusquellic2009}
used separate rotational constants for the two tunneling substates and
obtained $J=0$ gaps of 5.4210(28) and 39.2265(24)~MHz. They interpreted
the gaps with calculated inversion paths and a semiclassical
tunneling analysis. Smirnov \textit{et al.}\cite{Smirnov2013} used
common rotational constants for the substates within each conformer,
with independent terms for the rotational dependence of the splitting
and for Coriolis coupling. Their fits to 3384 and 2947 millimeter-wave
and microwave frequencies gave gaps of 5.42284(38) and
39.22430(38)~MHz and RMS errors of 20.7 and 16.4~kHz, respectively.

The quantum-mechanical (QM) calculation supplies the potential,
the kinetic metric and the transverse zero-point energy that
determine the positions and couplings of the wells. The DVR
wavefunctions then provide the two tunneling states on which the
rotational tensors and rotation--tunneling terms are contracted.
This makes it possible to test which skeletal motions matter and
to start the spectral refinement from operators tied to the same
molecular field. The line fit can then refine the effective gaps
and their rotational dependence while preserving that field.

For the comparison of PCS2 and BDPCS3 equilibrium structures, we
combine second-order vibrational perturbation theory (VPT2) for the
passive modes with the explicit DVR correction in a common molecular
frame.
\[
  \mathbf T_0 = \mathbf T_e-\boldsymbol\Delta_{\rm VPT2}^{(29)}
                       +\delta\mathbf T_{\rm DVR}^{(4)} .
\]
Here $\boldsymbol\Delta_{\rm VPT2}^{(29)}$ uses the equilibrium-minus-ground-state
sign convention and includes only the 29 modes transverse to the explicit
coordinates. The signed DVR increment is the change relative to the
equilibrium tensor of the same four-dimensional field. The projection
onto the transverse subspace removes the four explicit coordinates from
the VPT2 contribution, so each vibrational subspace enters once. The
principal values of $\mathbf T_0$ give $A_0$, $B_0$ and $C_0$.

The aligned structures differ by 0.0082 and 0.0075~\AA\ in Cartesian RMS
for I and II, and the largest change among the four explicit dihedrals
is $0.43^\circ$. At fixed vibrational corrections, going from BDPCS3 to
PCS2 increases $B_e$ by 31.30 and 34.18~MHz for I and II, respectively.
The RMS errors of the three ground-state rotational constants change from
6.04 to 21.27~MHz for I and from 22.88 to 14.62~MHz for II relative to
the parity-averaged experimental constants.\cite{Plusquellic2009}
The remaining MHz-scale deviations limit the use of these calculated
constants to starting values for line assignment and refinement.

Using the same PCS2 equilibrium constants, we compare VPT2
corrections over all 33 modes from B3LYP/6-31+G(d) and
revDSD-PBEP86-D3BJ/3F12$^{-}$. The revDSD corrections reduce the
RMS discrepancy in $A_0$, $B_0$ and $C_0$ from 6.87 to 3.42~MHz
for conformer I and from 6.57 to 0.82~MHz for conformer II.
The vibration-corrected constants replace the localized principal
values of the rotational tensor. They supply the common vibrational
shift, while the saved 4D operator supplies the tunneling gaps and
state-dependent rotation--tunneling terms. Before refinement, the
RMS on the same 84 assigned lines is 44.57~MHz with the B3LYP
corrections and 7.78~MHz with revDSD.

Both refinements give 0.964~MHz line RMS with 4D tunneling fixed
and Gaussian scales of 0.05\% of the respective rotational centers.
All six constants lie within their declared $\pm2\sigma$ intervals
($\pm0.10\%$) with the revDSD centers. With the B3LYP centers,
$A_0$ of I and II and $B_0$ of II lie outside. For $B_0$ of II, the
required shift from its QM center changes from $+8.05$ to $-0.97$~MHz.

For the contracted 4D model, the two saddle heights affect the
$J=0$ gaps through nearly collinear responses. Refining only their
heights with Gaussian predicate scales of 5~cm$^{-1}$ gives gaps of
6.15 and 38.12~MHz in the local response calculation. Releasing
the heights in a fit of 84 resolved lines formally places the
crossed saddle below minimum II. With the calculated surface fixed,
two independent effective gaps give 5.406 and 39.231~MHz and a
15.15~kHz RMS in the 20-parameter fit. The line frequencies constrain
these gap parameters more directly than the saddle heights.
The residuals of the 19 resolved doublets of conformer I isolate
the rotation--tunneling contribution. Adding the leading $J$- and
$K_a$-dependent corrections to the gaps reduces the 84-line RMS from
15.15 to 5.72~kHz and the separation RMS from 40.13 to 6.44~kHz.
Within \LOCK{}, the 24-parameter contracted model gives 12.45~kHz
RMS on the pooled excluded lines, compared with 27.67~kHz with two
independent gaps and 15.83~kHz with the 29-parameter Watson model
reconstructed from Plusquellic \textit{et al.}\cite{Plusquellic2009}
All three fits use the same four training partitions and line weights.
In a separate program check, \LOCK{} and SPFIT both give 5.52~kHz
when refining the same 29 Watson coefficients on all 84 lines.
The individual residuals agree within 5~Hz, at the resolution of the
SPFIT output.

In a sensitivity test, we allow the two tunneling substates to
differ in their fitted quartic corrections and in the coefficient
of $J_b^2-J_c^2$. The 38-parameter model reaches 5.46~kHz on the
84 fitted lines within the iteration budget and gives 13.62~kHz
on the grouped assessment. The 24-parameter model gives the
lowest excluded-line RMS among these models. The SI reports the
Coriolis correction and parity-dependent variants, the shared
partitions and the convergence diagnostics.

\subsubsection{Non-equivalent methyl rotors: 2,4-dimethylfluorobenzene}
\label{sec:dmfb-results}
The two methyl rotors of 2,4-dimethylfluorobenzene give rise to five
torsional species. We use the published rho axes and rotational
constants for this comparison.\cite{Khemissi2024} The two barriers differ by more than an
order of magnitude and one top approaches
the free-rotor limit. We use 885 assigned transitions from the published
Table S5, with a species-stratified split of 709 training and 176 validation
lines. A
combination-difference fit of the training network predicts 145 validation
lines whose two states belong to the same connected training component, with
a 4.124~kHz RMS.  The remaining 31 lines join components whose relative
origins are intentionally undetermined by the training subset and are not
used in that statistic.

The two-rotor Hamiltonian includes $V_{31}$, $V_{32}$,
$F_{12}p_1p_2$, $V_{12}(1-\cos3\alpha_1)(1-\cos3\alpha_2)$, coordinate-dependent
rotational tensors, $p_\mu^2J_aJ_b$, $p_\mu J_aJ^2$, and the independent
$p_\mu\{J_a^2,J_b\}/2$ family required by the published $q_K$ and $r_K$
terms.  The latter also contains $p_\mu J_a^3$ when $a=b$.  In a product DVR, the Hamiltonian is Hermitian within
$1.8\times10^{-12}\MHz$. The excluded-line comparison tests the
assignments and combination differences.

A nonlinear refinement uses 30 adjustable coefficients. Six working
predicates and 24 weak constraints supplement the 709 fitted
frequencies. The remaining 176 frequencies are excluded from the fit.
The SI gives the ordered operator products that define the Hamiltonian. With 401 contracted functions on a $39\times39$ grid and a
fixed $J,K$ contraction of 36 functions per sector, the converged training,
validation, and all-line RMS values are 4.774, 3.582, and 4.562~kHz,
respectively.
The fit satisfies the declared local stationarity tests. Independent
contraction and quadrature enlargements keep numerical frequency changes
below 14~Hz, well below the kHz spectral residuals. The data and augmented
Jacobians both have rank 30. Parameter uncertainties remain conditional on
the declared theoretical constraints; the SI gives convergence, covariance
and parameter-sensitivity diagnostics.

The reference reconstruction uses the published equilibrium constants
as starting targets for the BELGI Hamiltonian, which is expressed in
axes close to the principal inertia axes.\cite{Khemissi2024} The
molecular predicates in the paired comparison below use the composite
input from Sec.~\ref{sec:qm-rotation-protocol}.

A paired retrospective refinement uses 99 of the training lines.
Both fits start from the 709-line solution and use the same
assignments and 24 weak constraints. The second fit adds three
composite rotational predicates and three torsional predicates from
published potential parameters. Without these six predicates,
$\delta A$ and $\delta B$ depart from their composite centers by
26.57 and 3.52 Gaussian scales. With them the departures are 0.35
and 0.61 widths. The other four corrections stay within three widths
in both fits. Even at full data-Jacobian rank, the correlation of
$\delta A$ with the torsion--rotation coefficient $f_{1K}$ is
$-0.9994$ in the first fit. The working
widths set the compatibility criterion for this comparison.
For $\delta A$, $\delta B$ and $\delta C$, each width is 0.2\% of the
corresponding diagonal element of the bare composite rotational tensor
in the fit basis. This retrospective test uses tensor elements, while
Table~\ref{tab:lock-composite-prescription} sets defaults for principal
ground-state constants (see the width provenance table in the SI). This assumed width is 2.63
times the monoterpene BPCS scale of 0.0761\% in
Table~\ref{tab:qm-scale-calibration} and 2.26 times that scale after
multiplication by its indicative $k_c$. The BPCS pilot concerns
principal-axis constants of a different molecular family. At fixed
free-fit parameters and centers, a narrower width would increase
the standardized departure. The dimethylfluorobenzene flag remains
conditional on its Gaussian scales.

The fitted-line RMS changes from 5.70 to 6.45~kHz and the RMS on
the same 176 excluded lines decreases from 9.73 to 7.29~kHz. The
709-line refinement above gives 3.582~kHz on those 176 lines.
Of these excluded lines, 41 share an upper and lower rotational
label pair $(J,K_a,K_c)$ with fitted lines, omitting torsional species.
The three composite rotational targets and their Gaussian scales were
introduced after the 709-line fit. The three torsional targets and their
widths were retained from that fit. This retrospective comparison shows
that the six predicates stabilize $\delta A$ and $\delta B$ in a poorly
determined local refinement. A prospective comparison would be needed
to test the choice of scales.

For the 709-line reference fit, local nonlinear profile checks
reoptimize all nuisance coefficients while
fixing either $\delta A$ or $\delta V_{31}$ at one conditional standard error
on each side of its optimum. The penalized cost rises by 0.916--0.991, close
to the local quadratic value of one; these four points do not define complete
confidence intervals. Data-only standard errors are 3.19 and 1.74 times their
augmented values, respectively. Nevertheless, halving or doubling all six working
predicate widths changes fitted coefficients by at most 0.0702 and 0.0239
original conditional standard errors, and training frequencies by at most
185 and 59~Hz. Thus point estimates are locally stable to these weight changes,
while their individual uncertainties remain conditional on QM information.

With the final model fixed, we predict 80 $a$-type transition
components with upper $J=13$--16, beyond the fitted range. These
transitions use the dipole component along the $a$ axis.
Increasing the basis from 401 to 481 functions changes the
frequencies by at most 0.0433~Hz. The SI lists these predictions
for future comparison with measurements.

\begin{figure*}[tbp]
\centering
\includegraphics[width=\textwidth]{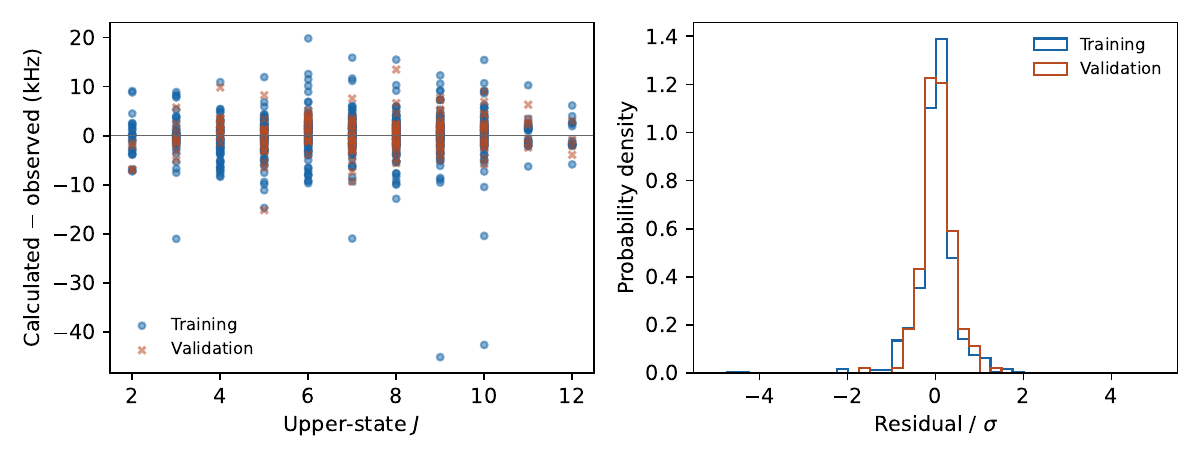}
\caption{Converged two-rotor fit for 2,4-dimethylfluorobenzene.
Left: calculated minus observed frequencies versus upper-state $J$.
Right: residuals divided by their declared uncertainties. Training and
validation lines are distinguished; validation does not enter the objective.
All 885 assigned frequencies are retained.}
\label{fig:dmfb-converged-residuals}
\end{figure*}

Figure~\ref{fig:dmfb-converged-residuals} compares the fitted and
excluded-line residuals at the converged parameters.

\begin{figure}[tbp]
\centering
\includegraphics[width=0.98\linewidth]{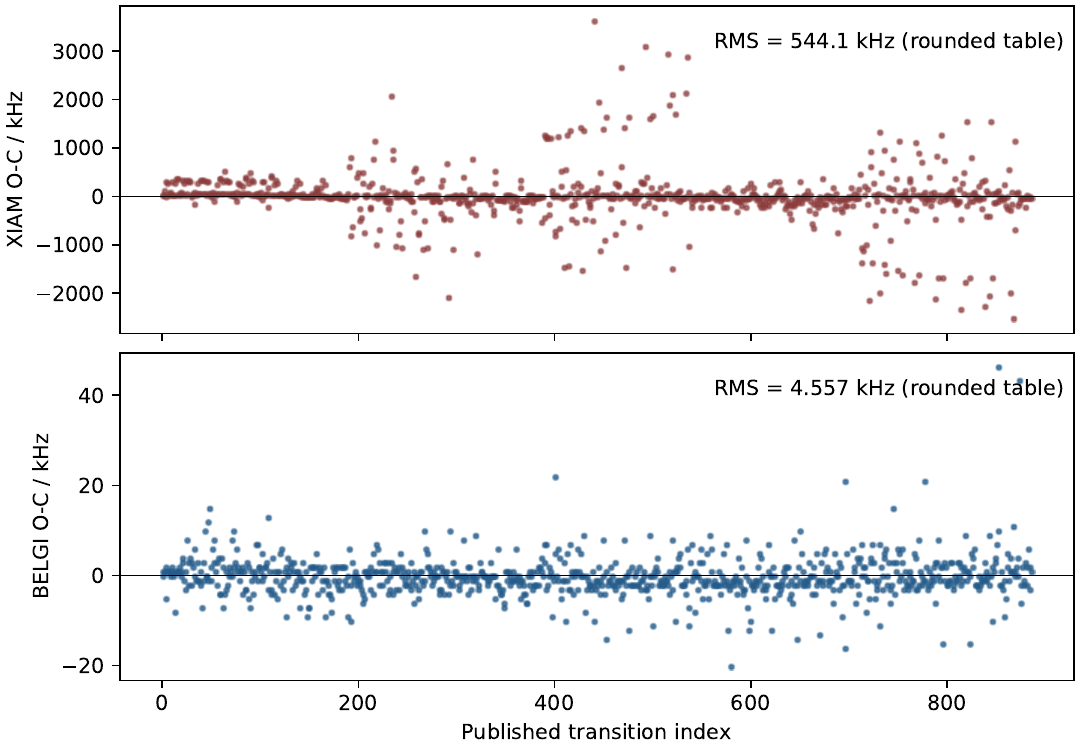}
\caption{Published residuals for 2,4-dimethylfluorobenzene.}
\label{fig:dmfb24-residuals}
\end{figure}

Table~\ref{tab:dmfb24-qm-fit} compares the molecular starting values
with the published fit; Fig.~\ref{fig:dmfb24-residuals} shows the
published residuals.

\begin{table}[tbp]
\centering
\caption{Published quantum-chemical and BELGI fit values for
2,4-dimethylfluorobenzene.  Rotational constants are in MHz and potential
coefficients in cm$^{-1}$.  The principal-axis BELGI values are used so that
the rotational comparison is frame consistent.}
\label{tab:dmfb24-qm-fit}
\begin{tabular}{lrrr}
\toprule
Parameter & QM start & BELGI fit & Change (\%)\\
\midrule
$A$ & 3001.7 & 2927.5 & $-2.47$\\
$B$ & 1282.4 & 1277.53 & $-0.38$\\
$C$ & 908.6 & 909.3679 & $+0.085$\\
$V_{31}$ & 203.4 & 233.92 & $+15.0$\\
$V_{32}$ & 12.1 & 16.860 & $+39.3$\\
$V_{12}$ & $-6.03$ & $-6.529$ & $+8.27$\\
\bottomrule
\end{tabular}
\end{table}

\subsubsection{Equivalent methyl rotors: 2,5-dimethylthiophene}

In 2,5-dimethylthiophene (DMTP), molecular symmetry interchanges the
two methyl rotors. The starting potential and
geometric and kinetic tensors were derived from the converged points of a
B3LYP/6-311++G(d,p) torsional scan, with the permutation--inversion action
constrained by the molecular geometry. The $9\times9$ scan contains only four
sets of symmetry-distinct points. The third and sixth torsional
harmonics have indistinguishable effects on this grid, so we fit
only the three independent symmetry-allowed Fourier combinations
that the grid resolves.

The comparison uses the 157 included transitions in Supplementary Table S5 of
Van, Stahl, and Nguyen.\cite{Van2015DMTP} All torsional components of a given
rotational transition were assigned together either to a training set (130
lines) or to a held-out set (27 lines). No observed frequency was used to
assign a torsional sector or track a state. The five Watson A-reduction
quartic parameters were initialized from the calculated second-order
Møller--Plesset (MP2)/6-311++G(d,p)
values in Table S6(a) of the same supporting information.
This test uses the published MP2 center for $\delta_K$ with a
case-specific width of 100\% (0.0390~kHz). The semirigid
quartic default in Table~\ref{tab:lock-composite-prescription}
pertains to the separate composite protocol. A common 2 kHz
weighting scale was used because individual line uncertainties are not
reported. The QM predicate widths are declared model-discrepancy assumptions,
not calibrated uncertainties in the electronic-structure calculation.
The resulting changes for the 16-parameter model are summarized in
Table~\ref{tab:dmtp-qm-fit}.

\begin{table*}[t]
\centering\small
\caption{Quantum-chemical starting values and fitted values for the DMTP
model.}
\label{tab:dmtp-qm-fit}
\begin{tabular}{l@{\hspace{1em}}r@{\hspace{1em}}r@{\hspace{1em}}r@{\hspace{1em}}r}
\toprule
Parameter & Unit & QM start & Fitted value & Change (\%)\\
\midrule
$A_R(q_{\min})$ & MHz & 4940.1272 & 4963.6656 & $+0.48$\\
$B_R(q_{\min})$ & MHz & 1729.9576 & 1747.0822 & $+0.99$\\
$C_R(q_{\min})$ & MHz & 1302.0103 & 1313.2657 & $+0.86$\\
$\langle F_{11},F_{22}\rangle$ & MHz & 163119.33 & 159448.73 & $-2.25$\\
$\langle F_{12}\rangle$ & MHz & $-4667.7466$ & $-4895.8803$ & $+4.89$\\
RMS $\rho_a$ & 1 & 0.0297634 & 0.0301418 & $+1.27$\\
RMS $\rho_b$ & 1 & 0.00300816 & 0.00316181 & $+5.11$\\
RMS $\rho_c$ & 1 & 0.000547367 & 0.000546176 & $-0.22$\\
$c_{\phi_1}$ & cm$^{-1}$ & $-1.12919$ & $-1.24494$ & $+10.25$\\
$c_{\phi_2}$ & cm$^{-1}$ & $-1.17162$ & $-1.10447$ & $-5.73$\\
$c_{\phi_3}$ & cm$^{-1}$ & $-132.71607$ & $-115.84621$ & $-12.71$\\
$\Delta_J$ & kHz & 0.0630 & 0.065761 & $+4.38$\\
$\Delta_{JK}$ & kHz & 0.1710 & 0.137947 & $-19.33$\\
$\Delta_K$ & kHz & 0.8030 & 0.892312 & $+11.12$\\
$\delta_J$ & kHz & 0.01710 & 0.017685 & $+3.42$\\
\textbf{$\delta_K$} & \textbf{kHz} & \textbf{0.0390} & \textbf{0.221029} & \textbf{$+466.74$}\\
Derived $V_3=-2c_{\phi_3}$ & cm$^{-1}$ & 265.432 & 231.692 & $-12.71$\\
\bottomrule
\end{tabular}
\end{table*}

For this model, the training and held-out RMS values are $2.814$ and
$3.543$ kHz, respectively. A refit to all 157 transitions gives $2.914$
kHz, with a maximum absolute residual of $11.056$ kHz.

The published XIAM model also includes three higher-order internal-rotation
distortion terms. We added the molecule-independent operator family
\begin{equation}
 H_{\pi^2\mathrm{rot}}=\sum_{B\in\{J^2,J_a^2,J_b^2-J_c^2\}}
 D_B\left\{\sum_{\mu}(p_\mu-\boldsymbol{\rho}_\mu\!\cdot\!\mathbf J)^2,B\right\},
 \label{eq:dmtp-pi2}
\end{equation}
Here $D_B$ is the coefficient for each rotational operator $B$ and
$\boldsymbol{\rho}_\mu$ couples the $\mu$th torsion to overall
rotation. With these operators the all-line \LOCK{} refinement
reaches $1.730$~kHz RMS when the optimizer exhausts the allotted
number of model evaluations.

In a separate fit, we rescale the fit directions using the singular
values of the frequency-response matrix and choose the predicate widths
by five-fold cross-validation within the 130 fitted lines. Its RMS is $1.809$ kHz on those lines and $1.353$ kHz
on the 27 excluded components. They belong to eight rotational
transitions and were inspected during model development, so this is a
retrospective assessment. The source study also reports unresolved
splittings of about 10~kHz in some (00) and (01) torsional components.

In the initial 16-parameter model, the largest parameter displacement is the
$\delta_K$ quartic constant:
$0.0390\rightarrow0.2210$ kHz, a $466.7\%$ increase. With the declared
relative Gaussian scale of 100\%, the fitted displacement is
4.67 times that scale. This correction shifts the coefficient
substantially from its MP2 value. It shows that this parameter is absorbing
significant spectral discrepancy in the present model. Correlations with
omitted higher-order torsion--rotation operators or limitations of the
torsional surface are possible explanations, but this fit alone does not
separate them or establish a precise experimental $\delta_K$.

\begin{figure}[tbp]
\centering
\includegraphics[width=0.98\linewidth]{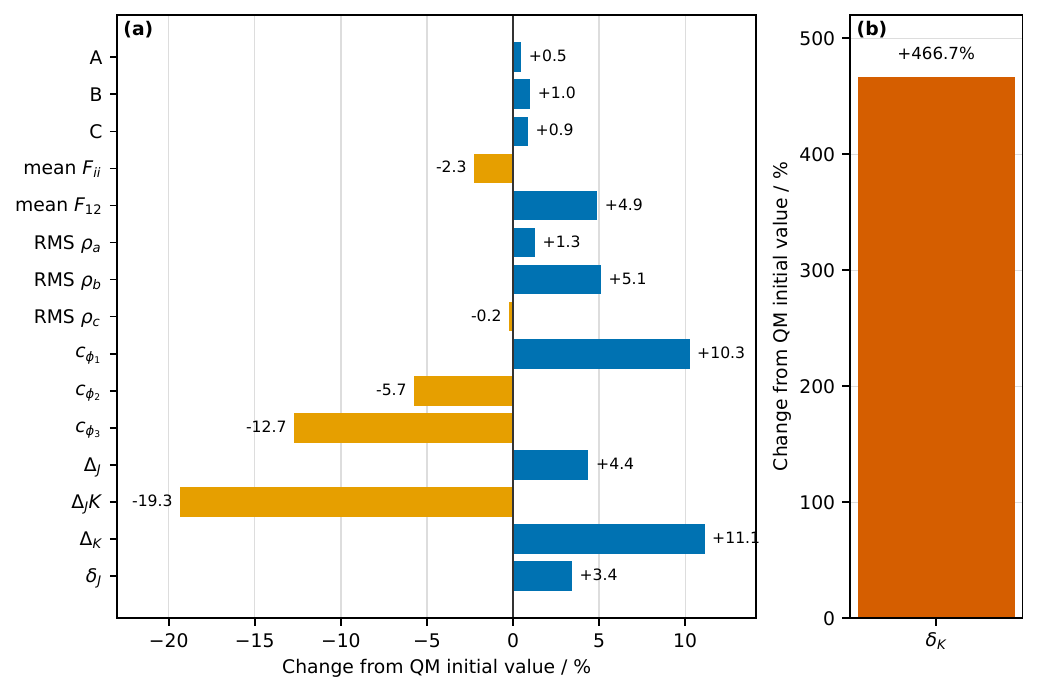}
\caption{Relative displacement of the fitted DMTP parameters from their
quantum-chemical starting values.}
\label{fig:dmtp-qm-shifts}
\end{figure}

Figure~\ref{fig:dmtp-qm-shifts} compares the parameter displacements.

For the initial 16-parameter model, numerical convergence is tighter than the
spectroscopic residual: increasing
the contraction from 49 to 81 LAM functions per sector changes included
frequencies by at most $125.4$ Hz; increasing each DVR grid from 45 to 51
points changes them by at most $0.14$ Hz. Recontracting the LAM basis at the
fitted potential and kinetic parameters changes the 81-function frequencies
by at most $0.30$ Hz. The directional relative error of the analytic Jacobian
is below $2.3\times10^{-8}$. The remaining mismatch is therefore not explained
by the tested grid or contraction errors.

\subsubsection{Two equivalent methyl rotors: acetone and dimethyl ether}

The QM-seeded acetone calculation uses the coupled two-methyl potential of
Dalbouha, Al-Mogren, and Senent, obtained with explicitly correlated
coupled-cluster singles and doubles with perturbative triples
[CCSD(T)-F12/aug-cc-pVTZ-F12].\cite{Dalbouha2021} The published effective methyl
barrier is 245.7~cm$^{-1}$ for the parent isotopologue. The calculation
uses the full Fourier potential, including the term coupling the sines
of the two methyl angles, and
the published mean torsional kinetic matrix. Translation symmetry and
the excited torsional manifold identify the experimental states before
the fit. With QM predicates, the seven-parameter fit gives RMS errors of
4.639 and 4.423~MHz for the 35 fitted and nine excluded lines,
respectively. Despite the coupled-cluster potential, the model retains
constant kinetic and rotational tensors. These errors measure performance
of that reduced molecular Hamiltonian. The complete effective-Hamiltonian
comparison with ERHAM tests the precision fit independently.

Acetone provides a separate effective-Hamiltonian reconstruction. The distributed reference example uses the lowest excited torsional
state. With identical final parameters,
\LOCK{} reproduces all 754 unblended
transitions within 50 Hz, the rounding resolution of the published output.
An independent fit from the distributed initial parameters uses all
671 positive-weight components, or 621 independent features after blend
averaging, through $J=38$. Its residual standard deviation is 2.41727712,
compared with the reference value 2.4172771; the unweighted feature RMS is
$0.218665\MHz$. Both calculations use the same 40 adjustable parameters.
All positive-weight features enter both fits.

Dimethyl ether tests the treatment of two equivalent methyl rotors
and their four torsional species, AA, EE, EA, and AE.
The published observations comprise 6830 assigned components
through $J=70$, grouped into 2941 measured features.
\cite{Endres2009} We refit the published effective Hamiltonian in
\LOCK{} and ERHAM with the same 34 adjustable parameters and the
same experimental uncertainties. In this comparison we give the
unresolved components within each feature equal weights in both
programs. Both fits give a feature RMS of 156.71~kHz and a
dimensionless residual standard deviation of 1.451762. All
calculated component frequencies agree within 51~Hz, consistent
with the 100~Hz resolution of the ERHAM output. On one thread, the median time for five refinement cycles is
18.23~s for \LOCK{} and 21.00~s for the established reference program.

A separate \LOCK{} calculation uses relative strengths from a
$b$-axis dipole of 1.302~D and thermal populations at 300~K to
weight the components. With these weights, the RMS is
$0.16601\MHz$ over measured features and $0.70616\MHz$ over
individual components.

\subsubsection{Proton-transfer tunneling: malonaldehyde at high $J$}
\label{sec:malon-results}

Malonaldehyde (3-hydroxypropenal) provides a non-torsional proton-transfer
test.  The starting full-dimensional surface is the CCSD(T)-F12* surface of
Mizukami, Habershon, and Tew.\cite{Mizukami2014}  Its archived local-channel
Hamiltonian contains 9360 basis functions and follows the Bowman $Q_{im}$
construction: a fixed rectilinear mass-scaled imaginary transition-state
normal coordinate is scanned while the orthogonal normal coordinates are
relaxed.\cite{WangBowman2008,WangBowman2013}  The extension retains several vibrational functions of a second, transverse
coordinate and contracts the remaining modes.
The production kinetic operator retains the constant rectilinear masses and
omits the variable effective mass and vibrational angular-momentum terms of the curved relaxed manifold.  Its order-four DVR splitting is
$19.052816\cm$, close to the spectroscopically refined $21.583140\cm$ value.
SMITH constructs this coordinate automatically from a transition structure with one unstable mode
and the requested isotopic masses, while ORACLE supplies the molecular
symmetry actions.  Second-order calculations with increasing local-channel spaces converge
from 19.225 to 19.136~cm$^{-1}$.

As a negative control, we also construct the kinetic metric induced on the
two-dimensional relaxed manifold.  It is strongly coupled, with maximum
normalized off-diagonal element 0.933, and gives $4.177208\cm$ with 16
channels and $3.09517(251)\cm$ after geodesic-grid extrapolation.  This is the
known failure of a minimum-energy-path (MEP) arc-length kinetic coordinate for malonaldehyde,
rather than the production result.\cite{WangBowman2008}

The automatic construction supplies the molecular symmetry action,
coordinate derivatives and rotational fields of the constant-mass model.
Independent reconstruction checks are given in the SI.

The assigned data are the 2024 line list from the Cologne Database for Molecular Spectroscopy
(CDMS),\cite{Endres2016CDMS} in SPFIT format, for the global
rotation--tunneling analysis of M\"uller \textit{et al.}\cite{Muller2024}
We refit the published Hamiltonian in \LOCK{} and SPFIT with the
same 80 parameter cards, comprising 56 free coefficients and 24
fixed ratios, and the same assignments and weights. On 3464 fitted
features, 865 excluded features in the fitted $J$ range, and 1152
excluded features at higher $J$, both programs give root-mean-square
(RMS) residuals of 13.88, 14.75, and 25.32~kHz, respectively.
The calculated component frequencies agree within 5.1~Hz.
Starting from the original parameter and line cards, the compiled
\LOCK{} fit takes 0.069~s compared with 0.151~s for SPFIT on one
thread.

\begin{figure}[tbp]
\centering
\includegraphics[width=0.98\linewidth]{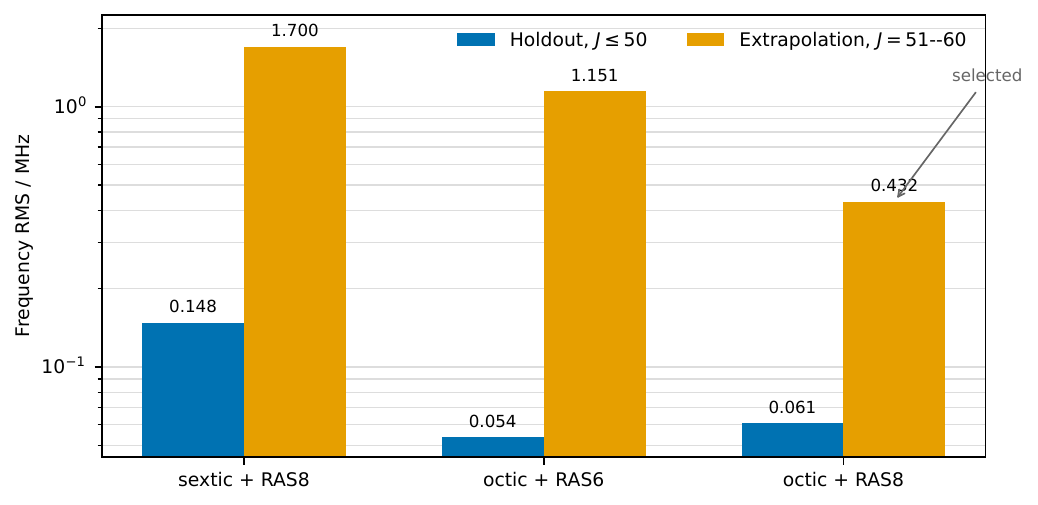}
\caption{Malonaldehyde operator selection from holdout and high-$J$ extrapolation errors.}
\label{fig:malon-hierarchy}
\end{figure}

A separate assessment keeps the \LOCK{} parameters fixed and uses
42 unambiguously assigned, resolved intersubstate P- and R-branch
lines subsequently reported by Tanaka \textit{et al.} and absent
from the M\"uller line list.\cite{Tanaka2025Malon}
The fixed \LOCK{} model gives 63.67~kHz RMS. All 42 selected
measurements are scored, including the six marked for reduced
weight in the original analysis. This is an external check of
an archived model on published measurements.
The production fit contains 3464 training frequencies through $J=50$, 865
deterministic holdout frequencies within the same range, and 1152
extrapolation frequencies at $J=51$--60. The latter are excluded from
parameter fitting. Their residuals and those of the holdout set inform the
choice of operator order in Fig.~\ref{fig:malon-hierarchy}. Adding the
complete octic Watson family to the sextic model lowers both sets of
errors. Adding the eighth-order reduced-axis tunneling terms then
lowers the high-$J$ RMS from $1.15106$ to $0.43179\MHz$, while the holdout
RMS changes from $0.05378$ to $0.06070\MHz$.  The resulting 58-parameter
augmented Jacobian has rank 58; the experimental Jacobian has rank 56, so the
record is explicitly marked predicate-regularized. The octic
regularizers are centered at zero.
The tunneling origin moves from the $Q_{im}$ value of $571189.043\MHz$
($19.052816\cm$) to $647046.267\MHz$ ($21.583140\cm$), a 13.28\% change;
the six state-specific rotational constants move by at most 2.10\%.
The data resolve all 40 parameter directions in the sextic model with
eighth-order reduced-axis-system (RAS) tunneling terms. For the octic
models with sixth- and eighth-order RAS terms, the data resolve 55
of 56 and 56 of 58 directions, respectively. The higher-order models
improve the high-$J$ comparison, and the predicates stabilize the
one or two combinations that remain weakly constrained by the lines.
The two combinations in the largest model mainly involve
state-specific octic constants $L_{JK}$, $L_{KKJ}$, $L_K$ and $l_3$.
The first also involves the reduced-axis coefficients $F_{JKK}$ and
$F_{KK}$.

\begin{figure}[tbp]
\centering
\includegraphics[width=0.98\linewidth]{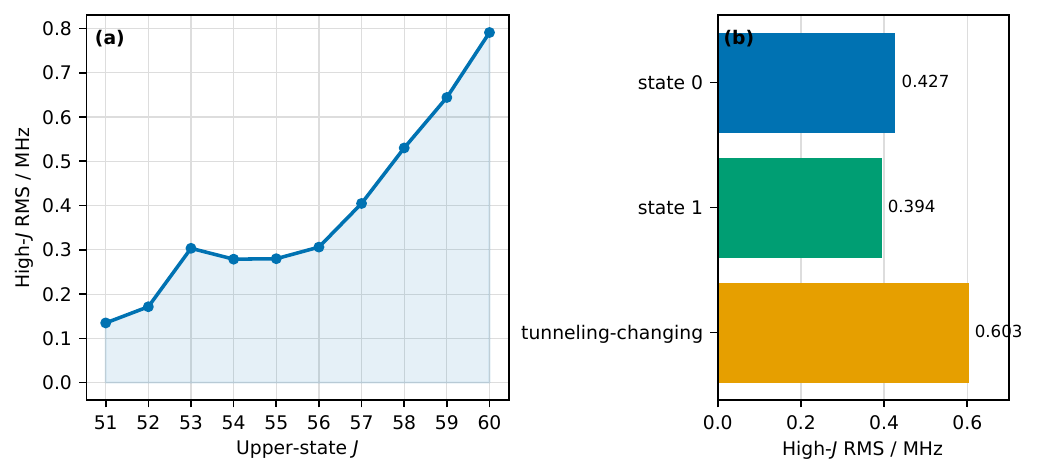}
\caption{Malonaldehyde extrapolation residuals at $J=51$--60.}
\label{fig:malon-residuals}
\end{figure}

Figure~\ref{fig:malon-residuals} shows the remaining extrapolation structure.
The RMS rises from $0.1349\MHz$ at $J=51$ to $0.7910\MHz$ at $J=60$ and is
largest for tunneling-changing transitions.  State-0 and state-1 rotational
families also retain comparable residuals, so the discrepancy is not confined
to a single tunneling operator.  Extending the same eighth-order polynomial
fit to $J=55$ worsens the error in the next high-$J$ block, and extension to $J=60$
produces high-order crossings.  We therefore stop the present model at the
complete eighth-order reduced-axis model instead of introducing decic terms or a
molecule-specific correction.

A paired line-subset test isolates parameter stability in the full-rank
sextic model with eighth-order reduced-axis terms. Five nested samples
at each of five training fractions were fitted with and without the
predicates, keeping the assessment lines fixed. Across the 25 paired
subset fits, all eight parameters with independent QM centers stay
within their declared working intervals in both treatments. The
largest departure is 0.765 Gaussian scales without predicates and
0.764 with them. The result shows that this model and these starting
assignments already give physically consistent low-order parameters
at the tested line counts, where the predicates are unnecessary for
keeping those parameters within their stated intervals. The correlation
of $-0.9994$ between the $\delta A$ and $f_{1K}$ estimates in
dimethylfluorobenzene illustrates where external information can
stabilize a refinement. The SI reports the checks on the separate
zero-centered regularizers for higher-order terms.

\subsubsection{Open-shell systems with coupled internal motion}

For CCN, the measured origin of the bending band $\nu_2$,
$179.598176(67)\cm$, is recovered by the contracted rovibronic fit.  A separate
two-state calculation uses the reported $\epsilon\omega_2=133.639\cm$ scale and
agrees to numerical precision with the analytic eigenvalues of the corresponding $2\times2$
Renner--Teller block.  The measured spin--orbit intervals of 40.37990 and
$35.9977\cm$ provide two further energy scales for this coupled
problem.\cite{Allen2000}

The same symmetry action is used for transition moments and spin
operators; independent product-basis checks are reported in the SI.

For CH$_3$CO, the reduced torsional Hamiltonian of Coudert \textit{et al.} is
implemented as
\begin{equation}
 \begin{aligned}
 H_T={}&F(p_\gamma-\rho N_z)^2+e_zS_zp_\gamma\\
       &+\frac{1}{2}e_zS_zN_z+\frac{V_3}{2}(1-\cos3\gamma).
 \end{aligned}
 \label{eq:ch3co}
\end{equation}
Here $\gamma$ is the methyl angle, $z$ is the internal-rotation axis,
and $e_z$ couples the spin to torsional momentum. Using the
reported $V_3$, $F$, $\rho$ and $e_z$, the first eight DVR levels
for each tested block agree with a separately assembled plane-wave matrix to
$1.74\times10^{-7}\MHz$.  The lowest $k=0$ spin splitting vanishes at numerical precision, while nonzero $k$ values show the expected
symmetry-dependent effect.  The paper reports that including the spin--torsion
interaction improves the millimeter-wave RMS by a factor of 6.49.  The calculation
verifies the published reduced operator and its numerical representation;
it is not labeled as a refit because the public article source does not include
the assigned line table.

For methoxy (CH$_3$O), an external SPFIT run with the published
Hamiltonian uses 559 of the 970 records for refinement and gives
2.386~MHz RMS on the 411 excluded records. This tests the reference
input and partition independently of LOCK.\cite{MartinDrumel2025}

The representative results are collected in Table~\ref{tab:qualification}.
\begin{table*}[tp]
\centering\footnotesize
\renewcommand{\arraystretch}{1.12}
\caption{Summary of tests by evidence level.}
\label{tab:qualification}
\begin{tabular}{@{}l@{\hspace{1em}}l@{\hspace{1em}}l@{\hspace{1em}}l@{}}
\toprule
\parbox[t]{0.20\textwidth}{\raggedright System\strut} & \parbox[t]{0.22\textwidth}{\raggedright Evidence\strut} & \parbox[t]{0.24\textwidth}{\raggedright Data range\strut} & \parbox[t]{0.27\textwidth}{\raggedright Result\strut}\\[0.8ex]
\midrule
\parbox[t]{0.20\textwidth}{\raggedright Indene\textsuperscript{[P]}\strut} & \parbox[t]{0.22\textwidth}{\raggedright QM prediction without spectral fit\strut} & \parbox[t]{0.24\textwidth}{\raggedright 39 observed lines, upper $J=11$--20\strut} & \parbox[t]{0.27\textwidth}{\raggedright L1 to BL1, RMS 115.014 to 1.661 MHz\strut}\\[0.8ex]
\parbox[t]{0.20\textwidth}{\raggedright 1,3-Propanediol\strut} & \parbox[t]{0.22\textwidth}{\raggedright QM tunneling\textsuperscript{[P]} and line refinement\textsuperscript{[F/E]}\strut} & \parbox[t]{0.24\textwidth}{\raggedright Two tunneling gaps and 84 measured lines\strut} & \parbox[t]{0.27\textwidth}{\raggedright Gap errors at most 1.6 MHz; internal \LOCK{} excluded-line RMS 12.45 kHz (4D) and 15.83 kHz (Watson)\strut}\\[0.8ex]
\parbox[t]{0.20\textwidth}{\raggedright H$_2$S\textsuperscript{[F/E]}\strut} & \parbox[t]{0.22\textwidth}{\raggedright Free and QM-constrained octics\strut} & \parbox[t]{0.24\textwidth}{\raggedright 429 excluded ground-state lines at $J_{\max}=13$--20\strut} & \parbox[t]{0.27\textwidth}{\raggedright RMS 780.43 and 780.44 MHz, respectively\strut}\\[0.8ex]
\parbox[t]{0.20\textwidth}{\raggedright $^{35}$ClCN\textsuperscript{[F/E]}\strut} & \parbox[t]{0.22\textwidth}{\raggedright Fit with one or two nuclear quadrupoles\strut} & \parbox[t]{0.24\textwidth}{\raggedright 20 fit and 6 excluded lines\strut} & \parbox[t]{0.27\textwidth}{\raggedright Excluded-line RMS 491 to 52 kHz\strut}\\[0.8ex]
\parbox[t]{0.20\textwidth}{\raggedright HO$_2$\textsuperscript{[V]}\strut} & \parbox[t]{0.22\textwidth}{\raggedright experimental comparison using published fitted constants\strut} & \parbox[t]{0.24\textwidth}{\raggedright 6 measured components\strut} & \parbox[t]{0.27\textwidth}{\raggedright RMS $0.072878\MHz$\strut}\\[0.8ex]
\parbox[t]{0.20\textwidth}{\raggedright Methoxyacetaldehyde\textsuperscript{[P]}\strut} & \parbox[t]{0.22\textwidth}{\raggedright unfitted predictions at fixed electronic profile\strut} & \parbox[t]{0.24\textwidth}{\raggedright 3 measured A/E separations\strut} & \parbox[t]{0.27\textwidth}{\raggedright RMS 216.2 to 53.6 kHz\strut}\\[0.8ex]
\parbox[t]{0.20\textwidth}{\raggedright 2-Methylfuran, molecular model\textsuperscript{[F]}\strut} & \parbox[t]{0.22\textwidth}{\raggedright 2D fit with prescribed QM predicates\strut} & \parbox[t]{0.24\textwidth}{\raggedright 53 observed lines through $J=8$, all fitted\strut} & \parbox[t]{0.27\textwidth}{\raggedright $F/F_{\rm QM}=0.4948$ and $V_3=172.24$~cm$^{-1}$\strut}\\[0.8ex]
\parbox[t]{0.20\textwidth}{\raggedright 2-methylfuran\textsuperscript{[V]}\strut} & \parbox[t]{0.22\textwidth}{\raggedright high-$J$ reference-Hamiltonian verification\strut} & \parbox[t]{0.24\textwidth}{\raggedright 17,894 lines, $J\le70$\strut} & \parbox[t]{0.27\textwidth}{\raggedright matched 21-parameter fits; 108.824 kHz RMS in both\strut}\\[0.8ex]
\parbox[t]{0.20\textwidth}{\raggedright 2,4-Dimethyl\-fluoro\-benzene\textsuperscript{[F/E]}\strut} & \parbox[t]{0.22\textwidth}{\raggedright paired retrospective refinement with and without six predicates\strut} & \parbox[t]{0.24\textwidth}{\raggedright 99 fit and 176 excluded lines in both arms\strut} & \parbox[t]{0.27\textwidth}{\raggedright $\delta A$ and $\delta B$ return within three Gaussian scales; excluded-line RMS 9.73 to 7.29 kHz\strut}\\[0.8ex]
\parbox[t]{0.20\textwidth}{\raggedright Dimethyl ether\textsuperscript{[F]}\strut} & \parbox[t]{0.22\textwidth}{\raggedright matched LOCK and ERHAM fits\strut} & \parbox[t]{0.24\textwidth}{\raggedright 2941 measured features (6830 components), $J\le70$\strut} & \parbox[t]{0.27\textwidth}{\raggedright 156.71~kHz feature RMS in both fits\strut}\\[0.8ex]
\parbox[t]{0.20\textwidth}{\raggedright Malonaldehyde\textsuperscript{[F/E/X]}\strut} & \parbox[t]{0.22\textwidth}{\raggedright experimental fit and high-$J$ extrapolation\strut} & \parbox[t]{0.24\textwidth}{\raggedright 3464 fit, 865 holdout and 1152 lines at $J=51$--60\strut} & \parbox[t]{0.27\textwidth}{\raggedright 0.06070/0.43179 MHz holdout/extrapolation RMS\strut}\\[0.8ex]
\bottomrule
\end{tabular}
\par\smallskip
\begin{minipage}{0.96\textwidth}\footnotesize
Evidence levels: P, unfitted molecular comparison with measurements; V, verification against reference calculations or published
parameters; F, fit; E, excluded experimental lines; X, extrapolation
assessment used in model selection. A comparison with calculated reference frequencies counts as verification
even when some of those frequencies are excluded from the fit.
\end{minipage}
\end{table*}

\section{Discussion}

\subsection{Electronic inputs and vibration--rotation dynamics}

The value of a common Hamiltonian becomes apparent when the molecular
input and the nuclear-motion model can be varied separately. Indene
illustrates the first case. Changing the equilibrium geometry
accounts for most of the improvement in its spectrum, with the
vibrational treatment held fixed. Methoxyacetaldehyde illustrates
the second. On the same electronic surface, quantizing the soft
skeletal torsion lowers the RMS error on the three measured doublet
separations from 216.2 to 53.6~kHz relative to the relaxed
one-coordinate model.

A tunneling splitting can respond strongly to changes that barely
affect a band center. In 2-methylfuran, adding the stiffer skeletal
coordinate shifts the torsional band center by 0.181~cm$^{-1}$
and changes its A/E gap by 11.4\%. In propanediol, it is chiefly
the gap of conformer II that responds to additional skeletal motion.
For conformer I, the effect of including the symmetric skeletal
coordinate is within the numerical sensitivity of the shared-grid
comparison. These differences point to the measurements most likely
to distinguish competing descriptions of the potential. A few
splittings can be reproduced by several barrier shapes, whereas
lines that connect different internal or rotational states sample
more of their consequences.

\subsection{When calculated constraints help}
\label{sec:lock-constraint-discussion}

In 2-methylfuran, a change in the methyl barrier can nearly
offset a change in inverse inertia. On the same 53 lines, the fit
at the weights prescribed in Table~\ref{tab:lock-composite-prescription}
gives a line RMS of 1.046~MHz with both parameters well outside their
working intervals. After accounting for the other fit parameters, the cosine between
the weighted responses to $\log F$ and $V_3$ changes from
$-0.999965$ on 53 lines to $-0.999961$ on 99. Each rotational
transition is an energy difference within a torsional state, so
that state's common energy origin cancels. In the leading
one-coordinate rotor model, the reduced barrier $4V_3/(9F)$
governs the degree of torsional hindrance. The intra-state
frequencies respond to tunneling and rotation--torsion coupling,
but for these lines the responses remain nearly proportional
with opposite signs. A transition connecting the two torsional
states would measure their energy separation directly.
As a sensitivity
test, a narrow barrier constraint draws the inverse inertia close to
its calculated value. The 0.76~cm$^{-1}$ difference between the
zero-point-corrected coupled-cluster barrier and the microwave
estimate exceeds the 0.2~cm$^{-1}$ Gaussian width in that test.
A quantitative uncertainty on the inferred inertia requires an
independent estimate of the barrier uncertainty. In the compact
constant-metric model of the same molecule, systematic MHz residuals
on excluded lines also point to limitations of the Hamiltonian.
For dimethylthiophene, the large fitted change in $\delta_K$ calls
attention to terms that may compensate for changes in other
interactions.

For the 53-line fit, all five quartic corrections are within their prescribed
intervals at the Table~\ref{tab:lock-composite-prescription} weights. In the
separate test with $F$ tightly constrained ($\kappa_F=2500$), the
$\delta_J$ correction falls outside its interval. After accounting for
the response of the other parameters, lines with $|\Delta K_a|=1$ supply more
than 99\% of the net spectral gradient along this direction.
The $7_{25}\leftarrow7_{16}$ transitions have residuals of
opposite sign in the ground and excited torsional states. Moving
$\delta_J$ to the nearest interval edge raises the local profiled
$\chi^2$ by about 3.3. The outlying common correction therefore
reflects a shallow compromise between groups of lines. This test
identifies where the mismatch occurs in the spectrum.

Propanediol illustrates two ways to locate a discrepancy. We
first change the electronic treatment of vibrational averaging,
keeping the PCS2 equilibrium constants and 4D tunneling operators
fixed. Both the B3LYP and revDSD refinements give an RMS of
0.964~MHz on the same 84 lines. The fitted constants agree more
closely with the revDSD calculation. All six lie within their prescribed
intervals, compared with three of six for B3LYP.

We then keep the 4D molecular field fixed and change the
spectroscopic Hamiltonian. Including the leading $J$- and
$K_a$-dependent terms in the tunneling gaps lowers the RMS from
27.67 to 12.45~kHz on the same excluded-line partitions. For
conformer I in particular, the RMS on excluded doublet separations
falls from 50.92 to 8.77~kHz. The two comparisons identify different
sources of improvement. The first concerns the vibrationally
averaged inertia, and the second the way tunneling and rotation
interact.

The refits with two-standard-deviation intervals retain the
centers and line assignments, with scales specified before
optimization. In
dimethylfluorobenzene the three rotational corrections remain
within their intervals, while the two threefold coefficients
fall outside them. In dimethylthiophene, $\delta_K$ remains 3.78
interval half-widths from its QM center. The weakest direction in
the line response is dominated by torsional potential terms and
rotation--torsion coupling. The departure flags a mismatch in
the coupled model whose attribution requires information beyond
the fitted rotational lines. In malonaldehyde the departures are concentrated
in seven angular-momentum-dependent torsion--rotation terms.
Its low-order rotational constants and tunneling origin remain
within their intervals. For H$_2$S all fitted octic coefficients
remain inside their intervals, although the bending-state RMS on
excluded lines increases from 7148~MHz in the free fit to 7402~MHz.
Together these cases distinguish a compatible calculated parameter
from an accurate prediction of the measured spectrum. The SI
reports the two-standard-deviation refits and their outlying parameters.

Numerical comparisons with established Hamiltonians verify the
representation of specified interactions. Experimental line
comparisons test how well a molecular model describes observations.
Table~\ref{tab:qualification} identifies which evidence each example
provides. The common basis is most useful when one Hamiltonian must
connect several internal motions, spin interactions or transition
intensities, or when calculated molecular fields are to be refined
against measured lines.

\section{Conclusions}

The molecular interpretation of a rotational spectrum depends on
both the accuracy of the electronic field and the interactions retained
in the vibration--rotation Hamiltonian. LOCK uses the same internal
wavefunctions to calculate the spectroscopic parameters and to fit the
lines. It therefore connects a change in a molecular quantity, such as a
torsional barrier or an inertia tensor, to the frequencies and strengths
that can be measured. Matched calculations with established spectroscopy
programs verify the implementation of the reference Hamiltonians.

Propanediol shows why calculated constants and fitted residuals are
complementary. Improving the vibrational averaging brings the fitted
rotational constants into closer agreement with the calculated ones
at the same line RMS. At fixed molecular field, including the dependence
of tunneling on rotation improves the prediction of excluded doublets.
In 2-methylfuran, adding rotational lines within the excited torsional
state leaves the methyl barrier and inverse inertia strongly correlated.
A transition between torsional states would measure the energy interval
that cancels from the lines within each state.

These results suggest a way to plan the next measurement or calculation.
When residuals vary systematically with rotational excitation or symmetry,
they can point to an interaction worth including in the Hamiltonian.
When the lines chiefly determine a combination of quantities, an
independent measurement can help resolve it. A natural next step is
to connect calculated quantities and spectral fits systematically.
Calculated parameters could enter refinements as weighted constraints
with intervals calibrated on independent benchmarks. Line responses
and excluded-line residuals would then show which quantities the
molecular calculation most needs to improve.

\section*{Supplementary Material}
The SI documents operator conventions, molecular inputs, numerical
convergence and the complete experimental comparisons. The accompanying
archives provide the sources, figure data and verification records.
The propanediol surface archive includes the Fourier coefficients,
geometries and instructions for evaluating the fitted potential.

\section*{Author Declarations}
\subsection*{Conflict of Interest}
The author has no conflicts of interest to disclose.

\subsection*{Funding}
The author has no funding to disclose for this work.

\subsection*{Artificial intelligence assistance}
The author used \href{https://openai.com/codex/}{OpenAI Codex} for code and manuscript preparation and takes full responsibility for the content.
Independent checks include agreement with analytic limits and established
programs (Table~\ref{tab:qualification} and the SI).

\subsection*{Author Contributions}
Vincenzo Barone: Conceptualization; Methodology; Software; Validation;
Formal analysis; Visualization; Writing -- original draft;
Writing -- review \& editing.

\section*{Data Availability}
The LOCK results are documented in the article and Supporting
Information. The accompanying \path{reproducibility_data.zip} contains
selected numerical results, figure data and inputs for the reference
comparisons. The full numerical archive is available from the author. \path{PES.tar.gz} contains the fitted 1,3-propanediol
potential and the files needed to evaluate it. The LOCK source distribution
is available on Zenodo at \href{https://doi.org/10.5281/zenodo.24942385}{doi:10.5281/zenodo.24942385}.\cite{BaroneLOCKSoftware2026}
The ancillary README gives extraction instructions for the numerical and surface archives.
The original code has a Berkeley Software Distribution (BSD) 3-Clause
license, and third-party components retain their own licenses.

The source distribution includes the CH$_3$O SPFIT input and the script
for the reported comparison. The reproducibility archive includes
the matched 2-methylfuran BELGI-C$_s$ inputs, assigned lines and timing
records. The original measurements and reference parameters can be
consulted in the studies of
\href{https://doi.org/10.1021/acs.jpca.4c07638.s001}{CH$_3$O}
and \href{https://doi.org/10.3390/molecules27113591}{2-methylfuran}.
OH frequencies come from the JPL molecular spectroscopy catalog.
The 2-chloroethanol benchmark includes the matched input decks,
comparison scripts and refit results. The measured line list is
available with the original study.\cite{Bunn2026Chloroethanol}

The earlier WMS-Rot data used in Table~\ref{tab:wms-lock-cases} are
available as a separate dataset at
\href{https://doi.org/10.5281/zenodo.23365308}{Zenodo}.
\cite{LazzariBaroneRotTun2026}

\input{bibliography/references.tex}
\end{document}


\maketitle
\setcounter{tocdepth}{2}
\tableofcontents

\input{sections/lock_si_topics.tex}

%% file: sections/lock_nano_matrix_workflow.tex
\begin{figure*}[t]
\centering
\begin{tikzpicture}[
  font=\footnotesize,
  stage/.style={draw=black!45, rounded corners=2pt, align=left,
                text width=.265\textwidth, minimum height=13mm,
                inner xsep=7pt, inner ysep=5pt, fill=blue!5},
  result/.style={stage, fill=black!3, minimum height=10mm},
  transfer/.style={-{Stealth[length=2mm]}, draw=black!70, semithick}
]
\node[stage] (coordinates) at (-.325\textwidth,0) {
  \textbf{ORACLE and SMITH}\\
  Topology, symmetry and\newline internal coordinates
};
\node[stage] (electronic) at (0,0) {
  \textbf{Electronic structure with LINK}\\
  Energies, derivatives and\newline properties at each geometry
};
\node[stage] (fields) at (.325\textwidth,0) {
  \textbf{Force fields}\\
  Fit the potential and\newline solve for vibrational states
};
\node[stage, fill=teal!8, text width=.91\textwidth,
      below=7mm of electronic, minimum height=0pt] (lock) {
  \textbf{LOCK \enspace Rotation and spin}\\
  Solve for rotation and spin coupled to internal motion.\newline
  Calculate spectroscopic parameters and transitions.
};
\node[result, text width=.427\textwidth, anchor=north west] (predict)
  at ([yshift=-6mm]lock.south west) {
  \textbf{Spectrum prediction}\\
  Frequencies and intensities from calculated molecular parameters
};
\node[result, text width=.427\textwidth, anchor=north east] (refine)
  at ([yshift=-6mm]lock.south east) {
  \textbf{Spectral refinement}\\
  Fit assigned lines using the same model\newline with optional QM constraints
};
\draw[transfer] (coordinates.east) -- (electronic.west);
\draw[transfer] (electronic.east) -- (fields.west);
\foreach \source in {coordinates,electronic,fields}
  \draw[transfer] (\source.south) -- (\source.south |- lock.north);
\draw[transfer] (predict.north |- lock.south) -- (predict.north);
\draw[transfer] (refine.north |- lock.south) -- (refine.north);
\end{tikzpicture}
\caption{LOCK within nano-MATRIX. A common rotation and spin Hamiltonian
connects calculated molecular properties to spectral prediction and refinement.}
\label{fig:lock-nano-matrix}
\end{figure*}

%% file: sections/lock_capabilities.tex
\begin{table*}[tbp]
\centering\footnotesize
\caption{Spectroscopic capabilities of the cited programs and the comparisons made in this study.}
\label{tab:capabilities}
\begin{tabular}{@{}l@{\hspace{0.6em}}l@{\hspace{0.6em}}l@{\hspace{0.6em}}l@{\hspace{0.6em}}l@{\hspace{0.6em}}l@{}}
\toprule
\parbox[t]{0.095\textwidth}{\raggedright Program\strut} & \parbox[t]{0.135\textwidth}{\raggedright Explicit internal motion\strut} & \parbox[t]{0.130\textwidth}{\raggedright Spin treatment\strut} & \parbox[t]{0.150\textwidth}{\raggedright Transition operators\strut} & \parbox[t]{0.160\textwidth}{\raggedright Refinement variables\strut} & \parbox[t]{0.230\textwidth}{\raggedright Assessment used here\strut}\\[.6ex]
\midrule
\parbox[t]{0.095\textwidth}{\raggedright XIAM 2.5E\par \cite{Hartwig1996}\strut} & \parbox[t]{0.135\textwidth}{\raggedright Up to three symmetric rotors\strut} & \parbox[t]{0.130\textwidth}{\raggedright Weak quadrupole treatment\strut} & \parbox[t]{0.150\textwidth}{\raggedright Specified dipoles\strut} & \parbox[t]{0.160\textwidth}{\raggedright Rotational and internal-rotation constants\strut} & \parbox[t]{0.230\textwidth}{\raggedright Reproduction of the distributed example\strut}\\[.9ex]
\parbox[t]{0.095\textwidth}{\raggedright ERHAM\par \cite{Groner2012}\strut} & \parbox[t]{0.135\textwidth}{\raggedright One or two periodic motions, effective form\strut} & \parbox[t]{0.130\textwidth}{\raggedright Not assessed here\strut} & \parbox[t]{0.150\textwidth}{\raggedright Effective moments\strut} & \parbox[t]{0.160\textwidth}{\raggedright Effective rotational and tunneling parameters\strut} & \parbox[t]{0.230\textwidth}{\raggedright Complete acetone reference fit\strut}\\[.9ex]
\parbox[t]{0.095\textwidth}{\raggedright BELGI family\par \cite{Kleiner2010}\strut} & \parbox[t]{0.135\textwidth}{\raggedright One- and two-top variants\strut} & \parbox[t]{0.130\textwidth}{\raggedright Hyperfine variants\strut} & \parbox[t]{0.150\textwidth}{\raggedright Torsion--rotation moments\strut} & \parbox[t]{0.160\textwidth}{\raggedright Effective Hamiltonian and barrier parameters\strut} & \parbox[t]{0.230\textwidth}{\raggedright 17,894 observed components; matched residuals and timing\strut}\\[.9ex]
\parbox[t]{0.095\textwidth}{\raggedright PGOPHER\par \cite{Western2017}\strut} & \parbox[t]{0.135\textwidth}{\raggedright Coupled effective manifolds\strut} & \parbox[t]{0.130\textwidth}{\raggedright Electron and nuclear spin\strut} & \parbox[t]{0.150\textwidth}{\raggedright Angular transition moments\strut} & \parbox[t]{0.160\textwidth}{\raggedright Effective constants and moments\strut} & \parbox[t]{0.230\textwidth}{\raggedright Published capabilities\strut}\\[.9ex]
\parbox[t]{0.095\textwidth}{\raggedright SPFIT/\\SPCAT\par \cite{Pickett1991,SPFITDocumentation}\strut} & \parbox[t]{0.135\textwidth}{\raggedright Coupled effective manifolds\strut} & \parbox[t]{0.130\textwidth}{\raggedright Up to nine spins\strut} & \parbox[t]{0.150\textwidth}{\raggedright Effective transition dipoles\strut} & \parbox[t]{0.160\textwidth}{\raggedright Effective-Hamiltonian constants\strut} & \parbox[t]{0.230\textwidth}{\raggedright Spin-resolved reference frequencies and fits\strut}\\[.9ex]
\parbox[t]{0.095\textwidth}{\raggedright TROVE\par \cite{Yurchenko2007,Yurchenko2011Refinement,TROVEDocumentation,Yachmenev2022Hyperfine}\strut} & \parbox[t]{0.135\textwidth}{\raggedright Variational molecular coordinates\strut} & \parbox[t]{0.130\textwidth}{\raggedright Published extensions\strut} & \parbox[t]{0.150\textwidth}{\raggedright Contracted molecular property fields\strut} & \parbox[t]{0.160\textwidth}{\raggedright Potential expansion coefficients\strut} & \parbox[t]{0.230\textwidth}{\raggedright Published capabilities\strut}\\[.9ex]
\parbox[t]{0.095\textwidth}{\raggedright westerfit\par \cite{Westerfield2024}\strut} & \parbox[t]{0.135\textwidth}{\raggedright One internal rotor, $C_s$\strut} & \parbox[t]{0.130\textwidth}{\raggedright One spin source, full coupling\strut} & \parbox[t]{0.150\textwidth}{\raggedright Spin--torsion--rotation model\strut} & \parbox[t]{0.160\textwidth}{\raggedright Effective-Hamiltonian constants\strut} & \parbox[t]{0.230\textwidth}{\raggedright Published spin--torsion scope\strut}\\[.9ex]
\parbox[t]{0.095\textwidth}{\raggedright LOCK\strut} & \parbox[t]{0.135\textwidth}{\raggedright Periodic and confined coordinates\strut} & \parbox[t]{0.130\textwidth}{\raggedright Coupled electron and nuclear spins\strut} & \parbox[t]{0.150\textwidth}{\raggedright Common projected scalar, vector and tensor fields\strut} & \parbox[t]{0.160\textwidth}{\raggedright Effective constants or supplied potential, metric and property parameters\strut} & \parbox[t]{0.230\textwidth}{\raggedright Common-basis response; reference checks, experimental fits and excluded-line tests\strut}\\[.9ex]
\bottomrule
\end{tabular}
\par\smallskip
\begin{minipage}{0.96\textwidth}\footnotesize
XIAM-2NQ extends the listed XIAM model to four rotors, two nuclear
quadrupoles and double-well-like motion.\cite{XIAM2NQ} TROVE can refine
its potential coefficients. The comparisons here also examine the
response to changes in the kinetic and property fields.
\end{minipage}
\end{table*}

%% file: sections/lock_propanediol_workflow.tex
\begin{figure}[tbp]
\centering
\begin{tikzpicture}[
  font=\footnotesize,
  stage/.style={draw=black!45, rounded corners=2pt, align=left,
                text width=.86\columnwidth, inner xsep=7pt, inner ysep=5pt},
  handoff/.style={font=\footnotesize, anchor=west, align=left, inner sep=0pt},
  transfer/.style={-{Stealth[length=2mm]}, draw=black!70, semithick}
]
\node[stage, fill=blue!5] (field) {
  \textbf{Fit the force field}\\
  Fit MP2 energies, gradients and Hessians in the two OH torsions
  and two skeletal dihedrals.
};
\node[stage, fill=teal!6, below=11mm of field] (dvr) {
  \textbf{Internal-motion solver (DVR)}\\
  Evaluate the potential on the four-coordinate grid. Add the
  zero-point energy of the 29 passive modes and use the
  coordinate-dependent kinetic metric to solve at \(J=0\).
};
\node[stage, fill=orange!8, below=11mm of dvr] (lock) {
  \textbf{LOCK}\\
  Project inverse-inertia and rotation--tunneling terms onto the
  retained states. Couple to symmetric-top functions and
  diagonalize at finite \(J\).
};
\node[stage, below=9mm of lock] (lines) {
  \textbf{Rotational spectrum}\\
  Predicted transition frequencies and refinement against
  84 assigned microwave lines.
};
\draw[transfer] ([xshift=-.39\columnwidth]field.south)
  -- node[handoff, right=5pt] {Fourier coefficients of the electronic potential}
  ([xshift=-.39\columnwidth]dvr.north);
\draw[transfer] ([xshift=-.39\columnwidth]dvr.south)
  -- node[handoff, right=5pt] {Tunneling energies and wavefunctions}
  ([xshift=-.39\columnwidth]lock.north);
\draw[transfer] ([xshift=-.39\columnwidth]lock.south)
  -- node[handoff, right=5pt] {Coupled rotation--tunneling levels}
  ([xshift=-.39\columnwidth]lines.north);
\end{tikzpicture}
\caption{From the fitted electronic potential to the rotational
spectrum of 1,3-propanediol. The four-coordinate DVR calculation
supplies the tunneling energies and wavefunctions.}
\label{fig:propanediol-workflow}
\end{figure}

%% file: sections/lock_si_topics.tex
\section{Scope, molecular inputs and software references}
\subsection{Scope and interpretation of the supplied records}

This Supporting Information (SI) documents the molecular fields,
Hamiltonians and comparisons behind the spectra. LOCK stands for
Large-amplitude and Overall-rotation Coupled Kinetics. Frequencies and
Hamiltonian matrix elements are in megahertz (MHz) unless stated
otherwise. The numerical archive records the origin and checksums of the
input files, the residuals and the convergence tests. File identities
use the 256-bit Secure Hash Algorithm (SHA-256).

We use discrete-variable representation (DVR) for grid-based wavefunctions.
Large-amplitude motion (LAM) includes internal rotation and tunneling.
Small-amplitude motion (SAM) denotes vibrations treated near a reference
structure. Quantum-mechanical (QM) values supply the molecular input.
Root-mean-square (RMS) and mean absolute error (MAE) summarize the
differences from reference values. The Jet Propulsion Laboratory (JPL)
and the Cologne Database for Molecular Spectroscopy (CDMS) supply the
catalogs and assigned line lists identified in the data notes.
\cite{Pickett1998JPL,Endres2016CDMS}

We denote one, two, three and four explicit internal coordinates by
1D, 2D, 3D and 4D, respectively. We also use vibrational self-consistent field (VSCF), vibrational
configuration interaction (VCI), internal-axis method (IAM), rho-axis
method (RAM), microwave (MW), far-infrared (FIR) and electric dipole (E1).
Numerical abbreviations used in the verification records are singular-value
decomposition (SVD), Levenberg--Marquardt (LM), generalized internal
coordinates (GIC), self-consistent field (SCF), half width at half maximum
(HWHM), Gaussian process (GP), standard error (SE), potential-energy surface
(PES) and basic linear algebra subprograms (BLAS). File and implementation
notes use JavaScript Object Notation (JSON), NumPy compressed arrays (NPZ),
comma-separated values (CSV), Portable Document Format (PDF), graphical
user interface (GUI), command-line interface (CLI), application binary
interface (ABI) and resident set size (RSS).

\subsubsection{Interpretation of the evidence}
Analytic and reference-Hamiltonian comparisons check the numerical
implementation. Residuals on fitted observations show how closely the
model reproduces those lines. Residuals on excluded lines test how well
the fitted model transfers to other transitions in the stated partition.

For methoxyacetaldehyde, the fixed-surface comparison from 216.2 to
53.6~kHz isolates the effect of the second coordinate. The separate
hybrid-profile test used the same three doublets to compare candidate
profiles and gave 14.8~kHz. Fitting one barrier parameter to those
doublets gave 8.56~kHz.

\subsubsection{Electronic levels used in the molecular comparisons}
\label{sec:si-electronic-input-audit}

L0 denotes a hybrid density functional and L1 a double hybrid. The
protocol uses L1 for the harmonic field and L0 for anharmonic corrections
of semirigid molecules. For flexible molecules with coupled soft motions,
such as hydrogen-bonded propanediol, it also uses L1 for the anharmonic
corrections. Equilibrium geometries use BL1, a double hybrid with bond-length
corrections, or L2, a coupled-cluster method. Relative electronic energies use L2
or higher. The examples use the Pisa Composite Schemes (PCS) family, including
the double-hybrid variant DPCS3, its bond-corrected form BDPCS3 and the
coupled-cluster scheme PCS2.\cite{BaroneLazzari2023BDPCS,Barone2023Rotational}
Here B3LYP is the Becke three-parameter Lee--Yang--Parr hybrid, and revDSD
is the revised dispersion-corrected, spin-component-scaled double hybrid.
DSD denotes the corresponding double-hybrid family.
\cite{Becke1993,LeeYangParr1988,Santra2019revDSD}
Vibrational corrections use second-order vibrational perturbation
theory (VPT2).\cite{Barone2005VPT2} MP2 denotes second-order
M{\o}ller--Plesset theory.\cite{MollerPlesset1934} The F12 label denotes explicit correlation. CCSD(T) denotes
coupled cluster with single and double excitations and perturbative
triples.\cite{Knizia2009F12}
Table~\ref{tab:si-molecular-level-audit} lists the inputs actually used in
each test, including fixed fields and published reference Hamiltonians.

\begin{table}[htbp]
\centering\small
\caption{Electronic inputs used in the molecular tests. The level labels
identify the role of each input in the composite prescription.}
\label{tab:si-molecular-level-audit}
\begin{tabular}{@{}lp{0.72\linewidth}@{}}
\toprule
System & Inputs of the reported comparison\\
\midrule
Indene & BL1 geometry with L0 vibrational corrections and L0 quartics.\\
H$_2$S & Archived double-hybrid field for the distortion-tensor calculation.\\
Methoxyacetaldehyde & L1 centerline and electronic barrier with L0
transverse curvatures, off-path energies and geometry increments.\\
2-Methylfuran & BL1 geometry, L0 coupled and passive fields, and
an L2 barrier on L1 geometries with the L0 transverse zero-point correction.\\
1,3-Propanediol & BL1 and L2 equilibrium structures and an MP2 field
for the DVR comparisons. The rotational fits compare all-mode L0
(B3LYP) and L1 (revDSD) VPT2 corrections with common PCS2 equilibrium
constants. The passive-mode comparison uses L0 corrections.\\
2,4-Dimethylfluorobenzene & BL1 geometry with L0 passive corrections
and published torsional predicates in the paired comparison.\\
2,5-Dimethylthiophene & L0 torsional field and published MP2 quartic
centers in the fit.\\
Acetone and malonaldehyde & Published coupled-cluster F12 surfaces
for the molecular calculations and separate spectroscopic
Hamiltonians for the matched line comparisons.\\
\bottomrule
\end{tabular}
\end{table}

\subsubsection{Molecular inputs and preparation components}
The spectroscopic input consists of coordinate definitions and their domain,
the potential $V$, internal inverse-mass tensor $F$, rotational tensor $R$,
rotation--internal-motion coupling $\rho$, geometric scalar, and the supplied
dipole or spin-tensor fields. Units, masses and the body-frame convention
accompany these arrays. LOCK contracts the fields on one internal basis;
the preparation components are not additional terms in the Hamiltonian.

ORACLE\cite{BaroneORACLE2026} determines molecular connectivity and permutation--inversion actions.
SMITH implements the extended symmetry-adapted local-coordinate
(ESALC) construction\cite{BaroneESALC2026}
and supplies nonredundant internal coordinates and kinetic metrics;
LINK (Level-aware Internal-coordinate Network)\cite{BaroneLINK2026}
evaluates or imports electronic-structure data and supplies optimization. TRINITY\cite{BaroneTRINITY2026} supplies
vibrational fields and perturbative corrections. We fit an analytic
force field to electronic energies and, where available, their derivatives.
The fitted potential and the kinetic tensors determine the internal
Hamiltonian. Vibrational configuration interaction uses products of
one-coordinate functions, with perturbative corrections for discarded
products when specified.\cite{Bowman1986,BaroneTRINITY2026}
LOCK can use the resulting internal wavefunctions or solve the supplied
Hamiltonian in a discrete-variable, Fourier or mixed representation. It combines them with symmetric-top rotational functions
and, where required, angular-momentum spin functions to solve the
coupled problem. MORPHEUS\cite{BaroneMORPHEUS2026} supplies topology-aware
structural refinement. The notes for each example identify the origin
of the electronic field, including calculations with
\href{https://gaussian.com/gaussian16/}{Gaussian} and Molpro.\cite{WernerMolpro2020}
The archive includes instructions for reproducing the calculations.
The original source uses the Berkeley Software Distribution (BSD)
3-Clause license, and third-party code retains its own licenses.

\subsection{Program inputs and documented scope}

Table~\ref{tab:si-program-scope} summarizes the established program limits
used for comparison.
\begin{table}[htbp]
\centering
\caption{Established spectroscopy programs and the comparisons made here.}
\label{tab:si-program-scope}
\begin{tabular}{@{}>{\raggedright\arraybackslash}p{2.8cm}
>{\raggedright\arraybackslash}p{5.0cm}
>{\raggedright\arraybackslash}p{7.3cm}@{}}
\toprule
Program & Primary model & Comparison with LOCK\\\midrule
\shortstack[l]{SPFIT/SPCAT\\\cite{Pickett1991,SPFITDocumentation}} & Effective Hamiltonians for
least-squares fitting and catalog prediction & Compare frequencies and fits
using the same assignments and operator sets\\
XIAM\cite{Hartwig1996} & IAM treatment of up to three threefold internal rotors & Compare
torsion--rotation levels and fitted constants for methyl-rotor limits\\
ERHAM\cite{Groner2012} & Effective rotational Hamiltonian for one or two periodic LAMs & Compare
effective splittings; LOCK also solves and contracts the coordinate Hamiltonian\\
BELGI/\allowbreak RAM36\cite{Kleiner2010} & High-order rho-axis internal-rotation Hamiltonians & Compare
well-defined one-rotor limits term by term\\
\shortstack[l]{PGOPHER\\\cite{Western2017}} & Effective simulation and fitting with spin and fields & Compare
effective levels, line strengths and field limits\\
TROVE\cite{Yurchenko2007} & Theoretical ROVibrational Energies program
for variational polyatomic nuclear motion & Relate the contracted
rovibrational representations for isolated electronic states\\
WMS-Rot\cite{LazzariBaroneWMSRot2026} & Web tool for rigid and semirigid
rotational spectra & Compare the molecular inputs and assigned lines in
the shared semirigid examples\\
\bottomrule
\end{tabular}
\end{table}

The comparisons test three things independently: the reading of
published data, the evaluation of the Hamiltonian and the resulting fit.

\section{Hamiltonians, molecular fields and spectral operators}
\subsection{Detailed Hamiltonian, intensity and refinement conventions}

The theoretical foundations of effective rotational Hamiltonians, their
spin extensions, and coupled rotation--internal-motion treatments are well
established.\cite{Watson1977,BrownCarrington2003,Pickett1991,Groner2012}
We summarize only the elements needed to specify the present implementation
and to connect its spectroscopic parameters to quantities calculated by
electronic-structure QM methods. The presentation starts from the semirigid
Watson Hamiltonian, adds fine and hyperfine structure, and then extends the
same effective-operator description to explicitly retained large-amplitude
coordinates.

\subsubsection{Semirigid and spin conventions}
Hamiltonians use frequency units, $H/h$, with angular momenta in units of
$\hbar$. Semirigid rotational operators use the declared Watson A or S
reduction and axis representation.\cite{Watson1977,Watson2005Distortion}
Electron-spin and nuclear-spin operators follow the tensor conventions of
Brown and Carrington; nuclear quadrupoles use the stated traceless Cartesian
tensors.\cite{BrownCarrington2003} All reductions, signs and normalization
factors accompany the supplied constants.

The molecular construction includes both potential and kinetic sources
of centrifugal response. In dimensionless normal coordinates and a common
body-fixed frame, its spin-free form is
\begin{equation}
\begin{aligned}
 \hat H_{\rm vr}={}&V(\bm q)+U(\bm q)
 +\tfrac12\sum_{ij}\hat p_iG_{ij}(\bm q)\hat p_j\\
 &+\tfrac12\sum_{i\alpha}\{\hat p_i,G_{i\alpha}(\bm q)\}\hat N_\alpha\\
 &+\tfrac12\sum_{\alpha\beta}G_{\alpha\beta}(\bm q)
                         \hat N_\alpha\hat N_\beta .
\end{aligned}
\label{eq:centrifugal-molecular-source}
\end{equation}
The blocks of $G$ describe vibrational motion, Coriolis coupling and
rotation; $U$ is the scalar kinetic contribution in the flat-measure
representation. Their derivatives supply the anharmonic $H_{30}$ and
$H_{40}$ vertices, the mixed $H_{21}$ and $H_{31}$ vertices and the
rotational $H_{02}$, $H_{12}$ and $H_{22}$ vertices. The general tensor
input extends these families to the supplied higher derivatives.
The complete leading vibrational change of the quartic constants already
includes products of first and third derivatives of the rotational metric.
Rectilinear Watson and curvilinear normal coordinates use the same
contraction with their corresponding complete kinetic tensors.

For an isolated vibrational state, finite algebraic contractions eliminate
explicit sums over intermediate vibrational eigenstates and retain the
order of every angular-momentum product. The vibrational Taylor cutoff
$P$ and the formal angular cutoff $L$ are independent. Any finite $P$
can be requested when the required potential, metric and scalar tensors
are supplied. Cylindrical normal ordering followed by rotational contact
reduction yields the five quartic, seven sextic and nine octic constants,
and their differences between vibrational states, in the native Watson
A convention.\cite{Watson2005Distortion,Chang2023Angular,Krasnoshchekov2024Distortion}
Terms of formal angular degree six and higher can contribute to reduced
quartic constants through angular commutators. The vibrationally dependent
quartic contribution often denoted $H_{24}$ is therefore obtained from
the consistent elimination and reduction of the molecular vertices.
It is already contained in the resulting state-specific constants.
The SI lists the retained contributions, their grading and the
connection to the implemented operator families.

\subsubsection{Retaining large-amplitude motion in the same effective model}
\label{sec:lam-basis}

A torsion, inversion, or transfer coordinate can sample regions far from a
single minimum and connect symmetry-equivalent wells. In that regime,
perturbatively eliminating its excited states need not yield a convergent
Watson expansion over the spectral range of interest. Such a coordinate is
retained explicitly as a large-amplitude motion (LAM). The distinction is a
choice of retained space: nonresonant SAMs are eliminated perturbatively,
whereas LAM wavefunctions are obtained variationally. It does not introduce
an additional independent interaction: the retained internal states enlarge
the space of the same effective Hamiltonian.

The effective reduction is performed with a model space containing the
selected SAM state and an entire LAM basis, rather than one vibrational
level alone. Consequently, the potential, kinetic metric, rotational
coefficients, and spin tensors remain functions or differential operators
of the retained coordinates $\bm q=(q_1,\ldots,q_d)$. SAM corrections can be
evaluated at fixed $\bm q$ and incorporated into these effective surfaces.
The contributions of explicitly retained LAM states must be excluded from
the perturbatively generated Watson and spin constants, since the coupled
solve generates those contributions directly. Constants obtained from a
fully reduced experimental fit cannot therefore be combined unchanged with
an explicit LAM model without checking for this double counting.

The retained coordinates must also allow the molecule to leave a relaxed
one-coordinate scan when a soft transverse motion participates in tunneling.
A minimum-energy path determines the inertia along that path. A second
coordinate lets the nuclear wavefunction explore nearby geometries with their
own potential and kinetic couplings. The methyl--skeletal example below
tests this distinction on an existing electronic surface.

At zero overall rotation, the internal operator used for one to four retained
LAM coordinates is
\begin{equation}
 \begin{aligned}
 \hat H_{\rm LAM}={}&
 \sum_{\mu\nu}\hat p_\mu F_{\mu\nu}(\bm q)\hat p_\nu\\
 &+V_{\rm eff}(\bm q)+V_{\rm geom}(\bm q).
 \end{aligned}
 \label{eq:hlam}
\end{equation}
Here $\hat p_\mu=-i\partial/\partial q_\mu$, $F$ is the reduced internal
inverse-mass tensor including its frequency-unit prefactor, and
$V_{\rm eff}$ contains the electronic potential and the retained SAM energy
correction. A constant energy origin is omitted when only transition
frequencies within the same manifold are needed. The geometric scalar
$V_{\rm geom}$ is fixed by the kinetic representation and its measure; it
cannot be chosen independently of the metric. Equation~(\ref{eq:hlam}) uses
the flat discrete-variable representation (DVR) measure, with the corresponding scalar correction when required.

Overall rotation adds the quadratic rotational metric and momentum couplings
of the same nuclear kinetic energy. Denoting the Hermitian coefficient of
$\hat N_a$ by $\hat K_a(\bm q,\bm p)$, the leading cross operator has the form
\begin{equation}
 \hat K_a=\frac12\sum_\mu
       \{C_{\mu a}(\bm q),\hat p_\mu\}.
 \label{eq:lam-coriolis}
\end{equation}
For example, the familiar one-rotor limit contains\cite{Groner2012,Bruckhuisen2022}
\begin{equation}
 \hat H_{\rm kin}=F(\hat p_\alpha-\rho\hat N_a)^2
                  +\hat H_{\rm rot,res}^{(2)}.
 \label{eq:ram-limit}
\end{equation}
The square generates both the cross term
$-2F\rho\hat p_\alpha\hat N_a$ and the rotational contribution
$F\rho^2\hat N_a^2$. Thus the internal kinetic term, the linear
rotation--LAM coupling, and the rotational metric must be assembled
consistently. The residual quadratic rotor in Eq.~(\ref{eq:ram-limit}) is
defined after this separation; its coefficient of $\hat N_a^2$ must not also
include the displayed $F\rho^2$ contribution.

Periodic coordinates are expanded in complex Fourier functions, whereas
confined coordinates use a uniform-grid derivative representation.\cite{ColbertMiller1992}
Mixed periodic--confined problems combine these representations. At a complete
periodic grid cutoff, the Fourier and Fourier-DVR Hamiltonians are related by
a unitary transformation and describe the same discrete problem. The gain
comes from constructing exact translation sectors before assembly and, when
justified by convergence, retaining fewer harmonics. Surface quadrature,
harmonic cutoff, and the number of contracted states are controlled separately.
Diagonalization of Eq.~(\ref{eq:hlam}) gives internal functions $U$ retained
for contraction. Scalar surfaces and internal differential operators are
projected with the same functions,
\begin{equation}
 A^{\rm c}=U^\dagger\hat A U.
 \label{eq:contract}
\end{equation}
In particular, $H_{\rm LAM}^{\rm c}$ is diagonal in this eigenbasis,
$L_a^{\rm c}=U^\dagger\hat K_aU$ contains internal momentum matrix elements,
and $Q_{ab}^{\rm c}$ is the contracted quadratic rotational metric.
For a given $N$ in the spin-free model, the extension of the Watson hierarchy
is therefore
\begin{equation}
 \begin{aligned}
 \hat H_N^{\rm c}={}&H_{\rm LAM}^{\rm c}
                  +\sum_a L_a^{\rm c}\hat N_a\\
 &+\frac12\sum_{ab}Q_{ab}^{\rm c}
             \{\hat N_a,\hat N_b\}\\
 &+\sum_{r=2}^{4}\sum_k C_{rk}^{\rm c}\hat O_k^{(2r)}.
 \end{aligned}
 \label{eq:lamrot}
\end{equation}
Here $\hat O_k^{(4)}$, $\hat O_k^{(6)}$, and $\hat O_k^{(8)}$ are the
standard reduced rotational operators, but their coefficients
are matrices in the LAM space, describing both diagonal and off-diagonal
internal-state couplings. Additional symmetry-allowed higher-order operators
containing internal momenta must be specified separately when required by the
chosen torsion--rotation model. Retaining LAMs does not make an arbitrary
finite set of Watson operators complete.

For each supplied spin interaction,
a constant spin tensor becomes a surface $A(\bm q)$ and then a matrix
$A^{\rm c}$ through Eq.~(\ref{eq:contract}). A momentum-dependent
spin--LAM interaction requires an additional operator,
\begin{equation}
 \hat H_{S\mathrm{-LAM}}=
 \frac12\sum_{\mu a}\{e_{\mu a}(\bm q),\hat p_\mu\}\hat S_a.
 \label{eq:spinlam}
\end{equation}
This term cannot be reproduced by averaging a coordinate-dependent
spin--rotation tensor. It is projected and recoupled in the same basis as
the other spin interactions.\cite{Coudert2025}
The complete coupled model consists of Eq.~(\ref{eq:lamrot}), the contracted
spin and field operators, and the declared additional interactions; its
blocks are labeled by conserved total angular momentum and symmetry. In the
absence of spins $N$ is conserved; with spin interactions, different $N$
components can mix within a fixed $J$ or $F$ block. In the semirigid limit,
projection onto one isolated internal state and perturbative elimination of
the remaining internal states recovers the Watson description, to the order
retained in the reduction.

For each periodic coordinate with molecular symmetry order $n_\mu$,
translations by $2\pi/n_\mu$ are diagonalized jointly within degenerate
subspaces. Sector labels and nuclear-spin statistical weights remain
attached to the contracted functions, and complete degenerate manifolds are
retained at the contraction boundary. The contraction dimension, energy
cutoff, and parent-state weights are recorded explicitly. When a SAM couples
so strongly to a LAM that its perturbative elimination is inadequate, that
mode must also be removed from the eliminated set.

A second contraction adapts the internal functions to rotational excitation.
For each spin-free $J,K$, the diagonal-$K$ block of the complete declared
Hamiltonian is diagonalized in the first contracted LAM space. Its low-energy
functions define a $K$-dependent basis, and every off-diagonal-$K$ operator is
then projected between the corresponding functions. This is a variational
reduction of the declared Hamiltonian, including its higher-order operators;
it introduces no molecule-dependent correction. For a non-Abelian molecular
group the selected span is closed under the full group action before irrep
projection, since independent truncation of the $K$ blocks need not preserve
symmetry. The additional contraction is qualified by comparison with the
uncontracted LAM--rotation calculation.

The $n$-mode/VSCF extension
described below treats such selected companion modes explicitly or by
variational modal contraction; its contribution replaces the corresponding
perturbative correction.

An energy-selected product basis reduces the first-stage LAM problem.
One-dimensional cuts through a reference minimum supply modal functions
$\chi^{(\mu)}_{n_\mu}$ and excitation energies
$\epsilon^{(\mu)}_{n_\mu}-\epsilon^{(\mu)}_0$. For each coordinate, the
cut kinetic coefficient is
$F_\mu^{\rm cut}=1/[(F^{-1})_{\mu\mu}]$, which holds the other coordinates
fixed. Products are ordered by
\begin{equation}
 E_{\bm n}^{\rm cut}=\sum_\mu
       [\epsilon^{(\mu)}_{n_\mu}-\epsilon^{(\mu)}_0]
\end{equation}
within each translation sector. LOCK projects the complete coupled
Hamiltonian and the rotational operators onto the selected products.
Mixed kinetic terms and multidimensional potential couplings are retained.
Increasing the product count and the subsequent number of contracted LAM
eigenstates provides separate tests of the two reductions.

Periodic coordinates use Fourier functions. Confined coordinates can use
Dirichlet sine functions, with potential and derivative matrix elements
evaluated on an independently refined quadrature. The mixed Fourier--sine
form uses the existing sine-quadrature routines and the same LOCK
rotational assembly. Its weak kinetic form is
\begin{equation}
 T_{ab}=\sum_{\mu\nu}\int
   (p_\mu\phi_a)^*F_{\mu\nu}(\bm q)(p_\nu\phi_b)\,d\bm q .
\end{equation}
The supplied geometric scalar and spectator-state energy use the same
flat-measure convention. Products of cut eigenfunctions can then be
selected in either the Fourier--DVR or Fourier--sine representation.
Translation symmetry is validated before assembling the weak Hamiltonian
and contracting rotational operators within each sector. Dipoles act by
pointwise multiplication, preserving inter-sector transitions allowed
by their symmetry.
The SI gives the implementation controls and the separate molecular
checks on the two quadratures.

\subsubsection{Symmetry adaptation of the coupled basis}

The molecular-symmetry layer accepts a finite permutation--inversion group
through its multiplication table, conjugacy classes, complex character table,
irrep dimensions, and the permutation cycles of each equivalent-nucleus set.
Character projectors generate symmetry-adapted bases for multidimensional as
well as one-dimensional irreducible representations.  Direct products provide
operator selection rules, while the permutation characters
$\prod_c(2I+1)$ yield nuclear-spin statistical weights automatically.  The
torsional-sector construction remains the optimized Abelian path for scalar
LAM blocks, while the general projector is active in the common variational
rovibronic solver.
For several nuclear groups, the operation matrices of the individual
product-spin spaces are combined by Kronecker products. Diagonalizing each
character projector gives explicit orthonormal spin functions, including
repeated irreps; a one-member group represents an inequivalent nucleus without
a separate code path.

\subsubsection{ORACLE-derived permutation--inversion actions}
\label{sec:oracle-pi}

For rigid cyclic internal rotors on acyclic single bonds, ORACLE constructs
the permutation--inversion (PI) extension of the equilibrium point group
directly from the nuclear identities, labelled molecular graph, and Cartesian
geometry. Each candidate top is separated by removing a graph bridge. A
rotation through exactly $2\pi/n$ is admitted when it induces a unique
nucleus-preserving permutation of the complete top and preserves every
labelled graph edge. The default geometric certification tolerance is
$10^{-5}$~\AA. Closure of these cycles together with the retained point-group
operations determines the finite group, including top-exchange conjugation
relations, without prescribing a molecular-group name or a direct-product
structure. Isotopic substitution restricts the admissible permutations.

For a top that is not rigidly cyclic at equilibrium, a complete labelled scan
provides a second certification route. Anchored graph automorphisms propose
nucleus-preserving permutations; a candidate is retained only if proper
alignment gives a unique match at every grid point and the induced grid action
is a constant cyclic translation of one coordinate. The search is bounded
explicitly and reports exhaustion rather than a partial group. The resulting
contract distinguishes rigid-geometry certification from scan-translation
certification and records the scan fingerprint. Neither route changes atomic
positions or infers the energetic accessibility of a permutation.

ORACLE publishes the generators, inversion bits, atom permutations, directed
rotor axes, geometric residuals, and operation products through a reproducible
contract in the shared chemical layer of \MATRIX{}. The same contract is
available to all tools as a Python object or a serialized data record.
SMITH supplies the internal coordinates; their values place the scan
geometries on the DVR grid. The surface record retains the PI action in the
same grid ordering and Cartesian embedding used to construct its kinetic
metric, so the spectral calculation is independent of the original scan
files.

Let $X_q$ contain the mass-centred Cartesian coordinates at grid point $q$,
stored as row vectors. For $g=(p,s)$, with inversion bit $s$, define
$gX_q=(-1)^sX_q[p^{-1}]$. The induced grid permutation $T_g$ and proper
compensating rotation $C_g(q)$ satisfy
\begin{equation}
 gX_q C_g(q)=X_{T_g(q)},\qquad
 C_{gh}(q)=C_h(q)C_g\bigl(T_h(q)\bigr).
 \label{eq:oracle-pi-cocycle}
\end{equation}
Labelled-distance searches followed by mass-weighted proper alignment
determine these actions for the generators. Generator products construct the
remaining operations, which are checked against both the group relations
and the sampled geometries. This construction preserves the distinction
between a PI operation and its action on internal and overall rotational
coordinates.\cite{Mellor2019}

The resulting action on the retained LAM--rotation basis is
\begin{equation}
 [U_g^{(J)}]_{mK,nK'}=
 \sum_q v_m^*\bigl(T_g(q)\bigr)
 W^{(J)}_{KK'}\bigl(C_g(q)\bigr)v_n(q),
 \label{eq:oracle-pi-contraction}
\end{equation}
where $W^{(J)}$ is the rotational anti-representation appropriate to the
body-fixed basis. Equation~(\ref{eq:oracle-pi-contraction}) accommodates a
coordinate-dependent compensating rotation without assuming a separate
LAM and rotational tensor-product action. Irreducible characters follow
from simultaneous diagonalization of the finite class algebra, with checks
on character orthogonality and integer dimensions. \LOCK{} checks closure of
the retained space and Hamiltonian invariance before applying the character
projectors. The automatic scan route retains a common Cartesian embedding
for differentiation; the PI operators are evaluated in that same embedding.

A coordinate-dependent change of body frame is represented at the discrete
operator level, consistently with the gauge description of molecular
rotation--internal-motion coupling.\cite{Littlejohn1997}
For $X'_q=X_q S_q$, let $\mathcal W_J=\bigoplus_q W^{(J)}(S_q)$.
The transformed Hamiltonian, symmetry action, and retained basis satisfy
\begin{equation}
 H'_J=\mathcal W_J H_J\mathcal W_J^\dagger,\quad
 U'_g=\mathcal W_J U_g\mathcal W_J^\dagger,\quad
 B'_J=\mathcal W_J B_J.
 \label{eq:discrete-frame-transport}
\end{equation}
Hence $B_J'{}^\dagger H'_J B'_J=B_J^\dagger H_J B_J$ at finite grid size and
finite contraction. Coefficient tensors remain in a reference embedding, and
the stored rotation field transports wavefunctions and the PI cocycle. This
construction does not assume a discrete product rule, nor project the
transported functions back onto an unchanged scalar LAM subspace. Kabsch
alignment is implemented through this transport after differentiation in the
reference embedding.

\subsubsection{Automatic nonperiodic \texorpdfstring{$Q_{im}$}{Qim} workflow}

For a certified index-one transition state, SMITH diagonalizes the
mass-weighted Cartesian Hessian and selects its unique negative-curvature
eigenvector $\bm e_{im}$.  With $\bm d=M^{-1/2}\bm e_{im}$ and
$\bm d^T M\bm d=1$, the rectilinear coordinate is
\begin{equation}
 \begin{aligned}
 Q_{im}&=\bm e_{im}^T M^{1/2}(\bm x-\bm x_{\rm TS}),\\
 \bm x(Q_{im})&=\bm x_{\rm TS}+Q_{im}\bm d+\sum_a c_a\bm t_a .
 \end{aligned}
 \label{eq:qim-coordinate}
\end{equation}
The coordinate unit is \AA$\sqrt{\mathrm{amu}}$ and the Cartesian direction
has unit $\mathrm{amu}^{-1/2}$.  The transverse vectors $\bm t_a$ are
orthonormal in the mass metric and exclude the $Q_{im}$ direction together
with all linearly independent translations and rotations.  ORACLE's
Cartesian operations determine the one-dimensional symmetry character of
the isolated unstable mode.  Periodic coordinates and saddles with more than
one significant negative curvature fail at this interface.

LINK minimizes the energy over the coefficients $c_a$ at fixed $Q_{im}$.
The grid point nearest the saddle is optimized first; positive and negative
branches then continue independently outwards.  A bounded limited-memory quasi-Newton step uses
the analytic projected Cartesian gradient with its explicit
bohr-to-\AA{} conversion.  Each converged point is written atomically to a
checkpoint, so an interrupted branch resumes without recalculating completed
electronic-structure points.  The same resident evaluation can supply the
molecular dipole and its covariance.

Because Eq.~(\ref{eq:qim-coordinate}) is mass normalized, LOCK derives the
constant kinetic coefficient rather than accepting it as input,
\begin{equation}
 \begin{gathered}
 -\frac{\hbar^2}{2\,\mathrm{amu}\,\text{\AA}^{2}h}
 \frac{\partial^2}{\partial Q_{im}^2},\\
 \frac{\hbar^2}{2\,\mathrm{amu}\,\text{\AA}^{2}h}
 =505379.009010\ \mathrm{MHz}.
 \end{gathered}
 \label{eq:qim-kinetic}
\end{equation}
The relaxed geometries determine the pointwise rotational tensors, while the
rotation--$Q_{im}$ momentum and induced geometric-scalar terms remain zero in
this declared rectilinear model.  Isotopic substitution rebuilds
$M^{-1/2}\bm e_{im}$, repeats the constrained relaxation, and constructs a
separate rotational metric and LOCK solution under the same numerical policy.
The graphical interface performs this LINK--SMITH--LOCK handoff directly from the certified
transition-state record and writes both the path record and the
ready-to-solve surface. Regression tests exercise the complete in-memory
handoff, including rigid-mode removal, two-branch convergence, checkpoint
creation, dipole transfer, automatic kinetic assembly, and correlated
surface-uncertainty construction.

\subsubsection{Quantum-chemical-to-fit $n$-mode representation and VSCF contraction}

The nonperiodic workflow uses one electronic model consistently for every
transverse relaxation, Hessian, and anharmonic increment.  When an accurate
electronic correction is available only along the reaction path, LOCK uses the
declared composite surface
\begin{equation}
 V(s,\bm q)=V_{\rm HL}(s,\bm 0)
 +\left[V_{\rm LL}(s,\bm q)-V_{\rm LL}(s,\bm 0)\right],
 \label{eq:composite-path-pes}
\end{equation}
so that the high-level barrier does not introduce transverse forces or
curvatures from a different model.  A calculation is rejected when displaced
energies and local harmonic curvatures do not refer to the same lower-level
surface.  At the saddle, transverse modes are ordered once.  Maximum-overlap
transport proceeds from the saddle towards one well; ORACLE's well-exchange
operation generates and phase-matches the opposite branch.  This avoids
isolated label exchanges at near-degenerate crossings.

For dimensionless local coordinates $q_i$, the sampled correction is expanded
as
\begin{equation}
 \Delta V(s,\bm q)=\sum_i V_i^{(1)}(s,q_i)
 +\sum_{i<j}V_{ij}^{(2)}(s,q_i,q_j)+\cdots,
 \label{eq:nmode-expansion}
\end{equation}
with the pure pair increment
\begin{equation}
 V_{ij}^{(2)}=V(s,q_i,q_j)-V(s,q_i,0)-V(s,0,q_j)+V(s,0,0).
 \label{eq:nmode-pair}
\end{equation}
Every retained pair polynomial contains positive powers of both coordinates
and therefore vanishes on either one-mode axis.  Symmetry-related samples are
averaged using the ORACLE coordinate action before fitting.  Polynomial degree
is limited by numerical rank, and the record stores the RMS and maximum
point error at every path image.

Before a polynomial is contracted in an oscillator basis, its full potential,
including the harmonic and retained pair terms, is checked for confinement
in the contracted coordinates at each supplied path and active-grid point.
An odd or negative leading term on an axis blocks the contraction. Mixed
directions are tested by a sufficient weighted-Young certificate; failure
to obtain this certificate is distinguished from a demonstrated unstable
axis. Sampled potentials on a declared finite support provide an alternative
that does not extrapolate polynomial tails. Increasing the oscillator basis
or following a persistent modal identity alone cannot validate an unbounded
potential. Grid, support and interpolation sensitivity are assessed separately.

Modes retained explicitly with the tunneling coordinate form the active set
$\bm q_A$.  The remaining selected modes are contracted together by
VSCF,\cite{Bowman1986}
\begin{equation}
 \begin{gathered}
 \Phi_{\rm VSCF}(\bm q_C; s,\bm q_A)
 =\prod_{c\in C}\phi_c(q_c; s,\bm q_A),\\
 \hat f_c[\{\phi_d\}_{d\ne c}]\phi_c=\epsilon_c\phi_c,
 \end{gathered}
 \label{eq:vscf-product}
\end{equation}
where each modal Fock operator contains its one-mode Hamiltonian, all sampled
active--contracted interactions, and mean fields from contracted--contracted
pairs.  Iteration continues until the modal projectors converge.  At each
diagonalization the state with maximum overlap with the preceding physical
modal is followed; the lowest eigenvalue of a finite polynomial basis is not
used as the sole assignment criterion because an unphysical edge state can
otherwise be selected.  The
effective active correction is
\begin{equation}
 \Delta V_{\rm eff}(s,\bm q_A)=
 E_{\rm VSCF}(s,\bm q_A)-E_{\rm VSCF}(s,\bm 0),
 \label{eq:vscf-effective}
\end{equation}
while $E_{\rm VSCF}(s,\bm 0)$ supplies the path-dependent zero-point
correction.  A rank-complete polynomial projection transfers
$\Delta V_{\rm eff}$ to the active LOCK basis.  LOCK rejects the contraction
when its declared maximum projection error is exceeded.  First and second
modal moments define displaced and scaled Gaussian link functions; the full
Duschinsky rotation retains mixing between neighboring path images.

The theoretical values enter refinement as fixed data or uncertain
constraints. Their declared widths are model assumptions; the molecular
examples report their parameter shifts and excluded-line discrepancies.
No general prediction accuracy is inferred from the numerical convergence
of a field or contraction.\cite{Barone2023Rotational,Tasinato2022HFO,Hait2018Dipoles}

\subsubsection{Transition-operator angular convention}
For multi-electronic models, explicit body-frame transition moments connect
contracted basis functions.  Case-(a) H\"onl--London amplitudes are generated
with
\begin{equation}
 (-1)^{J-\Omega}\sqrt{(2J+1)(2J'+1)}
 \begin{pmatrix}J&1&J'\\-\Omega&p&\Omega'\end{pmatrix}
 \mu_p,
 \label{eq:honllondon}
\end{equation}
and transformed by the eigenvectors in both blocks.  In external fields, the
same reduced moments are resolved into spherical laboratory polarizations.

\subsection{Angular momentum and tensor conventions}

The body-fixed axes are ordered $(a,b,c)$.  Symmetric Cartesian rank-two tensors
are supplied in $(aa,bb,cc,ab,ac,bc)$ order.  Their trace is removed before
conversion to spherical components.  Quantum numbers that can be half integral
are represented internally by doubled integers. The field-free Hund's
case (b) basis couples internal-motion and symmetric-top rotational
states with electron- and nuclear-spin angular momentum eigenstates.
Its coupling order is
\begin{equation}
 \bm N+\bm S=\bm J,\qquad
 (((\bm I_1+\bm I_2)+\bm I_3)+\cdots)=\bm I,\qquad
 \bm J+\bm I=\bm F.
\end{equation}
Distinct intermediate nuclear-spin paths are retained even when they produce
the same final $I$. Field-free hyperfine blocks are diagonalized at
fixed $F$. For electronic states with orbital angular momentum,
the parity-adapted Hund's case (a) basis uses
$\Omega=\Lambda+\Sigma$, the sum of the body-fixed projections
of electronic orbital and spin angular momentum, and rotational
functions labelled by $J$ and $\Omega$.

For a rank-$k$ scalar product, \LOCK{} evaluates the sum over space-fixed
components explicitly,
\begin{equation}
 T^{(k)}\!\cdot U^{(k)}=\sum_{p=-k}^{k}(-1)^p
 T^{(k)}_p U^{(k)}_{-p},
\end{equation}
and caches the resulting recoupling factor.  This direct construction is used
as the reference against the compiled block assembler.

\subsection{Molecular centrifugal-distortion contributions}

\label{sec:centrifugal-tensor-contributions}
The molecular Hamiltonian in the main-text subsection on the implementation
of state-dependent centrifugal distortion separates
the potential from the vibrational, mixed and rotational blocks of the
inverse kinetic metric. Here $q_i$ and $p_i=-i\partial/\partial q_i$ are
dimensionless, $\alpha,\beta$ label body-fixed axes, and all Hamiltonian
coefficients are converted to the same frequency units before contraction.
In this normalization $G_{\alpha\beta}(0)=2\operatorname{diag}(A_e,B_e,C_e)$.
The scalar $U$ is supplied in the same flat-measure representation.
Its Watson or curvilinear form must accompany the chosen metric.

For an ordered tuple $I$ of $r$ mode indices, let
$q_I=\prod_{k\in I}q_k$, with ordinary derivatives evaluated at the
reference geometry. The elementary terms are
\begin{align}
 V_r&=F^{(r)}_I q_I/r!, &
 Q_r&=G^{(r)}_{ij,I}p_iq_Ip_j/(2r!),\\
 C_r&=G^{(r)}_{i\alpha,I}\{p_i,q_I\}N_\alpha/(2r!), &
 R_r&=G^{(r)}_{\alpha\beta,I}q_IN_\alpha N_\beta/(2r!),\\
 U_r&=U^{(r)}_I q_I/r! .
\end{align}
Repeated indices are summed. Table~\ref{tab:centrifugal-vertices} lists
their independent vibrational and angular grades. The harmonic reference
is $H_{20}=V_2+Q_0$; the equilibrium mixed block vanishes in the normal
Eckart frame. Packed polynomial inputs include their Taylor factorials,
whereas ordinary derivative tensors use the factorials written above.

\begin{table}[htbp]
\centering
\caption{Molecular terms in the centrifugal contraction. $P$ limits the
Taylor grade and $L$ the angular grade. The low-order labels identify
familiar rovibrational operator families.}
\label{tab:centrifugal-vertices}
\small
\begin{tabular}{p{3.0cm}p{1.5cm}p{1.5cm}p{8.0cm}}
\toprule
Source & Taylor grade & Angular grade & Spectroscopic contribution\\
\midrule
$V_r$, $r\geq3$ & $r-2$ & 0 & Anharmonic potential; cubic and quartic
terms enter $H_{30}$ and $H_{40}$\\
$Q_r$, $r\geq1$ & $r$ & 0 & Coordinate-dependent vibrational kinetic
terms, including mixed momenta\\
$C_r$, $r\geq1$ & $r$ & 1 & Hermitian Coriolis terms; $C_1$ and $C_2$
supply the bare $H_{21}$ and $H_{31}$ vertices\\
$R_r$, $r\geq0$ & $r$ & 2 & Inverse-inertia terms; $R_0,R_1,R_2$
supply $H_{02},H_{12},H_{22}$\\
$U_r$, $r\geq0$ & $r+2$ & 0 & Scalar Watson/Podolsky kinetic contribution\\
\bottomrule
\end{tabular}
\end{table}

The vertices are expressed in creation and annihilation operators. Closed
products returning to the target occupation are contracted with harmonic
energy denominators and canonical Hermitian normalization. The finite
contraction retains both grades and the ordered angular products.
Cylindrical normal ordering generates lower-degree terms through angular
commutators; successive rotational contact transformations then yield
Watson A constants in a declared principal-axis representation. The output
contains the five quartics, seven sextics and nine octics, together with
excited-minus-reference differences. An $H_{24}$ contribution is generated
by these steps and is not an extra empirical term to add to an already
reduced constant.

The adapter for a quartic potential and a quadratic metric accepts
$H_{30}$, $H_{40}$, $H_{21}$, $H_{31}$, $H_{02}$, $H_{12}$ and $H_{22}$.
Higher-order tensor inputs
use the general contraction with separately requested $P$ and $L$.
An adapter restricted to the quadratic metric does not supply missing
higher derivatives. In particular, the contribution quadratic in the
first derivative of the rotational metric is independent of vibrational
occupation and cancels in a state difference. The leading quartic change
also contains the product of first and third rotational-metric derivatives,
so its complete evaluation retains the cubic metric derivative.
Rectilinear and curvilinear calculations transport the
potential, all three kinetic blocks and the scalar term together. In a
perturbatively dressed variational calculation, the complete metric is
evaluated at quadrature points; its Taylor expansion belongs to the
perturbative calculation. Explicit interactions within a retained manifold
use deperturbed constants to avoid counting the same response twice.

The molecular coefficient study supplies a check of the angular reduction.
On the sextic H$_2$S field used by
Krasnoshchekov and co-workers
(\href{https://doi.org/10.1063/5.0239949}{J. Chem. Phys. 161, 234105 (2024)}),
matching the inverse-inertia cutoff and contact orders gives the five
bending-induced quartic changes within 0.88\% of the published values.
The inverse inertia is truncated before its products with Coriolis
operators; the vibrational contact is retained through sixth order and
the rotational contacts are $S_3,S_5,S_7$. These orders are part of the
comparison, independently of the degree of the final quartic operator.
The existing numerical report is archived with its source identities.

The general operator owners are
\path{matrix_rovib.centrifugal_algebra},
\path{matrix_rovib.centrifugal_response} and
\path{matrix_rovib.watson_reduction}. The reduction returns native rotational
parameters; their Hamiltonian can be diagonalized by the same LOCK engine
used for fitted parameters. Regression tests cover an
analytic quartic/sextic/octic response, normal-coordinate adapters,
resonance rejection, principal-axis representations and angular identities.
They pass on the verified Linux compute host. Source hashes, the imported
molecular check and the test report are retained under
\path{numerical_evidence/centrifugal_operator_integration_20261126/}.

\subsubsection{Molecular tensor-to-spectrum control on H$_2$S}
The archived double-hybrid H$_2$S tensors provide a complete molecular
control of the integrated path. The ground state and bending fundamental
are calculated in both rectilinear and curvilinear coordinates, with
Taylor order six and angular degree eight. Tensor construction uses the
native metric adapter and vibrational ladder operators. The optimized
sparse contraction is shared with the standalone calculation, while the
native rotational contact reduction and Hamiltonian assembly are checked
against the standalone contact code and its ordered angular products.
Compatible contraction stages are saved with their input and order identities.
The request-specific implementation keeps the two cutoffs independent.

Table~\ref{tab:h2s-native-pipeline} summarizes the differences for all
21 constants: five quartics, seven sextics and nine octics. The conventional
Watson quartic constants have the opposite sign to the native quartic
operator multipliers; this conversion is applied before comparing coefficients.
Both paths retain the same origin when comparing rotational matrices.
The sampled angular momenta are $J=0,1,2,5,10$.

\input{numerical_evidence/lock_final_controls_20261126/h2s/table.tex}

The largest constant difference is $1.79\times10^{-17}$~cm$^{-1}$ and the
largest level difference is 0.049~Hz. A focused regression also
covers the Fourier--sine assembly, mixed quadratic and quartic kinetic
terms, multiple cyclic sectors, sparse contraction against the recursive
algebra, checkpoint reuse and the complex tensor solver. All tests pass
on the verified Linux compute host. Input hashes and all 21 constants
for both states and both representations are retained in
\path{numerical_evidence/lock_final_controls_20261126/h2s/}.

A separate comparison with experimental fits uses only the rectilinear
normal-coordinate field. The nine octic Watson $A$-reduced coefficients in
the $I^r$ representation are compared for $(000)$ and $(010)$ with the
experimental values compiled by Krasnoshchekov \textit{et al.}%
\cite{Krasnoshchekov2024Distortion}
The discrepancy is the Euclidean norm of the coefficient errors divided
by the norm of the experimental coefficient vector. Direct perturbative
contraction gives discrepancies of 49.2\% and 77.3\%, respectively.
Second-order dressing gives 58.4\% and 28.8\%. Higher-order dressing of
the same molecular Hamiltonian, using shell 11, six bending products
and levels through $J=6$, reduces the discrepancies to 6.33\% and 11.31\%.
The shift used to define the external-space partition is added and
subtracted in constructing the dressed Hamiltonian. The reduction
uses the same angular tensors in the primary comparison.

At these settings, all nine signs agree with experiment in each state.
The ground-state $l_{KJ}$ is $-6.071$ compared with $-3.014$ in
$10^{-10}$~cm$^{-1}$, illustrating the difference between the
aggregate discrepancy and accuracy for an individual coefficient.
Changing the level fit from $J\leq6$ to $J\leq5$ gives discrepancies of
7.35\% and 10.09\%. The dressing-order check establishes numerical stability within the
chosen molecular model. It is not an independent transfer test of the
choice of truncation. Dressing orders 32 and 36 change each octic
coefficient by less than $9\times10^{-15}$~cm$^{-1}$.
The nine coefficients, evaluated with and without the extended
angular tensors, are archived under
\path{numerical_evidence/qm_acceptability_20261127/}.

\subsubsection{H$_2$S line fits and extrapolation to high $J$}
\label{sec:si-h2s-high-j}

We use assigned measured intrastate transitions directly from the ortho
and para inputs of the Measured Active Rotational--Vibrational Energy
Levels (MARVEL) archive.\cite{Furtenbacher2007MARVEL,Chubb2018H2SMARVELData} For
repeated endpoint pairs we keep the accepted primary record with the
smallest stated uncertainty. The common weight uses the reported
uncertainty with a floor of $10^{-4}$~cm$^{-1}$. We define $J_{\max}$
as the larger angular momentum of the two endpoints and use identical
assignments, weights and partitions in all three fits. Only transitions
with $J_{\max}\leq12$ enter refinement. The 15 lower-order Watson
A/$I^r$ coefficients vary in each arm. The nine octics are free,
constrained, or set to zero. The constrained arm uses the archived
rectilinear dressed-field centers from levels through $J=6$ and working
widths of 30\% of each coefficient magnitude with a floor of
$10^{-10}$~cm$^{-1}$. These widths define the constraint strength.
All free-fit octics are within 0.50 and 0.89 Gaussian scales of their
QM centers for the ground and bending states, respectively.
Table~\ref{tab:h2s-high-j} gives the line errors for the three fits
on the same partitions.

\begin{table}[htbp]
\centering\small
\caption{H$_2$S line-frequency RMS in MHz. Each row uses the same assigned
transitions in the three fits. The last row evaluates the bending holdout
without its largest-residual line, using the original fitted parameters.}
\label{tab:h2s-high-j}
\begin{tabular}{@{}llrrrr@{}}
\toprule
State & Subset by $J_{\max}$ & Lines & Free & QM octic predicates & No octics\\
\midrule
Ground & Fit, $\leq12$ & 612 & 7.755 & 7.756 & 60.062\\
 & Excluded, 13--20 & 429 & 780.428 & 780.435 & 3001.319\\
 & Excluded, 21--26 & 45 & 2639.192 & 2632.530 & 3887.657\\
Bending & Fit, $\leq12$ & 163 & 62.340 & 62.975 & 107.130\\
 & Excluded, 13--20 & 38 & 7147.780 & 7229.997 & 5146.029\\
 & Same range, one line omitted & 37 & 298.313 & 305.354 & 1112.309\\
\bottomrule
\end{tabular}
\end{table}

The bending line $17_{13,5}\leftarrow16_{14,2}$
(\texttt{13AzYuTeMa\_1097}) has residuals of 44.024, 44.530 and
30.992~GHz in the free, constrained and sextic-only fits. Neither
endpoint has an additional accepted measured transition in this
archive, so the line stays in the primary assessment and the omission
is reported as a sensitivity check. The training Jacobians have
numerical ranks 24, 24 and 15. The numerical comparison with native
LOCK reconstructs the three predicted spectra to within 0.25~Hz.
The archived frequencies and residuals, the half- and double-width
checks, and the reproducible fit are in
\path{numerical_evidence/h2s_high_j_20261127/}.

\subsection{Internal contraction and momentum-dependent spin operators}

For retained primitive LAM eigenvectors $U$, a coordinate surface $a(\bm q)$ is
contracted as $U^\dagger aU$.  Momentum-dependent surfaces use the explicitly
Hermitian primitive operator
\begin{equation}
 P_{\mu\alpha}=\frac12\left[
 e_{\mu\alpha}(\bm q)p_\mu+p_\mu e_{\mu\alpha}(\bm q)\right].
\end{equation}
The production spin--LAM Hamiltonian is
\begin{equation}
 H_{S\text{-LAM}}=\sum_{\mu\alpha}P_{\mu\alpha}S_\alpha .
\end{equation}
The implementation accepts one coefficient vector $(e_a,e_b,e_c)$ for each of
one to four LAM coordinates, or a grid surface with shape
\texttt{grid+(dimension,3)}.  If an iterative primitive DVR solve did not retain
the dense momentum matrices, the Fourier or confined-coordinate action is
reconstructed from the surface contract.

\begin{figure}[h]
\centering
\begin{tikzpicture}[
 node distance=7mm,
 box/.style={draw,rounded corners,align=center,minimum width=5.0cm,minimum height=8mm},
 arr/.style={-{Latex[length=2.2mm]},thick}]
\node[box] (grid) {Fourier/DVR grid\\$V,F,\rho,R,e_{\mu\alpha}$};
\node[box,below=of grid] (basis) {LAM solve and symmetry adaptation\\retained vectors $U$};
\node[box,below=of basis] (contract) {Contracted scalar, rank-1 and rank-2 operators};
\node[box,below=of contract] (blocks) {$F$ blocks\\dense or matrix-free};
\node[box,below=of blocks] (qual) {Residual, orthogonality and Hermiticity gates};
\draw[arr] (grid)--(basis);\draw[arr] (basis)--(contract);
\draw[arr] (contract)--(blocks);\draw[arr] (blocks)--(qual);
\end{tikzpicture}
\caption{Contraction of LAM operators and solution of the coupled blocks.}
\label{fig:si-lam-contraction}
\end{figure}
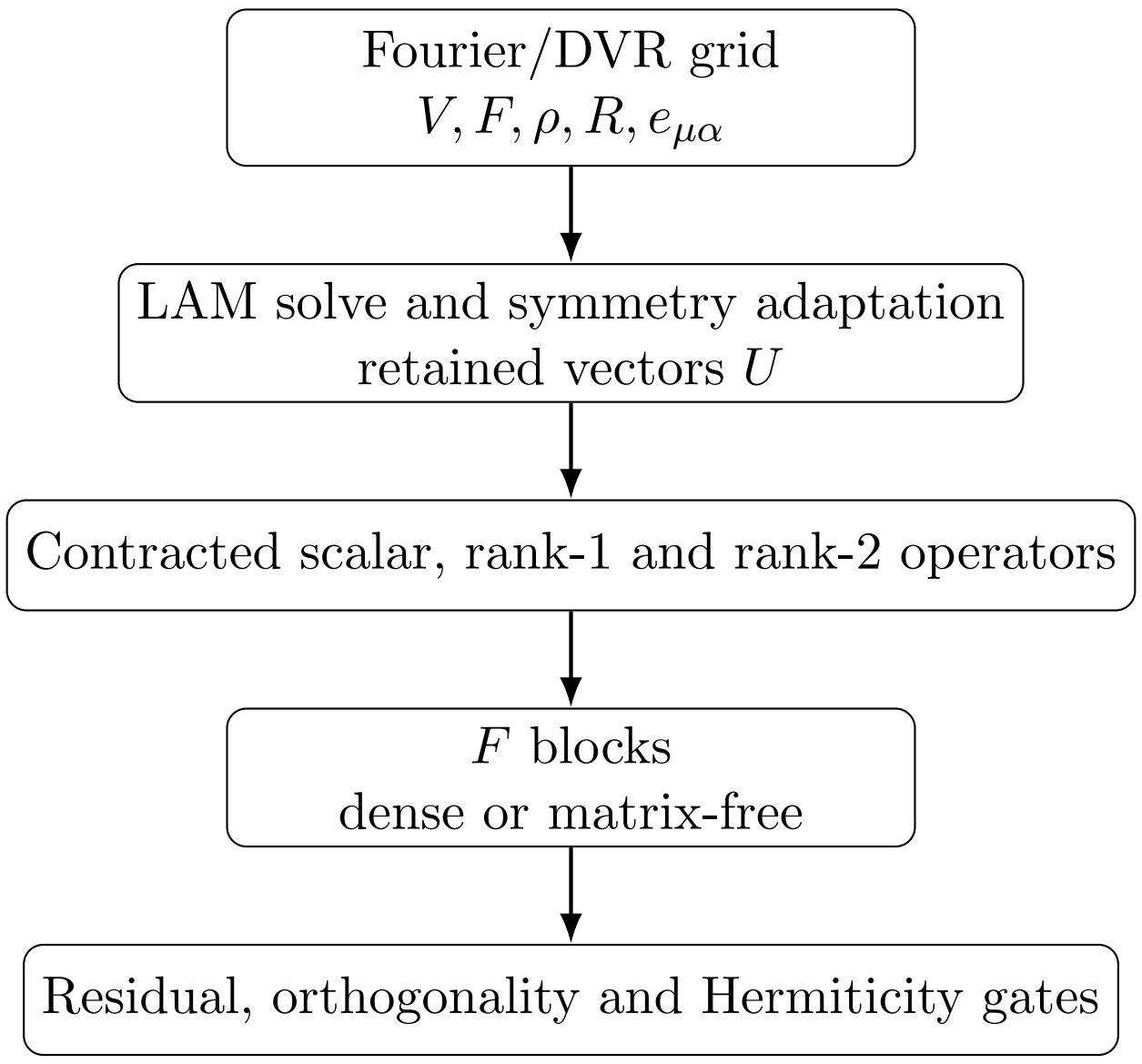

The contraction sequence is summarized in Figure~\ref{fig:si-lam-contraction}.

\subsubsection{Periodic basis, symmetry sectors, and rotational contraction}
For a periodic angle $q_\mu$, the primitive functions are
$(2\pi)^{-1/2}\exp(i m_\mu q_\mu)$. With $\bm m$ denoting the product
indices, the sampled Hermitian kinetic operator has matrix elements
\begin{equation}
 H_{\bm m\bm n}=\widetilde V(\bm m-\bm n)
 +\sum_{\mu\nu}m_\mu\widetilde F_{\mu\nu}(\bm m-\bm n)n_\nu.
\end{equation}
Fourier coefficients use the same cyclic discrete transform as the
Fourier-DVR reference; at full cutoff these are unitarily equivalent finite
Hamiltonians. Aliasing is controlled by increasing the surface grid, not
by changing this convention silently. Optional harmonic cutoffs reduce the
basis independently of the quadrature. Exact translations classify functions
by $m_\mu\bmod n_\mu$ before matrix assembly. A field that violates a declared
translation symmetry is rejected rather than stripped of its couplings.
Confined axes retain their DVR kinetic action in mixed-coordinate problems.

Let $U_{JK}$ contain the selected eigenvectors of the complete diagonal-$K$
block at a declared reference parameter vector. The reduced matrix is
\begin{equation}
 H^{\mathrm{red}}_{KK'}=U_{JK}^{\dagger}H_{KK'}U_{JK'}.
\end{equation}
All ordered operator products, including higher-order torsion--rotation
terms, follow this projection. For full molecular actions the selected span
is closed under the group using rank-revealing orthogonalization before
character projection; scalar translation labels do not substitute for
non-Abelian irreps. Complete cutoff multiplets are retained. Eigenvectors
are returned in the common first-stage LAM--rotation space, so transition
moments and state overlaps retain their original meaning.

For a fixed primitive LAM core, the additional contraction may be frozen
throughout the fit. Checkpoints store its original reference parameters,
state identities, and operator digest, so restarting at improved fit values
does not rebuild a different objective. A moving $J,K$ basis requires
numerical derivatives; analytic/hybrid derivatives are rejected in that
configuration. Repeated evaluations reuse immutable core and operator
contractions, evaluate Hellmann--Feynman columns only for observed states,
and partition overlap matching by exact sectors when their purity permits.

\subsection{Permutation--inversion symmetry}

The general molecular-symmetry contract covers finite groups with real or
complex characters and multidimensional irreducible representations. It contains:
\begin{enumerate}
 \item ordered operations and a closed, associative multiplication table;
 \item irrep labels, dimensions, and one character per operation;
 \item representation matrices for character projectors;
 \item permutation cycles for each set of equivalent nuclei;
 \item direct-product multiplicities and operator selection rules.
\end{enumerate}
For a nucleus with spin $I$, the permutation character is the product of
$(2I+1)$ over its disjoint permutation cycles. Character reduction gives the
nuclear-spin multiplicity of every irrep. Direct products then give the
statistical weight compatible with the required total symmetry.

The non-Abelian validation fixture uses $C_{3v}(M)$ and three equivalent
spin-one-half nuclei. It recovers
$E\otimes E=A_1\oplus A_2\oplus E$, nuclear-spin decomposition
$4A_1\oplus2E$, and a rank-two $E$ isotypic projector. The general projector is
used by the common variational solver; the optimized torsional filter continues
to apply one-dimensional species directly inside scalar LAM blocks.

\subsection{Variational rovibronic representation}

The production basis is
$|v_{LAM}\rangle|e\rangle|SM_S\rangle|JK\rangle$.  The exact rotational
kinetic angular momentum is $R=J-L-l-S$. Matrix-valued diabatic surfaces and
the Hermitian derivative operator $\{D_\mu(q),p_\mu\}/2$ are contracted with
the same LAM vectors before rotational assembly. Tests combine Jahn--Teller or
Renner--Teller mixing, anisotropic spin--orbit, Coriolis and spin--LAM terms;
each reported eigenpair carries an explicit residual norm. The TRINITY data
handoff and LOCK data result use the defined fields
\path{matrix.lock.variational_rovibronic.v1} and
\path{matrix.lock.variational_rovibronic_result.v1}.
The handoff may also contain a fully contracted internal hyperfine matrix,
three Cartesian dipole matrices, a finite molecular-symmetry group and its
representation matrices. Production $J$ blocks are projected by irrep before
diagonalization. The output carries the irrep, nuclear-spin weight, assembly
implementation, residual norm, and mixed-eigenvector transition strengths.

\section{Assignment, molecular refinement and uncertainty}
\subsection{Fitting, assignment, and uncertainty}

\subsubsection{Weighted refinement}
Assigned lines and declared theoretical constraints form a whitened residual
vector. Bounded trust-region optimization and singular-value decomposition
supply local parameter updates and covariance; the numerical implementation
uses SciPy.\cite{Virtanen2020} The detailed stationarity and identifiability
criteria follow in the molecular-fit subsections below.

\subsubsection{Hamiltonian derivatives}

For a linear Hamiltonian parameter $p_k$, the derivative of an eigenvalue is
\begin{equation}
 \frac{\partial E_n}{\partial p_k}=
 \langle\psi_n|\frac{\partial H}{\partial p_k}|\psi_n\rangle.
 \label{eq:hf}
\end{equation}
LOCK constructs $\partial H/\partial p_k$ at the Hamiltonian level and evaluates
Eq.~(\ref{eq:hf}) in batches.  When a parameter also changes the contracted
LAM basis, \LOCK{} adds the analytic response of the retained vectors.  If
$C$ and $D$ contain retained and discarded primitive eigenvectors, respectively,
the first-order response is
\begin{equation}
 \frac{\partial C}{\partial p_k}=
 D\,\frac{D^\dagger(\partial H_{\rm LAM}/\partial p_k)C}
 {\varepsilon_C-\varepsilon_D},
 \label{eq:contracted-response}
\end{equation}
with the energy denominator applied elementwise.  The derivative of every
projected operator includes both $C^\dagger(\partial H/\partial p_k)C$ and the
two response terms containing $\partial C/\partial p_k$.  A transition
derivative is the difference of
the upper- and lower-state derivatives. For a fixed primitive LAM core and
a fixed $J,K$ contraction, Hellmann--Feynman derivatives are exact within the
chosen finite space. Only states entering training or validation transitions
need be evaluated. If the additional $J,K$ contraction moves with nonlinear
surface parameters, the present implementation requires numerical derivatives
of that moving-space calculation; it does not apply the fixed-space formula
to a changing basis. The first-stage response in
Eq.~(\ref{eq:contracted-response}) is evaluated over a finite discarded-state
window and must itself be converged. These distinctions keep derivative
accuracy separate from the accuracy of the contracted spectrum.

\subsubsection{Structural refinement and interacting LAM bands}

The parameters refined against the spectrum can also be structural variables
and coefficients of the underlying potential. For this calculation, SMITH
realizes a grid of generalized internal-coordinate (GIC) displacements in an Eckart frame and differentiates
the coordinate constraints to obtain Cartesian LAM tangents. Removing
translation and adjoining the three infinitesimal rotational tangents gives
a mass metric $G=T^{T}MT$. The internal, mixed, and rotational blocks of
$G^{-1}$ determine $F$, $\boldsymbol{\rho}$, and the residual rotational tensor
of the LAM Hamiltonian. Each isotopologue uses its actual atomic
masses. The volume factor $w=\sqrt{\det G}$ also contributes the scalar
completion of the kinetic operator in flat grid measure. Consequently a
structural correction changes the kinetic and rotational surfaces together;
it cannot be represented by an independently adjusted rotational offset.
A potential supplied by QM or TRINITY completes the same native Hamiltonian.

The direct structural fit uses the correlated Gaussian residual and the
More--Hebden trust-region kernel described above. Theoretical predicates may
constrain correlated combinations of structural and potential parameters.
State overlaps maintain the assignment as the coordinates and potential change.
Analytic coordinate derivatives propagate the geometry through the mass metric,
its inverse, and the kinetic and rotational surfaces. Product-rule response
then differentiates the contracted Hamiltonian. Parameter directions are
constructed from the original reference fields, while the operator and its
response are evaluated at the fitted point; reapplying a fitted scale to an
already scaled field would give an incorrect derivative. Bounded differences
provide an independent check and a fallback for unsupported derivatives.
Convergence of the response space is checked separately from convergence of
the retained spectral basis. The qualification establishes a local
inverse problem; it does not establish experimental accuracy of a new
structure or potential-energy surface (PES).

An isolated LAM band can be summarized by scalar effective rotational
constants. For interacting bands, the appropriate observable is a matrix
Hamiltonian on the retained LAM manifold. LOCK constructs a Hermitian
second-order effective Hamiltonian by partitioning the complementary
space.\cite{Lowdin1951} If $i,j$ belong to the retained manifold and $r$ to its
complement, the contribution from linear rotation--LAM operators $L_a$ is
\begin{equation}
 \begin{split}
 (\Delta Q_{ab})_{ij}={}&\frac12\sum_r (L_a)_{ir}(L_b)_{rj}\\
 &{}\times\left[(E_i-E_r)^{-1}+(E_j-E_r)^{-1}\right].
 \end{split}
\end{equation}
Exact degeneracies are retained together; a declared energy window can also
include near-degenerate partners. Thus there are no denominators between
members of the active manifold. Differentiating the external-space response
retains matrix-valued sensitivities without choosing individual vectors
inside a degenerate subspace. Unitary changes of the active basis transform
all effective matrices together and leave their spectra unchanged. This
second-order representation is a low-rotation reduction of the native
Hamiltonian and requires a separated external space.

The covariance estimate is
\begin{equation}
 C=s^2(J^T J)^+,
 \qquad s^2=\chi^2/(N_{\rm obs}-N_{\rm par}),
 \label{eq:covariance}
\end{equation}
when a common unknown noise scale is estimated and the number of degrees of
freedom is positive. For the native joint LAM and structural fits, supplied
experimental and theoretical covariances are absolute: $s^2=1$ and no
reduced-$\chi^2$ rescaling is applied. \LOCK{} reports the
pseudoinverse explicitly, numerical rank, singular values, parameter standard
errors, correlations, and predictive line uncertainties.  A small RMS without
full data rank is therefore not presented as a determined spectroscopic model.

The global fitter combines electronic or vibrational states and isotopologues
in one residual vector.  Parameters may be shared directly or related by
Dunham reduced-mass scaling; theoretical values can be fixed, used as Gaussian
priors, or entered as pseudo-observations.  Experimental covariance blocks are
whitened before optimization.  Rows declared as validation data never enter
the fit and receive separately propagated prediction intervals and empirical
coverage statistics.

For a QM-derived LAM surface, uncertainty propagation acts on the joint
parameter vector containing potential, dipole-surface, and fitted Hamiltonian
coefficients.  Correlated samples are generated from the supplied positive
semidefinite covariance with a recorded random seed, and every sample is sent
through the same production LOCK calculation used for the central calculation.
The resulting record reports observable means, standard deviations,
percentiles, and the complete observable covariance.  For $Q_{im}$ paths,
subtracting the minimum-energy reference is performed at the covariance level,
which introduces the shared reference-energy correlations rather than treating
the grid uncertainties as independent.  Pointwise $3\times3$ dipole
covariances are carried into the same surface-parameter distribution.

\subsection{Local stationarity and numerical convergence}

The linearized stationarity audit uses the training rows, 24 weak parameter
priors, and six QM predicates. For the two-top checkpoint these form a
$739\times30$ whitened Jacobian. Its columns are equilibrated to unit norm
before SVD; bounds are applied by bounded linear least squares if the
unconstrained correction is infeasible. Full augmented rank is required.
The correction norm and largest training-row displacement have default
budgets 0.1 and 0.01 in whitened units. These fixed numerical budgets are
independent of molecular identity and coefficient units. Robust-loss fits
retain their solver stopping rules, since their objective is not this
quadratic residual norm.

The default audit checks the final optimizer result. An \texttt{xtol} or
\texttt{ftol} exit that fails the statistical check is labeled a stall and
is not a successful fit. Statistical mode additionally checks each accepted
Jacobian evaluation and can terminate on the uncertainty-scaled conditions.
An optional bounded Gauss--Newton implementation uses an Armijo line search.
The reported fit uses a bounded More--Hebden trust region based on
singular-value decomposition.
Declared parameter scales define the optimization metric; column-equilibrated
SVD defines the separate stationarity diagnosis. The complete linearization
is saved with a SHA-256 digest.

The fit converges in 24 evaluations (248.18~s on the recorded host), with 22 accepted
steps and one rejected trial. It gives training/validation/all-line RMS
values of 4.77415/3.58236/4.56200~kHz and augmented $\chi^2=166.83816$.
The joint correction norm is 0.0109802, and the largest training displacement
is $0.00277041\sigma$. Both experimental and augmented ranks are 30; the
parameter-scaled augmented condition number is $5.80\times10^5$.
The correction and displacement satisfy the local stationarity criteria.
The excluded lines form a retrospective comparison.

The restart record includes parameter values, paths, scales, bounds, trust
radius, and damping. Incompatible values or metrics are rejected. A split-run
nonlinear test reproduces every accepted and rejected step of an uninterrupted
run. A native restart from the converged molecular checkpoint also reproduces
all 885 frequencies exactly and passes the stationarity check without a new
optimization step.

\input{numerical_evidence/final_checkpoint_summary.tex}

The reproducible utilities \path{examples/lock/audit_lam_checkpoint.py} and
\path{examples/lock/qualify_lam_checkpoint.py} consume the saved surface,
request, checkpoint, and linearization. They use no molecule-name branch or
embedded fitted constants. The latter audit is explicitly restricted to
frozen affine-operator fits; periodic grid refinement tests quadrature of
the unchanged Fourier-interpolated fields, not the electronic-structure
accuracy of a newly sampled surface.

\subsection{Primary-line data and parameter identifiability}

The SHA-256-verified source PDF is reimported with the original parser and
reproduces every one of the 885 frozen CSV records. At 19982.8057 and
22339.4421~MHz, the LOCK calculated-minus-observed residuals are $-45.105$
and $-42.611$~kHz, whereas the published BELGI observed-minus-calculated
residuals are $+46$ and $+43$~kHz. The nearest $(11)$ features are at
19982.8044 and 22339.4428~MHz, only 1.3 and 0.7~kHz away. Table S-5 contains
no per-line blend flag or uncertainty column. The article gives an approximate
4~kHz measurement accuracy and 2~kHz line half-width. The imported 10~kHz
standard uncertainty is explicitly a uniform analysis weight, not a source
estimate for each line. These checks identify a pre-existing residual pattern
and close features, without resolving their physical cause or removing lines.

For a selected coefficient $p_i$, the diagnostic minimizes the original
penalized objective over all other coefficients at fixed $p_i$:
\begin{equation}
 \chi^2_{\rm prof}(p_i)=\min_{\bm p_{-i}}\chi^2(p_i,\bm p_{-i}).
\end{equation}
The fixed coordinate is eliminated exactly; the original bounds apply to
nuisance coordinates. Analytic Jacobians, the existing SVD trust-region solver,
and the unchanged 0.1/0.01 stationarity budgets are used. The conditional
linearized optimum initializes each nuisance fit. The two selected coordinates
have the largest data-only/augmented error ratios among QM-constrained
coefficients. All four nuisance fits pass the statistical stopping check.
\begin{center}
\begin{tabular}{lrrr}
\toprule
Fixed coefficient & Offset in conditional SE & $\Delta\chi^2$ & Joint correction norm\\
\midrule
$\delta A$ & -1 & 0.99080 & 0.000219\\
$\delta A$ & +1 & 0.98938 & 0.000404\\
$\delta V_{31}$ & -1 & 0.93537 & 0.009771\\
$\delta V_{31}$ & +1 & 0.91570 & 0.001134\\
\bottomrule
\end{tabular}
\end{center}
These are local checks at one conditional SE, not threshold-bracketed
likelihood intervals. The profiles retain all weak priors and QM penalties;
no independent calibration of their widths is inferred. Without QM rows but
retaining weak priors, standard errors for $\delta A$ and $\delta V_{31}$ are
17.981 and 29802.6~MHz, versus 5.676 and 17339.8~MHz with QM rows. Data alone
give 18.104 and 30088.0~MHz. All three Jacobians remain full rank.

All six QM widths are then multiplied jointly by 0.5 or 2, and all 30
coefficients are reoptimized to statistical stationarity. Weak priors and
experimental weights stay fixed. The largest shifts are 0.0702 and 0.0239
original conditional SE, respectively; the maximum training-frequency shifts
are 185.35 and 58.56~Hz. Because the penalties differ, costs from these two
objectives are not ranked against one another as a model-selection statistic.
The reference checkpoint is unchanged: post-fit probes cannot overwrite its
saved fit history or accepted optimizer state.

\subsection{Molecular-coordinate response and inverse problems}

The portable workspace stores typed JSON metadata and numerical arrays in an
NPZ container, without Python pickle. Array checksums and a physical-contract
hash are checked before reuse. The contract includes surfaces, assignments,
operator conventions and numerical spaces; run budgets and output paths are
excluded. Shared array references and read-only flags are preserved.
Response action closures are rebuilt from the current operator, while the
preconditioner data and warm response vectors are retained. Native and joint
restart tests forbid a new eigensystem calculation and recover identical
frequencies and covariance, respectively. A changed surface and corrupted
array are rejected. This numerical workspace complements the existing
portable parameter checkpoint.

For a Cartesian coordinate representation $x(q)$, let $T$ contain mass-centered internal tangents
and the three Cartesian infinitesimal rotation vectors. With
$B=(T^TMT)^{-1}$ and $c=505379.0090099937$ in MHz\,u\,\AA$^2$, the surface
producer uses
\begin{align}
 F&=c B_{qq}, & \rho&=-B_{rq}B_{qq}^{-1},\\
 R&=c B_{rr}-\rho F\rho^T.
\end{align}
The flat-measure scalar is
\begin{equation}
 U_g=\tfrac12\partial_i(F_{ij}\partial_j\log w)
     +\tfrac14(\partial_i\log w)F_{ij}(\partial_j\log w),
 \qquad w=\sqrt{\det(T^TMT)}.
\end{equation}
Derivatives of coefficient fields use Fourier differentiation on periodic
axes and cubic-spline derivatives on confined axes. Grid refinement must
converge this scalar as well as the spectrum. Rank-deficient coordinate sets are
rejected without a fitted regularization. The producer covers nonlinear
rotors in nonsingular sets of one to four coordinates. It does not infer a
new global coordinate atlas from the spectrum.

The SMITH interface obtains each Cartesian tangent by solving the augmented
GIC/Eckart constraint Jacobian against the prescribed GIC tangent. Structural
and PES variables are refined in the outer fit; native coefficient variables
can be omitted. The native solver evaluates each reconstructed surface and
tracks assigned states from the initial reference. Correlated QM predicates
and priors enter once at the outer level. Bounded three-point differences
include geometry, kinetic tensors, potential, contraction and blend-weight
changes; their scaled columns are compared with half-step differences at
the solution (default relative tolerance $10^{-3}$). This checks the stated
local derivative step, not basis or grid convergence. Synthetic structural
recovery uses a four-atom nonlinear coordinate representation, two independent structural/PES
variables, six training transitions and one deliberately shifted validation
transition; the shifted row does not move the recovered parameters.

\begin{center}
\begin{tabular}{p{0.25\linewidth}p{0.62\linewidth}}
\toprule
Qualification & Checks performed\\
\midrule
Persistent workspace (3) & Native and joint replay without diagonalization;
preconditioner retention and checksum rejection.\\
Interacting manifold (4) & Exact-degeneracy completion, unitary covariance,
small-rotation comparison, derivative comparison, native global export.\\
Structural inverse problem (3) & Geometric scaling and isotope metric,
synthetic joint recovery with validation exclusion, SMITH coordinate realization.\\
Residuals and QM selection (5) & Calibration isolation, whole-block refits,
correlated-noise selection, Fourier energy/gradient designs, native fit
integration and rejection of training-row calibration.\\
\bottomrule
\end{tabular}
\end{center}

The five public interfaces are the native workspace options
\nolinkurl{workspace_checkpoint_path} and \nolinkurl{resume_workspace},
\nolinkurl{lam_effective_manifold},
\nolinkurl{fit_structure_pes_spectra},
\nolinkurl{structured_model_discrepancy}, and
\nolinkurl{select_qc_candidates}. The direct fit schema is
\nolinkurl{matrix.lock.structure_pes_fit.v1}. The global native fit also accepts
manifold projections through \nolinkurl{active_states}, and postfit
\nolinkurl{structured_discrepancy} and \nolinkurl{qc_acquisition} specifications.
These operate on the same native surfaces and covariance; no molecular
identifier selects an implementation branch. A reusable geometry/PES producer
is still required to connect a particular QM representation to the coordinate representation.

For structured discrepancy, the user declares feature length scales before
final validation. Only the calibration rows determine the Gaussian-kernel
amplitude. Whole physical blocks can be kept disjoint between calibration
and final validation. Hyperparameter uncertainty is excluded from the
conditional intervals. Block cross-validation refits from the same declared
QM initial values in every fold and never uses the full-fit solution as an
initial value. QM acquisition uses the fitted covariance and native line
sensitivities. A candidate with no direct PES sensitivity provides no energy
or gradient information about a purely kinetic or rotational parameter.
A common uncertain QM reference must be represented by the full correlated
candidate covariance, rather than independent candidate noise blocks.
No additional electronic calculation or experimental accuracy claim is
implied by these tests.

\subsubsection{Residual calibration and supported prediction intervals}

Let $r=y^{\rm phys}-y^{\rm obs}$ denote residuals and let $C_0$ be their
known covariance on rows excluded from the physical fit. It contains
experimental noise, the local fitted-parameter contribution, and relevant
cross terms with the training observations. For a discrepancy kernel
$K_\delta$, define $T=C_0+K_\delta$. Conditional on calibration rows $c$,
\begin{align}
 m &=T_{:c}T_{cc}^{-1}r_c,\\
 S &=T-T_{:c}T_{cc}^{-1}T_{c:}.
\end{align}
These expressions condition both contributions together. Adding an
independent parameter covariance to $S$ would double count information.
The optional decomposition retains the conditional known, discrepancy,
and known--discrepancy cross-covariance terms, whose sum is $S$.

Within each declared transition family, the kernel is
\begin{equation}
 (K_\delta)_{ij}=a^2\exp\left[-\frac12\sum_d
 \frac{(x_{id}-x_{jd})^2}{\ell_d^2}\right],
\end{equation}
and it is zero between different families. The features are common
assigned $J/N$, $K/K_a/K_c$, and LAM-state labels; missing optional labels
are reported rather than replaced by fictitious zeros. Blended or
unlabelled states require explicit descriptors. Isotopologues or systems
can be assigned separate families and blocks. The default length scale
is the calibration range in each feature, with a floor of one quantum-number
unit. Alternatively the user declares positive scales in advance.
Only the calibration residuals determine $a^2$.

The physical-centered diagnostic at confidence $1-\alpha$ is
\begin{equation}
 y_i^{\rm phys}\ \pm\left[|m_i|+
 z_{1-\alpha/2}\sqrt{S_{ii}}+b_i\right],
\end{equation}
where $b_i$ is a supplied nonnegative numerical envelope. This interval
contains the shifted conditional Gaussian interval without changing the
Hamiltonian frequency. It targets measured frequencies, includes
measurement noise, and excludes hyperparameter uncertainty.
A missing numerical envelope is reported as an incomplete budget.
Supported interpolation additionally requires that $x_i$ belong to the
convex hull of calibration features from its own family, including their
affine constraints. New families and points outside that hull receive an
unsupported status; their wider conditional intervals remain diagnostics.

For a distinct finite-sample diagnostic, form block scores
$q_b=\max_{i\in b}|r_i|/\sqrt{(C_0)_{ii}}$ on calibration blocks.
For $B$ such blocks the requested quantile uses order
$k=\lceil(B+1)(1-\alpha)\rceil$ without interpolation; it is unavailable
when $k>B$. In particular, $B\ge19$ is necessary at 95\%.
These raw scores do not reuse the fitted GP residuals.
Exchangeability of whole-block scores is an additional statistical
assumption, not a consequence of grouping by $J$; it is not established
by the present experiment; see G. Shafer and V. Vovk,
\textit{J. Mach. Learn. Res.} \textbf{9}, 371--421 (2008),
\url{https://jmlr.org/papers/v9/shafer08a.html}.

\paragraph{Bounded retrospective molecular assessment.}
The 34 original training frequencies of 2-methylfuran were repartitioned
by complete maximum-$J$ blocks, cycling physical fit, calibration, and
assessment roles across three predeclared partitions. All fits start from
the same QM values, with at most 20 evaluations each. The original 19
previously examined frequencies are excluded from these choices, physical
fits, and discrepancy calibrations. They remain retrospective queries.

Table~\ref{tab:discrepancy-calibration} summarizes the three data partitions and their assessment.

\begin{table}[htbp]
\centering
\caption{Separate physical-fit and discrepancy assessment. ``Supported''
counts assessment points inside the same-family calibration convex hull.
All interval counts are retrospective diagnostics, not validated coverage.}
\label{tab:discrepancy-calibration}
\begin{tabular}{lrrrrr}
\toprule
Partition & Fit/cal./test & Evaluations & Cal. blocks & Included & Supported\\
\midrule
0 & 9/14/11 & 20 & --- & --- & ---\\
1 & 11/9/14 & 7 & 2 & 14/14 & 1/14\\
2 & 14/11/9 & 9 & 3 & 8/9 & 1/9\\
\bottomrule
\end{tabular}
\end{table}

Partition 0 fails the original stationarity criterion at its evaluation
limit and is excluded from discrepancy calibration. No convergence
threshold or budget is relaxed. Partitions 1 and 2 converge, with
assessment RMS values of 13.388 and $5.182\MHz$ before calibration.
Their fitted discrepancy variances are 601.8700 and $26.7277\MHz^2$.
The conditional mean does not uniformly improve residuals, so no empirical
frequency correction is adopted. Only one assessment point per converged
partition lies in the supported domain. Two or three calibration blocks
are insufficient for a finite 95\% block-score quantile, and block
exchangeability has not been established. No new numerical envelopes
are supplied for these reduced-data fits. Accordingly, neither validated
95\% coverage nor a complete predictive error budget is claimed.

The complete assessment used 36 physical-fit evaluations, below its
predeclared total limit of 60, and no new QM calculations. The retained
checkpoint and calibration arrays reproduce the statistical calculation
without repeating a physical fit. Evidence and the 680-test regression
are in \path{numerical_evidence/discrepancy_calibration_20261020/};
the earlier 674-test freeze retains its original scope.

\subsubsection{Assignment and progressive refinement}

This example is synthetic, with no added noise, and does not constitute an
additional molecular validation. The seed has $(A,B,C)=(1000,700,500)\MHz$,
one periodic coordinate $q$ on nine equally spaced points in $[0,2\pi)$,
$V(q)=600(1-\cos q)\MHz$, $F=5000\MHz$, and $\rho=0$.
The dipole is $(1,0.7,0.3)$ atomic units. The reference constants are
$(1000.5,700.2,500)\MHz$. Both the reference and refinement models use
constant S-reduced quartic coefficients
$(D_J,D_{JK},D_K,d_1,d_2)=(0.001,0.0002,0.0003,0.0001,0.00005)\MHz$.
The initial assignment model omits these quartic corrections but preserves
the LAM core. This separable example deliberately tests the workflow rather
than the predictive accuracy of a coupled tunneling model.

The reference spectrum through $J=3$ uses one LAM function; peaks above 5\%
of the strongest line give 38 synthetic observations. The initial catalogue
contains 72 transitions. A declared $5\MHz$ predictive matching scale is
combined with the assigned $0.02\MHz$ measurement weighting scale only for
candidate generation, within three combined standard deviations. No random
noise is generated. Intensities select the synthetic peak list but do not
enter the assignment cost or either fit.

Within a connected candidate component, one-to-one assignment minimizes
summed squared standardized frequency differences, with private unassigned
slots. Each alternative is assessed by a constrained global re-solve.
Alternatives with cost increases below four remain ambiguous; this threshold
is a declared discrimination rule, not a posterior probability. At least
two nonambiguous lines per transition family are required. The existing
weighted transition-network solver checks combination differences using the
measurement weighting scale alone. Thirty assignments are accepted and all
agree with the known reference identities; eight remain ambiguous. The
accepted network has 15 independent cycles and no inconsistent component.
No uncertain assignment is forced into the fit.

Table~\ref{tab:initial-assignment-example} follows the accepted assignments through refinement.

\begin{table}[htbp]
\centering
\caption{Synthetic progression from coarse assignments to refinement.
The same 30 accepted peaks are used throughout; no experimental accuracy
claim follows from this known-Hamiltonian calculation.}
\label{tab:initial-assignment-example}
\begin{tabular}{lrrr}
\toprule
Stage & LAM states & Free parameters & RMS (MHz)\\
\midrule
Coarse assignment, no quartics & 1 & 0 & 1.306742\\
Full supplied model, first fit & 1 & 1 ($A$) & 0.494482\\
Expanded-space refinement & 3 & 2 ($A,B$) & $3.8969\times10^{-5}$\\
\bottomrule
\end{tabular}
\end{table}

Both fit stages satisfy the original statistical stationarity checks, with
ranks one and two; their predeclared limits are 15 evaluations each.
The second starts from the first accepted solution. The final recovered
shifts are $\Delta A=0.50001171\MHz$ and
$\Delta B=0.20001141\MHz$. Minimum squared state overlaps across the
stage and postfit transfers exceed 0.9999999. The LAM basis enlargement is a
workflow demonstration, not evidence for complete vibrational convergence.
The original $0.02\MHz$ measurement weights remain unchanged in both fits.

The matcher consumes indexed catalogues with explicit physical families and
persistent state IDs. Refinement supports both native spin-free LAM spectra
in the Ir representation and coupled-$F$ spin spectra assembled with the
existing Wigner machinery. The latter uses a fixed Galerkin LAM basis within
each fit stage and transports the eigenvectors when that basis is enlarged
between stages, on a common primitive grid. The coefficient frame is fixed.
Exactly degenerate individual states require projector observables rather
than arbitrary eigenvector labels. Insufficient overlap, incompatible
symmetry, or a failed fit stops promotion and retains the last accepted
parameter values. Finite search and fit budgets are declared in advance.
These examples do not establish unrestricted automatic spectrum assignment.

The full configuration, source surface, candidate alternatives, accepted
state transfers, and fit records are in
\path{numerical_evidence/initial_assignment_20261020/}.
The driver is \path{examples/lock/initial_assignment/run.py}.

\paragraph{Theoretical constraints and parameter selection}
\label{sec:si-theoretical-constraints}
A parameter can be fixed to its quantum-chemical value, assigned a Gaussian
prior, or constrained through a theoretical relation involving several
parameters. Fixed parameters are excluded from the fitted variables and
have no fitted variance. Priors and theoretical relations supply additional
weighted residuals and contribute to the fitted covariance. Their
standardized residuals and chi-square contributions are retained separately
from the experimental residuals.

Parameter selections expressed as patterns are resolved to explicit
parameter paths before optimization. The fit record retains the selected
paths, fixed values, prior means and uncertainties, correlated theoretical
constraints and their contributions to the objective. This permits the
spectral information and the dependence on quantum-chemical assumptions to
be examined separately. Correlations with fixed parameters are retained in
the declared theoretical constraint model, as detailed below.

\paragraph{Correlated measurements and accepted-stage restart}

A persistent measured-peak identifier separates measurement identity from
catalogue order and eigenstate index. If $P$ selects and reorders the accepted
measurements, their covariance is
\begin{equation}
 C_{\mathrm{accepted}}=P C_{\mathrm{source}}P^{\mathsf T}.
\end{equation}
This is a marginal submatrix, not a covariance conditioned on the discarded
peaks. Off-diagonal correlations are retained. A new measurement without a
specified covariance entry is rejected rather than assumed independent.
An unresolved feature occupies one measurement row even when it contains
several transitions. Correlated QM predicates remain in their full local
parameter space, including correlations between active and frozen variables.

For the 38-peak illustration above, a separate diagnostic uses the covariance
$(0.02\MHz)^2(0.8I+0.2\mathbf{1}\mathbf{1}^{\mathsf T})$, stored in reversed
peak order, and a correlated two-parameter QM covariance with diagonal
$25\MHz^2$ and off-diagonal $10\MHz^2$. Selecting the same 30 accepted peaks
recovers $\Delta A=0.50001238\MHz$ and
$\Delta B=0.20001137\MHz$. The eight ambiguous peaks are excluded without
conditioning on them. Separate checks reject missing covariance identities.

An atomic, typed checkpoint stores the input fingerprint, initial catalogue,
assignment alternatives, accepted measurement and state registries,
eigenvector references, parameter values, and completed stage records.
A pause after the first accepted stage followed by resumption performs the
one-variable and two-variable fits exactly once each; neither the catalogue
nor the accepted stage is recomputed. A completed fit can be read directly from the saved results. Changed inputs are rejected. This is restart at accepted-stage
boundaries: interruption inside an unfinished fit restarts that stage from
the last accepted solution, not from its interrupted internal iteration.

\paragraph{Coupled-spin spectra and unresolved features}

The coupled-$F$ adapter uses the native rotational, electronic, and nuclear
spin operators and their analytic responses, including scalar operator
specifications. The required rotational blocks follow from the angular-momentum
coupling paths. Eigensystem residuals and orthogonality are checked at
$10^{-10}$. State transfer uses primitive-grid LAM overlaps together with the
rotational and spin coupling labels; physical quantum numbers are not
replaced by artificial level indices.

For an unresolved feature with component frequencies $\nu_i$ and weights
$w_i$, the calculated observable and its differential are
\begin{align}
 \bar\nu &= \frac{\sum_i w_i\nu_i}{W},\qquad W=\sum_i w_i,\\
 d\bar\nu &=\sum_i\frac{w_i}{W}\,d\nu_i
       +\frac{1}{W}\sum_i(\nu_i-\bar\nu)\,dw_i.
\end{align}
Weights may be fixed or evaluated from the native E1 strengths and, when
specified, thermal populations. The second term retains their response to
fitted parameters. Native normalized spin statistical weights are preserved.
Grouping requires the entire component frequency span to lie within the
specified resolution; a chain of nearby lines cannot form a wider blend.
A centroid is not treated as a fictitious single energy-difference edge in
the combination-difference network.

Table~\ref{tab:assignment-spin-completion} reports the coupled-spin recovery checks.

\begin{table}[htbp]
\centering
\caption{Noise-free synthetic coupled-spin diagnostics, with $S=1/2$.
$\Delta A$ is the imposed rotational-constant shift and $\gamma$ the
isotropic electron spin--rotation constant. Errors and RMS values measure
numerical recovery of a known Hamiltonian, not experimental prediction.}
\label{tab:assignment-spin-completion}
\small
\begin{tabular}{lrr}
\toprule
Quantity & Resolved & Including blends\\
\midrule
Accepted measured features & 52 & 64\\
Unresolved features & 0 & 3\\
Imposed $\Delta A$ (MHz) & 0.1 & 0.01\\
Recovered $\Delta A$ (MHz) & 0.100000008 & 0.010000009\\
Initial $\gamma$ (MHz) & 20 & 20\\
Imposed $\gamma$ (MHz) & 20.2 & 20.02\\
Recovered $\gamma$ (MHz) & 20.200000007 & 20.020000013\\
Final RMS (MHz) & $1.63\times10^{-8}$ & $2.56\times10^{-8}$\\
\bottomrule
\end{tabular}
\end{table}

The resolved example resumes after its first accepted stage and enlarges the
LAM basis from one to two functions. The blend example uses a
$0.5\MHz$ resolution, a temperature of 5 K, a $0.1\MHz$ prediction scale,
and measurement covariance
$(0.001\MHz)^2(0.8I+0.2\mathbf{1}\mathbf{1}^{\mathsf T})$.
It also retains an anisotropic spin--rotation tensor, specified in the
archived configuration. The largest difference between analytic centroid
derivatives and central finite differences is $4.35\times10^{-8}$ for the
two MHz-valued fit parameters. A separate diagnostic exercises the spin-free
blend path; another checks a scalar $J_a^2$ operator list against the equivalent
rotational metric direction in both energies and derivatives.

Configurations, diagnostic drivers, restart checks, covariance checks,
and numerical summaries are preserved in
\path{numerical_evidence/assignment_completion_20261020/}.
\paragraph{Fitting sampled spectra with the native Hamiltonian}

For recorded channels $x_k$ in MHz, the calculated signal is
\begin{equation}
 y_k^{\mathrm{calc}}=b_0+b_1(x_k-x_0)
 +a\sum_i S_i(\boldsymbol\theta)
  \int R(u)\,V\!\left(x_k-\nu_i(\boldsymbol\theta)-\delta-u;
               \sigma,\gamma\right)\,du .
\label{eq:sampled-profile}
\end{equation}
Here $\nu_i$ and $S_i$ are native component frequencies and strengths,
$R$ is a normalized instrumental response, $\delta$ is a frequency offset,
and $V$ is a unit-area Voigt profile. The intrinsic Gaussian width $\sigma$
is a standard deviation; the Lorentzian width $\gamma$ is a half width at
half maximum. A fixed Gaussian instrumental width combines in quadrature
with $\sigma$. A general supplied instrumental response is represented by
nonnegative normalized quadrature masses at declared frequency offsets.
The intensity normalization is fixed at the initial model and absorbed into
$a$. Strengths can be fixed or calculated from native E1 matrix elements and
thermal populations. The same implementation accepts spin-free LAM and
coupled-$F$ component lists.

The Voigt profile is evaluated through the complex error function, using the
existing SciPy dependency.\footnote{P. Virtanen \textit{et al.}, Nat. Methods \textbf{17}, 261--272 (2020), DOI: \href{https://doi.org/10.1038/s41592-019-0686-2}{10.1038/s41592-019-0686-2}.} Its frequency and width responses
are analytic; native Hamiltonian derivatives also enter through $\nu_i$ and
$S_i$. Signal amplitude, baseline, slope, and frequency-offset derivatives
are included when these nuisance parameters are released. With channel
covariance $C_y=L_yL_y^{\mathsf T}$, the data residual is
$L_y^{-1}(\mathbf y^{\mathrm{calc}}-\mathbf y^{\mathrm{obs}})$; the existing
correlated QM penalty rows are appended unchanged. Covariance rows follow
channel IDs and are marginalized to training channels. A frequency covariance
cannot be reused as a signal covariance. Held-out channels are evaluated
without contributing to the objective. Statistical stationarity and full
augmented rank use the same criteria as native line-frequency fits.

A bounded, noise-free check uses five native transitions from the preceding
periodic-coordinate example and 255 sampled channels in five frequency
windows. Of these, 246 are training channels; nine validation signals are
shifted by 10 signal units to verify their exclusion. Training uncertainties
are 0.002 signal units. Intrinsic Lorentz half width at half maximum (HWHM) is fixed at $0.02\MHz$.
The instrumental response has Gaussian standard deviation $0.015\MHz$ and
two equally weighted offsets $\pm0.01\MHz$. Component strengths are fixed
in this recovery example. Two rotational shifts, signal amplitude, intrinsic
Gaussian width, and constant baseline are fitted simultaneously; slope and
frequency offset remain zero. The five-column Jacobian has rank five and the
training signal RMS is $2.75\times10^{-8}$.

Table~\ref{tab:sampled-profile-recovery} gives the recovered spectrum parameters.

\begin{table}[htbp]
\centering
\caption{Recovery of known parameters from the sampled synthetic spectrum.
Signal units are arbitrary; $a$ is an integrated signal scale. These numerical
errors do not measure experimental or quantum-chemical accuracy.}
\label{tab:sampled-profile-recovery}
\begin{tabular}{lrr}
\toprule
Parameter & Imposed & Recovered\\
\midrule
$\Delta A$ (MHz) & 0.020000000 & 0.020000007\\
$\Delta B$ (MHz) & 0.010000000 & 0.010000004\\
Signal amplitude $a$ & 2.000000000 & 1.999999984\\
Gaussian $\sigma$ (MHz) & 0.070000000 & 0.070000002\\
Baseline $b_0$ & 0.030000000 & 0.030000002\\
\bottomrule
\end{tabular}
\end{table}

Separate checks compare analytic profile, instrumental, nuisance, and native
spin intensity derivatives with central finite differences. A correlated
channel-covariance fit checks identity-based selection and the public command.
The profile component list must include the transitions contributing to each
window; a peak list alone does not establish completeness. The current model
is an isolated-line superposition and excludes saturation, line mixing,
collision-induced coherence, and derivative detection. Raw channels and
centroids extracted from them must not be counted as independent data.

\paragraph{Separation of linear signal coefficients}

Amplitude, constant baseline, and baseline slope enter
Eq.~(\ref{eq:sampled-profile}) linearly. When declared as fitted variables,
these coefficients are eliminated by variable projection.\footnote{D. P.
O'Leary and B. W. Rust, Comput. Optim. Appl. \textbf{54}, 579--593 (2013),
DOI: \href{https://doi.org/10.1007/s10589-012-9492-9}{10.1007/s10589-012-9492-9}.}
Fixed coefficients remain fixed. Let $\boldsymbol\theta$ collect the nonlinear
Hamiltonian, width, and offset variables and $\mathbf c$ the fitted linear
coefficients. After whitening the training channels and appending all QM
penalty rows, the complete residual has the separable form
\begin{equation}
 \mathbf r(\boldsymbol\theta,\mathbf c)
       =A(\boldsymbol\theta)\mathbf c+\mathbf b(\boldsymbol\theta),\qquad
 \mathbf c_\star(\boldsymbol\theta)
       =\mathop{\mathrm{arg\,min}}_{\mathbf l\leq\mathbf c\leq\mathbf u}
          \|\mathbf r(\boldsymbol\theta,\mathbf c)\|^2.
\end{equation}
The full covariance blocks enter before elimination. In particular, a
correlated QM block spanning a Hamiltonian variable and a signal coefficient
contributes to both $A$ and $\mathbf b$; neither variable is conditioned on a
fixed value of the other. Column-scaled SVD checks the linear rank and solves
interior coefficient problems. Finite coefficient bounds use bounded linear
least squares, with feasibility preserved to machine precision.

On a constant active set, let $A_F$ contain the free coefficient columns and
let $\mathbf B_j=\partial_{\theta_j}\mathbf r$ at fixed $\mathbf c_\star$.
The exact reduced residual derivative is
\begin{equation}
 \partial_{\theta_j}\mathbf r_\star
  =(I-A_FA_F^+)\mathbf B_j
   -(A_F^+)^{\mathsf T}
      (\partial_{\theta_j}A_F)^{\mathsf T}\mathbf r_\star .
\label{eq:profile-variable-projection}
\end{equation}
The second term is retained even when the fitted residual is nonzero.
Only the signal-amplitude column has a nonlinear response in the present
profile model; the baseline and slope columns are constant. The native
frequency and intensity derivatives therefore provide the required mixed
response without finite differences or additional molecular-specific terms.
Active-set changes are piecewise smooth. Rank-deficient linear blocks are
reported explicitly rather than resolved by silently dropping a coefficient.

The existing trust-region optimizer varies only $\boldsymbol\theta$.
Acceptance requires statistical stationarity and rank of the full augmented
problem, including $\mathbf c$. A wholly linear fit needs one coefficient
solve and no nonlinear iteration. At an interior, identifiable solution,
uncertainty is obtained from the full joint Jacobian $J_{\mathrm{aug}}$,
\begin{equation}
 \Sigma=J_{\mathrm{aug}}^+(J_{\mathrm{aug}}^+)^{\mathsf T},
\end{equation}
using SVD in the original parameter order. Thus uncertainty in the estimated
linear coefficients and its cross-covariance with the nonlinear variables are
retained. The supplied noise scale is not rescaled by the residual. Gaussian
standard errors are not reported for rank-deficient or bound-active solutions;
the report identifies the limitation rather than assigning zero uncertainty
to eliminated coefficients. These are local, model-conditional uncertainties,
not calibrated model-error bounds or a guarantee of a global nonlinear minimum.

Table~\ref{tab:profile-variable-projection} compares joint fitting with variable projection.

\begin{table}[htbp]
\centering
\caption{Same-objective comparison for the five-variable synthetic sampled
spectrum. Both modes use identical uncertainties and full-problem stopping
criteria. Timings are medians of three warm repeats on the recorded host;
they do not establish a universal speedup.}
\label{tab:profile-variable-projection}
\begin{tabular}{lrr}
\toprule
Quantity & Joint fit & Variable projection\\
\midrule
Nonlinear variables & 5 & 3\\
Total estimated parameters & 5 & 5\\
Distinct native parameter points & 4 & 4\\
Median time (ms) & 26.24 & 21.12\\
Training signal RMS & $2.75\times10^{-8}$ & $7.66\times10^{-10}$\\
\bottomrule
\end{tabular}
\end{table}

The largest parameter difference between the two accepted solutions is
$1.62\times10^{-8}$ in the recorded parameter units, and the largest channel
prediction difference is $1.20\times10^{-7}$ signal units, compared with the
$0.002$ signal weighting scale. Normalizing each covariance-entry difference
by the corresponding product of joint-fit marginal standard errors gives a
maximum difference of $8.88\times10^{-8}$. The timing ratio is 1.24 for this
example; the unchanged count of distinct native points does not demonstrate
fewer diagonalizations. Different residuals in this noise-free calculation
reflect the common finite stationarity tolerances, not a molecular accuracy
improvement. The preceding recovery table records the joint-fit result;
this comparison identifies the default projected implementation separately.

Additional bounded checks verify Eq.~(\ref{eq:profile-variable-projection})
against finite differences at nonzero residual, a correlated training-channel
covariance together with correlated QM blocks spanning both parameter sets,
active coefficient bounds, linear-rank rejection, and a wholly linear native
profile. The results are in \path{numerical_evidence/variable_projection_20261020/}.

\paragraph{Bounded comparison and reproducible assignment review}

Complete assignment hypotheses are constructed from retained candidate
alternatives, subject to one-to-one physical-component usage and the declared
minimum family support. Every compared map uses the same measured features,
measurement covariance, Hamiltonian, variable-release schedule, initial values,
and QM predicates. The comparison objective is the Gaussian data chi-square
plus the unchanged QM penalty, rather than the initial matching cost. An
unqualified fit cannot be discarded because its last residual is larger.
Null assignments or exhausted search/fit budgets prevent automatic selection.
The default discrimination gap is nine objective units, a declared rule rather
than a posterior probability or a calibrated significance threshold.

The supplied illustration retains the 30 initially accepted peaks and one
ambiguous peak with two physical candidates. Both maps refer to the same 31
measured features. One passes the native two-stage refinement with penalized
objective $1.16766\times10^{-4}$; the other violates measured combination
differences. This checks native integration. Independent deterministic checks
exercise comparison of two stationary fit objectives, retained null
alternatives, truncated searches, and replay of completed comparisons.
The sparse cycle prefilter assumes independent frequency errors; with a
specified correlated frequency covariance, alternatives proceed to the
full-covariance native fit without a diagonal-noise rejection. Completed
hypothesis records are checkpointed; an unfinished fit restarts from its
declared initial values. Selection remains conditional on the supplied
catalogue and retained search space.

\section{Molecular datasets and experimental assessments}
\subsection{Literature datasets and reference calculations}

Table~\ref{tab:si-reference-cases} collects the reference datasets and
the corresponding numerical or experimental checks.
\begin{longtable}{p{2.2cm}p{5.0cm}p{2.3cm}p{4.5cm}}
\caption{Reference datasets and numerical comparisons.}\label{tab:si-reference-cases}\\
\toprule
System & Data or limit & Size & Result\\\midrule
\endfirsthead
\toprule System & Data or limit & Size & Result\\\midrule\endhead
HO$_2$ & Direct prediction from Chance et al. constants & 6 components & RMS $0.072878\MHz$\\
HO$_2$ & Saito subset from JPL SPFIT/SPCAT archive & 34 lines, 15 variables & RMS $0.141066\MHz$; no $4\sigma$ outliers\\
HO$_2$ & Deterministic blind LOCK holdout & 28 training + 6 validation lines & validation RMS $0.210567\MHz$\\
OH & Drouin/JPL $X\,{}^2\Pi$, $v=0,1,2$ term-value network & 3153 lines, 648 states & 502-line holdout RMS $7.04\times10^{-5}\MHz$\\
CCN & Band origin, Renner limit, spin--orbit intervals & 3 level data & exact $2\times2$ operator limit\\
CH$_3$CO & Published reduced spin--torsion Hamiltonian & $k=0,1,2$, two spins & DVR/Fourier maximum $1.73\times10^{-7}\MHz$\\
CH$_3$O & Public SI external SPFIT split & 559 training + 411 validation records & validation RMS $2.385872\MHz$\\
Rotational tunneling & Frozen Zenodo-derived surface recovery & 89 lines & RMS about $2.2\times10^{-7}\MHz$\\
Rigid cross & LOCK/WMS-Rot/SPFIT common limit & 12 lines plus SPFIT fit & max. $3.64\times10^{-11}\MHz$\\
Internal rotor cross & LOCK/XIAM/ERHAM acetone protocols & two methyl rotors & external runs reproduced; parallel parity exact\\
2-methylfuran & B3LYP-seeded DVR refinement & 39 fit + 14 holdout lines & holdout RMS $2.000\MHz$\\
2-methylfuran & complete RAM $K$ contraction & 17,894 lines through $J=70$ & observed RMS $0.108824\MHz$; LOCK--BELGI RMS $0.000468\MHz$; rank 21/21; high-$J$ cluster overlap 0.9810\\
RAM36 operator registry & Hermitian $(k,n,p,q,r,s,t)$ terms & symmetry, grouped coefficients, derivatives and solver injection & 6/6 acceptance gates passed\\
CH$_3$SH RAM36 & complete public 2019 model and line list & 124 parameters, 27,279 components, $J\le61$ & refined MW/FIR parity RMS $0.129/0.126\MHz$; rank 124/124; 59.25 s\\
Two coupled $C_3$ LAMs & product symmetry, spin and hyperfine & 9 sectors, 688 lines & Hermiticity $2.73\times10^{-11}\MHz$\\
\bottomrule
\end{longtable}

\subsubsection{Reconstruction of the calculated OH catalog}
The official catalog contains calculated SPCAT frequencies for 3153
transitions linking 648 quantum-number
states in three connected components.  A spanning forest is always retained;
one fifth of redundant edges forms a deterministic 502-line holdout.  Term
values fitted to the remaining 2651 edges predict the holdout with RMS
$7.0423\times10^{-5}\MHz$ and maximum absolute error
$8.0530\times10^{-4}\MHz$.  Catalog uncertainties smaller than half the last
printed frequency digit are assigned that digitization floor for coverage.
The redundant transitions test the term-value reconstruction at the
scale of the printed digits. Independent experimental validation
requires measured frequencies outside this catalog calculation.

\subsubsection{HO$_2$ comparison with SPFIT/SPCAT data}
The complete 34-line Saito subset distributed in the JPL archive is fitted
independently.  The active model contains $B$, $C$, five quartic constants and
eight spin/hyperfine constants; $A$ and sextic terms retain the JPL starting
values.  The RMS is $0.141066\MHz$, reduced $\chi^2=3.225$, and the maximum
absolute residual is $0.383847\MHz$.  Covariance propagation places 58.8\%,
94.1\%, and 100\% of observations inside combined one-, two-, and three-sigma
intervals, respectively.

\subsubsection{CCN}
The measured $\nu_2$ band origin is $179.598176(67)\cm$.  The reported
$\epsilon\omega_2=133.639\cm$ gives the exact eigenvalues of the independent
two-state Renner block.  Experimental effective spin--orbit intervals are
$40.37990\cm$ for $v_2=0,K=1$ and $35.9977\cm$ for $v_2=1,K=2$.  Their
second-order estimates differ by 0.3021 and $0.5907\cm$, respectively, which
supports explicit variational mixing.

\subsubsection{CH$_3$CO}
The reduced Eq. (13) model uses $V_3=144.72\cm$, $F=296758\MHz$,
$\rho=-0.498963$, and $e_z=-2038\MHz$.  The production contracted solver gives
a maximum coupling-induced shift of $17.484\MHz$ and a maximum Hermiticity
defect of $1.14\times10^{-12}\MHz$.  The independent DVR/Fourier comparison
has maximum error $1.73\times10^{-7}\MHz$.  The arXiv source archive includes
the manuscript and derivation but no assigned 371-line table; the present work
therefore reports an operator qualification rather than a full experimental
refit.

\subsubsection{Public radical blind fits}
The CH$_3$O Supporting Information contains 970 assigned transition records
from 82 to 854 GHz together with its SPFIT parameter and residual files. The
frozen split places records through 371 GHz in training and all higher-frequency
records in validation. Official SPFIT source gives a training RMS of
$0.047703\MHz$ and a blind pre-update validation RMS of $2.385872\MHz$; the
distributed all-data fit has RMS $0.097572\MHz$. The source DOI, license, file
identity, aggregate \texttt{N,K,v,nn,F} labels, split, and metrics are stored in
the benchmark report. This record is marked as an external compatibility
calculation, not as a native LOCK Hamiltonian result.

The independent LOCK blind test uses the public 34-line HO$_2$ subset. Six
frequency-stratified lines are excluded, and 15 general Hamiltonian parameters
are fitted to the remaining 28. Training and validation RMS values are
$0.132042$ and $0.210567\MHz$, respectively; 1, 4, and 6 of the six validation
lines lie within the propagated one-, two-, and three-sigma intervals.

On the same open-shell HO$_2$ split, the spin--rotation and magnetic
hyperfine operators and all assignments are retained while adding QM
predicates for $B$ and $C$. The centers are the calculated HO$_2$ values
of Widicus Weaver \textit{et al.} (\href{https://doi.org/10.1088/0004-637X/697/1/601}{DOI}).
At Gaussian scales of 50, 100 and 300~MHz, the excluded-line RMS values
are 0.20814, 0.20975 and 0.21054~MHz, compared with 0.21058~MHz for
the reference of this comparison. This spectrum is insensitive to
the two tested rotational constraints over these widths.

\subsubsection{Two nuclear quadrupoles in closed-shell $^{35}$ClCN}
The independent check uses 20 resolved $J=2$--1 lines for the fit and
six $J=1$--0 lines for assessment, from the National Institute of
Standards and Technology compilation. Unresolved blends are omitted.
The nuclear spin--rotation constants are held at the independently
measured values and the eigenstates are assigned using the experimental
angular-momentum coupling order. Including both quadrupoles gives
$eQq(^{35}\mathrm{Cl})=-83.2821$~MHz and
$eQq(^{14}\mathrm{N})=-3.6184$~MHz, with RMS residuals of 4.70~kHz in
the fit and 52.35~kHz on the excluded lines. With only the chlorine
quadrupole these residuals are 516.56 and 490.83~kHz. The stored results
give the line and spin--rotation sources and both model variants under
\path{numerical_evidence/qm_acceptability_20261127/}.

\subsubsection{Watson reduction and decic test on 2-chloroethanol}
\label{si:chloroethanol-reductions}
The \href{https://doi.org/10.1021/acsearthspacechem.6c00221.s002}{published
ground-state line file} contains 16,508 assigned components of the
$^{35}$Cl isotopologue through $J=113$. These form 5,292 independent
measured centers. LOCK evaluates each unresolved center as the
intensity-weighted average of its assigned component frequencies.
The same measurement uncertainties, spin quantum numbers and blend
weights were used in SPFIT. The benchmark uses the Python/C++
LOCK rotor and spin kernels. The test implementation provides the
Pickett form of the $S$-reduced sextic operators and the degree-ten
extensions used below.

In $A,I^r$, the added degree-ten term is
$\{J_a^8,J_b^2-J_c^2\}$, where $\{X,Y\}=XY+YX$. It connects
the same rotational basis functions as the corresponding eighth-degree
term multiplying $l_K$, with two additional powers of $J_a$.
To compare reductions, we project the principal symbol of this
term onto the degree-ten $S$ basis modulo the rotational contact
generators. The resulting terms share one adjustable amplitude.
Table~\ref{tab:lock-chloroethanol-forward} gives the frequency
comparison at the common SPFIT parameter vectors.

\begin{table}[htbp]
\centering
\caption{LOCK and SPFIT forward calculations for 5,292 measured
line centers of 2-chloroethanol. Each row uses the same parameter
vector in both codes.}
\label{tab:lock-chloroethanol-forward}
\begin{tabular}{@{}llrr@{}}
\toprule
Reduction & Highest degree & LOCK residual RMS (kHz) & LOCK--SPFIT RMS (Hz)\\
\midrule
$A,I^r$ & 8 & 57.380 & 2.878\\
$A,I^r$ & 10 & 57.090 & 2.878\\
$S,I^r$ & 8 & 57.585 & 2.861\\
$S,I^r$ & 10 & 57.367 & 2.864\\
\bottomrule
\end{tabular}
\end{table}

For the refits, each measured center contributed one residual,
divided by its experimental standard uncertainty. The fits varied
three rotational constants, five quartics, seven sextics, nine
octics and five independent components of the chlorine quadrupole
tensor. The extended models varied one additional tenth-degree
amplitude, initialized at zero. The initial lower-degree parameters
were taken from the corresponding octic deck, with a 5\% perturbation
to $l_K$ in $A$ or $L_K$ in $S$ for the octic refits. LOCK uses
assigned levels tracked by eigenvector overlap and analytic
Hellmann--Feynman derivatives. Table~\ref{tab:lock-chloroethanol-refit}
gives the independent fit results. The line centers from the separate
optima differ by 182--216~Hz RMS. The
corresponding octics differ by at most 0.018 times their
LOCK standard errors (Table~\ref{tab:lock-chloroethanol-parameters}).

\begin{table}[htbp]
\centering
\caption{Residual RMS of the independent SPFIT and LOCK refits, and
RMS difference between their fitted line centers. The four models
use the same 5,292 observations.}
\label{tab:lock-chloroethanol-refit}
\begin{tabular}{@{}lrrrr@{}}
\toprule
Reduction & Highest degree & SPFIT (kHz) & LOCK (kHz) & LOCK--SPFIT (Hz)\\
\midrule
$A,I^r$ & 8 & 57.3801 & 57.3795 & 181.8\\
$A,I^r$ & 10 & 57.0899 & 57.0893 & 195.5\\
$S,I^r$ & 8 & 57.5850 & 57.5840 & 216.1\\
$S,I^r$ & 10 & 57.3673 & 57.3663 & 212.5\\
\bottomrule
\end{tabular}
\end{table}

\begin{table}[htbp]
\centering
\caption{Selected fitted octics and LOCK standard errors in $\mu$Hz.
Lowercase $l_K$ in $A$ and uppercase $L_K$ in $S$ multiply different
operators.}
\label{tab:lock-chloroethanol-parameters}
\begin{tabular}{@{}lrrrr@{}}
\toprule
Constant & Highest degree & SPFIT & LOCK & Std. error\\
\midrule
$l_K$ (A) & 8 & +24.414 & +24.404 & 8.764\\
$l_K$ (A) & 10 & -30.032 & -30.262 & 13.074\\
$L_K$ (S) & 8 & -68.969 & -68.969 & 0.293\\
$L_K$ (S) & 10 & -68.232 & -68.232 & 0.341\\
\bottomrule
\end{tabular}
\end{table}

\subsubsection{Three crossed examples}
The rigid example evaluates twelve common LOCK and WMS-Rot lines and runs
SPFIT on a synthetic assigned set. The internal-rotor example compiles the
official XIAM 2.5E and ERHAM V16g-R3 acetone inputs in a temporary directory,
checks their distributed outputs, and maps the XIAM low-order constants onto a
two-coordinate LOCK DVR. The external programs and LOCK do not share all
higher-order operators, so this is a crossed limit rather than full
Hamiltonian parity.

The independent acetone QM-seeded calculation uses 44 positive-weight ERHAM
lines with 35 assigned to the fit and nine to a deterministic blind holdout.
The extended rank screen retains $D_{ab}$ and rejects the null $D_{ac}$,
$D_{bc}$, and sine--sine $V_{33}$ columns. The holdout RMS changes from
$1268.665$ to $1169.965\MHz$; the large residual records the inadequacy of the
compact ground-torsional-state subset rather than measurement accuracy.

For 2-methylfuran, the initial $A,B,C,F,\rho,V_3,V_6$ values are from the
B3LYP/aug-cc-pVTZ results of Bruckhuisen \textit{et al.} The extended LOCK
surface also includes $k_5,F_v,c_2,\Delta_{ab},L_v,G_v,k_4,N_v,H_K$ through
coordinate-dependent rotational metrics, $p_\alpha^2J_aJ_b$,
$p_\alpha J_aJ^2$, $p_\alpha^4$, and Watson sextic operators. All nine begin
at zero in the QM-seeded fit. The subset contains every published row with
$J\leq8$, $K_a\leq3$, and frequency below 20 GHz; every fourth source-order
row is held out. Gaussian priors are appended to the data residual, and data
rank is reported separately from augmented rank. Training and holdout RMS
values decrease from 213.626 and 414.078 MHz to 0.818 and 2.000 MHz. The
16-dimensional data Jacobian has full rank. A four-worker $J=0\ldots35$
benchmark is 1.30 times faster than the serial calculation, with no energy
difference at printed precision.

For the complete RAM benchmark, coordinated tail exchanges of adjacent
asymmetric-top ladders are accepted only when they lower the aggregate residual
of all incident transitions. This removes four exchanged E-doublet assignments
without a molecule-specific line list. The assignment-only LOCK--BELGI RMS
decreases from 3.455 to 2.495 kHz. An unregularized continuation with one
refreshed analytic Jacobian followed by two reused-Jacobian steps reaches
0.468 kHz at rank 21/21. The same Apple arm64 host gives 1.42-fold speedup for a
ten-column two-LAM response Jacobian and 1.28-fold for all $J\le70$ RAM blocks
and 21 derivative columns; both serial--parallel parity errors are zero.

The public overlap-tracking interface was also exercised across parameter points.
For CH$_3$SH, 967 transitions in the $J=37$--39 window give mean squared
overlap 0.9763 in the selected clusters and essentially unchanged anchor/overlap RMS values of
0.314402/0.314356 MHz. For 2-methylfuran, the $J=68$--70 blocks give mean
squared overlap 0.9810 in the selected clusters and reduce the local term-value differential from
0.545250 to 0.478084 MHz. These results qualify local state continuity while
showing that the global ladder optimization remains necessary for the final
0.468 kHz BELGI equivalence.

A separate differential audit groups every line by $J$, torsional state, and
symmetry. Exact Hellmann--Feynman responses for six additional Watson sextic
operators form a full-rank design with condition number 10.62. Applied to the
earlier incompletely converged state, nonlinear verification gives 1.401 kHz
RMS on all lines and 1.420 kHz RMS on an unseen fifth. Continuing the original
21-parameter Hamiltonian without the step prior reaches 0.468 kHz, so the
sextic tomography is retained as a residual diagnostic rather than as evidence
for missing operators.

\paragraph{Independent full-range BELGI-C$_s$ fit of 2-methylfuran.}
We refit the 17,894 components in Table S3 of
Bruckhuisen \textit{et al.}\cite{Bruckhuisen2022} through $J=70$.
The list has 14,152 observations in $v_t=0$ and 3742 in $v_t=1$.
We assign each component the same 0.100~MHz uncertainty in both
programs. The published supplement gives frequencies and assignments
without individual fit weights. The fits vary the same 21 RAM
parameters with $F=5.64$~cm$^{-1}$ fixed. They start from the common
coefficients obtained by matching the published calculated frequencies
and refine against the observed frequencies, with all lines retained.
The 10,644 spectroscopic states are assigned before fitting. We resolve
near-degenerate states using all transitions connected to the state and
use the same eigenvalue ranks within each $J$ and symmetry block for
both refinements.

Both programs use 21 primitive Fourier functions and retain nine
torsional functions per $K$ and symmetry. The $p_\alpha^4$ term enters
the second diagonalization in both. The BELGI-C$_s$ build supports
$J\le70$ and evaluates the sextic powers in floating point. In the
public source, the signed 32-bit integer expression $K^6$ overflows
from $|K|=36$. The reference uses the divide-and-conquer solver from the
\href{https://netlib.org/lapack/}{Linear Algebra Package (LAPACK)}
diagonalizer for the second-stage matrix and the native BELGI
least-squares routines. \LOCK{} uses the compiled matrix and derivative
routines and computes the required portion of the eigenspectrum.
Both runs use two least-squares updates and a final frequency
calculation. The residuals and elapsed times are given in
Table~\ref{tab:matched-2mf-belgi-full}. Timings include startup and
writing results and exclude the common assignment preparation.

\begin{table*}[t]
\caption{Full-range 2-methylfuran comparison on 17,894 components through
$J=70$. Timings are for two alternating pairs on one Apple M3 Ultra thread.}
\label{tab:matched-2mf-belgi-full}
\centering
\begin{tabular}{@{}lrr@{}}
\toprule
Quantity & \LOCK{} & BELGI-C$_s$ \\
\midrule
Observed-line RMS (kHz) & 108.824 & 108.824 \\
Observed-line RMS, $v_t=0$ (kHz) & 107.325 & 107.323 \\
Observed-line RMS, $v_t=1$ (kHz) & 114.314 & 114.317 \\
Median elapsed time (s) & 33.57 & 56.81 \\
Elapsed-time range (s) & 33.51--33.64 & 56.75--56.86 \\
\bottomrule
\end{tabular}
\end{table*}

A third pair reproduced the residuals.
The starting frequencies at common
coefficients differ by 0.025~Hz RMS and by at most 0.173~Hz.
After the independent refinements, the RMS difference of the
archived component frequencies is 0.124~kHz and the maximum
is 0.602~kHz. The individual levels in the archived BELGI
fit output are rounded to $10^{-8}$~cm$^{-1}$, or about 0.30~kHz.
The input, assignment, portable reference build and timing logs are
included in the reproducibility archive.

\paragraph{Low-$J$ control.}
The direct comparison uses every component in Table S3 of
Bruckhuisen \textit{et al.}\cite{Bruckhuisen2022} through $J=20$ (1129 in $v_t=0$ and 208
in $v_t=1$). The published line list gives frequencies and assignments.
We apply a uniform 0.100~MHz uncertainty since individual input weights
are unavailable. Both fits use the same Table S1 operators and starting
values, with $\delta_J=2.38514\times10^{-9}$~cm$^{-1}$. This inferred
correction of a factor of ten agrees with the magnitude in the main
article and substantially improves the reproduction of the tabulated
frequencies.
All 21 coefficients vary freely, with $F=5.64$~cm$^{-1}$ fixed.
Both codes use 21 primitive Fourier functions and nine retained torsional
functions for each $K$ and symmetry. The $p_\alpha^4$ term enters the
first diagonalization in \LOCK{} and the second in BELGI-C$_s$.
Signed E-state labels are assigned before fitting by matching the
published term values within each $J$, $v_t$, and $|K|$.
Table~\ref{tab:matched-2mf-belgi-si} gives the residuals and elapsed times.

\begin{table*}[t]
\caption{Matched 2-methylfuran comparison on 1337 components through $J=20$.
Times are for independent least-squares refinements on one thread.}
\label{tab:matched-2mf-belgi-si}
\centering
\begin{tabular}{@{}lrr@{}}
\toprule
Quantity & \LOCK{} & BELGI-C$_s$ \\
\midrule
Observed-line RMS at starting coefficients (kHz) & 135.538 & 135.539 \\
Observed-line RMS after fitting (kHz) & 41.980 & 41.981 \\
Median elapsed time (s) & 9.16 & 9.84 \\
Elapsed-time range (s) & 9.16--9.30 & 9.70--9.99 \\
\bottomrule
\end{tabular}
\end{table*}

The three runs alternate program order on an Apple M3 Ultra.
Times include startup and writing results.
The public BELGI-C$_s$ source was compiled with GNU Fortran 15.2 and
\texttt{-O3}, using LAPACK in place of the two International Mathematical and
Statistical Libraries (IMSL) routines of the distributed program.
Both programs use the same double-precision conversion from
wavenumbers to megahertz. Both fits reached an RMS below 42.1~kHz,
after five refinement steps in \LOCK{} and four iterations in BELGI-C$_s$.
The fitted frequencies differ by 0.140~kHz RMS and at most 0.593~kHz.
This subset uses the Table S1 start and a different diagonalizer
in the reference. The full-range comparison uses the common
contraction and starting coefficients described above.

\subsection{Semirigid aromatic fields: geometry sensitivity}
\label{si:aromatic-qm}
Indene gives the semirigid molecular-input comparison in the main text;
1H-phenalene supplies a second geometry control. Both use a Watson
Hamiltonian with imported molecular constants and established
asymmetric-top conventions. The archived scripts use the native rotor routines.

The aromatic comparisons use the already calculated frequency lists and
molecular constants archived under
\path{numerical_evidence/aromatic_qm_20261126/}. The source list and checksums
identify the molecular inputs, frequency lists and scripts.
Table~\ref{tab:aromatic-controls-si} reports RMS, maximum absolute and
mean absolute errors (MAEs).

\subsubsection{1H-Phenalene: geometry, fields and observations}
The starting DPCS3 coordinates are those in Section 2.3 of the published
supplementary material of Lazzari et al.\cite{Lazzari2026Phenalene}
The BDPCS3 model uses linear covalent-bond corrections and weighted
internal-coordinate reconstruction from the published composite
workflow.\cite{Mendolicchio2025FastDvib}
The correction was applied with the
\href{https://www.skies-village.it/webtools/bdpcs3_unified/}{BDPCS3 web tool}.
The improvement comes from the BDPCS3 geometry correction, supplied by
the external structural workflow, rather than from the spectroscopic
diagonalization. No fit to these observed frequencies was performed in the
archived comparison. The present archive does not document the complete
training membership of the correction model. Independence of indene or
related polycyclic molecules from that training is therefore not established
here, and this comparison is not a blind test of structural transferability. The calculated equilibrium
constants $(A_e,B_e,C_e)$ in MHz are
$(1112.1891824,1070.6479747,547.3174381)$ before bond correction and
$(1115.5966773,1074.1148815,549.0395423)$ after it.
Both use the B3LYP/6-31G(d) vibrational corrections
$(-7.228,-6.755,-3.289)$~MHz. The calculated quartics are
$(18.85597,-28.63404,11.59673,0.15806,22.69146)$~Hz in the order
$(\Delta_J,\Delta_{JK},\Delta_K,\delta_J,\delta_K)$, Watson $A$
reduction, representation III$^l$. The archived Gaussian excerpt supplies
the source corrections and distortion constants.

The observations are the deposited astronomical fit entries of
Cabezas et al.\cite{Cabezas2025Phenalene}, available at
\url{https://doi.org/10.5281/zenodo.16911003}. There are 71 features,
267 assigned components and 70 distinct reported frequencies. Unresolved
components retain the grouping and weights of that list. The comparison
uses upper-state $J=15$--34; its errors apply to the 71 grouped features,
not to 267 independent observations. Published assignments enter the
comparison, but the observed frequencies do not enter the QM constants.
The B3LYP ground-state constants are
$(1098.697,1058.211,541.026)$~MHz.

\subsubsection{Indene: geometry and centrifugal controls}
For indene, L1 is the DPCS3 optimization with D4 dispersion. BL1 is
the BDPCS3 geometry with the core--valence and valence bond corrections.
The common L0 B3LYP/6-31G(d) calculation supplies vibrational corrections
$(-27.899,-9.515,-7.009)$~MHz and all five quartics. The equilibrium and
ground-state constants are listed in the rotational-constants table.
Both quartic sets use Watson's $A$ reduction in representation $I^r$.
The CeDiTT formulation describes how quartic and sextic tensors can be
transported when the conventions differ.\cite{BaroneCeDiTT2026}
The 39 isolated lines of Cernicharo et al.\cite{Cernicharo2021Indene}
have upper-state $J=11$--20. The parent laboratory constants from
Burkhardt et al.\cite{Burkhardt2021Indene} are
$(3775.037690,1580.864105,1122.248364)$~MHz.
The separate distortion control uses the parent laboratory quartics listed
by Heras et al.\cite{Heras2026Indene}
The BDPCS3 field comparison uses calculated quartics unless a measured
substitution is explicitly indicated.

Table~\ref{tab:aromatic-controls-si} separates these cases. For indene,
substituting laboratory quartics at fixed BDPCS3 geometry changes the
signed mean residual from $-0.847$ to $+0.342$~MHz, although the MAEs
are similar. Calculated quartics at fixed measured rotational constants
give a 1.20~MHz MAE. This identifies the cancellation concealed by an
aggregate error alone. The tabulated laboratory substitutions are
sensitivity controls; they do not belong to the fully calculated prediction.

\begin{table}[htbp]
\centering\small
\caption{Aromatic frequency errors in MHz. Ground-state constants and
quartics are varied separately. Calculated quartics define the imported-field comparison;
measured substitutions are sensitivity controls.}
\label{tab:aromatic-controls-si}
\begin{tabular}{llrrr}
\toprule
Molecule & Constants / quartics & MAE & RMS & Maximum $|r|$\\
\midrule
1H-Phenalene & DPCS3 / calculated & 116.543 & 116.769 & 131.756\\
 & BDPCS3 / calculated & 5.560 & 5.636 & 7.178\\
 & BDPCS3 / measured & 5.524 & 5.598 & 7.163\\
 & measured / calculated & 0.038 & 0.043 & 0.075\\
Indene & DPCS3 / calculated & 114.628 & 115.014 & 133.373\\
 & BDPCS3 / calculated & 1.112 & 1.661 & 4.449\\
 & BDPCS3 / measured & 1.081 & 1.221 & 2.222\\
 & measured / calculated & 1.195 & 1.269 & 2.388\\
 & measured / measured & 0.016 & 0.023 & 0.071\\
\bottomrule
\end{tabular}
\end{table}

For BDPCS3, the RMS and maximum absolute errors are 5.636 and
7.178~MHz for phenalene, and 1.661 and 4.449~MHz for indene.
The phenalene statistics weight 71 grouped features (70 distinct frequency
values), not 267 independent measured frequencies. No molecular spectral
fit was made for these imported-field comparisons. Their retrospective
assignments, external structural correction and semirigid Hamiltonian
define their role as molecular-input sensitivity controls. Parent-anchored
isotope predictions and semiexperimental geometry fits do not enter these
reported errors.

\begin{figure}[htbp]
\centering
\includegraphics[width=.83\textwidth]{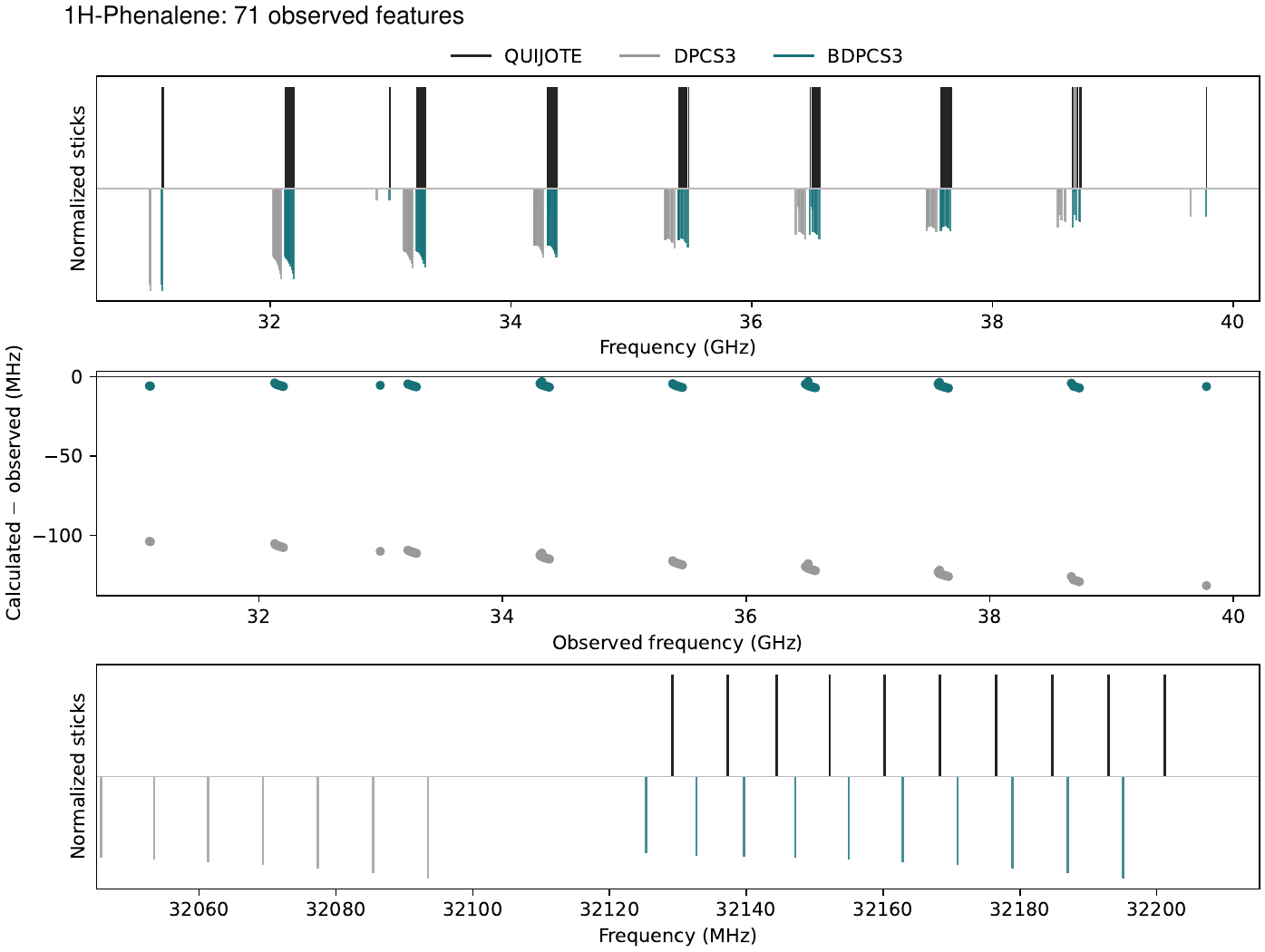}
\caption{Imported phenalene fields with DPCS3 and BDPCS3 geometries.
Observed centers have unit height; calculated intensities are normalized
separately. The structural correction changes the predicted pattern;
the figure does not assess internal-basis contraction.}
\label{fig:aromatic-import-si}
\end{figure}

Figure~\ref{fig:aromatic-import-si} illustrates the archived phenalene
comparison at fixed vibrational and centrifugal corrections.

\subsection{Acetone: reference fit and numerical error controls}

\subsubsection{Independent numerical error budgets}
A per-observation frequency budget is shared conservatively among grid,
LAM contraction, and response refinements. Absolute frequency changes are
summed; cancellation cannot manufacture convergence. Refinement preserves
the exact torsional translation orders and grid parity. The next LAM request
must exceed the actual symmetry-completed dimension; repeated requests for
the same span are not independent checks. Exhausted budgets remain failed
qualifications. These tests measure a represented Hamiltonian, not its
physical completeness.

An archived moving-span trial has a 90.23 MHz frequency discontinuity under
a feasible displacement scaled by $10^{-8}$, with a minimum principal span
overlap of $3.7\times10^{-7}$. The new fixed Galerkin option holds the trial
space constant during inner optimization and projects the complete current
LAM Hamiltonian, including off-diagonal terms. The basis response is then
exactly zero for that fixed span. Accepted points alone update the state
tracking reference. Coordinate-dependent coefficient fields remain supported;
constant kinetic and rho fields additionally admit an exact polynomial
response using shared projected momentum matrices. Independent displaced
spectra test nonunit scales, mixed kinetic coefficients, rho directions,
and Fourier corrections in one and two coordinates.

For the corrected seven-parameter QM case, the final 54 by 54 grid uses a
Fourier cutoff of 24 in each coordinate and 600 LAM functions. Rebuilding
the span at the fitted point changes the 44 transition frequencies by at most
0.154 Hz. Expanding to 753 and then 901 symmetry-completed functions changes
them by 8.479 and 0.282 Hz, respectively. Increasing the grid to 66 by 66
changes them by 0.0624 Hz; increasing the cutoff to 27 changes them by
0.0708 Hz. The conservative sum is below 10 Hz, compared with a 200 Hz
budget equal to 1\% of the smallest experimental uncertainty. The fixed-space
stationarity norm is $3.46\times10^{-5}$, and no bound is active. Numerical
qualification therefore succeeds without identifying the physical model
with the precision-fit Hamiltonian.

\subsubsection{Primary-source acetone reconstruction}
The official \texttt{ac10x-r3} example is explicitly the lowest excited
torsional state. Its physical sigma labels are $00$, $01$, $11$, and $12$;
for two threefold translations these correspond to the product sectors
$(0,0)$, $(0,1)$, $(1,1)$, and $(1,-1)$. The source IDIAG integer determines
a $K_a$ family and the energy order of its asymmetry pair, including
inverted doublets. No observed frequency enters this label construction.

The explicit-surface model uses the complete effective potential in Eq.~5
of Dalbouha, Al-Mogren, and Senent.\cite{Dalbouha2021}
For the parent isotopologue, their CCSD(T)-F12/aug-cc-pVTZ-F12 effective
one-methyl barrier is 245.7~cm$^{-1}$. LOCK imports the complete
coupled surface in $\mathrm{cm}^{-1}$:
\begin{align}
V={}&329.201-204.048(c_1+c_2)+76.937c_1c_2\nonumber\\
 &-2.443(d_1+d_2)+4.273(c_1d_2+d_1c_2)\nonumber\\
 &-1.704d_1d_2-87.997s_1s_2,
\end{align}
where $c_i=\cos3q_i$, $d_i=\cos6q_i$, and $s_i=\sin3q_i$.
The mean kinetic matrix is
$\left(\begin{smallmatrix}5.6696&-0.1984\\-0.1984&5.6696\end{smallmatrix}\right)
\mathrm{cm}^{-1}$ from Table~3. These are mean coefficients, not a complete
coordinate-dependent metric. The rho axes follow top exchange by $C_2$
about $b$: $\rho_2=(-\rho_{1a},+\rho_{1b},0)$. Their initial magnitude and
angle are transferred kinematic parameters, not new ab initio data.

Seven physical parameters retain the original QM predicates and the
previously declared 100 MHz model-discrepancy scale. The original 35/9
partition is preserved and described as retrospective validation. Training
and validation RMS values are 4.63862 and 4.42313 MHz. The rotational
constants change as follows; their interpretation remains that of this
explicit-LAM Hamiltonian, not a separate ground-state effective fit.
\begin{center}
\begin{tabular}{lrr}
\toprule
Constant & Initial QM seed (MHz) & Refined (MHz)\\
\midrule
$A$ & 10156.81 & 10179.56559\\
$B$ & 8570.45 & 8504.42948\\
$C$ & 4930.49 & 4907.90289\\
\bottomrule
\end{tabular}
\end{center}
The potential, mean kinetic, and rho scale factors are 1.016632, 0.994268,
and 1.014686. An additional cosine--cosine coefficient is
$-11838.95$ MHz. An extended constant-metric trial with five residual
quartics and independent sine, kinetic-cross, and rho-orientation directions
also fails laboratory adequacy and reaches its potential-correction bounds;
it is not promoted to the precision model. Total ground-state QM quartics
must not be added as residual quartics on top of an explicit LAM calculation,
as that would double count the torsional contribution.

The complete precision benchmark instead uses LOCK's existing general native
ERHAM effective expansion. All 876 distributed transitions are replayed with
the printed reference parameters; all 754 unblended calculated frequencies
agree within $4.995\times10^{-5}$ MHz, consistent with the four-decimal-place
reference output. Fitting from the distributed initial constants uses 671
positive-weight components and 621 independent blend features through
$J=38$, with 38 linear coefficients and two linked motion parameters.
No external executable is used for this native fit.
\begin{center}
\begin{tabular}{lrr}
\toprule
Quantity & ERHAM reference & LOCK native fit\\
\midrule
Residual standard deviation & 2.4172771 & 2.41727712\\
Independent features & 621 & 621\\
Adjustable parameters & 40 & 40\\
\bottomrule
\end{tabular}
\end{center}
The standard deviation is $\sqrt{\chi^2/(621-40)}$, whereas the normalized
RMS $\sqrt{\chi^2/621}$ is 2.33813029; these statistics are not interchangeable.
The unweighted feature RMS is 0.218665 MHz. The full reference fit has no
held-out subset. The offline source-derived fixture preserves the initial
and final reference constants, assignments, weights, blend coefficients,
printed frequencies, source URLs, and original file SHA-256 identities.
The complete native benchmark and the approximate QM model have distinct
Hamiltonian and data contracts; neither is used to disguise the other's
accuracy boundary.

\subsection{Methyl--skeletal model and retrospective profile comparison}

\label{sec:methyl-two-coordinate}

The source revision and the numerical records used here are copied to
\path{numerical_evidence/methyl_skeletal_2d_20261126/}. The molecular
reference is the trans-methoxyacetaldehyde extension of the WMS-Rot
study. It uses a DSD-PBEP86-D3(BJ)/3F12$^{-}$ methyl centerline and
B3LYP-D3(BJ)/6-31G(d) transverse increments. The second coordinate $x$
displaces the C1--O2--C3--C4 skeletal dihedral from its relaxed value
at each methyl phase. An angular displacement is $0.32x$ in radians
when $x$ is in $\sqrt{\mathrm{u}}\,\text{\AA}$. At $x=0$ the model
recovers the relaxed scan.

Constrained curvatures at methyl phases $0^\circ$, $24^\circ$,
$36^\circ$ and $60^\circ$ and opposite off-path displacements define
a local quartic transverse field. Periodic interpolation respects
methyl permutation and reflection symmetry. Confining quadratic tails
continue the transverse correction beyond the sampled region.
The 25-mode spectator zero-point correction excludes translations,
overall rotations and both retained coordinates. Its coordinate
dependence and the geometric scalar are retained separately from
the electronic potential.

\subsubsection{Fixed-surface control and barrier shape}
Adiabatic elimination of the skeletal motion at fixed methyl phase
and the coupled 2D solve use the same original DSD centerline and
the same methyl-dependent spectator correction. Their ground A/E
gaps are 4.42 and 7.05~MHz, and the three resolved line-separation
RMS values are 216.2 and 53.6~kHz. Adding the two-coordinate
spectator correction and geometric term gives 43.0~kHz.
For the molecular comparison in the main text, we select the
centerline profile by agreement with electronic energies. Each
candidate uses the form $\sum_{k=1}^3 c_k[1-\cos(3kq)]$ and the
same electronic endpoint difference. The DSD and barrier-scaled
B3LYP candidates are built from phases $0^\circ$, $24^\circ$,
$36^\circ$ and $60^\circ$. We exclude both members of the
$12^\circ$/$108^\circ$ and $48^\circ$/$72^\circ$ reflection
pairs from construction. Relative to the four excluded DSD
energies, the RMS errors are 0.059 and 2.83~cm$^{-1}$, respectively.
The original DSD profile from the full scan supplies the molecular
prediction. With the complete spectator and geometric corrections,
the three calculated separations are 431.56, 436.12 and
449.63~kHz in ascending order of transition frequency, compared
with 472, 467 and 504~kHz. The RMS is 42.99~kHz.

In a separate retrospective sensitivity comparison, the hybrid
retains the DSD barrier height, 870.01~cm$^{-1}$,
and uses the normalized six-point B3LYP centerline shape. It gives
a gap of 7.7092~MHz and an RMS of about 14.8~kHz. Its three
resolved separations are 0.4810, 0.4657 and 0.4606~MHz, compared
with 0.5040, 0.4670 and 0.4720~MHz observed, respectively.
No tunneling splitting is fitted within these calculations. The profile
alternatives were nevertheless assessed against these same three doublets;
this is a retrospective model comparison, not an independent validation.

\subsubsection{Experimental coverage of the methyl doublets}

The jet-cooled spectrum reports three complete ground-state A/E
pairs. The A components at 13451.894 and 13453.259~MHz are
measured, and their E components overlap each other. These two
lines therefore supply no additional measured A/E separations.
\cite{Kolesnikova2018Methoxy}
The associated Strasbourg astronomical data centre line list
contains 1353 rotational entries, with 632 for the ground state
(including nine older Stark measurements) and 721 for five excited
vibrational states. We grouped entries by vibrational state and
by the six upper and lower rotational quantum numbers. Every
assignment has one listed frequency and the list has no A/E label.
The later astronomical detection also reports features with
unresolved A/E structure.\cite{SanzNovo2026Methoxy}
The three separations used here are the complete resolved sample
in these sources. For the skeletal excitation, a separate comparison
uses the changes in $A$, $B$ and $C$ relative to the vibrational ground
state. The coupled model gives $(-360.3,-1.34,+2.44)$~MHz from the
$J=1$ levels of the A sector. The measured $v_{26}=1$ shifts are
$(-411.2,-0.83,+3.76)$~MHz.\cite{Kolesnikova2018Methoxy}
The model gives the observed signs and the dominant change in $A$,
whose magnitude it underestimates by 50.9~MHz.

\subsubsection{Fourier--sine reference and product pruning}
The molecular reference uses 120 quadrature points over one methyl
period and 56 Gauss--Legendre points on
$[-2.5,2.5]\,\sqrt{\mathrm{u}}\,\text{\AA}$.
There are 39 Fourier functions per methyl sector and 25 Dirichlet
sine functions, hence 975 products per sector. The lowest
192 coupled internal eigenstates enter the rotational calculation
through $J=4$. Reducing that contraction to 144 changes the three
resolved separations by less than 0.5~kHz.

The cut states at $x=0$ and $q=0$ use the restricted covariant
inertia. Sorting their summed excitation energies selects the product
space, onto which the full 2D Hamiltonian is projected.
Table~\ref{tab:methyl-cut-products} gives changes against the complete
975-product reference with the same 192-state rotational contraction.

\begin{table}[htbp]
\centering
\caption{Fourier--sine cut-product checks on the original quadrature.
Absolute changes are in kHz.}
\label{tab:methyl-cut-products}
\begin{tabular}{rrrr}
\toprule
Products/sector & Maximum resolved A/E change & $J=0$ gap change & E--E change\\
\midrule
192 & 0.043 & 27.816 & 0.121\\
384 & 0.006 & 0.004 & 0.001\\
512 & 0.002 & 0.220 & 0.002\\
\bottomrule
\end{tabular}
\end{table}

Differences of independently converging A and E energies can be
nonmonotonic with product count. This motivates checking the
ground-state gap as well as the rotational line separations.
The archived timing comparison on four BLAS threads gives about
0.66 to 0.24~s for the torsional part upon reducing 975 to 384
products; total times are about 4.9 and 4.4~s because the rotational
diagonalizations dominate. Direct Hermitian assembly in rotational
$K$ blocks and reuse of a time-reversed E sector reduce that
rotational cost. They are checked independently at fixed contraction.

\subsubsection{Fourier--sine contraction at fixed molecular field}
\label{sec:methyl-sine-same-field}
The archived six-point hybrid model is evaluated using its original
analytic potential construction and its saved
\path{skeletal_metric_120_56_2.5.npz} metric. No electronic energies,
gradients or Hessians are recalculated. Repeating the 120-node methyl
period three times gives a complete $360^\circ$ grid with 360 nodes.
The skeletal nodes and weights are the same 56-point Gauss--Legendre
rule on $[-2.5,2.5]\,\sqrt{\mathrm{u}}\,\text{\AA}$.
There is no interpolation of the kinetic fields in this replay.

The complete Fourier range $m=-58,\ldots,58$ contains the reference
sets $m=3k+\sigma$ with $k=-19,\ldots,19$ and
$\sigma=0,+1,-1$. Combined with 25 sine functions, this gives
975 products in each of the three sectors. LOCK uses its general
Fourier--sine surface constructor, weak-form internal solve and
rotational contraction. From a globally energy-ordered internal
eigensystem we retain the lowest 192 states in each sector, matching
the molecular reference exactly. The A, E$_+$ and E$_-$ rotational
blocks are diagonalized independently through $J=4$ with the
same body-fixed angular-momentum convention.

Table~\ref{tab:methyl-sine-same-field} compares the three resolved
doublets at fixed Hamiltonian and contraction. The reference RMS is
14.8275636~kHz and the LOCK RMS is 14.8275922~kHz, both against the
same measured separations. The numerical agreement tests the
implementation of this molecular model.

\input{numerical_evidence/lock_final_controls_20261126/sector_assembly/doublets.tex}

The $J=0$ gap is 7.709197415~MHz in the reference and
7.709197571~MHz in LOCK, a difference of 0.156~Hz.
The signed frequency separation between the two blended E components
is 231.003110~kHz in the reference and 231.003172~kHz in LOCK,
a difference of 0.061~Hz. The minimum rigid-parent overlap for the
reported transitions is 0.99924. All comparisons pass the declared
1~Hz numerical criterion. The weak form is built separately in the three
975-product symmetry sectors, instead of assembling the full
2925-product Hamiltonian. Table~\ref{tab:sector-assembly-cost} compares the
two assemblies in one paired execution on Linux/AMD EPYC 7543 with
16 requested BLAS threads. The physical fields, quadrature, retained
states and rotational calculation are identical.

\input{numerical_evidence/lock_final_controls_20261126/sector_assembly/timing.tex}

The measured peak resident memory for the complete replay falls by 62.1\%,
from 6.58 to 2.50~GiB. The internal solve is 1.22 times faster. Relative to
the full-product assembly, line frequencies change by at most 0.027~Hz
and the A/E origin gap by 0.048~Hz. The paired reports and measured
memory records are retained under
\path{numerical_evidence/lock_final_controls_20261126/sector_assembly/}.

The sampled source fields, the LOCK surface, the report, the replay
script and source identities are archived in
\path{numerical_evidence/methyl_fourier_sine_same_field_20261126/}.
The large eigenvector checkpoint is retained on the compute host
for reuse. The Fourier--DVR protocol below is a separate finite-grid
pruning control.

\subsubsection{Reduced kinetic quadrature at fixed Fourier--sine basis}

For the same hybrid profile and physical parameters, the integrated
Fourier--sine calculation assembles the electronic potential and spectator
zero-point energy directly from the archived Galerkin moments. The kinetic
fields and geometric scalar $U_w$ are projected separately from their
Fourier expansions, using 46 uniform nodes per methyl period and 38
Gauss--Legendre skeletal nodes on the interval specified above. The basis
retains 39 Fourier and 25 analytically normalized sine functions per
sector. The lowest 192 coupled states in each sector enter the rotational
calculation through $J=4$, with independent diagonalizations of both E
sectors. The kinetic quadrature has 1748 points per period; the
$120\times56$ reference quadrature has 6720.

The largest element of the 38-node sine Gram matrix minus the identity
is 0.423. Analytic normalization keeps the trial functions fixed across
quadratures. At fixed parameters, Table~\ref{tab:methyl-galerkin-46x38}
shows deviations of up to 0.144~Hz from the companion rotational-tunneling
reference. The maximum deviations over the same four observables are
0.537~Hz against the full $120\times56$ Fourier replay and 0.113~Hz against
an independent implementation on the reduced grid. These differences
measure numerical sensitivity at fixed molecular field. The archived
comparison is \path{numerical_evidence/methyl_skeletal_2d_20261126/methoxy_galerkin_46x38.json},
from the nano-MATRIX source commit \texttt{d4b11c080cad}.

\begin{table}[htbp]
\centering\small
\caption{Fourier--sine results on the $46\times38$ kinetic quadrature.
Signed shifts are relative to the companion two-coordinate reference.}
\label{tab:methyl-galerkin-46x38}
\begin{tabular}{@{}lrlr@{}}
\toprule
Observable & Value & Unit & Signed shift (Hz)\\
\midrule
$J=0$ A/E gap & 7.709197270683944 & MHz & -0.14435499906539917 \\
$3_{13}\leftarrow4_{04}$ & 460.631282068789 & kHz & +0.017695128917694092 \\
$2_{12}\leftarrow3_{03}$ & 465.7139992341399 & kHz & -0.04377216100692749 \\
$1_{11}\leftarrow2_{02}$ & 481.00720159709454 & kHz & -0.014901161193847656 \\
\bottomrule
\end{tabular}
\end{table}

\subsubsection{Sectorwise rotational operators and transition intensities}
The rotational contraction uses the same exact translation sectors as the
internal weak Hamiltonian. Linear and quadratic rotational terms, scalar
quartic and sextic corrections, momentum-squared rotational metrics,
cubic rotational couplings and momentum anticommutators retain their
original weak-form product ordering. Each block uses the resident grid
projector. Dipole components multiply the quadrature wavefunctions
pointwise, avoiding a square grid-diagonal matrix. Invariant components
are contracted within sectors; a noninvariant operator retains the
complete projection. Constant components reuse the numerical overlap.

The molecular control resumes the saved 576-state methyl--skeletal basis
and solves rotation through $J=4$. The permanent dipole is read from the
archived Gaussian file \path{axis012.fchk} and aligned to the fixed frame
of the molecular field. Its body-fixed components are
$(-1.11096722,0.23168830,0.03552945)$ atomic units. The same vector is held
constant in both calculations. This tests contraction and spectral
assembly using the available electronic data. The temperature is 20~K.

Table~\ref{tab:sector-operator-intensity} compares the contractions.
Rotational coefficient matrices, eigenvalues and all 1,431 line frequencies
are identical in this execution. The maximum dipole-matrix difference is
$1.56\times10^{-15}$ atomic units. Line strengths, expressed in squared
dipole atomic units $(ea_0)^2$, differ by at most $1.43\times10^{-14}$;
the largest difference in the native thermal intensity is
$6.04\times10^{-14}$. The relative change in total thermal intensity is
$1.2\times10^{-15}$.

\input{numerical_evidence/lock_operator_intensity_20261126/table.tex}

A separate projector comparison matches complete quasi-degenerate
subspaces with a 10~Hz gap tolerance. Actual eigenvectors and eigenvalues
are retained throughout. The minimum principal overlap is
0.9999999999999986. Summed strengths for 946 resolved subspace pairs agree
within $9.77\times10^{-15}$ squared dipole atomic units. Complete self-block
norms, including zero-frequency diagonal elements, agree within
$2.85\times10^{-14}$. The approximately 1~Hz line inside the closest
subspace has a thermal intensity of $2.10\times10^{-20}$ in both spectra.
Direct comparison of individual lines above $10^{-12}$ of peak strength
gives relative differences below $1.60\times10^{-11}$.

The timings use 16 requested BLAS threads on the same Linux/AMD EPYC host.
Rotational contraction times are medians of three runs; dipole projection
times refer to the recorded spectral executions. The complete dipole
reference also uses pointwise multiplication, isolating the sector
contraction comparison. Eliminating the dense grid-diagonal temporary
is a separate memory benefit. The focused 69-test regression includes
explicit diagonal-dipole references, invariant and noninvariant fields,
and every typed weak rotational contribution. Source identities,
comparison records and the test report are retained under
\path{numerical_evidence/lock_operator_intensity_20261126/}; the two complete
transition lists are preserved with the executable software benchmark.

\subsubsection{Density-matrix renormalization-group solver comparison}
\noindent\textbf{Evidence status: numerical verification only.}
This test compares two solvers on the same Hamiltonian. The comparison below tests the solver on a
supplied Hamiltonian, separately from the physical adequacy of that model.

The density-matrix renormalization-group (DMRG) solver\cite{White1992DMRG} in
the common vibrational library is tested on the same methyl--skeletal field.
Each A/E sector has 39 Fourier and 25 sine functions. The exact-translation
check permits quadrature over one methyl period. Both solvers receive the
same 975-dimensional weak-form Hermitian matrix; the tensor calculation
converts this matrix to a matrix-product operator. This control concerns the
three sector ground states. The 192-state rotational contraction reported
above remains the direct calculation.

Independent energies and residuals are evaluated with the original matrix.
The tensor rank is increased through 4, 8, 16 and 25. The final energy
differences from direct diagonalization are $-0.265$, $-0.216$ and $+0.108$~Hz
for A, E$_+$ and E$_-$, respectively. The direct and DMRG A/E gaps are
7.709197139 and 7.709197188~MHz, differing by 0.049~Hz. Residual norms are
below $2.5\times10^{-11}$~cm$^{-1}$. Rank 16 already yields sub-Hz energies;
rank 25, the full two-site Schmidt rank, also satisfies the residual test.

On the same Linux/AMD EPYC host, with 16 requested BLAS threads, the three
ground-only direct solves take a total of 0.493~s (sum of sector medians
from three executions). The complete direct eigensystems take 3.089~s in
the original run. DMRG takes 12.125~s plus 0.631~s for tensor conversion
in one execution. The common Hamiltonian assembly is excluded. Direct
solution therefore remains the preferred choice for this two-coordinate
case. These measurements compare solvers after matrix assembly.
DMRG remains available as an optional internal solver for larger
coupled-coordinate spaces. A computational advantage is expected only
when the relevant states and Hamiltonian admit effective tensor
compression; it must be measured for the chosen molecular problem.
The present two-coordinate control establishes numerical agreement.

The complex Fourier representation also tests the physical bra/ket ordering
at the tensor-solver interface. The general solver preserves the original
Hamiltonian for residual checks and uses the corresponding physical-leg
ordering during local updates. Independent real and complex ground/excited
state tests pass. The source identity, rank history, timings and molecular
replay are retained under
\path{numerical_evidence/methyl_fourier_sine_same_field_20261126/dmrg/}.

\subsubsection{Origin of the residuals against experiment}
Table~\ref{tab:methyl-experimental-residuals} audits the three measured
doublets directly from Table~1 of Kolesn\'ikov\'a and co-workers
(DOI 10.1051/0004-6361/201833773). The comparison uses the observed
A and E frequencies, whose quoted uncertainties are each 0.010~MHz.
The third doublet contributes 80.15\% of the sum of squared residuals,
the first 19.60\% and the second 0.25\%.

\input{numerical_evidence/methyl_fourier_sine_same_field_20261126/residual_table.tex}

For a splitting $\Delta=\nu_A-\nu_E$, uncertainty propagation gives
\begin{equation}
 u_\Delta^2=u_A^2+u_E^2-2\,\operatorname{cov}(\nu_A,\nu_E).
\end{equation}
With independent component errors, $u_\Delta=14.142$~kHz.
The normalized residuals are $-0.804$, $-0.091$ and $-1.626$, and
their nominal squared sum is 3.30. The publication supplies individual
frequency uncertainties; the covariance needed for a correlated
splitting uncertainty is unspecified.

\paragraph{Rotational-field diagnostic.}
The same internal eigenstates give effective low-$J$ constants
$A=28667.922652$, $B=2297.788333$ and $C=2189.038331$~MHz in the A sector.
For diagnosis, constant diagonal corrections to $R$ target the
Table~1 experimental values
$A=28475.3075$, $B=2296.4338$ and $C=2187.5328$~MHz. The applied shifts are
$(-192.615152,-1.354533,-1.505531)$~MHz. The internal Hamiltonian,
kinetic metric, rotation--LAM coupling and internal eigenstates remain
fixed. The quadratic rotational contractions receive exactly the
corresponding constants times the identity in internal-state space.

Correcting only $A$ gives a 14.8291~kHz doublet RMS, correcting $B,C$
gives 14.8443~kHz and correcting all three gives 14.8458~kHz.
The largest splitting change in the last control is only 0.031~kHz.
Thus the substantial absolute rotational-constant discrepancy has
little influence on the A/E separations in this low-$J$ set.

\paragraph{Barrier-amplitude diagnostic.}
Two additional nuclear solves use the same fields and basis, changing
only the height of the normalized electronic centerline by
$-1$ and $+1$~cm$^{-1}$ about 870.006823~cm$^{-1}$.
The full 2D transverse correction, spectator zero-point energy,
geometric scalar and kinetic/rotational tensors are fixed.
The resulting central derivatives of the three separations are
$(-3.7021,-3.7707,-4.0050)$~kHz per cm$^{-1}$.
The second differences are $(0.03194,0.03304,0.03660)$~kHz.
These controls use the archived electronic field and introduce no
electronic calculations.

For the residual vector $\bm r$ in kHz and the sensitivity $\bm d$,
the linear diagnostic
\begin{equation}
 \delta V_{\rm eq}=-\frac{\bm d^{\mathsf T}\bm r}
                         {\bm d^{\mathsf T}\bm d}
\end{equation}
gives $-3.1623$~cm$^{-1}$. The remaining linear residuals are
$(0.338,10.638,-10.328)$~kHz, with an RMS of 8.562~kHz.
This direction accounts for 66.65\% of the original squared error.
The equivalent shift describes the local sensitivity. Predictions retain
the original 870.0068~cm$^{-1}$ electronic barrier.

\paragraph{Direct verification at the finite barrier shift.}
One further nuclear calculation lowers the electronic barrier by exactly
3.16~cm$^{-1}$, from 870.0068226 to 866.8468226~cm$^{-1}$,
keeping its normalized shape, the metric, rotation--LAM coupling,
spectator correction and geometric scalar fixed. The full general
Fourier--sine internal problem is solved again, followed by the same
192-state-per-sector rotational contraction through $J=4$.
This is a finite-shift variational calculation on the archived field.

Table~\ref{tab:methyl-barrier-direct} compares the resulting splittings
with the linear response evaluated at the same rounded shift.
The direct RMS is 8.560394~kHz and the linear RMS is
8.562470~kHz, a difference of 0.002076~kHz.
Individual separations have nonlinear changes of 0.160--0.185~kHz
relative to the linear estimate. The direct residuals are
0.490, 10.795 and $-10.152$~kHz, and the $J=0$ A/E gap is
7.906194840~MHz.

\input{numerical_evidence/methyl_fourier_sine_same_field_20261126/barrier_minus3p16/direct_table.tex}

The barrier shift was inferred from these same doublets in the
sensitivity analysis. This comparison verifies the finite nuclear
response for that residual-guided calibration. The unfitted, retrospectively selected hybrid field retains the
14.8276~kHz RMS. The script, numerical
output and execution record are saved in the
\path{barrier_minus3p16/} subdirectory of the same evidence folder.

\paragraph{Electronic-field accuracy and spectroscopic refinement.}
The verified barrier change is
$3.16$~cm$^{-1}=0.0378$~kJ~mol$^{-1}$, or 0.363\%
of the original barrier. Agreement of electronic calculations at this
energy scale requires a dedicated accuracy assessment even for
refined methods. For the present hybrid field, a shift this small
lies below a reliably assignable absolute barrier accuracy.
The reduction from 14.8276 to 8.5604~kHz illustrates how spectroscopic
adjustment can absorb a small residual error in the effective field.

The analogous rotational-constant comparison is quantitative.
A relative error of 0.1\% in constants of 2--30~GHz corresponds to
2--30~MHz, far above the 10~kHz uncertainties of the measured
components in this example. Such accuracy can be valuable for a
direct quantum-chemical prediction, while fitting resolves much
smaller frequency differences by adjusting the effective parameters.
Within an unconstrained least-squares refinement that includes the
initial parameter vector, the minimum residual sum of squares is
at most its value for the direct prediction. Smaller in-sample
residuals follow from that adjustment. Independent transitions
assess the predictive accuracy of the refined Hamiltonian.

The rounded published observed-minus-calculated columns also imply
$(471,476,496)$~kHz for the three splittings of the authors' effective
spectroscopic fit. These are a correlated representation of the same
observations. Relative to those fitted values, the present model is
low by $(10.369,10.286,14.993)$~kHz. The same barrier direction
accounts for 97.76\% of that squared difference, with a linear
remainder RMS of 1.809~kHz. This supports a common tunneling-amplitude
offset superimposed on the scatter of the measured frequencies.

Together, the same-field solver agreement and the rotational-field
control isolate the residual at the level of the effective tunneling
model and the experimental frequency comparison. A barrier-height
change provides one quantitative direction for that offset.
Electronic shape, transverse averaging and metric corrections can
also affect the tunneling amplitude. The three doublets constrain
their combined spectral effect. All reported unfitted hybrid-profile values retain the retrospectively
selected field and its 14.8276~kHz RMS.

\subsubsection{Fourier--DVR contraction on the sampled grid}
The native protocol samples the same hybrid physical fields on 45
methyl phases over a complete revolution and 25 interior confined
points, with 27 retained LAM states and $J=0$--4.
This Fourier--DVR finite problem has 375 primitive functions per
translation sector. The complete-basis gap is 7.776895~MHz, which
identifies it separately from the 7.7092~MHz molecular
Fourier--sine reference. Table~\ref{tab:methyl-keymaker}
reports changes induced by product selection on each platform.

\input{numerical_evidence/methyl_skeletal_2d_20261126/keymaker_summary.tex}

The accepted count is confirmed at larger product counts. The three
pruned signed A/E separations agree across platforms within 0.036~Hz.
Independent E-sector diagonalization and time-reversal reuse differ
in rotational energy by at most 0.13~Hz for the accepted model.
All comparisons retain the same fields and parameters.

\subsubsection{General weak-form interface}
LOCK also accepts the Fourier--sine quadrature representation through
\path{matrix_rovib.lam_fourier_sine.fourier_sine_lam_surface}.
Periodic axes use Fourier functions, confined axes use the existing
\path{matrix_dvr.sine_galerkin.sine_product_quadrature} owner.
The input supplies the analytic sampled potential, full kinetic
metric, rotational tensor, rotation--LAM couplings and any geometric
scalar. Basis counts and quadrature counts are independent.
The resulting weighted wavefunctions use the existing scalar-property
contraction, and the derivative values contract the linear and
quadratic rotational operators in weak form. The same energy-selected
cut products and rotational solver are reused. Implementation checks
against analytic rotor--box levels, variable-metric quadrature
refinement and saved-surface reload are archived with the supplied calculation.

\subsection{Two-torsion reference fits and state assignment}
\label{sec:si-wms-two-torsions}

These calculations use the molecular fields and the WMS-Rot solver
of the Lazzari--Barone reference study. The native LOCK Fourier--sine
comparison above uses methoxyacetaldehyde. The numerical records
for the two additional reference systems are in
\path{numerical_evidence/wms_rot_two_torsions_20261201/}.

\paragraph{Phenyl acetate.}
The two $J=0$ gaps from Ferres \textit{et al.} are 36.40881(32) and
33.533(75)~GHz for A and E, respectively.\cite{Ferres2022} The
reference profiles are reconstructed from the published Fourier
coefficients. The original MP2 scan nodes were unavailable.
At fixed kinetic prescription, the restricted additive model
uses two amplitudes and the coupled family adds a mixed-amplitude
direction. A minimum-change penalty selects a representative in the
coupled family. Broader compatibility fits reproduce both gaps at
the imposed profile barriers of 20.65, 26.71 and 68~cm$^{-1}$ under
both fixed and rigid metrics. The highest value requires an independent
$\cos(8\alpha)$ term. The lowest two values come from the published
scan and optimized saddle. The 68~cm$^{-1}$ value is an effective
spectroscopic estimate. In this comparison they are used as targets
for the same minimized-profile barrier. All six compatible predictions
change by less than 0.09~Hz in the final basis check. For the
four-amplitude family the gap Jacobian has rank two. These fits assess
compatibility with the two calibration targets.

\paragraph{1,3-Propanediol.}
The measured gaps of conformers I and II are 5.42284(38) and
39.22430(38)~MHz, respectively.\cite{Smirnov2013} The coupled fit gives
5.422842 and 39.224292~MHz. Under the same mean kinetic metric and partner
symmetry, the original two-direction additive fit gives 6.583860 and
60.398955~MHz. The order-four representative in the wider additive
family gives 5.422838 and 39.224243~MHz after the convergence check.
Its harmonic ground-state overlaps for I and II are 0.262 and 0.674
against the threshold of 0.60. Additional assignment-directed searches
find a candidate with overlaps near 0.596 and 0.593. The final basis
checks for the order-4, 5, 6 and 8 additive candidates give changes
below 0.001~kHz. The restricted two-direction gap mismatch therefore
depends on the potential parametrization.

An independent fixed-potential check increases the Fourier cutoff per
coordinate from 30 to 34, the kinetic Fourier cutoff from 10 to 12,
the kinetic quadrature from $192^2$ to $256^2$ points, and the assignment
grid from $256^2$ to $512^2$ points. The largest gap change at any
individual step is 0.53~Hz across the three compared surfaces. The final
ground-state overlaps for conformers I and II are 0.9694 and 0.9802 for
the correlated surface, 0.2620 and 0.6738 for the additive gap fit, and
0.5957 and 0.5928 for the closest additive assignment candidate. The
state assignment outcomes are unchanged at the 0.60 overlap threshold.
This check concerns the numerical solution of the tested two-coordinate
Hamiltonians.

\subsection{Quantum-mechanical 2D, 3D and 4D tunneling in 1,3-propanediol}
\label{sec:si-propanediol-qm}

\paragraph{Molecular fields.}
The two-dimensional (2D) reference is the relaxed, symmetry-constrained
MP2/jun-cc-pVTZ field in the two terminal OH torsions. The passive
zero-point energy (ZPE) uses 31 transverse modes. The nuclear
Hamiltonian is diagonalized in parity-adapted Fourier bases. Increasing
the Fourier cutoff from 22 to 28 changes the gaps of I and II by
0.0034 and 0.0290~Hz in magnitude. The reference uses the average of
the two rigid kinetic metrics evaluated in the conformer wells.
Using the metric of I, the averaged metric, or the metric of II
gives 7.238, 6.963, or 6.697~MHz for conformer I and 31.499,
30.438, or 29.407~MHz for conformer II. The 2D molecular prediction
remains sensitive to the kinetic approximation after convergence of
the Fourier basis.

Local CCSD(T*)-F12c/cc-pVDZ-F12 electronic corrections of $-3.63$ and
$-82.35$~cm$^{-1}$ at the I--II saddle and the constrained direct crest,
respectively, give 7.031 and 30.483~MHz for I and II with the MP2 ZPE.
The 2D entries in the main comparison use the uncorrected MP2
electronic energies, as do the 3D and 4D entries. The separate
correlated 2D potential from the spectroscopic comparison is refined
against the two measured gaps, whereas the relaxed 2D molecular
reference uses only calculated input.

The four-dimensional field makes the symmetric and antisymmetric
skeletal dihedrals explicit and uses 29 passive modes. The Fourier
surface is fitted to the molecular energies and their available
first and second derivatives. The accompanying \path{PES.tar.gz}
provides the fitted coefficients and periodic continuation, the
molecular geometries and a point evaluator. The geometry-dependent
kinetic tensor and passive zero-point correction are included in
the nuclear Hamiltonian. This construction uses the electronic
data, and the later spectral refinement uses the microwave lines. The 3D
calculation projects this field and its full internal kinetic operator
onto the local ground function of the symmetric skeletal coordinate.
Both calculations include the coordinate-dependent metric and its
volume measure. The passive ZPE is added once. The periodic continuation
of the Fourier field lifts extrapolated wells outside the calibrated
skeletal region. It preserves the sampled MP2 energies, gradients and
Hessians. Starting from the previously identified artificial wells
verifies their removal below the crossed barrier for the electronic
field and for adiabatic fields with passive interpolation widths of
$15^\circ$, $25^\circ$ and $40^\circ$. The root-mean-square electronic
error on 14 independent intrinsic reaction coordinate (IRC) points is
3.34~cm$^{-1}$. The largest IRC error is 4.82~cm$^{-1}$. The independent
shoulder is overestimated by 26.30~cm$^{-1}$.

The MP2 Hessian between minimum II and the crossed saddle gives 29
positive passive frequencies, the smallest being 223.67~cm$^{-1}$.
The passive ZPE there is 25.20~cm$^{-1}$ above minimum II. Diminishing
the differencing step by a factor of two in the projection changes
the ZPE by $5.23\times10^{-7}$~cm$^{-1}$. Before incorporating this
point, the $15^\circ$, $25^\circ$ and $40^\circ$ interpolants err by
$+18.60$, $+9.68$ and $-3.67$~cm$^{-1}$ in ZPE, respectively. Their
relative metric eigenvalue intervals, evaluated against the computed
metric at the same geometry, are $[0.844,1.323]$, $[0.839,1.256]$ and
$[0.792,1.272]$. The production calculation uses the updated
$25^\circ$ interpolant.

\paragraph{Equilibrium structures and rotational constants.}
The PCS2 structures were optimized in nonredundant internal coordinates
using CCSD(T*)-F12c/cc-pVDZ-F12 with a core--valence correction from
the difference between all-electron and frozen-core MP2/cc-pwCVTZ.
The PCS2 electronic energy of II is 57.91~cm$^{-1}$ above I.
After least-squares Cartesian alignment to BDPCS3, the heavy-atom RMS
displacements are 0.0066 and 0.0065~\AA\ for I and II. The changes in
the two terminal OH and two skeletal dihedrals are
$(+0.039,+0.052,-0.428,-0.124)^\circ$ for I and
$(-0.166,-0.139,-0.105,+0.106)^\circ$ for II.

Table~\ref{tab:si-propanediol-equilibrium} gives the rotational constants
from both structures. For each geometry, the effective rotational
tensor in the common molecular frame is
\[
  \mathbf T_0 = \mathbf T_e-\boldsymbol\Delta_{\rm VPT2}^{\rm passive}
               +\delta\mathbf T_{\rm DVR}^{(4)},
\]
and its principal values give $(A_0,B_0,C_0)$.
The passive VPT2 correction uses the 29-mode projection of the
diagonal B3LYP/6-31+G(d) vibration--rotation constants, with the
curvature correction for the fixed torsions. It is rotated from the
local principal axes into the common frame. The DVR term includes
the inverse-inertia and quadratic rotation--torsion response of the
four explicit coordinates in the localized tunneling state, relative
to the equilibrium tensor of the same interpolated field. The same
DVR tensor is used for both geometries, retaining its off-diagonal
elements before diagonalization. The experimental
reference averages the constants of the two tunneling substates in each
conformer.\cite{Plusquellic2009}

\begin{table}[htbp]
\centering
\caption{Equilibrium and ground-state rotational constants of 1,3-propanediol
(MHz). The signed DVR and VPT2 increments add to the equilibrium value.
$X$ denotes $A$, $B$ or $C$.}
\label{tab:si-propanediol-equilibrium}
\begin{tabular}{lllrrrrr}
\hline
\hline
Conformer & Structure & $X$ & $X_e$ & $\delta X_{\rm DVR}^{(4)}$
 & $\delta X_{\rm VPT2}^{(29)}$ & $X_0$ & Measured $X_0$\\
\hline
I & BDPCS3 & $A$ & 7761.036 & $-10.227$ & $-43.719$ & 7707.091 & 7701.236\\
  &   & $B$ & 3930.625 & $+8.088$ & $-51.382$ & 3887.331 & 3891.296\\
  &   & $C$ & 2881.066 & $+14.317$ & $-33.112$ & 2862.270 & 2854.554\\
  & PCS2 & $A$ & 7755.918 & $-10.161$ & $-43.719$ & 7702.038 & 7701.236\\
  &   & $B$ & 3961.923 & $+8.144$ & $-51.382$ & 3918.686 & 3891.296\\
  &   & $C$ & 2898.091 & $+14.195$ & $-33.112$ & 2879.173 & 2854.554\\
\hline
II & BDPCS3 & $A$ & 7631.984 & $+22.958$ & $-43.367$ & 7611.575 & 7586.703\\
  &   & $B$ & 3925.596 & $-24.763$ & $-49.884$ & 3850.949 & 3881.708\\
  &   & $C$ & 2875.373 & $+1.782$ & $-32.468$ & 2844.687 & 2846.939\\
  & PCS2 & $A$ & 7626.482 & $+22.980$ & $-43.367$ & 7606.095 & 7586.703\\
  &   & $B$ & 3959.773 & $-24.760$ & $-49.884$ & 3885.129 & 3881.708\\
  &   & $C$ & 2893.567 & $+1.757$ & $-32.468$ & 2862.856 & 2846.939\\
\hline
\hline
\end{tabular}
\end{table}

The scalar DVR entries report the change in each principal value after
adding the DVR tensor to the VPT2-corrected equilibrium tensor.
The active and passive projectors have traces 4 and 29. Before adding
the fixed-torsion curvature term, their VPT2 contributions sum to the
33-mode result. The latter reproduces the printed equilibrium-minus-ground-state
constants within 0.001~MHz for all three axes and both conformers,
which verifies the sign of the VPT2 subtraction.

\paragraph{Numerical resolution.}
Table~\ref{tab:si-propanediol-grid} gives the grid and modal tests.
Here $n$ counts points along each OH torsion and $m,k$ count points
along the antisymmetric and symmetric skeletal coordinates. At the
finest shared grid each parity state has at least $99.49\%$ probability
in its assigned conformer basin. The gaps' summed eigenpair residual
norms are below 0.02~MHz. At fixed $(m,k)=(23,23)$, increasing $n$
from 49 to 57 changes the 3D gap for II by 9.33~MHz. Increasing
$(m,k)$ to $(25,25)$ at $n=57$ changes it by 0.19~MHz. The 65-
to 73-point test still changes it by 4.94~MHz. Between the two finest
shared grids, the gap for I changes by 0.111~MHz in 3D and 0.303~MHz
in 4D. On the same grids the 4D gap for II changes by 0.601~MHz.
On the 41-point
grid, increasing the 4D modal count from seven to nine changes both
gaps by less than 0.007~MHz. Increasing the stiffness of the skeletal
continuation by 25\% at $(33,15,15)$ with five functions changes the
4D gaps by 0.02 and 0.30~MHz.

\begin{table}[htbp]
\centering
\caption{Grid checks for the 3D and 4D tunneling gaps (MHz) on the same field.}
\label{tab:si-propanediol-grid}
\begin{tabular}{lrrrrr}
\toprule
$(n,m,k)$ & 4D functions & I (3D) & I (4D) & II (3D) & II (4D) \\
\midrule
$(25,11,11)$ & 5 & 2.064 & 2.997 & 73.606 & 38.576 \\
$(33,15,15)$ & 5 & 3.996 & 4.599 & 45.094 & 33.877 \\
$(33,15,15)$ & 7 & --- & 4.602 & --- & 33.802 \\
$(41,19,19)$ & 7 & 5.701 & 5.712 & 43.324 & 36.749 \\
$(41,19,19)$ & 9 & --- & 5.712 & --- & 36.743 \\
$(49,23,23)$ & 7 & 5.812 & 6.015 & 32.862 & 37.350 \\
$(57,23,23)$ & --- & 5.923 & --- & 42.197 & --- \\
$(57,25,25)$ & --- & 5.935 & --- & 42.002 & --- \\
$(65,23,23)$ & --- & 5.914 & --- & 41.296 & --- \\
$(73,23,23)$ & --- & 5.894 & --- & 36.356 & --- \\
\midrule
$(57,27,27)$ & 27 & --- & 6.156 & --- & 37.504 \\
$(65,31,31)$ & 31 & --- & 6.240 & --- & 37.639 \\
\bottomrule
\end{tabular}
\end{table}

The two 4D grids listed at the bottom of
Table~\ref{tab:si-propanediol-grid} supply the rotational
contractions. They increase both the torsional grid and the
number of transverse functions on the same field. Their gap
differences are 0.085 and 0.135~MHz for I and II. On the finer
grid, the deviations from the measured gaps are 0.818 and
1.585~MHz in magnitude. The grid differences measure numerical
sensitivity within the model. The observed deviations also
reflect the electronic potential, the kinetic metric and the
treatment of the passive modes. The separate comparison of
assigned line frequencies below assesses an effective spectral
Hamiltonian built on the calculated states.

\paragraph{Barrier identifiability.}
The adiabatic same-orientation and crossed saddles are 361.24 and
932.70~cm$^{-1}$ above minimum II. The local sensitivity analysis
changes their heights independently at fixed metric and ZPE, with
compact, symmetry-paired potential increments in the two OH angles.
For each saddle and its reflection, the bump is
$[1-d^2/R^2]_+^3$, with
$d^2=4\sum_{j=1}^2\sin^2[(\phi_j-\phi_{j,s})/2]$.
The summed bumps for each saddle are unity at that saddle and zero
at the other saddle and both wells. The archived even and odd
wavefunctions give the Hellmann--Feynman derivatives by subtraction
of their expectations of these bumps. No Hamiltonian is rediagonalized.
At the reference radius $R=\pi/4$, the derivative matrix for the
two absolute gaps (MHz per cm$^{-1}$) is
\[
\begin{pmatrix}
-0.02182 & -0.00817\\
-0.12638 & -0.05305
\end{pmatrix}.
\]
The two response columns have a cosine of 0.99983 and the condition
number is 154. Adjusting just the first barrier would require
$+27.1$~cm$^{-1}$ to match I alone and $-14.8$~cm$^{-1}$ to match II
alone. The corresponding crossed-barrier shifts are $+72.5$ and
$-35.3$~cm$^{-1}$. A simultaneous exact match in the linearization
formally requires $+372$ and $-922$~cm$^{-1}$. At radii equivalent
to $40^\circ$ and $50^\circ$ the formal shifts are $(+582,-1609)$ and
$(+253,-554)$~cm$^{-1}$, respectively. The size and variation of these
shifts place the extrapolation outside the local-response regime.

The predicate refinement penalizes each barrier displacement relative
to its MP2 plus ZPE center. The gap weights use the numerical changes
between the finest grid and the 41-point grid with nine functions
(0.303 and 0.607~MHz). The barrier widths are assumed Gaussian scales.
At the reference radius, widths of 5 and 10~cm$^{-1}$ give fitted
shifts of $(-5.13,-2.35)$ and $(-7.23,-3.88)$~cm$^{-1}$ and residuals
of $(+0.72,-1.10)$ and $(+0.78,-0.75)$~MHz, respectively. The measured
gaps remain outside the accuracy of this local two-height model.
The experimental targets in this comparison are the full $J=0$ level
separations. For example, the conjugate microwave lines connecting
$0_{00}$ and $1_{01}$ differ by 10.838 and 78.446~MHz for conformers I
and II. Because each transition crosses between tunneling substates,
this frequency difference contains the tunneling gaps at both $J=0$
and $J=1$, with a small difference in the rotational terms.
\cite{Plusquellic2009,Smirnov2013}

\paragraph{Assigned microwave lines at fixed rotational contributions.}
Tables S5 and S6 of the microwave study supply 40 and 44 resolved
lines for conformers I and II after filtering.\cite{Plusquellic2009}
Unresolved features and the 16264.880~MHz entry are excluded. The latter
has a printed tunneling label inconsistent with the stated selection
rule. For each retained transition, the published observed-minus-calculated
residual gives the reference frequency. The rotational contribution
stays fixed while the 4D barrier response changes the inversion origins.
The fitted origins from the two line sets are 5.42114 and 39.22684~MHz
within this fixed rotational model. The numerical 4D gap uncertainty
is common to the inversion lines of each conformer and is carried into
the fit as a shared scale. Using 5~cm$^{-1}$ as both a Gaussian scale and
a bound on each displacement, the fitted shifts are $-5.00$ and
$-2.41$~cm$^{-1}$. The 84-line RMS changes from 1.048 to 0.702~MHz.
The RMS for I changes from 0.441 to 0.536~MHz and the RMS for II
changes from 1.386 to 0.825~MHz. This retrospective comparison tests
the barrier response with empirically fixed rotational contributions.
A fit with quantum-mechanical predicates on the rotational parameters
requires the rotational and Coriolis operators contracted on the 4D
tunneling states.

\paragraph{Effective gaps in the contracted rotational Hamiltonian.}
The 4D calculation supplies the rotational inverse-inertia tensors
and the rotation--tunneling terms, including the linear contribution
within the doublet and the second-order contribution from its
complement. The line fit has six principal rotational constants, ten
Watson quartic corrections, two scale factors for the direct
off-diagonal inverse inertia, and two effective $J=0$ gaps. The
line weights come from the experimental uncertainties.

In the local barrier-shift formulation, the gaps are
$\boldsymbol{\Delta} =
\boldsymbol{\Delta}_{\rm QM} + \mathbf{R}\,\delta\mathbf{V}$,
where $\delta\mathbf{V}$ contains the same-orientation and crossed
saddle displacements. The response matrix $\mathbf{R}$ is invertible
on both grids. The saddle shifts enter the fit only through the two
gaps. With both shifts free and no predicates, replacing them by
independent gaps leaves the set of predicted frequencies and the
least-squares objective identical. Table~\ref{tab:si-propanediol-effective}
uses this exact transformation of the converged fit. The QM surface
and its contracted operators are retained as the reference. On the
finer grid the two effective gap corrections are $-0.8344$ and
$+1.5924$~MHz. A repeat from zero offsets reproduces the fitted gaps
within $1.1\times10^{-7}$~MHz.

\begin{table}[htbp]
\centering
\caption{Effective gaps and RMS errors on the 84 retained microwave lines.
The published gaps are spectroscopic references.}
\label{tab:si-propanediol-effective}
\begin{tabular}{lrrr}
\toprule
Model & Gap I (MHz) & Gap II (MHz) & RMS (kHz) \\
\midrule
Contracted 4D, $(57,27,27)$ & 5.40582 & 39.23123 & 15.25 \\
Contracted 4D, $(65,31,31)$ & 5.40603 & 39.23143 & 15.15 \\
Plusquellic \textit{et al.}\cite{Plusquellic2009} & 5.4210 & 39.2265 & --- \\
Smirnov \textit{et al.}\cite{Smirnov2013} & 5.42284 & 39.22430 & --- \\
\bottomrule
\end{tabular}
\end{table}

Among the 40 retained lines of conformer I, 38 form 19 pairs with
identical rotational labels and opposite tunneling labels at both
endpoints. The RMS errors of the pair means and signed separations
are 3.3 and 40.1~kHz, respectively. All 44 lines of II form pairs,
with corresponding RMS errors of 3.2 and 16.1~kHz. For I, the eight
pairs whose transitions preserve the tunneling label have a
separation RMS of 43.1~kHz. A constant offset of one tunneling
manifold cancels from these frequencies. These residuals test the
rotational dependence of the tunneling Hamiltonian.

\paragraph{PCS2/VPT2 rotational predicates at fixed 4D tunneling.}
The general prescription for this flexible, hydrogen-bonded
molecule uses an all-mode L1 anharmonic correction (33 modes),
with interval half-widths of $0.10\%$ for PCS2 or $0.15\%$ for BDPCS3.
The reported comparison tests a hard bound at fixed centers
and fixed Gaussian weights. In that comparison, the centers for $A_0$, $B_0$ and $C_0$ use the PCS2 equilibrium
structures and all 33 B3LYP/6-31+G(d) VPT2 vibration--rotation
corrections. They replace the localized principal values of the
contracted rotational tensor. The common vibrational contribution
therefore enters only through the centers. The 4D state dependence
and linear mixed terms enter through the contracted operator. The
barrier shifts and interparity scale adjustments were held at zero,
giving the same gaps of 6.240 and 37.639~MHz for I and II in both fits.

Both fits use the same reported line uncertainties and the same eight
adjustable quantities, namely three principal constants and one
fractional quartic scale per conformer. Both quartic scales have
Gaussian Gaussian scales and hard limits of 0.10. The six rotational
constants have the same Gaussian Gaussian scales in both fits. In
the bounded fit, the hard bounds are one Gaussian scale around each
center. The other fit uses only the Gaussian penalty for the rotational
constants. These widths specify the comparison and have no independent
uncertainty calibration for these conformers.
Table~\ref{tab:si-propanediol-pcs2-predicates-rms} reports the line errors,
and Table~\ref{tab:si-propanediol-pcs2-predicates-constants} gives the
rotational constants and their widths.

\begin{table}[htbp]
\centering
\caption{Line RMS (MHz) for the PCS2/VPT2 centers and the two
refinements at fixed 4D tunneling.}
\label{tab:si-propanediol-pcs2-predicates-rms}
\begin{tabular}{lrrr}
\toprule
Treatment & I (40 lines) & II (44 lines) & All (84 lines) \\
\midrule
At the QM centers & 18.425 & 59.028 & 44.574 \\
Gaussian predicates and hard rotational limits & 3.679 & 22.209 & 16.273 \\
Gaussian predicates alone for the rotational constants & 0.634 & 1.188 & 0.964 \\
\bottomrule
\end{tabular}
\end{table}

\begin{table}[htbp]
\centering
\caption{Rotational predicate centers, widths and fitted constants (MHz)
for the 84-line comparison.}
\label{tab:si-propanediol-pcs2-predicates-constants}
\begin{tabular}{llrrrr}
\toprule
Conformer & Constant & Center & Width & With hard limits & Gaussian only \\
\midrule
I & $A_0$ & 7712.739 & 7.776 & 7704.963 & 7701.205 \\
  & $B_0$ & 3888.306 & 3.979 & 3891.205 & 3891.265 \\
  & $C_0$ & 2855.081 & 2.931 & 2854.807 & 2854.565 \\
II & $A_0$ & 7594.558 & 7.689 & 7586.869 & 7586.667 \\
   & $B_0$ & 3873.620 & 3.861 & 3877.480 & 3881.672 \\
   & $C_0$ & 2845.400 & 2.861 & 2844.134 & 2846.956 \\
\bottomrule
\end{tabular}
\end{table}

In the bounded fit, $A_0$ of I and II reaches its lower bound and
$B_0$ of II reaches its upper bound. With the Gaussian penalty alone
for the rotational constants, $B_0$ of II moves by $+8.052$~MHz from
its center, compared with the allowed $+3.861$~MHz in the bounded fit.
The corresponding shift is 2.09 Gaussian scales. The RMS values
describe the fitted lines.

\paragraph{B3LYP and revDSD VPT2 predicate centers.}
The signed correction is $\Delta_\mathrm{Vib}=B_e-B_0$, obtained
from the sum of the vibration--rotation coefficients over all 33 modes
for each axis. Table~\ref{tab:si-propanediol-revdsd-centers}
uses identical PCS2 equilibrium constants for the two electronic
methods. The B3LYP/6-31+G(d) corrections are calculated at the
optimized B3LYP minima and the revDSD/3F12$^{-}$ corrections at the
optimized DPCS3 minima. Thus the comparison assesses the complete
vibrational correction at each level. The revDSD/3F12$^{-}$ corrections improve the agreement
with experiment for both conformers. The RMS over $A_0$, $B_0$
and $C_0$ changes from 6.868 to 3.416~MHz for conformer I and
from 6.570 to 0.816~MHz for II.

\begin{table}[htbp]
\centering\small
\caption{PCS2 equilibrium constants, all-mode VPT2 corrections and
ground-state rotational centers (MHz). Experimental constants are
parity-averaged values from Plusquellic \textit{et al.}\cite{Plusquellic2009}}
\label{tab:si-propanediol-revdsd-centers}
\begin{tabular}{@{}llrrrrrr@{}}
\toprule
& & & & \multicolumn{2}{c}{$\Delta_\mathrm{Vib}$} &
\multicolumn{2}{c}{PCS2/VPT2 center} \\
\cmidrule(lr){5-6}\cmidrule(lr){7-8}
Conformer & Constant & PCS2 $B_e$ & Experimental $B_0$ &
B3LYP & revDSD & B3LYP & revDSD \\
\midrule
I & $A_0$ & 7755.918 & 7701.236 & 43.179 & 48.996 & 7712.739 & 7706.922 \\
 & $B_0$ & 3961.923 & 3891.296 & 73.617 & 72.255 & 3888.306 & 3889.668 \\
 & $C_0$ & 2898.091 & 2854.554 & 43.010 & 43.333 & 2855.081 & 2854.758 \\
II & $A_0$ & 7626.482 & 7586.703 & 31.924 & 39.837 & 7594.558 & 7586.645 \\
 & $B_0$ & 3959.773 & 3881.708 & 86.153 & 77.126 & 3873.620 & 3882.647 \\
 & $C_0$ & 2893.567 & 2846.939 & 48.167 & 45.573 & 2845.400 & 2847.993 \\
\bottomrule
\end{tabular}
\end{table}

The two refinements use identical assignments and weights for the 40
and 44 lines of I and II and the same archived 4D rotation--tunneling
operator. The gaps are fixed at 6.240 and 37.639~MHz. The six Gaussian
predicates use $\sigma_k=0.0005p_k^{\rm QM}$ and the intervals are
$p_k^{\rm QM}\pm 2\sigma_k$. The two passive quartic scale offsets
have a Gaussian scale of 0.05 and both reach their existing upper
bound of 0.10. Table~\ref{tab:si-propanediol-revdsd-fit} lists the
shifts of the fitted rotational constants. Before refinement, the overall
line RMS is 44.574~MHz with the B3LYP corrections and 7.783~MHz with
revDSD. After refinement
both fits give 0.634, 1.188 and 0.964~MHz for I, II and the combined
84-line set, respectively.

\begin{table}[htbp]
\centering\small
\caption{Fitted rotational constants and shifts $d=p_\mathrm{fit}-p_\mathrm{QM}$
for the two sets of centers. Shifts with $|d/\sigma|>2$ lie outside
the prescribed interval. Both fits give the same fitted constants
to the precision shown.}
\label{tab:si-propanediol-revdsd-fit}
\begin{tabular}{@{}llrrrrr@{}}
\toprule
& & & \multicolumn{2}{c}{B3LYP centers} &
\multicolumn{2}{c}{revDSD centers} \\
\cmidrule(lr){4-5}\cmidrule(lr){6-7}
Conformer & Constant & Fitted (MHz) & $d$ (MHz) & $d/\sigma$ &
$d$ (MHz) & $d/\sigma$ \\
\midrule
I & $A_0$ & 7701.205 & $-11.535$ & $-2.99$ & $-5.717$ & $-1.48$ \\
 & $B_0$ & 3891.265 & $+2.959$ & $+1.52$ & $+1.597$ & $+0.82$ \\
 & $C_0$ & 2854.565 & $-0.516$ & $-0.36$ & $-0.193$ & $-0.14$ \\
II & $A_0$ & 7586.667 & $-7.891$ & $-2.08$ & $+0.022$ & $+0.01$ \\
 & $B_0$ & 3881.672 & $+8.052$ & $+4.16$ & $-0.975$ & $-0.50$ \\
 & $C_0$ & 2846.956 & $+1.556$ & $+1.09$ & $-1.038$ & $-0.73$ \\
\bottomrule
\end{tabular}
\end{table}

\paragraph{Rotation--tunneling corrections and excluded doublets.}
Following the leading terms of the reduced-axis model,\cite{Smirnov2013}
we add $E_J J(J+1) + E_K J_a^2$ to the upper tunneling block
of each conformer. A further fit replaces the single scale on the
direct off-diagonal inverse inertia with independent coefficients of
$\{J_a,J_b\}/2$ and $\{J_a,J_c\}/2$ between the two substates.
These corrections act on the contracted 4D Hamiltonian in its common
body frame. The fitted $J=0$ gaps and the calculated barrier heights
remain separate. All three refinements use the reported line
uncertainties, with no parameter predicates. The 24- and 26-parameter
fits on the coarser 4D grid give 5.723 and 5.628~kHz overall,
compared with 5.723 and 5.629~kHz on the finer grid.

For the prediction check, transitions with the same upper and lower
rotational labels and the same tunneling-label change stay together.
Groups are ordered by rotational labels and assigned cyclically to
four folds within each conformer and tunneling-label class. The
excluded sets contain 23, 23, 20 and 18 lines, with every line excluded
once. The reference fit starts from the fixed-surface values in each
training set, and each extension starts from the preceding model
fitted to that same training set. Table~\ref{tab:si-propanediol-rotation-tunneling}
reports pooled errors on the excluded lines and on the 19 excluded
doublet separations of I. This test probes prediction across assigned
transitions in the available microwave range.

\begin{table}[htbp]
\centering
\caption{RMS errors (kHz) at fixed 4D barriers on the finer grid. The
separation columns refer to the 19 complete doublets of conformer I.}
\label{tab:si-propanediol-rotation-tunneling}
\begin{tabular}{lrrrrr}
\toprule
Model & Parameters & \multicolumn{2}{c}{Fit on all lines} & \multicolumn{2}{c}{Excluded sets} \\
\cmidrule(lr){3-4}\cmidrule(lr){5-6}
 & & Lines & Separations & Lines & Separations \\
\midrule
Independent gaps          & 20 & 15.15 & 40.13 & 27.67 & 50.92 \\
Also $E_J$ and $E_K$       & 24 &  5.72 &  6.44 & 12.45 &  8.77 \\
Independent $F_{ab}$, $F_{ac}$ & 26 & 5.63 & 5.94 & 14.19 & 9.26 \\
\bottomrule
\end{tabular}
\end{table}

The 29-parameter Watson fit in \LOCK{} uses independent rotational
and quartic constants for the two substates of conformer I and shared
quartics for conformer II. The starting constants and operator
structure follow Plusquellic \textit{et al.}\cite{Plusquellic2009}
On the four grouped partitions the pooled excluded-line RMS is
15.83~kHz. This is the Watson result in the internal model comparison.

For the program comparison, both \LOCK{} and the JPL SPFIT executable
refine this same Watson Hamiltonian in the $I^r$ representation and
$A$ reduction, with 17 free coefficients for I and 12 for II. The
84 frequencies, assignments, weights and initial constants are
identical. The RMS is 5.5198~kHz in both programs, and individual
residuals agree within 5~Hz at the SPFIT print resolution of 10~Hz.
The compiled \LOCK{} solver separates the invariant tridiagonal
sectors, reuses their operator matrices throughout the fit and evaluates
derivatives from the sector eigenvectors. From prepared inputs, the median
elapsed times for the two conformers are 5.31~ms for \LOCK{} and 6.60~ms
for SPFIT with one invocation per conformer in both programs. A single
\LOCK{} invocation for both independent fits takes 2.94~ms. The runs use
one thread of an Apple M3 Ultra, with 30 interleaved repetitions after
two warm-ups. The timings include process startup and file input and output.
Preparation of the \LOCK{} sectors and reference assignments by the Python
driver took 0.33~s and is reused across fits. All four grouped refinements
give residuals within 5~Hz of the dense \LOCK{} solver. These timings
apply to the uncoupled Watson Hamiltonian.

The 38-parameter extension of the contracted model adds one
$J_b^2-J_c^2$ term and five independent Watson quartic corrections
to the upper tunneling block of each conformer. These are fitted
on top of the state dependence already present in the 4D
contraction. The barrier surface and state assignments remain fixed.
The full-data RMS at the iteration limit is 5.46~kHz.
The four grouped assessments give 13.62~kHz pooled line RMS.
Two of the four optimizations stop at the evaluation limit.
The reported RMS for this extension is therefore a sensitivity
result, and the 24-parameter model remains the primary result.

\subsection{Molecular convergence and reference controls}

\subsubsection{Fixed-field one-channel/two-coordinate 2-methylfuran comparison}
\label{sec:2mf-fixed-field-si}
The active coordinates are the collective methyl phase and the improper
coordinate $U(2,3,6,1)$ associated with the 243.192~cm$^{-1}$ harmonic mode.
The B3LYP/aug-cc-pVTZ reference has thirty real normal modes; the harmonic
methyl torsion is 134.668~cm$^{-1}$. Twelve constrained optimizations
supply the analytic potential, passive-coordinate embedding and dipole;
four geometries remain outside the fit. The maximum energy and dipole
errors on these controls are 2.6175~cm$^{-1}$ and 0.002736 atomic units,
respectively. No experimental frequency enters the field construction.
The reconstructed held-out geometries differ from the electronic
geometries by at most $1.83\times10^{-4}$~\AA. The coordinate inverse
retains the prescribed ring amplitudes and a continuous, atom-labelled
methyl phase.

The native bond-fixed kinetic metric is pulled back to the two internal
coordinates and three overall rotations in a permutation-invariant Eckart
frame. All mixed internal--rotational blocks and the physical volume
measure enter the weak contraction. No additional scalar is added.
The one-channel reference suppresses off-diagonal transverse blocks in
the internal Hamiltonian, retaining the moving transverse ground function
and virtual rotational response. The two-coordinate reference retains
those internal couplings as well. Both use the same potential, dipole,
passive-coordinate field, masses and frame.

The reference contraction uses 192 periodic and 96 Gauss--Legendre
quadrature points, 43 Fourier functions, 24 transverse sine functions,
42 torsional and 20 transverse virtual functions, and the confined
interval $|\beta|<0.60$ rad. Only fifteen vibrational products enter the
explicit selected space (five per methyl permutation sector). Canonical
perturbative dressing through order eight treats the remaining products
and the dipole at matched order. Writing the canonical wave operator as
$\Omega=\sum_{n=0}^{N}\Omega^{(n)}$, the retained dipole grades are
\begin{equation}
 M^{(n)}_{lu}=\sum_{a+b=n}
 C_l^\dagger\Omega_l^{(a)\dagger}\mu\Omega_u^{(b)}C_u,
 \qquad n\le N.
\end{equation}
The normalization factor $(1+\chi^\dagger\chi)^{-1/2}$ is expanded at the
same order, with matrix multiplication order preserved. Unrequested
selected roots and external products contribute virtually; no external
eigensystem is constructed. Zero operator grades are omitted exactly,
and operator--wavefunction actions are reused across contractions.
The source-operator residual is checked
on each endpoint of all 53 assigned targets, through $J=8$ and $K_a\le3$;
the largest reference residual is $7.83\times10^{-6}$~cm$^{-1}$.
This statement concerns the declared target manifold, rather than every
higher rotational level constructed during assignment.

Independent controls use twelve selected products, a 384-point periodic
quadrature, a 128-point transverse quadrature, a transverse domain of
$\pm0.72$ rad, and a larger modal contraction (61 Fourier and 28 sine
functions; 60 torsional and 24 transverse virtual functions). Numerical
tail extensions evaluate the unchanged analytic functions and introduce
no further electronic points. A common physical half-density overlap
transports each endpoint to the same grid and body frame before comparing
complex amplitudes. Cubic and quintic interpolation independently check
the transported phase. The original native weak form is also contracted
in independently accumulated quadrature blocks to test Hamiltonian,
rotation and dipole projection directly. Table~\ref{tab:2mf-native-convergence}
summarizes the numerical checks for the assigned lines.

\input{numerical_evidence/2methylfuran_2d_20261126/final_convergence_table.tex}

The torsional A-sector band centers are 123.2379745 and
123.0571210~cm$^{-1}$, and their internal dipole strengths are
$1.8368850\times10^{-4}$ and $1.8508270\times10^{-4}$~D$^2$.
The ground A/E gaps are 633.7680 and 561.6838~MHz. Relative changes in
individual rotational strengths reach 2.423\%; the largest line-center
shift is 168.774~MHz. All 53 observed line centers are assigned without
refinement. Before addition of the passive small-amplitude correction, their RMS
errors are 260.094 and 222.068~MHz, with maximum errors 1013.457 and
844.683~MHz. These active-only values describe an incomplete vibrational
model; the complete passive-mode comparison is given below. Table~\ref{tab:2mf-qm-fit-si} compares these QM predictions with existing
spectroscopic fits on exactly the same assigned lines. Matching uses both
endpoints $(J,K_a,K_c)$, methyl symmetry and torsional parent, followed by
an independent observed-frequency check. The compact seven-parameter fit
uses 34 lines and excludes 19; the 21-parameter global fit includes all 53
within its 17,894 observations. The latter is a fitted reference for this
subset. No optimization is performed for this comparison. The
line-resolved predictions, including the published BELGI values, are in
\path{QM_vs_existing_fits_lines.csv}.

\input{numerical_evidence/2methylfuran_2d_20261126/QM_fit_table.tex}

These absolute errors describe the molecular fields and the effect of
spectroscopic refinement; the numerical controls isolate the difference
between the two contractions of the fixed fields.

\paragraph{Multilevel molecular input.}
For this comparison, BL1 is the BDPCS3 equilibrium structure,
obtained by correcting the bond lengths of the L1
revDSD-PBEP86-D3BJ/3F12red structure. The archived hybrid B3LYP fields
at L0 provide both harmonic and anharmonic information. The structural
comparison uses the L1 barrier, and the barrier predicate uses the
L2 CCSD(T$^*$)-F12c energy difference on the L1 geometries with the
transverse zero-point increment. The L0/6-31+G(d) field supplies
spectator corrections; the acquired internal potential and path use
L0/aug-cc-pVTZ. The latter shape is retained when an L1 barrier height
is inserted. The separate zero-point and centrifugal-distortion
completions account for passive modes without duplicating explicit ones.

\paragraph{Equilibrium structure and passive vibrational correction.}
Table~\ref{tab:2mf-complete-deltavib} isolates the equilibrium rotational reference while
preserving the explicit one-channel or two-coordinate Hamiltonian.
The B3LYP/6-31+G(d) anharmonic field supplies all 30 vibration--rotation
constants. Mass-weighted mode overlaps match the methyl and skeletal
motions to modes 1 and 2 of this field, at 133.266 and
241.882~cm$^{-1}$, with absolute overlaps 0.999929 and 0.999931.
Both reduced models already contain the conditional skeletal ground-state
response as well as the methyl coordinate. Their two perturbative rows
are therefore removed before adding the remaining 28-mode correction.
With $\Delta B=B_0-B_e$, this passive contribution is
$\Delta(A,B,C)=(-61.164,-21.596445,-16.689260)$~MHz.
The sum of all 30 rows gives
$B_e-B_0=(69.192490,23.024735,18.050130)$~MHz;
the explicit rows account for
$(8.028490,1.428290,1.360870)$~MHz of that sum.
Thus no small-amplitude row is discarded, and the two motions already
represented explicitly are not added a second time.

The equilibrium constants, in MHz, are
\[
\begin{array}{lrrr}
 & A_e & B_e & C_e\\
\text{B3LYP/aug-cc-pVTZ} & 8871.522 & 3548.880 & 2575.275\\
\mathrm{BDPCS3} & 8862.270 & 3563.993 & 2582.454
\end{array}
\]
The DPCS3 geometry is corrected with the official
\href{https://www.skies-village.it/webtools/bdpcs3_unified/}{BDPCS3 service}.
The same diagonal passive correction is transferred to both principal-axis
references. In the orthonormal contracted basis the comparison changes
only the constant part of the quadratic rotational operator:
\[
 Q'_{ab}=Q_{ab}+\delta_{ab}(B'_{e,a}-B_{e,a})\mathbf 1.
\]
The potential, Coriolis terms, explicit vibrational response and spectral
assignments remain the same. The two electronic basis sets have distinct
roles: the original larger-basis structure supplies the B3LYP equilibrium
reference, and the standard smaller-basis anharmonic field supplies the
identical passive correction used in both columns. No observed frequency
enters the construction of either reference.

\begin{table}[htbp]
\centering\small
\caption{Unfitted predictions for the same 53 assigned lines, with identical
passive-mode corrections and a change of equilibrium constants only.}
\label{tab:2mf-complete-deltavib}
\begin{tabular}{@{}llrrr@{}}
\toprule
Model & Equilibrium reference & RMS (MHz) & Maximum (MHz) & RMS reduction\\
\midrule
One channel & B3LYP & 224.533 & 899.623 & ---\\
One channel & BDPCS3 & 197.930 & 824.008 & 11.85\%\\
Two coordinates & B3LYP & 185.920 & 731.006 & ---\\
Two coordinates & BDPCS3 & 155.278 & 655.252 & 16.48\%\\
\bottomrule
\end{tabular}
\end{table}

All 53 assignments are retained in each calculation. The largest source
Hamiltonian residual among their endpoints is
$3.26\times10^{-10}$~cm$^{-1}$ for the one-channel calculations and
$7.83\times10^{-6}$~cm$^{-1}$ for the two-coordinate calculations.
The equilibrium-reference improvement is 26.603 and 30.642~MHz RMS,
respectively. This comparison separates the equilibrium-structure effect
from the retained explicit and passive vibrational contributions; no
spectroscopic parameter is adjusted. The preparation, Gaussian field,
mode overlaps and line-resolved predictions are archived in
\path{numerical_evidence/2methylfuran_composite_20261127/}.

\paragraph{Complete multilevel model and seven-parameter refinement.}
The equilibrium-only comparisons above isolate one contribution and omit
the transverse zero-point and passive quartic completions. The complete
model uses the constrained tangent space of both explicit coordinates.
Projection of the Cartesian gradient and analytic Hessian onto this space
retains 28 passive modes. Their zero-point difference between the methyl
maximum and minimum is $+9.768518$~cm$^{-1}$, giving a multilevel barrier
of $399.567909+9.768518=409.336427$~cm$^{-1}$. The same correction added
to the L0 internal surface gives 386.748403~cm$^{-1}$. A 29-mode
correction would repeat the skeletal response already contained in the
one-channel conditional ground function.

The passive quartic tensor is obtained by contracting first derivatives
of the rotational metric over these 28 modes. In dimensionless normal
coordinates its convention is
\[
 \tau_{abcd}=-\frac12\sum_{i\in\mathrm{passive}}
 \frac{G'_{ab,i}G'_{cd,i}}{\omega_i},\qquad
 H^{(4)}=\frac14\sum_{abcd}\tau_{abcd}J_aJ_bJ_cJ_d .
\]
Its largest absolute element is $1.354\times10^{-7}$~cm$^{-1}$.
The ordered rotational operator is included in both the original molecular
Hamiltonian and its dressing. Active-mode contributions remain in the
explicit calculation and are not duplicated by a full-field quartic tensor.
The complete unfitted RMS values on the same 53 lines are 179.829 and
146.970~MHz for L0 in one and two coordinates, and 55.620 and
25.050~MHz for the multilevel model. Their largest errors are 706.874,
548.172, 245.079 and 108.057~MHz, respectively.

The seven fitted physical parameters are three constant rotational offsets,
the torsional inverse-inertia scale $f$, coupling scale $r$, and two
potential coefficients $\Delta V_3,\Delta V_6$. In the positive kinetic
metric, $F'=SFS$ with $S=\operatorname{diag}(\sqrt f,1)$ and the first
row of the internal-axis coupling matrix is multiplied by $r$.
All associated linear and quadratic rotational terms are changed together.
The potential corrections are $\Delta V_n[1-\cos(n\alpha)]/2$ for
$n=3,6$. These operations retain the original mixed metric and field.

QM means are $(0,0,0,1,1,0,0)$; the corresponding tolerance scales are
8.8623, 3.5640 and 2.5825~MHz, followed by 0.05, 0.10 and
22.5880 and 10.0~cm$^{-1}$. The first three represent 0.1\% of the
BL1 equilibrium constants; the $V_3$ scale is the L1--L0 electronic barrier
difference. These are declared physical tolerance scales. The objective
adds squared standardized parameter displacements to the weighted line
residuals. The search bounds are $\pm300$~MHz for rotational offsets,
$0.8\le f\le1.2$, $0.5\le r\le1.5$, $|\Delta V_3|\le100$ and
$|\Delta V_6|\le50$~cm$^{-1}$.

The one-channel fit gives rotational offsets
$(-3.68346,-0.77205,-1.88598)$~MHz, $f=0.80$, $r=1.078774$,
$\Delta V_3=-80.89085$ and $\Delta V_6=-10.09271$~cm$^{-1}$.
The two-coordinate fit gives
$(-2.84263,-0.63547,-1.79316)$~MHz, $f=0.80$, $r=1.022361$,
$\Delta V_3=-92.26707$ and $\Delta V_6=-3.27418$~cm$^{-1}$.
Their source-Hamiltonian RMS residuals are 2.363605 and 1.320309~MHz.
Both reach local stationarity with seven locally identifiable parameter
directions. All 53 observations enter each fit; none are held out.
The fitted $f$ reaches its lower bound and the $V_3$ displacements are
3.58 and 4.08 QM tolerance scales. These effective fitted parameters
therefore include compensation for residual molecular-model error.

A 32-function scalar contraction per symmetry sector supplies the fitting
blocks. Analytic Hellmann--Feynman derivatives and overlap tracking retain
the assigned endpoints. Each fitted field is recomputed with the original
molecular operators, an 18-product variational space and eighth-order
dressing. The largest final projected-to-source line differences are
$6.93\times10^{-7}$~MHz in one channel and
$4.33\times10^{-4}$~MHz in two coordinates. Source corrections depend
only on calculated parent and contracted spectra at the same parameters.
The complete comparisons and fitted source frequencies are archived in the
composite-reference numerical evidence, under \path{final_comparison/}.

\paragraph{Fit without QM predicates.}
Removing all seven QM penalty terms while retaining the same physical
parameters, observations, uncertainties and search bounds gives the following
source-Hamiltonian comparison:
\begin{center}
\begin{tabular}{@{}lrr@{}}
\toprule
Model & With QM predicates (MHz) & Without QM predicates (MHz)\\
\midrule
One channel & 2.36360 & 2.36360\\
Two coordinates & 1.32031 & 1.32031\\
\bottomrule
\end{tabular}
\end{center}
All 53 lines participate in each fit. The unpenalized fits have maximum
errors of 8.0014 and 3.0952~MHz; their largest projected-to-source
frequency differences are $6.98\times10^{-7}$ and
$4.33\times10^{-4}$~MHz. Both reach the same local stationarity criterion
as the penalized fits, and both retain $f=0.80$ at the lower bound.
Thus removing the QM penalty has negligible effect on the fitted residual
at these bounds. This comparison isolates the penalty from the search
bounds; it is not an unbounded determination of the seven parameters.
Final parameter vectors and source frequencies are retained alongside the
penalized-fit records.

\paragraph{Coupled-cluster barrier and its effect on the 2D fit.}
Two CCSD(T$^*$)-F12c/cc-pVDZ-F12 single points were computed with Molpro
2025.3 on the revDSD-PBEP86-D3BJ/3F12red minimum and relaxed torsional
maximum.\cite{WernerMolpro2020}
The energies with scaled triples are $-268.965813364447$ and
$-268.963958025281$~$E_{\rm h}$, giving
$\Delta E_{\rm el}=407.199880$~cm$^{-1}$.
The passive B3LYP transverse zero-point increment gives
416.968398~cm$^{-1}$. Table~\ref{tab:2mf-barrier-levels} places this
result alongside the lower-level barriers and the microwave estimate.
In the 2D model, the composite difference between the relaxed endpoints
supplies a target for the Fourier coefficient $V_3$ in the section at
zero skeletal displacement. The adjustable $\Delta V_3[1-\cos(3\alpha)]/2$
term is independent of the skeletal coordinate and leaves the mixed
potential coefficients in the original field intact.

\begin{table}[htbp]
\centering\small
\caption{Calculated and spectroscopic torsional barriers for 2-methylfuran (cm$^{-1}$).}
\label{tab:2mf-barrier-levels}
\begin{tabular}{@{}lrr@{}}
\toprule
Reference & Electronic & Corrected or spectroscopic\\
\midrule
L0, section at zero skeletal displacement & 376.980 & 386.748\\
L1, relaxed torsional maximum & 399.568 & 409.336\\
L2 at L1 geometries & 407.200 & 416.968\\
Microwave estimate\cite{NorrisKrisher1969} & --- & 416.209\\
Published global fit\cite{Bruckhuisen2022} & --- & 420.316\\
\bottomrule
\end{tabular}
\end{table}

The free 2D refinements use the same 53 line positions, experimental
weights and endpoint assignments as the fixed-field comparison. They
allow the three equilibrium rotational offsets, $F$, $\rho$, $V_3$ and
$V_6$ to vary. A logarithmic scale enforces positivity of $F$. Five
Watson A quartic corrections are applied to the full passive QM tensor,
with zero-centered predicates whose scales (in kHz) are
0.16449, 0.55509, 0.42182, 0.10000 and 0.10413, in the order
$\Delta_J,\Delta_{JK},\Delta_K,\delta_J,\delta_K$. These scales use
30\% of the magnitude of the corresponding coefficient obtained by
projecting the passive tensor onto the five Watson operators, with a
floor of 0.1~kHz. The original passive tensor remains in the Hamiltonian.

The barrier predicate adds $[(V_3-V_{\rm ref})/\sigma_{V_3}]^2$ to
the objective. The scan lists Gaussian scales and includes
$\sigma_{V_3}=10$~cm$^{-1}$ as a broad comparison. The scale of
0.2~cm$^{-1}$ probes the response to a tight barrier constraint.
In each case $V_3$ retains its
definition as the coefficient of $[1-\cos(3\alpha)]/2$ in the
zero-skeletal-displacement section. The remaining physical parameters
enter without penalties. Table~\ref{tab:2mf-barrier-predicates} gives
RMS errors on the rotational lines alone, after recalculation with the
original molecular Hamiltonian and eighth-order dressing.

\begin{table}[htbp]
\centering\small
\caption{Two-coordinate barrier scan on the same 53 lines with fixed
quartic predicates and unconstrained $F$. Both $\sigma_{V_3}$ and $V_3$
are in cm$^{-1}$ and RMS is in MHz.}
\label{tab:2mf-barrier-predicates}
\begin{tabular}{@{}r rrr rrr@{}}
\toprule
& \multicolumn{3}{c}{Microwave target, 416.21}
& \multicolumn{3}{c}{L2 plus zero point, 416.97}\\
\cmidrule(lr){2-4}\cmidrule(lr){5-7}
$\sigma_{V_3}$ & $F/F_{\rm QM}$ & $V_3$ & RMS & $F/F_{\rm QM}$ & $V_3$ & RMS\\
\midrule
0.1 & 0.9943 & 416.03 & 1.521 & 0.9958 & 416.79 & 1.523\\
0.2 & 0.9933 & 415.50 & 1.520 & 0.9948 & 416.26 & 1.522\\
0.35 & 0.9905 & 414.04 & 1.517 & 0.9920 & 414.80 & 1.518\\
0.5 & 0.9862 & 411.82 & 1.512 & 0.9877 & 412.57 & 1.514\\
0.75 & 0.9760 & 406.50 & 1.500 & 0.9774 & 407.24 & 1.502\\
1 & 0.9622 & 399.33 & 1.485 & 0.9636 & 400.05 & 1.486\\
2 & 0.8786 & 356.50 & 1.396 & 0.8799 & 357.15 & 1.398\\
3 & 0.7637 & 298.98 & 1.284 & 0.7649 & 299.59 & 1.285\\
5 & 0.4785 & 164.98 & 1.032 & 0.4794 & 165.39 & 1.033\\
10 & --- & --- & --- & 0.3214 & 98.16 & 0.931\\
\bottomrule
\end{tabular}
\end{table}

The fit with quartic predicates alone gives $F/F_{\rm QM}=0.2978$,
$V_3=88.68$~cm$^{-1}$ and an RMS of 0.928~MHz. Table values use the
initialization with fixed $F$. The independent initialization with
free $F$ changes $F/F_{\rm QM}$ by at most $1.6\times10^{-4}$, $V_3$
by 0.070~cm$^{-1}$ and the RMS by 0.13~kHz over all 18 target--weight
pairs through 5~cm$^{-1}$. At the 10~cm$^{-1}$ width, the
two initializations differ by \(2.2\times10^{-7}\) in $F/F_{\rm QM}$, \(8.9\times10^{-5}\)~cm$^{-1}$
in $V_3$ and \(6.2\times10^{-5}\)~kHz in line RMS. Both series are recalculated with
the source Hamiltonian.
Weaker weights allow the two coupled parameters to move away from
their external references as the RMS decreases. These fits use all
53 lines for calibration. The near-QM value of $F$ obtained with tight weighting
is conditional on the barrier information.
In the broad-width test, adding the Gaussian residual
$(F/F_{\rm QM}-1)/0.10$ at $\sigma_{V_3}=10$~cm$^{-1}$ changes $F/F_{\rm QM}$ from 0.3214 to 0.3229,
$V_3$ from 98.16 to 98.76~cm$^{-1}$, and the line RMS from 0.9311 to
0.9315~MHz. The same 53 lines, experimental weights and five quartic
predicates enter both refinements. The residuals of the two predicates
are $-6.77$ for $F$ and $-31.82$ for $V_3$. The scales of this broad
test coincide with the half-widths of the prescribed intervals, so
these are also the signed departures in units of those half-widths.

Table~\ref{tab:2mf-f-stiffness} compares fixed weights on the same
53 lines. The isolated $F$ tests retain the 10~cm$^{-1}$ barrier
predicate and all five original quartic weights. The uniform control
multiplies every Gaussian weight by 53, which is equivalent to using
the mean squared weighted line residual in the objective.

\begin{table}[htbp]
\centering\small
\caption{Relative predicate weights in the two-coordinate fit of
2-methylfuran. $\kappa_{\rm other}$ multiplies the barrier and all
five quartic weights. The RMS uses frequencies from the molecular
Hamiltonian.}
\label{tab:2mf-f-stiffness}
\begin{tabular}{lrrrrr}
\toprule
Fit & $\kappa_F$ & $\kappa_{\rm other}$ & $F/F_{\rm QM}$ &
$V_3$ (cm$^{-1}$) & RMS (MHz)\\
\midrule
No predicate on $F$ & 0 & 1 & 0.3214 & 98.16 & 0.9311\\
Broad Gaussian scales & 1 & 1 & 0.3229 & 98.76 & 0.9315\\
Uniform increase & 53 & 53 & 0.9385 & 387.07 & 1.4622\\
Increase on $F$ only & 53 & 1 & 0.4434 & 149.53 & 1.0038\\
Increase on $F$ only & 2500 & 1 & 0.9652 & 400.85 & 1.4883\\
\bottomrule
\end{tabular}
\end{table}

At $\kappa_F=2500$, the effective Gaussian scale of $F/F_{\rm QM}$ is 0.002.
The comparison uses 0.10 as the unscaled Gaussian scale for $F$. Compared with the
separate fit using a barrier width of 0.2~cm$^{-1}$ in
Table~\ref{tab:2mf-barrier-predicates}, the largest absolute shifts in
the three rotational constants and five quartic coefficients are
about 0.0042~MHz and 0.039~kHz, respectively. The dimensionless ratio
$\rho/\rho_{\rm QM}$ moves by about 0.0008 and $V_6$ by 1.12~cm$^{-1}$.
The uniform control changes a quartic coefficient by 1.49~kHz
relative to the same reference fit.

Table~\ref{tab:2mf-two-sigma} applies the interval convention in the
main text. The torsional barrier half-width of 10~cm$^{-1}$ yields
$\sigma_{V_3}=5$~cm$^{-1}$. The $F$ half-width of 10\% yields
$\sigma_F=5\%$ and an effective fitting scale of 0.10\% at the same
$\kappa_F=2500$. For the projected quartics, the half-width is 30\%
of the projected coefficient with a floor of 0.10~kHz.
The Gaussian scale is 15\% with a floor of 0.05~kHz. The resulting
five scales are 0.08224, 0.27755, 0.21091, 0.05000 and 0.05206~kHz.
The same 53 lines, line weights, QM centers and molecular Hamiltonian
enter the four fits. At the prescribed scales and unit stiffness,
$F$ and $V_3$ fall below their centers by 10.10 and 48.95 Gaussian
widths, respectively. All five quartic corrections are within their
$2\sigma$ intervals.

\begin{table}[htbp]
\centering\small
\caption{Sensitivity tests and the fit at the prescribed
two-standard-deviation intervals. All rows use
$\sigma_{V_3}=5$~cm$^{-1}$. The first three rows use $\kappa_F=2500$.
The prescribed fit uses $\kappa_F=1$.}
\label{tab:2mf-two-sigma}
\begin{tabular}{lrrrr}
\toprule
Scales converted & Effective $\sigma_F$ & $F/F_{\rm QM}$ &
$V_3$ (cm$^{-1}$) & RMS (MHz)\\
\midrule
Barrier & 0.20\% & 0.9661 & 401.32 & 1.4893\\
Barrier and $F$ & 0.10\% & 0.9908 & 414.18 & 1.5172\\
Barrier, $F$ and projected quartics & 0.10\% & 0.9908 & 414.15 & 1.5185\\
Prescribed barrier, $F$ and quartics & 5\% & 0.4948 & 172.24 & 1.0459\\
\bottomrule
\end{tabular}
\end{table}

\paragraph{Line response of the projected $\delta_J$ correction.}
In the control with stiffened $F$ and all scales converted, the
correction is $-0.15907$~kHz around a projected QM value of
$0.03327$~kHz. Its interval half-width is $0.100$~kHz and its
Gaussian scale is $0.050$~kHz. The molecular Hamiltonian retains
the full passive tensor. Projection onto the five Watson
operators only sets the scales for the five additional fit
corrections, with a relative residual of 0.566 in the Frobenius
norm over the projected blocks. At the fitted parameters,
the data and predicate contributions to
$\tfrac12\partial\chi^2/\partial\delta_J$ are
$+63.629$ and $-63.629$~kHz$^{-1}$.

To isolate the response after allowing the other parameters to
vary, we project the weighted $\delta_J$ derivative off the
remaining columns of the joint line-and-predicate Jacobian.
The net spectral contribution to the resulting gradient is
$56.884$ from $|\Delta K_a|=1$ lines and $0.507$ from
$\Delta K_a=0$ lines, in kHz$^{-1}$. The largest individual
contributions have opposite signs. For example, the
$7_{25}\leftarrow7_{16}$ E-species line has signed residuals
of $-2.143$~MHz for $v_t=0$ and $+3.393$~MHz for $v_t=1$.
Moving the correction to the nearest interval edge,
$-0.100$~kHz, costs 3.26 in the local quadratic approximation
to the profiled $\chi^2$. The projection identifies the
spectral groups responsible for the tension. The line
responses alone leave the missing operator undetermined.

In the fit with only quartic predicates, the weighted line responses
to $\log F$ and $V_3$, after projection off the other fitted directions,
have a cosine of $-0.99990$. Each of the 53 measured transitions
connects levels within a single torsional state. A measured inter-state
origin would add a distinct constraint on the internal motion.
The largest line change between the fitted contraction and the final
native calculation with the composite barrier predicate is $2.0\times10^{-4}$~kHz.

\input{sections/lock_2mf_vt1_si.tex}

The scaled and unscaled perturbative triples use the same
CCSD-F12c energy, L1 geometries and cc-pVDZ-F12 basis.
For each stationary point, dividing the printed triples
contribution by its scaling factor recovers the unscaled term.
The factors are 1.19758092 at the minimum and 1.19748153
at the maximum. The electronic difference is 407.20~cm$^{-1}$
with scaled triples and 410.38~cm$^{-1}$ with unscaled triples.
Adding the same 9.77~cm$^{-1}$ transverse zero-point increment
gives 416.97 and 420.15~cm$^{-1}$, respectively. The change is 3.18~cm$^{-1}$. Table~\ref{tab:qm-width-provenance}
distinguishes the fit scales from the spread between electronic methods.

\begin{table}[htbp]
\centering\small
\caption{Origins of the fit scales and electronic-method comparisons.}
\label{tab:qm-width-provenance}
\begin{tabular}{@{}llp{0.49\linewidth}@{}}
\toprule
Parameter and model & Scale & Source and interpretation\\
\midrule
$\delta_K$, dimethylthiophene & 0.0390 kHz &
100\% of the starting MP2 value, a working assumption.\\
$V_6$, reduced 2-methylfuran & 0.298 cm$^{-1}$ &
20\% of the magnitude of the starting Fourier coefficient, a working assumption.\\
$F$, reduced 2-methylfuran & 5\% of $F_{\rm QM}$ &
Working width centered on the relaxed QM torsional metric.\\
$F$, coupled 2-methylfuran & 10\% of $F_{\rm QM}$ &
Interval half-width centered on the calculated torsional kinetic
coefficient. The Gaussian scale is 5\%.\\
$V_3$, coupled 2-methylfuran & 0.1--10 cm$^{-1}$ &
Nine weights through 5~cm$^{-1}$ for both targets; 10~cm$^{-1}$ for the L2 target.\\
Electronic barrier, 2-methylfuran & 7.63 cm$^{-1}$ &
L1--L2 spread on the same geometries; an electronic-method comparison.\\
$\delta A,\delta B,\delta C$, 2,4-dimethylfluorobenzene & 0.2\% &
Relative to the composite target diagonal elements; a working assumption.\\
\bottomrule
\end{tabular}
\end{table}

The shifts of 4.67 scales for $\delta_K$ and about 15 scales for
$V_6$ are measured in the stated working widths. An independently
calibrated scale would be needed to assign a statistical coverage.

\paragraph{Rotational-reference diagnostic.}
The following restricted controls retain the equilibrium-only field above,
before transverse zero-point and passive quartic completion.

A separate refinement starts from the experimental ERHAM $v_t=0$
principal-axis constants $A_0=8791.54486$, $B_0=3543.321804$ and
$C_0=2565.603243$~MHz.
Only three constant quadratic rotational coefficients are varied;
the potential, $F$, $\rho$, coordinate-dependent metric, passive-mode
correction and dipole remain fixed. All 53 observations participate in
this fit; there is no excluded validation subset.
The zero-rotation constants are defined by the isolated-band second-order
tensor, including the virtual Coriolis contribution. An offset to a
quadratic rotational coefficient is therefore applied to the existing
complete operator; no second vibrational correction is added to the
experimental initial values.

The general affine-block fitter uses analytic Hellmann--Feynman responses,
maximum-overlap endpoint association and the shared bounded least-squares
optimizer. Source-dressed wavefunctions define the initial contracted
blocks. Every fitted model is then recomputed with the original native
operators and eighth-order dressing. The largest projected-to-source
frequency changes are $2.25\times10^{-7}$ and
$1.06\times10^{-4}$~MHz for one and two coordinates, respectively.
Both three-parameter fits reach the statistical stationarity criterion.
The original-source RMS residuals are 186.530 and 146.455~MHz, with
maximum errors of 714.423 and 569.180~MHz.
This restricted refinement assesses how much of the line residual can be
absorbed by the rotational reference alone. The complete line comparisons,
initial and fitted constants, parameter displacements and source checks
are retained in the composite-reference data directory.

The residuals of the unfitted BDPCS3 two-coordinate model are concentrated
in the excited-torsional E species. The RMS values are 10.652 and
10.040~MHz for ground-torsional A and E lines, and 43.796 and
353.772~MHz for their $v_t=1$ counterparts. For
$3_{21}\leftarrow3_{12}$ in $v_t=1$, the observed E-minus-A separation is
1340.452~MHz, compared with 2060.628~MHz from the model.
This paired difference tests torsion--rotation structure beyond a common
rotational reference. The frozen potential section at zero skeletal
displacement spans 376.980~cm$^{-1}$; the spectroscopic reference has
$V_3=420.3157$~cm$^{-1}$ (Table~1 of Ref.~\cite{Bruckhuisen2022}).
The smaller calculated torsional scale is consistent with the excess
tunneling splitting. It does not separately determine the contributions
of potential shape, mixed kinetic terms or state association.
The diagnostic retains each assigned line and the A/E paired differences.

\paragraph{Single-barrier replacement.}
A controlled variant retains the complete BDPCS3 equilibrium reference,
passive-mode correction, native kinetic matrices, $F$, $\rho$, all mixed
potential terms and the dipole. Only the torsional potential is changed:
\[
\Delta V(\alpha,\beta)=\frac{43.335815}{2}
                 [1-\cos(3\alpha)]\quad\mathrm{cm}^{-1}.
\]
This raises the zero-skeletal-displacement section from 376.979885 to
420.315700~cm$^{-1}$. The scalar correction is projected with the same
normalized quadrature values as the native Hamiltonian; no electronic
point or spectral fit is added. The rotational--vibrational response
follows the changed wavefunctions; no rotational coefficient is adjusted.
For the same 53 lines the one-channel RMS is 20.581~MHz and its largest
error is 84.630~MHz. The two-coordinate RMS is 13.340~MHz and its largest
error is 42.486~MHz. For the paired $v_t=1$ example above, the calculated
E-minus-A separation becomes 1283.301~MHz, compared with the observed
1340.452~MHz. The change isolates a torsional barrier contribution while
retaining the QM shape of the remaining field. Enlarging the selected
product space from 15 to 18 changes every target frequency by less than
0.139~kHz. The largest endpoint residual against the original source
Hamiltonian is $1.46\times10^{-5}$~cm$^{-1}$ in the larger space.

\paragraph{Relaxed revDSD barrier.}
A single additional constrained optimization determines the methyl
maximum with the same revDSD-PBEP86-D3BJ/3F12red definition as the existing
minimum. The circular collective methyl phase is fixed at the maximum
branch; all other coordinates are relaxed. No Hessian is acquired.
The final phase differs from the minimum by $60.0000^\circ$.
The minimum and maximum energies are $-268.965083738275$ and
$-268.963263172924$~hartree, giving a relaxed barrier of
399.567909~cm$^{-1}$. The maximum meets the standard force and
displacement criteria used for the minimum. The barrier is subsequently
inserted as a scalar torsional correction in the same fixed native model;
the equilibrium structure, passive correction and kinetic operators are
retained. This is a barrier-height composite, not a replacement of the
complete coupled B3LYP surface.

The data and source identities are retained in
\path{numerical_evidence/2methylfuran_2d_20261126/}.
The files \path{final_prescribed_summary.json},
\path{final_prescribed_lines.csv}, and the separate one-channel and
two-coordinate convergence certificates give the final target-resolved
results. Earlier numerical records remain separately labelled as
diagnostic and are not used for the values above.

\subsubsection{2-methylfuran screening model}
The 2-methylfuran example uses measured transitions and the
B3LYP/aug-cc-pVTZ constants and torsional scan reported by Bruckhuisen
\textit{et al.}\cite{Bruckhuisen2022} A 16-parameter model refines the
rotational tensor, $F$, $\rho$, $V_3$, $V_6$, and all nine higher-order
torsion--rotation terms listed in the supplementary material against 39 lines; every fourth
source-order line is reserved, giving a 14-line holdout. The training RMS falls
from $213.626$ to $0.818\MHz$ and the holdout RMS from $414.078$ to
$2.000\MHz$. Both data and augmented Jacobians have rank 16. Boundary contacts
and the residual above measurement accuracy diagnose the remaining convention
and truncation differences from the 21-parameter BELGI-C$_s$ analysis. 
\subsubsection{2-methylfuran representation and convergence}
The sixteen-parameter values above characterize the original nine-state
screening configuration; they are not a basis-converged molecular accuracy
claim. A separate bounded closure uses seven physical QM parameters and a
fixed split of 34 training and 19 held-out lines
(the main-text 2-methylfuran comparison). The published QM inertia constants,
internal-axis direction and Fourier potential provide its structural and
dynamical input; no new Cartesian reconstruction is inferred. Each QM datum
enters through one explicit predicate, with duplicate variable priors removed.
The calculation resumes from the archived checkpoint and retains the full
48-function Fourier representation. Seven evaluations in 2.53 s satisfy the
bounded statistical stationarity criterion. Training RMS decreases from
$283.025$ to $3.911\MHz$, and held-out RMS from $249.210$ to $3.361\MHz$.
Enlarging both grid and complete LAM space from 48 to 72 changes any frequency
by at most $1.1\times10^{-7}\MHz$; an independent restart prediction is
identical at recorded precision. The nine-state contraction changes the
final frequencies by up to $40.15\MHz$ and is therefore not adopted.

\subsubsection{CH3SH reference reconstruction and implementation cost}
The operator table was then exercised on the complete public 2019 CH$_3$SH RAM36
model. All 124 printed coefficients were parsed into 184 monomials, checked
against $C_s(ab)$ symmetry, and evaluated for 27,279 transition components
through $J=61$. Cached operator powers reduce assembly time by a factor of
1.99, while four concurrent $J$ workers reduce the representative solve time
by a factor of 2.67 with zero energy difference. Per-$J$ state retention gives
a further factor of 1.34 and agrees with constant retention within
$1.5\times10^{-7}\MHz$. Primitive-basis compiled derivative kernels give an
additional factor of 12.12 over the reference
derivative path. The rounded printed constants give fixed-parameter RMS
differences of $1.373\MHz$ for unblended microwave (MW) transitions and $12.265\MHz$ for
unblended far-infrared (FIR) transitions. A full-rank 124-parameter refinement against the
distributed calculated frequencies reduces the independent MW/FIR RMS values
to $0.129/0.126\MHz$ and the 20\% held-out RMS to $0.117\MHz$, below the
$0.35\MHz$ qualification criterion.
The complete fixed-parameter replay takes 59.25 s on the recorded Apple arm64
host, compared with 70.11 s before adaptive retention.  A one-sided basis
audit finds the Fourier cutoff converged to $8.2\times10^{-7}\MHz$ through
$J=61$.  The 15-state torsional contraction is instead part of the finite
RAM36 effective-model definition: changing it exposes material shifts or
spurious high-order roots.  In the difficult $J=37$--39 subset, parameter-point
overlap tracking has mean squared overlap 0.9763 in the selected clusters and changes the RMS only from
$0.314402$ to $0.314356\MHz$, excluding state identity as the source of the
remaining global differential.

\subsubsection{Two-top derivative and assembly controls}
The nonlinear rho-axis Jacobian is analytic.  Independent central differences
for $\rho$, $\beta$, and $\alpha$ agree within
$5.4\times10^{-7}\MHz$.  The discrete ERHAM phase rules were checked for all
ten symmetry codes and both projection signs.  Direct Wang/GETMASK reduction
splits the AA matrix into four sectors; through $J=80$ its eigenvalues agree
with dense diagonalization within $7.2\times10^{-7}\MHz$.  At these modest
matrix dimensions operator assembly dominates and the reduced and dense
diagonalization timings are comparable.  Vectorizing the two-axis Fourier and
$B_{kprq}$ assembly and caching immutable rotational registries reduces the
same-host assembly time by factors 2.61--2.83 for $J=20$--80, while leaving
the derivative and eigenvalue parity bounds unchanged.

\subsubsection{Non-equivalent-top fit stationarity and representation controls}
The converged fit uses the More--Hebden trust-region implementation
shared with MORPHEUS, without changing the Hamiltonian, assignments, bounds,
QM predicates, or statistical thresholds. Starting from the preceding saved
checkpoint, it requires 24 residual evaluations, with 22 accepted steps and
one rejected trial, and reaches augmented $\chi^2=166.8382$. The joint
linearized correction norm is 0.01098 and the largest predicted training-line
displacement is $0.00277\sigma$, below the respective 0.1 and $0.01\sigma$
budgets. The data and augmented Jacobians both have rank 30. Restarting the
final checkpoint reproduces every calculated frequency exactly and immediately
passes the same stopping test. This certifies local statistical stationarity
for the declared model, rather than a global minimum.

Numerical qualification is repeated at this converged parameter vector.
Removing the frozen $J,K$ contraction changes frequencies by at most
13.06~Hz, increasing the LAM basis from 401 to 481 functions by 0.383~Hz, and
refining periodic quadrature from $39\times39$ to $45\times45$ by 0.073~Hz.
All changes lie below the declared 100~Hz representation budget, one percent
of the smallest measurement uncertainty. Quadrature refinement refers to
the unchanged Fourier-interpolated fields. Thus the remaining kilohertz
residuals are resolved from the tested numerical representation errors.

The main-text non-equivalent-top figure shows the residuals. Two training
lines, in the $E^+/E^-$ species, exceed $3\sigma$; neither is removed. The
largest absolute residual is 45.10~kHz. Rank alone does not ensure precise
individual constants: 50 parameter pairs have $|\rho|>0.95$, including
$dB$--$V_{31BC}$ with $\rho=-0.999961$. The supplementary material reports
conditional errors, weak parameter combinations, and all six QM-to-fit
shifts. The two barrier corrections move by 1.50 and 1.61 declared working
widths. Such shifts quantify reconciliation within this model; they
do not independently establish the accuracy of its QM barriers. The validation
subset was inspected during development and is not a new prospective test.

The primary-data audit reproduces all 885 rows of Table S-5 exactly. The same
two anomalous lines have published BELGI observed-minus-calculated residuals
of 46 and 43~kHz. Their nearest reported $(11)$ components lie only 1.3 and
0.7~kHz away, respectively, flagging possible overlap or assignment ambiguity;
the published frequency table alone cannot establish either cause. All
assignments and weights are retained. The uniform 10~kHz uncertainty declared
for this LOCK test is an analysis choice, distinct from the approximately
4~kHz measurement accuracy estimated in the source article.\cite{Khemissi2024}

\paragraph{Rotational convention in the published two-top comparison.}
The effective quasi-principal-axis rotational coefficients in the
published BELGI Hamiltonian are 3007.7, 1282.88 and 909.3679~MHz.
The published B3LYP-D3(BJ)/6-311++G(d,p) equilibrium principal-axis
constants are 3001.7, 1282.4 and 908.6~MHz.%
\cite{Khemissi2024}
The published-model comparison uses the differences of these values as
working centers for three additive operator coefficients. The two sets
of constants have different physical meanings and conventions, so the
Gaussian scales describe the numerical restraint. The composite
BDPCS3 equilibrium tensor with B3LYP vibration--rotation corrections
defines the QM rotational input for molecular calculations.

For the independent molecular equilibrium reference, the
DPCS3 optimization starts from the geometry in Table S-1 of
Khemissi \textit{et al.}\cite{Khemissi2024}. The \href{https://www.skies-village.it/webtools/bdpcs3_unified/}{BDPCS3 reconstruction}
uses weighted IS1, with the core--valence and residual valence corrections.
It changes the equilibrium constants from 3010.9030, 1286.9704 and
911.7409~MHz to 3020.6873, 1291.5544 and 914.8920~MHz, respectively.
The two coordinate files and reconstruction diagnostics are in
\path{numerical_evidence/dmfb_composite_20261127/}.

\paragraph{Matched refinements with the composite rotational input.}
The two methyl-rotation directions were assigned by projecting the
mass-weighted torsion tangents into the B3LYP/6-31+G(d) normal-mode basis.
The resulting overlaps are 0.986 and 0.984, at 111.95 and
$i\,13.66$~cm$^{-1}$ for the ortho and para methyl groups, respectively.
Both torsions enter the variational Hamiltonian. The other 46
modes give passive corrections to the three rotational constants of
$-21.461$, $-6.604$, and $-5.396$~MHz. We align the heavy-atom frames
before transferring the vibration--rotation tensor to the BDPCS3
principal axes. Diagonalization after this transfer gives the
molecular reference values 2999.226, 1284.950, and 909.496~MHz.
These retain the passive correction while leaving the contribution
of the two methyl motions to the explicit Hamiltonian.

The kinetic operator supplies its own $\bm{\rho}^{T}\mathbf F\bm{\rho}$
quadratic term. For the predicates, the three molecular reference
values are the eigenvalues of the \emph{bare} rotational tensor.
We choose the diagonal elements to reproduce those eigenvalues,
with the published off-diagonal element of the bare tensor held fixed.
Their differences from the reference model's diagonal elements
therefore give the targets for $\delta A$, $\delta B$, and $\delta C$
in the effective fit basis. The widths are 0.2\% of the target
diagonal elements. These declared Gaussian scales are distinct from
a calibrated uncertainty for the composite calculation. The three
torsional predicates retain the published potential targets and
their Gaussian scales.

Transition groups were sampled within strata defined by upper-state
$J$, $K_a$ and multiplicity. Keeping groups intact and rounding within
strata gives 99 fitted lines from the 709-line training pool.
Both arms start from the archived checkpoint from the 709-line fit and use the same
basis, assignments, weights and 24 weak regularizers. They differ by
the addition of all six predicates to the second fit. The rotational
and torsional effects are assessed together. Both fits satisfy the
whitened local stationarity criterion, with data-Jacobian rank 30
out of 30. In the fit without the six predicates, the local
correlations of $\delta A$ with $f_{1K}$ and of $\delta B$ with
$V_{31J}$ are $-0.99940$ and $-0.99995$, respectively.
Table~\ref{tab:dmfb-composite-paired} gives the additive coefficients
and their signed departures in Gaussian scales.
Both fits use the same retrospective assessment of 176 excluded
lines. Forty-one of these share a pair of upper and lower rotational
labels $(J,K_a,K_c)$ with the 99 fitted lines when the torsional
species label is omitted.
The two complete fit records, the B3LYP field and the Keymaker
rotation calculation are archived under
\path{numerical_evidence/dmfb_composite_20261127/}.

\begin{table}[htbp]
\centering
\caption{2,4-Dimethylfluorobenzene refinements on the same 99 lines.
Coefficients and widths are in MHz. The signed distance $z$ is in
units of the stated width.}
\label{tab:dmfb-composite-paired}
\begin{tabular}{lrrrrrr}
\toprule
 & & & \multicolumn{2}{c}{Without predicates}
 & \multicolumn{2}{c}{With predicates}\\
\cmidrule(lr){4-5}\cmidrule(lr){6-7}
Parameter & Center & Width & Fit & $z$ & Fit & $z$\\
\midrule
$\delta A$ & 71.650 & 5.998 & -87.731 & -26.57 & 69.548 & -0.35\\
$\delta B$ & 7.420 & 2.570 & -1.627 & -3.52 & 5.844 & -0.61\\
$\delta C$ & 0.128 & 1.819 & -0.001 & -0.07 & 0.034 & -0.05\\
$\delta V_{31}$ & -914967 & 599585 & -70546 & 1.41 & 119875 & 1.73\\
$\delta V_{32}$ & -142701 & 89938 & 9284 & 1.69 & -15672 & 1.41\\
$\delta V_{12C}$ & 14960 & 29979 & 6843 & -0.27 & -12868 & -0.93\\
\bottomrule
\end{tabular}
\end{table}

\subsubsection{External assessment of the parameter scales}

The calibration defines a width as the RMS discrepancy between
an electronic-structure prediction and an independent spectroscopic
reference. For barriers we use absolute discrepancies, in
cm$^{-1}$. For quartics we use discrepancies divided by
$|p_{\rm QM}|$. Table~\ref{tab:si-external-qm-calibration} reports
the width from each full reference set. The coverage counts
come from estimates that exclude the assessed molecule, or both
methyl isomers of the assessed heterocyclic scaffold. The counts
describe these samples and carry no assumed Gaussian coverage.

For methyl barriers we use two external series. The first pairs
six B3LYP/aug-cc-pVTZ electronic $V_3$ coefficients with effective
spectroscopic $V_3$ values from Table~3 of
Ref.~\cite{Bruckhuisen2022}. It includes both positional isomers of
methylfuran, methylthiophene and methylpyrrole. The second uses the
17 methyl-bearing entries in rows 14--32 of Table~1 of
Ref.~\cite{Pereira2014MethylBarriers}, from the zero-point-corrected Gaussian-3 (G3)
differences (excluding entries 18 and 21). We keep the series
separate because their electronic levels and definitions of the
barrier differ. For the furan pair, the width estimated on the
other two scaffolds is 13.80~cm$^{-1}$. The 2- and 3-methylfuran
discrepancies are 44.20 and 8.85~cm$^{-1}$, or 3.20 and 0.64
times this width. Neither series calibrates the L2 barrier with
its zero-point correction or the 0.2~cm$^{-1}$ Gaussian scale in
the 2-methylfuran fit.

For semirigid quartics we use 50 pairs from Tables S31--S40 of
Ref.~\cite{Barone2020QuarticBenchmark}. The pooled scale compares
experiment and B3LYP-D3/SNSD predictions in the convention of
each source table. Eight of ten held-out molecules have all five
constants within three widths. For the separate operator widths,
we use the nine molecules reported in Watson's $A$ reduction.
A fixed width of $0.10|p_{\rm QM}|$ covers 44 of the 50
quartic coefficients at one width and 48 at three widths.
Seven of ten molecules have all five constants within one width,
and eight have all five within three widths. For the nine $A$-reduced
molecules, the one-width counts for $\Delta_J$, $\Delta_{JK}$,
$\Delta_K$, $\delta_J$ and $\delta_K$ are 9, 7, 8, 9 and 7,
respectively. These counts use the same fixed width for every
coefficient. The empirical widths apply to semirigid quartic
constants at the specified level.

For the same ten molecules, the rev-DSD-PBEP86-D3 columns of
Tables S31--S40 give pooled RMS discrepancies of 6.54\% with
jun-cc-pVTZ and 6.97\% with aug-cc-pVTZ. The fixed 10\% interval
contains 46 of 50 coefficients with either basis, and contains
all five coefficients in seven of ten molecules. The corresponding
5\% scale contains 40 and 39 coefficients, respectively. These
benchmarks compare equilibrium quartics with ground-state
spectroscopic fits for semirigid molecules. A separate reference
set would be needed for 3F12red and for the passive-mode quartics
projected into the two-coordinate fit. The transcribed values and
the molecule-excluded estimates are archived under
\path{numerical_evidence/lock_torsional_reference_20261210/}.

For H$_2$S, a fixed width of $0.20|p_{\rm QM}|$ covers seven
of seven ground-state and four of seven bending-state sextic
coefficients relative to the published spectroscopic fits. For
the dressed octics used as centers in the high-$J$ test, it covers
eight of nine and four of nine, respectively. All coefficients in
these four comparisons fall within three such widths. For use
before refinement, we set the minimum interval half-width in the Watson
coefficient convention to $10^{-8}$~cm$^{-1}$ for sextics and
$10^{-10}$~cm$^{-1}$ for octics. The sextic floor is below the
relative width of the smallest H$_2$S sextic in this comparison.
The octic floor has the same numerical value as the fitting-scale
floor in the high-$J$ refinement and
increases the one-width count for the bending state from four to
six. The high-$J$ fit itself uses the reported $30\%$ widths
with that floor. The quadrupole
example for $^{35}$ClCN uses spectroscopic input constants.
For a predicate centered on a revDSD quadrupole coupling constant,
the interval half-width is $10\%$ of its magnitude and the Gaussian
scale is $5\%$. For projected passive quartic corrections, the
half-width is $30\%$ of the calculated coefficient's magnitude,
with a 0.10~kHz floor. The Gaussian scale uses $15\%$ and 0.05~kHz.
For CCSD(T)-F12 barriers or comparable correlated calculations on
L1 geometries, the 10~cm$^{-1}$ half-width gives a Gaussian scale
of 5~cm$^{-1}$. Table~\ref{tab:2mf-barrier-predicates} lists
the Gaussian scales used in the barrier sensitivity scan.

For a fit to calibrated intensities or Stark data, the half-width
for an allowed revDSD permanent dipole component is the larger of
$5\%$ of its magnitude and 0.05 debye. The Gaussian scale is half
that value. The dipole
benchmark of Hait and Head-Gordon reports a regularized RMS
error of approximately 3.6--4.5\% for the best double hybrids
on molecular dipoles.\cite{HaitHeadGordon2018Dipoles} The
component widths are a working choice for this refinement. When
only field-free frequencies are fitted, the calculated dipole
enters the intensity prediction as a fixed input.

\begin{table}[htbp]
\centering
\caption{External widths and coverage assessed on excluded groups.
For methyl heterocycles the excluded group is the scaffold.}
\label{tab:si-external-qm-calibration}
\small
\begin{tabular}{lrrrr}
\toprule
Reference set & RMS width & Within one & Within two & Within three\\
\midrule
Methyl heterocycles, B3LYP/aug-cc-pVTZ & 21.58~cm$^{-1}$ & 5/6 & 5/6 & 5/6\\
Methyl barriers, G3 with zero-point energies & 76.87~cm$^{-1}$ & 9/17 & 17/17 & 17/17\\
Semirigid quartics, B3LYP-D3/SNSD & 9.89\% & 44/50 & 46/50 & 48/50\\
Semirigid quartics, revDSD-D3/jun-cc-pVTZ & 6.54\% & 45/50 & 47/50 & 48/50\\
Semirigid quartics, revDSD-D3/aug-cc-pVTZ & 6.97\% & 45/50 & 46/50 & 47/50\\
\addlinespace
$A$ reduction, $\Delta_J$ & 3.54\% & 7/9 & 8/9 & 8/9\\
$A$ reduction, $\Delta_{JK}$ & 8.63\% & 6/9 & 7/9 & 9/9\\
$A$ reduction, $\Delta_K$ & 13.83\% & 8/9 & 8/9 & 8/9\\
$A$ reduction, $\delta_J$ & 5.38\% & 6/9 & 8/9 & 9/9\\
$A$ reduction, $\delta_K$ & 14.12\% & 7/9 & 8/9 & 8/9\\
\bottomrule
\end{tabular}
\end{table}

Published coupled-cluster barriers for trans and gauche ethanol
are 3.114 and 3.400~kcal\,mol$^{-1}$ relative to their respective
minima. The spectroscopic ranges compiled with those calculations
are 3.31--3.55 and 3.58--3.805~kcal\,mol$^{-1}$.
\cite{Kirschner2018AlcoholBarriers}
These pairs document deviations of at least 0.196 and
0.180~kcal\,mol$^{-1}$ for that electronic surface. The two
conformers share a molecule, and the comparison juxtaposes
electronic barriers and effective spectroscopic estimates.
The 2-methylfuran barrier analysis uses a different, zero-point
corrected Hamiltonian. No common barrier width is inferred from
these unlike pairs.

\subsubsection{Matched Hamiltonian and independent line assessment for malonaldehyde}

Both refinements use the published CDMS Hamiltonian with 80 parameter
cards.\cite{Muller2024} The 24 dependent cards retain their original ratios to the
56 adjustable coefficients. The same 5019 component cards determine
the fit to 3464 measured features. Components of an overlapping
feature are averaged with their specified relative weights, normalized
within the feature. Both programs use the reported measurement
uncertainties to weight the feature residuals. The converged
coefficients are held fixed when scoring all 7952 components, including
the two excluded sets in Table~\ref{tab:si-malon-matched}.
The largest calculated component-frequency difference is 5.05~Hz,
consistent with the 10~Hz precision of the printed SPFIT frequencies.

\begin{table}[htbp]
\centering
\caption{RMS residuals in kHz for the same malonaldehyde Hamiltonian
and data. Both fits use only the training features.}
\label{tab:si-malon-matched}
\begin{tabular}{lrrr}
\toprule
Set & Features & \LOCK{} & SPFIT \\
\midrule
Training through $J=50$          & 3464 & 13.884 & 13.884 \\
Excluded through $J=50$          &  865 & 14.748 & 14.748 \\
Excluded at $J=51$--60          & 1152 & 25.320 & 25.320 \\
\bottomrule
\end{tabular}
\end{table}

The compiled \LOCK{} program assembles only the active bands of
the Wang symmetry blocks. Within each block, ordering the basis by
$K$ keeps the coupling matrix narrow. The program diagonalizes real
symmetric band matrices and reuses the accepted eigenvectors to build
the frequency derivatives. Median times from 20 interleaved full fits
on one thread of an Apple M3 Ultra, after two warm-ups per program,
are 0.0687~s for \LOCK{} and 0.1511~s for SPFIT, a factor of 2.20.
The times include reading the original cards, constructing the
Hamiltonian, fitting, and writing the programs' usual outputs.
SPFIT writes diagnostic tables for each iteration. \LOCK{} writes
the final coefficients, residuals, and component frequencies.

The independent Tanaka check uses the unambiguous resolved
P- and R-branch assignments from Table S-II, with both $K_c$
labels explicit. We match the six rotational labels and the
two tunneling labels to screen for duplication with the CDMS data.
All 42 of these rows are new relative to the CDMS list.
The archived \LOCK{} coefficients are held fixed and give an RMS
of 63.67~kHz on these lines.
The measurement source is
\href{https://doi.org/10.60893/figshare.jcp.29635760.v1}{the Tanaka supplement}.
The original files, comparison scripts and scored results are
identified in \path{numerical_evidence/lock_matched_comparisons_20261204/}.
This is an external check of frozen predictions against an existing
publication. The archived 80 predicted dimethylfluorobenzene
components still await measurements.

\subsubsection{Malonaldehyde data-transfer verification}
The contracted numerical model produced
is numerically identical to the reference model.  The
automatic hierarchy procedure, rerun from the three real fitted candidates,
again selects the octic Watson plus eighth-order reduced-axis model.  All
twenty-three numerical, physical-model, and provenance checks are recorded in
the complete end-to-end record.

\paragraph{Physical acceptability in paired malonaldehyde subsets.}
The full-rank sextic model with eighth-order reduced-axis couplings
was refined with and without predicates from the same archived
spectroscopic starting point. The five nested sampling fractions
were 10, 20, 40, 60 and 80\% of training transition groups within strata,
rounded up within each stratum. After grouping, this gave 588, 903,
1590, 2283 and 2970 measured features. The same 865 holdout and 1152
high-$J$ extrapolation features were assessed in every fit. The
high-$J$ data were excluded from parameter fitting and contributed to
operator selection for the production model. Five samples per
fraction and two full-data references give 52 converged fits.

The QM centers are the contracted tunneling gap, the six rotational
constants and the leading reduced-axis coupling. In the 25 paired
subset fits, all 200 parameter estimates per treatment are within
three declared Gaussian scales. The largest deviations are 0.765
and 0.764 widths without and with predicates, respectively.
The 32 higher-order coefficients use zero-centered regularizers
with assumed widths. The counts outside three such widths are
117 without the penalties and 114 with them, out of 800 estimates
per treatment. These counts indicate sensitivity to the assumed
regularization scale. The QM-centered comparison identifies no
low-order parameter departure for these sample sizes and starting
assignments. The complete parameter comparisons are available in
\path{numerical_evidence/qm_acceptability_20261127/parameter_plausibility.json}.

\paragraph{Pilot assessment of rotational-constant error scales.}
We estimated relative root-mean-square scales of 0.0761\% for the
bond-corrected Pisa composite scheme (BPCS) on ten training systems
and 0.0484\% for the double-hybrid composite on four aromatics.
The former training set uses the semiexperimental equilibrium constants
in Tables I, II and IV of Uribe \emph{et al.}%
\footnote{\href{https://doi.org/10.1063/5.0216384}{J. Chem. Phys. 161, 014307 (2024).}}
The aromatic training set uses the semiexperimental constants in Tables 2
and 3 of the azulene study by Uribe \emph{et al.}%
\footnote{\href{https://doi.org/10.1021/acs.jpca.4c05138}{J. Phys. Chem. A 128, 10474--10488 (2024).}}
The scale for each assessment constant is the corresponding relative
width multiplied by the magnitude of the QM constant. These
bond-corrected benchmarks do not include a direct PCS2 assessment.
The prescribed L2 interval transfers the scale of these comparisons
to ground-state constants with PCS2 equilibrium geometries.

The monoterpene assessment uses the semiexperimental $A_e,B_e,C_e$
values for $\alpha$-pinene, $\beta$-pinene, verbenone, verbenol g$+$,
myrtenal a and myrtenol ac$+$~g$-$ in Table VI of the monoterpene study.
All six share a scaffold. The aromatic assessment uses the ground-state
$A_0,B_0,C_0$ of indene and 1$H$-phenalene, with the archived vibrational
corrections added to the QM equilibrium constants. The sources are the
indene spectroscopic fit of Burkhardt \emph{et al.}\cite{Burkhardt2021Indene}
and the Taurus Molecular Cloud 1 (TMC-1) column in Table 1 of Cabezas \emph{et al.}%
\cite{Cabezas2025Phenalene}

With $z=(p_{\rm ref}-p_{\rm QM})/\sigma_{\rm QM}$, the assessment
root-mean-square values of $z$ are 1.163 and 0.518. These describe
the residual scale relative to the training width, without setting a
coverage probability. At one, two and three widths, the numbers of
monoterpenes with all three constants covered are 3/6, 5/6 and 6/6.
The corresponding counts for the aromatics are 2/2 at each width.
The exact binomial 95\% intervals for the $3\sigma_{\rm QM}$ coverage are
0.541--1 and 0.158--1 under an independent-molecule assumption.
Reference-value uncertainty contributes to the empirical discrepancies,
with no separate estimate of its contribution to the scale.
If a class factor is used for screening, the threshold is
$3\max(1,k_c)\sigma_{\rm QM}$. Neither pilot factor enters the fits
reported here. Shared scaffolds restrict the
interpretation of these intervals. The archived input and
\path{numerical_evidence/qm_acceptability_20261127/rotational_calibration_results.json}
give the partition and standardized-residual inputs.

The 2-methylfuran barrier comparison in
Table~\ref{tab:2mf-barrier-levels} gives an independent spectroscopic
estimate for comparison with electronic structure plus zero point.
The weights in Table~\ref{tab:2mf-barrier-predicates} are sensitivity
settings. The levels in Table~\ref{tab:2mf-barrier-levels} concern the
same molecule and therefore count as one reference system. Establishing
a common width for barriers and the other parameter classes requires
independent comparisons using the same physical definition and a
declared uncertainty scale.

\subsubsection{High-J reference and state-identity checks}
A complete rho-axis qualification then uses all 17,894 assigned
2-methylfuran transitions through $J=70$ and 21 active parameters.  The
contracted $K$ solver obtains an observed-line RMS of $0.108845\MHz$, has
numerical rank 21, and leaves no residual above $1\MHz$.  Recomputing every
transition from the saved parameter record changes a frequency by at most
$1.42\times10^{-7}\MHz$. A paired-ladder avoided-crossing audit removes four
exchanged high-$J$ E-doublet assignments. An unregularized full-rank
continuation with one refreshed analytic Jacobian and two reused-Jacobian steps
gives a LOCK--BELGI calculated-frequency RMS of $0.000468\MHz$. The LOCK and
published BELGI frequencies give respectively $0.108824$ and $0.108823\MHz$
against experiment. Because both columns used to reconstruct the published
BELGI frequencies are printed to 1 kHz, this establishes equivalence at the
resolution of the available data.
As an independent state-identity check, direct overlap tracking between two
fitted parameter points was applied to the $J=68$--70 blocks.  The mean squared
overlap in the selected clusters is 0.9810 and the subset differential decreases from $0.5453$ to
$0.4781\MHz$.  The remaining difference shows why local overlaps complement,
rather than replace, the global transition-network ladder optimization needed
at avoided crossings.

The higher-order rho-axis-method (RAM) implementation is table driven. Each term is
identified by the RAM36 indices $(k,n,p,q,r,s,t)$ and assembled as the
Hermitian half-sum of an ordered monomial and its adjoint. This representation
supports arbitrary momentum order and cosine or sine torsional harmonics while
rejecting time-reversal-odd terms before Hamiltonian assembly. Representative
$J^2$, $p_\alpha^2$, $p_\alpha J_a$, $J^2\cos(3\alpha)$,
$p_\alpha^3J_a$, and $p_\alpha J_b\sin(3\alpha)$ terms pass Hermiticity and
reverse-order tests; an injected $J^2$ term also gives the analytic
$cJ(J+1)$ shift in the contracted solver.

\subsubsection{Equivalent-rotor spin and symmetry checks}
In the production LOCK basis, the full $G_{36}$ action is
Fourier transformed onto the contracted two-top DVR.  A 27-dimensional
two-top--rotation test resolves all nine irreps with a Hermiticity defect of
$1.94\times10^{-13}\MHz$; the $a$, $b$, and $c$ dipoles transform as
$A_2A_1$, $A_1A_2$, and $A_2A_2$, respectively.  The explicit 64-function
product-spin representation independently decomposes into all nine complex
irreps with maximum orthogonality error $1.1\times10^{-15}$.

\subsubsection{Malonaldehyde molecular-coordinate and field reconstruction}
The complete geometry-to-spectrum handoff was rerun after introducing the
general LAM contract.  ORACLE identifies the $C_{2v}$ point group and the
order-four permutation--inversion action directly from the geometries, while
SMITH supplies the nonperiodic proton-transfer and transverse-relaxation
coordinates.  Transferring the potential, coordinate definitions,
rotational metric, and dipole surface through the general interface changes
every grid value by exactly zero.  The four source DVR levels are reproduced
within $9.5\times10^{-11}\cm$, and the constant-mass reassembly within
$6\times10^{-11}\cm$.  The automatically constructed molecular model reproduces the supplied
constant-mass DVR levels and rotational representation. The SI reports the
independent reconstruction checks.

\subsubsection{Rotational-tunneling data-path verification}
The public rotational-tunneling archive associated with DOI
\href{https://doi.org/10.5281/zenodo.23365308}{10.5281/zenodo.23365308} supplies
the scan and molecular data used for a full data-path test.  A compact frozen
fixture is built from that archive with file identities and provenance.  In a
synthetic recovery experiment based on the archived surface, 89 assigned
transitions determine independent scales for $V$, $F$, $\rho$, and $R$.  All
four scales are recovered within $3\times10^{-8}$ of unity and the final RMS is
approximately $2.2\times10^{-7}\MHz$.  The very small residual is expected for
a self-consistency recovery; its role is to detect data-layout, contraction,
assignment, or derivative regressions rather than to measure experimental
accuracy.

\subsubsection{2-methylfuran molecular constraints and excluded lines}

The molecular refinement uses the B3LYP/aug-cc-pVTZ field and
53 measured 2-methylfuran frequencies. A fixed split contains 34 training
and 19 held-out rows. This seven-parameter case is distinct from the earlier
sixteen-parameter 39/14 screening example and from the full 17,894-line RAM
benchmark. Structural input consists of published QM inertia constants and
an internal-axis direction; the potential is the published Fourier torsional
surface. No new electronic calculation or Cartesian reconstruction is made.
Experimental intensities are absent from this set.

The declared budget is 30 additional fit evaluations, with three preliminary
checkpoint-resume evaluations followed by seven in the adopted calculation.
The adopted configuration uses all 48 Fourier functions on its existing
48-point grid. It contains seven explicit QM predicate rows and no variable
priors duplicating those data. The shared native solver and trust-region
optimizer are unchanged. The final solve takes 2.53 s on the recorded local
host, a workload timing rather than a portable performance guarantee.

Table~\ref{tab:final-molecular-parameters} reports the molecular inputs and their fitted shifts.

\begin{table}[htbp]
 \centering
 \caption{Physical inputs and final seven-parameter molecular refinement.
 The last column uses the declared QM predicate uncertainty, rather than an
 experimentally calibrated error of the electronic model. $F$ is at its
 lower bound; the other six directions define the conditional covariance.}
 \label{tab:final-molecular-parameters}
 \begin{tabular}{llrrr}
 \toprule
 Parameter & Unit & QM input & Refined & Shift/$\sigma_{\rm QM}$\\
 \midrule
 $A$ & MHz & 8871.678 & 8790.7014 & $-0.304$\\
 $B$ & MHz & 3548.740 & 3542.8158 & $-0.056$\\
 $C$ & MHz & 2575.200 & 2565.3751 & $-0.127$\\
 $F$ & MHz & 170257.0 & 136205.6 & $-4.000$\\
 $\rho_a$ & 1 & 0.05473226 & 0.05522663 & $0.090$\\
 $V_3$ & cm$^{-1}$ & 376.120 & 321.6480 & $-0.724$\\
 $V_6$ & cm$^{-1}$ & $-1.490$ & $-5.9677$ & $15.026$\\
 \bottomrule
 \end{tabular}
\end{table}

The training RMS changes from $283.025337$ to $3.910541\MHz$ and the
held-out RMS from $249.210498$ to $3.361431\MHz$, an approximately
74-fold held-out improvement. Both experimental and augmented Jacobians have
rank seven. The remaining bounded Gauss--Newton correction has joint
whitened norm 0.001240 and maximum line displacement
$0.000676\sigma$, below the predeclared 0.1 and $0.01\sigma$ stationarity
tolerances. The minimum recorded principal overlap is 0.999999999800.
Stationarity is not equated with measurement-level model adequacy.

The final 48-point representation is compared at unchanged parameters with
72 points and all 72 LAM functions. The maximum frequency difference is
$1.06171\times10^{-7}\MHz$, below the $0.01\MHz$ numerical budget.
The corresponding training and held-out RMS values are unchanged at the
quoted precision. An independently rebuilt prediction from the serialized
restart differs by zero at recorded precision; checkpoint and linearization
parameter vectors equal the accepted final values. This joint refinement
difference is a numerical estimate, not a rigorous global bound.

At the fitted parameters, retaining only nine internal states changes
the frequencies by up to $40.151508\MHz$. The reported fit uses the
converged contraction.

The residual remains far above the $0.1\MHz$ experimental uncertainty.
$F$ reaches 0.8 of its QM value and $V_6$ moves by about 15 working QM
standard deviations. These shifts diagnose compensation for missing model
physics or convention differences, and do not independently validate the
refined QM quantities. The uncertainty decomposition conditions on the
active value of $F$; the QM contribution to the free-direction variance of
$V_6$ is approximately 50.8\%. Conditional local 95\% intervals cover
0/19 held-out frequencies. These intervals exclude physical-model
discrepancy; the separate calibration assessment below does not alter this
frozen fit or enlarge its parameter errors. The frozen result is therefore
a numerically qualified exploratory refinement, not a measurement-accuracy
molecular fit or an experimental-intensity validation.

The complete record is in
\path{numerical_evidence/final_molecular_closure_20261020/REPORT.md}, with
molecular inputs, linearization, residuals and QM-to-fit parameter table.

\section{Numerical convergence and operator verification}
\subsection{Symmetry, coordinate and molecular-data checks}

The $G_{36}$ symmetry test transforms the two-top Fourier representation
to the primitive grid before contraction.

The test contracts the representation with the internal eigenvectors
and resolves all nine irreducible species in the $J=0,1$ blocks; the maximum Hermiticity defect is
$1.94\times10^{-13}\,\mathrm{MHz}$.  Its $a$-, $b$-, and $c$-type dipoles
transform as $A_2A_1$, $A_1A_2$, and $A_2A_2$.  The multidimensional SMITH--LOCK
fixture retains a positive full kinetic metric and has a maximum eigenpair
residual of $5.40\times10^{-8}\,\mathrm{MHz}$.  The molecular extension uses
the 117-point DCOOH--HCOOH grid for the proton-transfer coordinate and
transverse mode 2.  Its metric remains positive, but the splitting and boundary
population fail the declared convergence gate; no molecular splitting is
therefore reported from this finite domain.

\paragraph{Dimethyl ether with a common ERHAM Hamiltonian.}
The Cologne Database for Molecular Spectroscopy catalog entry 046514
contains 45,654 predictions through $J=80$. The experimental line list
and uncertainties come from Table A.1 of the published analysis.\cite{Endres2009}
We reconstruct the ground-state Watson $A$-reduced Hamiltonian and
its rotational tunneling terms from the published parameters.
The six ordinary octic operators are encoded as the $q=(0,0)$
terms in the Fourier expansion, with the corresponding normalization
in each program. The two programs use all 34 variables, including the two linked
$\rho$-axis parameters, on the same 6830 components through $J=70$.
For this benchmark we use the arithmetic mean of the computed
frequencies for each unresolved feature, with inverse-variance fitting
weights from the reported measurement uncertainties. The shared
blend convention defines a new fit to the published observations.
Table~\ref{tab:si-dme-erham-matched} gives the results for the
2941 measured features.

\begin{table}[htbp]
\centering
\caption{Dimethyl ether fit using the same Hamiltonian, 34 parameters,
observations and weights.}
\label{tab:si-dme-erham-matched}
\begin{tabular}{lrr}
\toprule
Quantity & \LOCK{} & ERHAM \\
\midrule
Feature RMS (kHz) & 156.7064 & 156.7071 \\
Weighted residual standard deviation & 1.451762 & 1.451762 \\
Median time for five cycles (s) & 18.23 & 21.00 \\
\bottomrule
\end{tabular}
\end{table}

The compiled ERHAM V16g-R3 reference and the native \LOCK{} fit
start from the same constants. At those constants the maximum
component frequency difference is 49.98~Hz. After five refinement
cycles it is 50.38~Hz. The root-mean-square component difference is
29.18~Hz, consistent with the resolution of the printed reference.
The \LOCK{} solver projects the prolate rotational reference into
four Wang symmetry sectors and constructs the analytic torsional
derivatives along the active matrix bands.

With one thread of an Apple M3 Ultra, the median of three interleaved
runs after a warm-up pair is 18.23~s for \LOCK{} and 21.00~s for ERHAM,
a factor of 1.15. The measurements include startup, reading the
prepared input, five fit cycles and writing the programs' usual
outputs. ERHAM writes line tables at each cycle and \LOCK{} writes
the final line results and the fit history.

The separate \LOCK{} fit uses computed 300~K $b$-type relative
strengths to weight the components. It gives a $0.16601\MHz$
feature RMS and $0.70616\MHz$ component RMS. The median linearized
component uncertainty is $0.00544\MHz$ and the 90th percentile is
$0.02048\MHz$, from the covariance including the analytic
$\rho$-axis derivatives. The Wang sectors also reproduce the
dense eigenvalues through $J=80$ within $7.2\times10^{-7}\MHz$.

The non-equivalent-top qualification imports the published
2,4-dimethylfluorobenzene values $A=2927.5$, $B=1277.53$, and $C=909.3679$ MHz,
$\rho=(0.012953,0.018843)$, and rho-axis angles $(132.97,12.29)^\circ$.
\cite{Khemissi2024} The five reported species (00), (10), (01), (11), and (12) are exercised at
$J=0,5,12,20$.  The largest Hermiticity defect is zero at printed precision,
the smallest pairwise spectral separation is 0.979 MHz, and the largest
analytic--finite-difference motion derivative discrepancy is
$1.1\times10^{-6}$ MHz.  Effective Fourier coefficients in this audit are
declared probes, so the record does not claim reproduction of the 885-line
BELGI-C$_s$-2Tops fit.

The subsequent all-line nonlinear audit uses 81 contracted two-top functions
and 200 requested roots per $J$ block.  Direct product-symmetry assembly agrees
with the full $J=12$ diagonalization within $1.9\times10^{-8}$ MHz.  Twenty-four
Hamiltonian evaluations reduce the 885-line RMS from 94.896 to 63.712 MHz, with
a 458.584 MHz largest residual and full numerical rank (8/8).  The optimizer
does not meet its convergence criterion, so the archived result has status
\texttt{failed} and qualification \texttt{not\_equivalent}; it is an explicit
negative test of the low-order parameter subset, not a BELGI reproduction.

\subsubsection{Frequency checks and timings for two internal rotors}
The general ordered-product model replaces the eight-parameter negative test
by 30 adjustable parameters and 50 operator words. With the fixed 709/176
split, six QM predicates, and declared weak priors, the 401-function,
$39\times39$ calculation gives training/validation/all-line RMS values of
4.85184/3.77857/4.65814 kHz. Its 100-evaluation optimizer result has status
\texttt{failed} because the evaluation limit was reached. A subsequent
frozen-contraction checkpoint reaches 4.84020/3.77620 kHz after 14 recorded
residual evaluations; convergence had not been certified at that stage. The
final shared-LM continuation is reported below.
The stopping history, finite-basis qualification, and fit quality are separate
pieces of evidence; none changes the optimizer status retrospectively.

At the completed 100-evaluation parameter vector the numerical checks are:
\begin{center}
\begin{tabular}{lrr}
\toprule
Comparison over all 885 lines & Maximum change (Hz) & RMS change (Hz)\\
\midrule
Fourier vs DVR, 401 functions & 0.03865 & 0.01104\\
Fourier 401 to 481 functions & 0.65635 & 0.12067\\
Grid $39^2$ to $45^2$, 481 functions & 0.08848 & 0.01968\\
$J,K$ contraction, 24 functions/sector & 681.30 & 98.80\\
$J,K$ contraction, 30 functions/sector & 30.47 & 6.090\\
$J,K$ contraction, 36 functions/sector & 2.475 & 0.4864\\
\bottomrule
\end{tabular}
\end{center}
The last three rows compare with the uncontracted 401-function calculation;
the counts are per $K$ and exact translation sector. Cached solution times
are 10.78 s for the reference and 5.78, 7.33, and 9.12 s for the three
contractions, respectively. They quantify the cost--accuracy trade-off on
this molecular workload.

A separate synthetic unequal-two-rotor benchmark at $J=12$ uses 1521 grid
functions, partitioned into nine 169-dimensional sectors, and retains 401
LAM functions. Sector-first Fourier preparation takes 0.07643 s instead of
3.031 s for the DVR reference (39.66 times faster), with a maximum level
difference of 0.0326 Hz. In the 10025-dimensional coupled space, retaining
30 functions per $K$ and sector gives a 2.69-fold cached-solve speedup with
a maximum level change of 1.93 Hz. These are same-host, one-BLAS-thread
measurements for the declared synthetic Hamiltonian, not molecular speed
predictions or comparisons against external spectroscopy programs. The
associated 142-test qualification passed, including mixed-coordinate,
non-Abelian, derivative, tracking, and omitted-root checks. Report names,
source digests, model parameters, and measured timings are retained in
\path{numerical_evidence/}.

\subsubsection{Independent checks on intensities and uncertainties}
\paragraph{Refits with the two-standard-deviation convention.}
Table~\ref{tab:two-sigma-replay} reports soft Gaussian refits with
$\sigma_k=\Delta_k/2$ and signs expressed in units of the interval
half-width $\Delta_k$. The assignments, training and assessment
partitions, line weights, QM centers and operator sets remain fixed.
Case-specific half-widths are retained for inputs outside the
composite prescription. For H$_2$S the octic half-width is the
prescribed 20\% with the $10^{-10}$~cm$^{-1}$ floor. The
propanediol comparison retains its 4D tunneling operator and the
original bounds on the two passive quartic scale factors, while
halving their Gaussian scales and those of the rotational predicates.

\begin{table}[htbp]
\centering\small
\caption{Spectroscopic parameters outside their two-standard-deviation
intervals after refitting. Ratios are signed displacements divided by
the interval half-width. RMS values use the assigned lines.}
\label{tab:two-sigma-replay}
\begin{tabular}{@{}p{0.25\linewidth}p{0.46\linewidth}p{0.23\linewidth}@{}}
\toprule
Molecule & Parameters outside the interval & RMS (MHz)\\
\midrule
2-Methylfuran, coupled & $\delta_J$ ($-1.59$) & 1.5185 fitted\\
2-Methylfuran, reduced & $F$ ($-4.00$, at lower fit bound), $V_6$ ($+5.66$) & 3.358 excluded\\
2,5-Dimethylthiophene & $\delta_K$ ($+3.78$) & 0.00370 excluded\\
Dimethylfluorobenzene & $\delta V_{31}$ ($+1.70$), $\delta V_{32}$ ($+1.43$) & 0.00741 excluded\\
1,3-Propanediol, B3LYP centers & $A_0$(I) ($-1.50$), $A_0$(II) ($-1.04$), $B_0$(II) ($+2.08$) & 0.9644 fitted\\
1,3-Propanediol, revDSD centers & None. Maximum $|d|/\Delta=0.74$ & 0.9644 fitted\\
Malonaldehyde & Seven torsion--rotation terms across the subsets, maximum $|d|/\Delta=29.39$ & 1.633 median high-$J$ excluded\\
H$_2$S, ground and bend & None. Maximum $|d|/\Delta$ of 0.73 and 0.62, respectively & 780.08 and 7401.54 excluded\\
HO$_2$, $B$ and $C$ & None across the three half-widths. Maximum $|d|/\Delta=0.74$ & 0.2049 excluded at $\Delta=50$~MHz\\
Acetone & None. Maximum $|d|/\Delta=0.25$ & 5.276 fitted, 3.414 excluded\\
\bottomrule
\end{tabular}
\end{table}

In dimethylfluorobenzene, the three diagonal rotational corrections
are within 0.23 interval half-widths and the paired excluded-line
RMS is 7.41~kHz, compared with 9.73~kHz in the spectral-only arm.
The remaining displacement is in the torsional potential. In
propanediol the RMS on 84 lines is 0.964~MHz with either set of
PCS2/VPT2 centers. With the tunneling gaps fixed, the shift
of $B_0$ of conformer II changes from $+8.05$~MHz with the
B3LYP center to $-0.97$~MHz with the revDSD center. The two
passive quartic scale offsets reach the same prescribed bounds.
Table~\ref{tab:si-propanediol-revdsd-fit} lists the six shifts
relative to each set of centers.

For malonaldehyde, the 25 subsets and the full training set use
40 parameters per fit. There are 179 departures among the 1040
parameter entries, all involving
$F_{J}$, $F_2$, $F_{KK}$, $F_{JK}$, $F_{2J}$, $F_{JKK}$ or $F_{JJK}$
in the $ab$ channel. The largest displacement is in $F_{JKK}$
for a 10\% training subset. The full training fit still has
seven departures in these terms, with a maximum ratio of 24.34.
Over the 25 subsets, the median RMS is 0.138~MHz for the
within-range excluded lines and 1.633~MHz for high-$J$ lines.
These results concern the sextic model with eighth-order
torsion--rotation terms used for the paired comparison.

For the independent intensity audit, the byte-identical VizieR
J/ApJS/190/315 table is stored with its uncompressed SHA-256 digest.  The
selection rule is fixed before comparison: unblended, explicitly assigned
$v_t=0$ A-species transitions with $J\le12$.  For 213 lines, LOCK gives a
log-strength Pearson coefficient 0.9999869 and median normalization ratio
1.0005705.  The median and 95th-percentile absolute relative discrepancies
after reporting that normalization diagnostic are 0.001382 and 0.009942.

Three quantum-chemical-to-fit records define the uncertainty scope.  The
2-methylfuran validation RMS changes from $5.526$ to
$5.529\,\mathrm{MHz}$ in the small predicate test, despite full rank.  For
2,5-dimethylthiophene, higher-order operators reduce the excluded-set RMS from
$3.543$ to $1.353$~kHz within LOCK. The excluded set was inspected during
development.  The selected
malonaldehyde model has $0.06070\,\mathrm{MHz}$ holdout RMS, with 56
experimentally determined and two predicate-regularized directions.  These
different outcomes are retained to distinguish numerical functionality from
predictive validation.

The consolidated uncertainty audit applies the same rule to all four cases:
covariances and predictive intervals are called calibrated only when held-out
standardized residuals support their nominal coverage.  The 2-methylfuran
record shows that experimental uncertainty is not reproduced, the 2,5-dimethylthiophene
predicate widths remain model-discrepancy assumptions, and the malonaldehyde
high-$J$ extrapolation weighted RMS of 26.779 shows that measurement uncertainty alone
does not include Hamiltonian truncation error.

Recorded internal LOCK speedups are 1.99 for cached RAM36 assembly, 2.67 for
four-worker RAM36 blocks, 12.12 for compiled RAM36 derivatives, and 1.42 for
the multi-LAM Jacobian.  Each timing has an exact or tolerance-based numerical
parity gate.  They are same-code-path measurements on the recorded host and
are not cross-machine speed claims against SPFIT, XIAM, ERHAM, BELGI, or
RAM36.

\subsection{Confinement, physical support and solver checks}

The polynomial VSCF preflight sums the harmonic, one-mode, active--contracted
and contracted--contracted terms before checking the contracted potential at
each supplied path and active-grid point. A negative or odd dominant axis
term is rejected. For positive pure leading terms $a_i|q_i|^{d_i}$, a mixed
monomial with $w_i=\alpha_i/d_i$ and $\sum_iw_i=1$ satisfies
\begin{equation}
 |c_{\bm\alpha}\bm q^{\bm\alpha}|
 \leq |c_{\bm\alpha}|\prod_i a_i^{-w_i}
       \sum_i w_i a_i|q_i|^{d_i}.
\end{equation}
Strictly positive remaining margins provide a sufficient confinement
certificate. Positive mixed terms with only even powers do not weaken it;
terms of lower weighted degree are asymptotically dominated. Indefinite
higher-weight terms or a failed sufficient test are reported as uncertified,
without claiming that every such potential is unbounded. No coefficients
are clipped. The test does not establish confinement between untested active
or path points, modal convergence, or electronic-structure accuracy.

Finite-support potentials use sine-DVR kinetic matrices and the existing
pair VSCF solver. Potentials and properties remain inside their supplied
supports. Tensor averaging uses the same modal states, including averaging
the full kinetic quadratic form before its rotational reconstruction.
Numerical mesh, physical support, boundary density and fixed-point residual
are separate diagnostics. Acquisition uses a cumulative budget and small
selected batches, reuses existing scalar energies and limits each attempt.
Independent energy controls and numerical route validation precede further
acquisition; a diagnostic failure does not trigger an unlimited campaign.

The general observable policy is implemented by
\texttt{observable\_qualification\_policy} and consumed by
\texttt{qualify\_lam\_accuracy}. The exploratory accuracy is supplied as
input; precision refinement instead uses experimental uncertainty.
Coupling selection compares physically complete blocks against a stable
supplied reference and does not use experimental residuals as its selection
score. At a confinement boundary, local uncertainty derivatives use
second-order one-sided stencils, checked at $h$ and $h/2$, rather than
entering an uncertified potential. The boundary is reported; neither this
local derivative nor a supplied covariance certifies a Gaussian model
across the boundary. Calibrated QM covariance requires independent evidence.

The archive includes the general procedure, the final regression record,
the benchmark reports and their source identities. The frozen qualification
ends at the declared use and budget; it does not require further QM points.

\subsection{Operator and molecular-field verification}

\subsubsection{Operator, molecular-path and implementation checks}

The test hierarchy begins below the molecular examples.  Exact angular-momentum
limits test isotropic spin--rotation energies; Cartesian tensor rotations test
spectral covariance; three-nucleus calculations test coupling-order invariance
of both energies and total intensity; and three equivalent spin-one-half nuclei
recover two $I=1/2$ multiplets and one $I=3/2$ multiplet, spanning all eight
product functions.  Python and compiled assembly paths must give the same
eigenvalues.  Every dense block is checked for Hermiticity before
diagonalization.

The archived rectilinear and curvilinear H$_2$S tensors test the complete
molecular path. At sixth vibrational order and angular degree eight,
all 21 centrifugal constants for the ground and bending states reproduce
the standalone within $1.8\times10^{-17}$~cm$^{-1}$. Rotational levels
at $J=0,1,2,5,10$ agree within 0.05~Hz. This connects tensor construction,
angular reduction and the native rotational solver (SI).

The coupled-spin checks include $S=0,\tfrac12,1$ with multiple nuclei,
comparison with a Wigner construction and invariance to internal-basis phases.

Physical-response checks cover Cartesian-to-metric
chain derivatives, transported Hamiltonian and dipole derivatives, and a
synthetic fit through the physical surface adapter. Other controls exercise
accepted-point reconstruction, a strength failure despite an acceptable
frequency budget, and unidentified prediction directions. These tests use
small analytic systems and do not add an experimental molecular result.

The sparse Hellmann--Feynman test used 32 derivative operators, 20
nonzero diagonal elements per operator, a basis of 256, and 128 eigenstates.
On the recorded Apple arm64 host, the Python and C++ results differed by only
$2.78\times10^{-17}$; median times were 0.02161 and 0.003324 s, respectively,
for a speedup of 6.50.  This number characterizes the stated sparse workload
and is not used as a correctness gate on other machines.

The reference-scope verification includes
two distinct numerical boundaries.  First, the exact $G_{36}$ action is
transformed into the primitive two-rotor grid, contracted with the production
DVR eigenvectors, and combined with the $|J,K\rangle$ action before block
diagonalization.  The $J=0,1$ qualification resolves all nine irreducible
species with a maximum Hermiticity defect of
$1.94\times10^{-13}\MHz$.  The body-fixed dipole components transform as
$A_2A_1$, $A_1A_2$, and $A_2A_2$ for $a$, $b$, and $c$, respectively, so
transition selection follows directly from the same character table.  The
public Endres \textit{et al.} assigned-line table is normalized as
6830 observed components through $J=70$, with individual uncertainties, all
four torsional species, blend identities, and a frozen train/validation/test
partition.  The native ERHAM expansion fits all components with an RMS of
$0.70616\MHz$.

Second, SMITH represents a two- to four-dimensional nonperiodic manifold
by its Cartesian geometries, energy tensor, and full coordinate-dependent
kinetic metric.  LOCK interpolates the entire metric, including off-diagonal
elements, into the product DVR.  A curvature-weighted soft-mode criterion
selects transverse coordinates and records both eigenvalues and scores.  On a
two-dimensional numerical fixture the metric remains positive definite and
the maximum eigenpair residual is $5.40\times10^{-8}\MHz$.  The chosen metric is checked for positive definiteness throughout the retained domain.

\section{Optional model reductions and statistical extensions}
\noindent\textbf{Experimental validation is not established for these extensions.}
The higher-order reductions are tested against specified numerical
Hamiltonians and analytic or synthetic controls. The Gaussian-process
residual model has only the limited retrospective calibration reported
below. These checks document implementation and model behavior; they are
not evidence of calibrated predictive coverage or improved molecular
accuracy from the optional methods.

\subsection{Higher-order reduction and residual-based inference}

\subsubsection{Residual inference: limited retrospective evidence}

Parameter uncertainty and inadequacy of the Hamiltonian are distinct.
Following the model-discrepancy viewpoint,\cite{KennedyOHagan2001} LOCK
calibrates a correlated residual model on observations excluded from the
physical fit. Quantum labels such as $J$, $K$, and LAM state describe the
residual structure; distinct transition families have independent kernel
blocks. Physical fitting, discrepancy calibration, and final assessment use
disjoint whole blocks of transitions. Kernel length scales are either
specified in advance or determined from calibration features alone; the
amplitude is estimated using only calibration residuals.

The Gaussian-process calculation\cite{RasmussenWilliams2006} jointly
conditions the known residual covariance and the discrepancy covariance.
It retains experimental errors, propagated parameter errors, and their
cross correlations, without adding parameter uncertainty twice. Physical
Hamiltonian frequencies remain the reported centers: a conditional residual
mean enlarges the interval rather than silently correcting the spectrum.
An interpolation interval is supported only inside the convex hull of the
calibration features of the same transition family. Predictions outside
this domain are explicitly marked as extrapolations. These are conditional
Gaussian diagnostics, excluding hyperparameter uncertainty, rather than a
joint Bayesian determination of the Hamiltonian and model discrepancy.

A separate order-statistic diagnostic uses maximum standardized residuals
within declared calibration blocks. At 95\%, at least 19 blocks are needed
for a finite quantile. Exchangeability of these block scores must also be
justified; quantum labels and retrospective coverage do not establish it.
Thus this diagnostic does not by itself provide a conformal coverage
guarantee.\cite{ShaferVovk2008} Numerical envelopes, when available, remain
separate from statistical standard uncertainties. The Supporting Information
gives the conditioning equations and a bounded molecular assessment.

The covariance can also guide further QM work. For a candidate energy or
coordinate-gradient calculation with parameter sensitivity $A$ and noise
covariance $R$, the expected local covariance after adding that calculation is
\begin{equation}
 C_{\rm new}=C-CA^T(ACA^T+R)^{-1}AC.
\end{equation}
Candidates are ranked by the reduction of
$\mathrm{tr}(WJ_\nu C J_\nu^T)$ per declared cost, where $J_\nu$ contains the
sensitivities of the target frequencies. Selection therefore addresses
spectroscopic information, within the supplied linearized uncertainty
model. The calculation keeps correlations between candidate observations
when supplied, including those from a shared reference energy. Fourier PES
fields give both energy-difference and coordinate-gradient design rows;
SMITH can provide the corresponding geometries. This approach connects
variance-based active learning\cite{Cohn1996} with adaptive molecular PES
construction,\cite{Artiukhin2023} using the intended spectrum to define the
selection criterion. It produces proposed QM jobs and requires their actual
results before any PES update.

\subsubsection{Higher-order reduction: numerical controls}

The reduction can be extended beyond second order without treating angular
momenta as commuting variables. Let $P$ span a complete retained LAM
manifold and $Q=1-P$. A wave operator $\Omega=P+\chi$, with $\chi=Q\chi P$,
satisfies the decoupling equation
\begin{equation}
 QHP+QHQ\chi-\chi PHP-\chi PHQ\chi=0.
\end{equation}
Expanding this equation in ordered angular-momentum products gives the
external-space amplitudes recursively. The Hermitian effective Hamiltonian is
\begin{equation}
 H_{\mathrm{eff}}=M^{-1/2}\Omega^\dagger H\Omega M^{-1/2},
 \qquad M=P+\chi^\dagger\chi .
\end{equation}
This canonical construction is related to established effective-Hamiltonian
methods.\cite{Lowdin1951,Bravyi2011} Exact degeneracies are closed within
$P$ before elimination; only external-space gaps enter the recurrence.
Operator order and the size of the external LAM space are independent
approximations and must be qualified separately.

With spin, a complementary reduction starts directly from the native
Wigner-coupled Hamiltonian at fixed $F$. Triangle and parity rules determine
all allowed $N$ values and intermediate nuclear-spin paths automatically.
The same angular producer used for the full calculation supplies anisotropic
spin--rotation, zero-field, spin--LAM, quadrupolar, electron--nuclear and
nuclear pair interactions, including their coordinate-dependent fields.
No separately supplied angular factors are required. Within a retained and
external partition, the complete diagonal blocks, including their spin
interactions, define $H_0$; only their mutual coupling is expanded:
\begin{equation}
 \begin{aligned}
 H(\lambda)&=H_0+\lambda V,\\
 H_0&=PHP+QHQ,\qquad V=PHQ+QHP.
 \end{aligned}
 \label{eq:fixed-f-reduction}
\end{equation}
The physical coupling corresponds to $\lambda=1$. This is a coupling-order
expansion at fixed $F$, distinct from the spin-free angular-order expansion
above: native rank-one and rank-two spin operators can connect different
$N$. Spin interactions within each reference block enter the denominators
and eigenvectors before elimination, while near-degenerate states are
retained. The supplementary material gives the model-space construction
and its direct-solver checks.

The same reduction must act on observables. With the isometric wave
operator $W_F=(P+\chi_F)(P+\chi_F^\dagger\chi_F)^{-1/2}$, the reduced dipole is
$\mu^{\rm eff}_{FF'}=W_F^\dagger\mu_{FF'}W_{F'}$; using the bare projected
dipole would omit intensity borrowing.\cite{Bravyi2011} A bounded selection
procedure compares coupling orders and complete LAM parent spaces with a
cached full reference, requiring both Ritz residuals and absolute strength
errors to satisfy declared budgets. Exactly degenerate transition strengths
are compared as projector sums. Failure leads to an explicitly identified
full-space calculation, rather than an accepted reduced approximation.

Physical refinement also changes the LAM wave functions. Geometry, PES and
mass-metric derivatives from SMITH and the physical surface model are
therefore propagated through the contracted Hamiltonian and dipole, including
the response of the retained LAM span. Whole-manifold polar transport to an
anchor removes arbitrary phases and rotations of its internal eigenvectors;
its derivative follows from a Sylvester equation.\cite{GawlikLeok2017}
A rank-deficient overlap rejects that coordinate representation. The grid, primitive
discretization, masses and body-frame convention are held fixed. When an
electronic tensor or dipole field varies with a fitted parameter, its
physical derivative must be supplied by the QM model. The transformation
alone does not infer that electronic dependence.

Within each inner fit the retained and external spin projectors are fixed.
Analytic differentiation of the block Sylvester equations and of the metric
inverse square root supplies energy and transition-operator
responses.\cite{Simoncini2016,HighamRelton2014} Trial points are checked by
Ritz residuals, external spectral separation and a comparison with a higher
coupling order for both frequencies and strengths. On failure, an outer
step reconstructs the projectors using a full reference at the last
accepted parameters, then restarts refinement there. Near-degenerate groups
are retained together. Reconstruction and dimension budgets bound the
procedure; exhaustion leads to the full represented solver. These checks
cover evaluated trials and accepted anchors, rather than certifying every
point of a continuous parameter region. Primitive-basis and discarded LAM
response convergence remain separate requirements.

\begin{figure*}[tb]
 \centering
 \includegraphics[width=\linewidth]{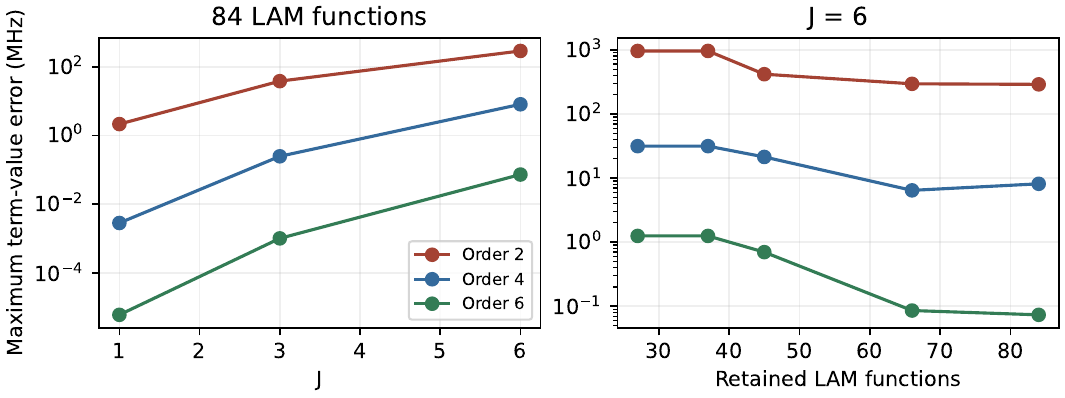}
 \caption{Reduced and full Hamiltonians for the two-torsion acetone test.
 Left: angular order at fixed basis size. Right: basis size at $J=6$.
 Maximum term-value errors are relative to a common $J=0$ origin.}
 \label{fig:ordered-reduction}
\end{figure*}

For a simplified barrier-only two-torsion acetone test Hamiltonian, the maximum term-value error at
$J=6$ decreases from 289.89 to 8.13 and 0.07346 MHz at orders two, four, and
six, respectively, with 84 retained LAM functions (Fig.~\ref{fig:ordered-reduction}).
The sixth-order error changes by 0.01230 MHz between 66 and 84 functions.
These comparisons use one common $J=0$ origin and the full native solver in
the same contracted space. They demonstrate systematic reduction, but do not
establish convergence of the primitive grid or laboratory-level accuracy.
The full solver remains the reference for precise line fitting.

Prediction uncertainty retains the full fitted covariance and separates
experimental and QM-predicate information within the local Gaussian
approximation.\cite{Tarantola2005} The two source components sum to the
fitted covariance; QM predicate uncertainty is therefore not added again.
Distinct external QM inputs can be propagated with their correlations to
fitted parameters. Null-sensitive predictions are flagged as undetermined.
Numerical refinement differences enter as an additive envelope, separately
from statistical standard uncertainties. The resulting intervals are
conditional on the supplied model and numerical checks; physical-model
bias requires separate calibration and independent validation. The
correlated discrepancy assessment above preserves this distinction and
flags unsupported extrapolations rather than assigning them validated
coverage.

Experimental parameter selection uses singular directions of the whitened
spectral Jacobian scaled by the declared QM uncertainties. Experimental rank
and rank after adding QM predicates are reported separately. A selected set
of individual constants is a conditional representative of these directions:
its omitted partners are explicitly fixed. It does not establish that each
constant is independently measured. Assignment tracking transports
quasi-degenerate spectral projectors using cross-space overlaps; individual
energy eigenvectors retain their physical meaning, and a trial step does
not replace the accepted reference before acceptance.

The acetone qualification also exposes an important numerical distinction.
Selecting a new low-energy LAM span at every trial point can change the
variational space discontinuously near a truncation boundary. A fixed
Galerkin span removes that inner-optimization discontinuity: the complete
current torsional Hamiltonian, including off-diagonal projected terms, is
reassembled as its physical parameters vary. Only accepted trial points
update the overlap-tracking reference. After convergence, the span is rebuilt
and enlarged independently; fixing it during optimization does not certify
its accuracy. For the final seven-parameter acetone calculation, rebuilding
600 functions and further increasing the LAM space verifies this separation
of stationarity and numerical convergence (supplementary material).

Sequential QM acquisition also retains the original theoretical information
and each distinct imported QM observation when updating its local posterior;
correlated candidate noise is conditioned jointly. Numerical and synthetic
qualifications establish this accounting and its nonlinear requalification,
without implying that additional electronic calculations have improved the
experimental benchmark. Resource budgets coordinate tasks and constrain
nested numerical-library threads. On the small acetone spectrum used here,
a profile without a memory-sampling thread identifies diagonalization as the
dominant cost. Extending exact translation-sector diagonalization from partial
to complete spectra reduces the serial median from 0.236 to 0.0506 s in this
environment, excluding the first profiled repetition. The maximum change in
term values is $1.7\times10^{-8}$ MHz. Four workers require 0.0584 s for the
optimized calculation: thread scheduling is unfavorable for these small
blocks. This is a local implementation benchmark, not a universal speedup
claim. The complete molecular-symmetry path is retained when an additional
rovibrational action is explicitly supplied.

\subsection{Coupled-spin reduction and operator response}

\label{sec:si-automatic-spin-intensity}

\subsubsection{Native angular producer and retained space}

The coupled-spin extension uses the same basis registry and operator
producer as the full field-free LAM--spin calculation. A basis function
has labels
\begin{equation}
 |rN,(NS)J;\gamma I;FM_F\rangle,
\end{equation}
where $r$ identifies a native LAM--rotation level and $\gamma$ retains the
complete sequential nuclear-spin coupling path. All integer $N$ for which
some allowed $J$ and $I$ satisfy
\begin{equation}
 |N-S|\leq J\leq N+S,\qquad |J-I|\leq F\leq J+I
\end{equation}
are generated with the corresponding integer or half-integer parity rules.
Using only the largest nuclear $I$, or truncating to a single $N$, would
not in general span the native anisotropic spin Hamiltonian.

Coordinate surfaces and constants follow the same production contractions
and Wigner phases. The supported terms comprise electron spin--rotation,
its anisotropy, zero-field splitting, spin--LAM momentum, nuclear
quadrupole, Fermi contact, electron--nuclear dipolar, isotropic nuclear
spin--rotation, and isotropic and dipolar nuclear pair interactions.
Rank-one and rank-two terms retain their $N$-changing matrix elements.
The angular producer is shared, rather than reconstructed by fitting
sampled angular energies or by substituting Cartesian body-fixed products
for space-fixed spin tensors.

The automatic route selects LAM parents and retains all coupling paths
of the corresponding native rotational levels. A lower-level calculation
may instead specify an explicit set of native levels for each supplied $N$;
that interface retains the declared $N$ range. Dense-memory checks precede
contraction, and the automatic route also checks its inferred rotational
workspace before constructing it.

\subsubsection{Canonical reduction at fixed total angular momentum}

For the initial model-space partition $P+Q=1$, the complete $PHP$ and $QHQ$
blocks, including their spin interactions, are diagonalized separately.
Their eigenvectors define the reference basis for Eq.~(\ref{eq:si-spin-split}),
\begin{equation}
 H(\lambda)=H_0+\lambda V,\quad
 H_0=PHP+QHQ,\quad V=PHQ+QHP.
 \label{eq:si-spin-split}
\end{equation}
Thus spin-only interactions enter reference denominators exactly; they are
not averaged away or divided by bare vibrational energy differences.
Exact and declared near degeneracies are closed before external-state
division. A promoted reference state remains in the retained space.

The Bloch equation for $\chi=Q\chi P$ is
\begin{equation}
 QH(\lambda)P+QH(\lambda)Q\chi
 -\chi PH(\lambda)P-\chi PH(\lambda)Q\chi=0.
\end{equation}
The existing canonical Hermitian recurrence is reused with one formal
coupling generator. With $M=P+\chi^\dagger\chi$,
\begin{equation}
 H_{\rm eff}(\lambda)=M^{-1/2}
 (P+\chi^\dagger)H(\lambda)(P+\chi)M^{-1/2}.
\end{equation}
The expansion degree counts powers of $\lambda$, not powers of $J$ or $N$.
This matters for operators coupling different $N$ inside a fixed $F$ block.
The physical evaluation uses $\lambda=1$. For a truncated wave operator,
\begin{equation}
 W=(P+\chi)(P+\chi^\dagger\chi)^{-1/2}
\end{equation}
is an isometric embedding in the original coupled basis. The exported
reference vectors, spin model, selected levels and coupling orders identify
this construction. A small algebraic residual does not by itself certify
external-space or order convergence.

\subsubsection{Joint potential, kinetic and property selection}

An atomic coupling block can contain potential, geometric-scalar,
complete kinetic, dipole and spin-tensor increments in one coordinate and
axis frame. Symmetry-related contributions belong in the same block.
For internal momenta $p$ and rotational momenta $N$, the complete quadratic
coefficient matrix is
\begin{equation}
 \mathcal{G}=\begin{pmatrix}
 F&-F\rho^{\mathsf T}\\
 -\rho F&R+\rho F\rho^{\mathsf T}
 \end{pmatrix}.
\end{equation}
Selected increments are added to $\mathcal{G}$ before Schur reconstruction
of $\rho$ and $R$; positive definiteness is checked. Independent increments
to $F$, $\rho$ and $R$ would not in general represent the same kinetic
operator. Property expansions over transverse coordinates retain the
existing common-state VSCF averages; already contracted field increments
act on the common active grid.

The deterministic selection score is the reduction in the largest
budget-normalized observable error per declared added cost, with
prerequisite closure. The full supplied model defines the reference.
Experimental residuals do not enter this selection. A dipole-only block
may be essential to line strengths while being invisible to frequencies.

\subsubsection{Frequency and strength error estimates}

Let $O_i$ be a frequency or native LAM strength, with absolute budget $b_i$.
For a model $m$, independent native refinements and their simultaneous
enlargement define the numerical estimate
\begin{equation}
 e_i^{\rm nat}(m)=\max\left(
    \sum_a|\Delta_a O_i(m)|,\ |\Delta_{\rm joint}O_i(m)|\right).
\end{equation}
The transverse VSCF basis is enlarged independently, giving
$e_i^{\rm VSCF}(m)=|\Delta_{\rm VSCF}O_i(m)|$. The selector requires
\begin{equation}
 |O_i(m)-O_i({\rm full})|+e_i(m)+e_i({\rm full})\leq b_i,
 \quad e_i=e_i^{\rm nat}+e_i^{\rm VSCF}.
\end{equation}
The reserved numerical fraction is shared between the selected and reference
models; native and transverse checks use their allocated sub-budgets.
These are refinement-difference estimates, not rigorous error bounds.

Absolute strength budgets avoid a relative division by a weak or vanishing
transition. For blends, component strengths and the measured blend
frequency retain different budget dimensions. Existing population factors
apply when a temperature is declared. A failed strength test, absent dipole,
or exhausted basis cannot be certified by a successful frequency test.
Without a numerical policy, selection remains a compression comparison;
with it, both frequency and requested strength qualification are performed
in the same call. Qualification concerns the declared numerical axes and
supplied physical surfaces, not missing couplings or QM model accuracy.

\subsubsection{Numerical spin checks}

The synthetic spin checks cover $S=0,\tfrac12,1$ and multiple nuclei.
Automatically generated matrices reproduce the native solver with maximum
elementwise eigenvector residuals below $10^{-8}\MHz$. A phase transformation of the
LAM basis and compensating rotational coefficients leaves the contracted
matrix unchanged within $10^{-10}\MHz$. A retained/external example checks
the embedded effective Hamiltonian against the full matrix to
$10^{-8}\MHz$ and its eigenvector residuals to $10^{-7}\MHz$.
These tolerances are test criteria for the stated small analytic models,
not molecular prediction errors.

Intensity controls include a simultaneous-refinement failure despite
unchanged frequencies, transverse-density nonconvergence, zero strengths,
blend components, and exhausted grid budgets. The shared selector cannot
promote these failures as positive numerical qualifications. The 649-test
record extends the earlier 608-test source freeze; it does not replace its
molecular results or imply a new remote-host installation. No additional
experimental line fit or electronic-structure calculation is claimed by
this extension.

\subsubsection{Consistent dipoles, automatic selection, and analytic refinement}

The native reduced dipole is constructed from the same physical Wigner
operator as the full solver:
\begin{equation}
 \mu^{\rm eff}_{FF'}=W_F^\dagger\mu_{FF'}W_{F'},\qquad
 W_F=(P+\chi_F)M_F^{-1/2},\quad M_F=P+\chi_F^\dagger\chi_F.
\end{equation}
Here $\chi_F$ is truncated at the selected coupling order; the positive
metric inverse square root is evaluated without a further series truncation.
This is an isometric normalization of that truncated wave operator, not a
claim to include every higher coupling order. Native selection rules and
population factors are reused. Thermal completeness of an omitted manifold
requires a separate partition-function check.

The selector caches one full diagonalization per supplied $F$ block. It
tries a bounded list of orders, then enlarges the retained space by whole
LAM parents, closing exact degeneracies. The next parent is selected by its
contribution to the physical Ritz residual. Qualification requires the
maximum Ritz norm and term-value error to be at most half the frequency
budget, all target frequency differences to fit the frequency budget, and
absolute strengths to fit their separate budget. Degenerate strengths use
Frobenius sums between complete target projectors. Targets are fixed at the
initial selection. Dimension, workspace and evaluation limits are explicit;
a full-space fallback is labelled separately and cannot certify a tolerance
below its own floating-point residual. No experimental residual guides this
selection. The cached reference has a setup cost and does not imply that
full diagonalizations have been eliminated.

For an inner fit let $A=QHQ$, $B=PHP$, and let a coefficient $X$ of the wave
operator solve $AX-XB=R$. Its directional derivative is obtained implicitly:
\begin{equation}
 A\,dX-dX\,B=dR-dA\,X+X\,dB.
\end{equation}
Only separation between the external and retained spectra is needed;
internal degeneracies do not require differentiation of individual reference
eigenvectors. If $M=U\,\mathrm{diag}(m_i)U^\dagger$, the derivative of its
inverse square root uses the divided difference
\begin{equation}
 d(M^{-1/2})=U\bigl[K\circ(U^\dagger dM U)\bigr]U^\dagger,
 \qquad K_{ij}=-\frac{1}{\sqrt{m_i}\sqrt{m_j}(\sqrt{m_i}+\sqrt{m_j})}.
\end{equation}
This expression is finite for repeated positive metric eigenvalues.
The effective-dipole derivative retains all three contributions:
\begin{equation}
 \begin{aligned}
 d\mu^{\rm eff}_{FF'}={}&dW_F^\dagger\mu_{FF'}W_{F'}
 +W_F^\dagger d\mu_{FF'}W_{F'}\\
 &+W_F^\dagger\mu_{FF'}dW_{F'}.
 \end{aligned}
\end{equation}
These are analytic matrix derivatives; numerical differences occur only in
the regression checks. Linear spin and coordinate-field directions reuse
the native angular producer, including its surface-override rules.
Structural or PES parameters require complete Hamiltonian and dipole
matrix derivatives in the same fixed basis. Discrete model-space changes
are outside the differentiable inner problem. Tracking references advance
only at accepted optimizer points. An external-gap or Ritz failure switches
permanently to the full represented solver and restarts the shared
LOCK/MORPHEUS trust-region procedure at the last accepted parameters.

The numerical checks cover the
full-space dipole limit for $S=0,\tfrac12,1$, selection rules, bounded
selection, a subprecision negative control, and analytic Hamiltonian,
embedding, frequency and strength derivatives checked at two difference
steps. A synthetic joint frequency/strength fit recovers a Fermi-contact
parameter of $0.045\MHz$ and a dipole multiplier of 1.13 from initial values
$0.020\MHz$ and 1.00 within $2\times10^{-6}$ in their respective units,
with a separate Gaussian QM row and experimental $\chi^2<0.01$.
This is a numerical inverse-problem check, not an additional molecular fit.
The record is
\path{numerical_evidence/lock_effective_spin_fit_regression_20261020.json};
\path{EFFECTIVE_SPIN_FIT_PROVENANCE.json} identifies the new software sources.

\subsubsection{Physical surface response in a transported LAM manifold}

The physical surface adapter connects SMITH geometry and QM potential
responses to the native coupled-$F$ matrices. For a parameter $a$, the normal
LAM response in a retained eigenbasis $U$ is
\begin{equation}
 (\partial_a U)_\perp
 =\sum_{r\in Q}|r\rangle
 \frac{\langle r|\partial_a H_{\rm LAM}|U\rangle}{E_U-E_r}.
\end{equation}
Only retained--discarded gaps are inverted. An exact degenerate cut is
rejected; the discarded response space must be converged independently.
One discarded-space eigensystem is shared by all parameter directions at a
physical point. Scalar, rank-two spin and dipole contractions use
\begin{equation}
 \begin{aligned}
 \partial_a(U^\dagger O U)={}&(\partial_a U)^\dagger O U
 +U^\dagger(\partial_a O)U\\
 &+U^\dagger O(\partial_a U).
 \end{aligned}
\end{equation}
The same rule applies to the symmetrized field--momentum operators. Native
Wigner factors are reused, including all allowed rotational and nuclear-spin
paths. Rotational product coefficients are fixed; no derivatives of
spin-free rotational eigenvectors are required.

For the anchor overlap $B=U_0^\dagger U$, choose a unitary $T$ such that
$C=BT$ is positive Hermitian. With $D=U_0^\dagger(dU)T$, the connection
$\omega=T^\dagger dT$ solves
\begin{equation}
 C\omega+\omega C=D^\dagger-D,\qquad
 d(UT)=(dU)T+UT\omega.
\end{equation}
Thus a rotation of the unaligned retained eigenvectors does not change the
transported matrices or their derivatives. Overlap rank loss rejects the
coordinate representation instead of regularizing its singular values. The adapter requires a
fixed coordinate grid, masses and coefficient body frame. Variable electronic
tensor and dipole fields require QM-supplied directions; undeclared
constant/surface override changes are rejected. This adapter does not
supply derivatives of a changing body-frame convention.

\subsubsection{Error checks during a nonlinear fit}

The inner least-squares problem holds the spin projectors fixed. At evaluated
trials, physical Ritz norms, external separation and differences from a
higher coupling order are tested. Frequency and strength comparisons retain
distinct absolute units. The higher-order comparison evaluates values
without an unnecessary batch of parameter derivatives. Its differences are
local error estimates, not rigorous error bounds.

A failed trial requests an outer reconstruction without promoting that
trial. At the last accepted parameters, one full reference per $F$ identifies
the tracked roots and closes nearby degenerate groups. This reference checks
the anchor observables. Repeated failures enlarge the retained space.
The model generation, anchor parameters, trigger and dimensions are recorded;
reconstruction or dimension exhaustion gives an explicit permanent full
fallback. The initially unqualified model follows the same outer protocol.
After reconstruction the shared optimizer resumes from the last accepted
parameters. These checks concern sampled trials and anchors in the fit,
not uniform certification over a continuous parameter box, and do not
replace primitive-grid or physical-surface accuracy checks.

\subsubsection{Experimental, QM, and numerical prediction contributions}

Let $J_e$ and $J_q$ be Jacobians whitened by the experimental and QM row
covariances, respectively. With absolute observation uncertainties, the
local covariance and its source decomposition are
\begin{equation}
 \begin{aligned}
 C&=(J_e^T J_e+J_q^T J_q)^{-1},\\
 C_e&=C J_e^T J_e C,\qquad C_q=C J_q^T J_q C,\\
 C&=C_e+C_q .
 \end{aligned}
\end{equation}
The inverse is restricted to identified directions using an SVD in the
specified parameter scales. Null-sensitive parameters and predictions are
flagged; a zero entry of the restricted covariance does not certify a zero
uncertainty in a null direction. The reported QM variance fraction for an
identified parameter is $(C_q)_{aa}/C_{aa}$. The decomposition assumes
independent experimental and QM row blocks after their respective
whitening. It does not rescale uncertainty by an empirical fit variance or
interpret QM model bias as measurement noise.

For prediction Jacobian $G$ and distinct external QM inputs with Jacobian
$K$, covariance $C_z$ and parameter cross covariance $C_{xz}$,
\begin{equation}
 C_y=GCG^T+KC_zK^T+GC_{xz}K^T+KC_{xz}^TG^T.
\end{equation}
The joint parameter/QM covariance must be positive semidefinite.
QM predicates already contained in $C$ are not added a second time.
Numerical refinement differences give a separate additive envelope
$b_i=\sum_k|\Delta_{ik}|$, and the displayed conditional interval is
$y_i\pm[1.95996\sqrt{(C_y)_{ii}}+b_i]$ when all required inputs are present
and the prediction is identified. Missing numerical comparisons remain
unavailable. Zero coupling-elimination error in a full represented solve
does not imply zero primitive-basis or electronic-structure error.

The current regression passes 674 tests in 37.52 s. Ten additional checks
cover physical and transported derivatives, recovery of a synthetic
physical-surface parameter $0.004$ within $10^{-7}$, initial and later
accepted-anchor reconstruction, bounded fallback, separate strength checks,
source-covariance closure, external QM cross terms, and unidentified
predictions. The Cartesian mass-metric chain is tested through the native
matrices. These are analytic/synthetic numerical qualifications, not new
experimental molecular fits. The record is
\path{numerical_evidence/lock_physical_spin_region_uncertainty_regression_20261020.json};
\path{PHYSICAL_SPIN_REGION_UNCERTAINTY_PROVENANCE.json} binds the software
sources and evidence.

\section{Computational costs, interfaces and reproducibility}
\subsection{Matrix-free and dense solvers}

The matrix-free action accumulates diagonal group blocks and off-diagonal
coupling blocks directly into a vector or a block of vectors.  It does not
materialize the full $F$ Hamiltonian.  The \href{https://www.arpack.org/}{Arnoldi Package (ARPACK)} returns the lowest requested
eigenpairs.  A QR step followed by a small Rayleigh--Ritz diagonalization
repairs nonorthogonality inside unresolved multiplets.  Three deterministic
bilinear probes test Hermiticity, and every returned pair is checked through a
scaled residual. A small residual alone cannot detect a missing lower root,
including a missed member of a degenerate manifold. An additional Lanczos
solve therefore searches the orthogonal complement after lifting the selected
Ritz span above an operator-norm bound. If a lower omitted root is found, it
is inserted and the Rayleigh--Ritz step is repeated. This numerical safeguard
is shared by the primitive and coupled iterative solvers and does not assume
a molecular degeneracy pattern.

Independent $F$ blocks may be submitted to a thread pool.  Results are collected
in ascending $F$ order, so parallel execution does not change the record.
The automatic policy selects matrix-free diagonalization when the block
dimension is at least 512 and fewer than $n-1$ eigenvalues are requested.

The measured crossover is listed in Table~\ref{tab:crossover}.
\begin{table}[h]
\centering
\caption{Dense and matrix-free solution times for representative block sizes.}
\begin{tabular}{rrrrr}
\toprule
Dimension & Dense (s) & Matrix-free (s) & Dense/MF & dense MiB\\
\midrule
192 & 0.201 & 0.407 & 0.493 & 0.56\\
288 & 0.212 & 0.501 & 0.424 & 1.27\\
384 & 0.333 & 0.619 & 0.539 & 2.25\\
576 & 1.095 & 0.849 & 1.289 & 5.06\\
\bottomrule
\end{tabular}
\label{tab:crossover}
\end{table}

\begin{figure}[h]
\centering
\begin{tikzpicture}[x=0.012cm,y=2.1cm]
 \draw[->] (150,0)--(620,0) node[right]{block dimension};
 \draw[->] (150,0)--(150,1.25) node[above]{median time (s)};
 \foreach \x in {192,288,384,576}{\draw (\x,0.015)--(\x,-0.015) node[below]{\x};}
 \foreach \y in {0.25,0.50,0.75,1.00}{\draw (154,\y)--(146,\y) node[left]{\y};}
 \draw[blue!70!black,very thick] plot coordinates {(192,0.201)(288,0.212)(384,0.333)(576,1.095)};
 \draw[red!70!black,very thick,dashed] plot coordinates {(192,0.407)(288,0.501)(384,0.619)(576,0.849)};
 \fill[blue!70!black] foreach \p in {(192,0.201),(288,0.212),(384,0.333),(576,1.095)} {\p circle (2.2pt)};
 \fill[red!70!black] foreach \p in {(192,0.407),(288,0.501),(384,0.619),(576,0.849)} {\p circle (2.2pt)};
 \node[blue!70!black,anchor=west] at (430,1.15) {dense};
 \node[red!70!black,anchor=west] at (430,0.78) {matrix-free};
\end{tikzpicture}
\caption{Solution-time crossover and eigenvalue agreement.}
\label{fig:si-crossover}
\end{figure}
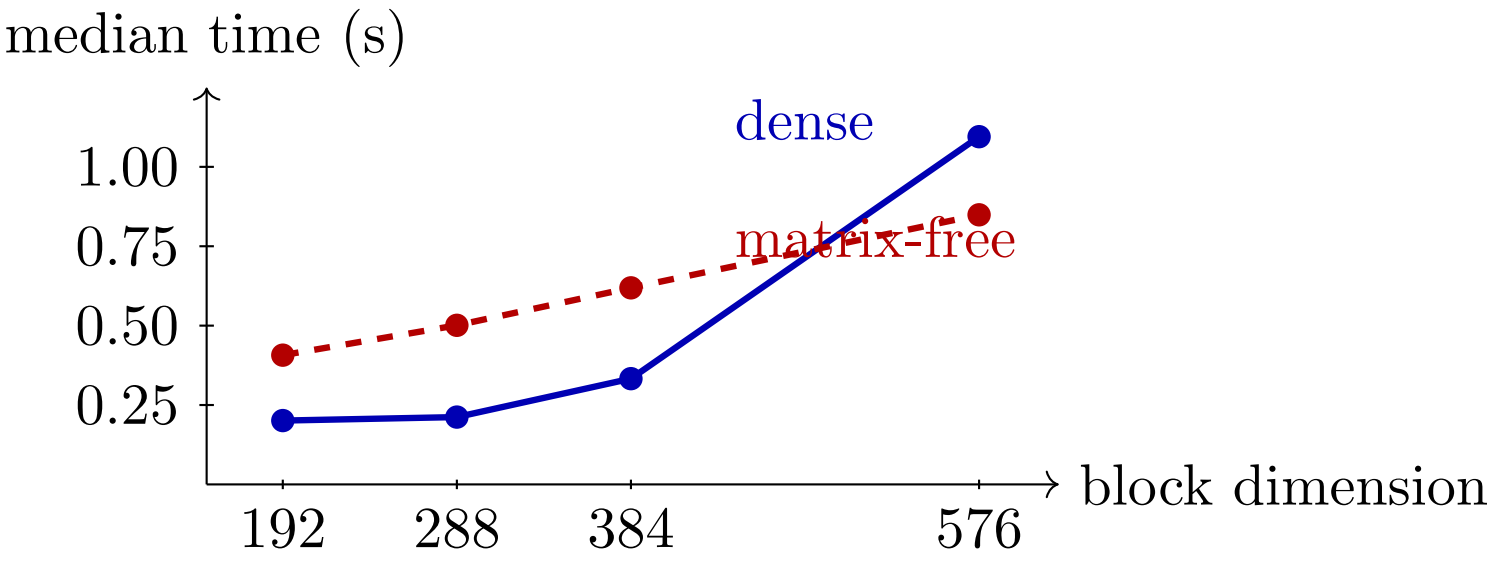

The corresponding timing crossover is shown in Figure~\ref{fig:si-crossover}.

The common rovibronic solver uses a distinct eleven-term Kronecker
factorization between the contracted internal and rotational spaces. At
dimension 512 the recorded construction is 273 times faster than dense
assembly and stores 18.6 times less matrix data. The compiled and dense actions
agree within $9.4\times10^{-10}\MHz$. Dense BLAS remains about eight times
faster for an isolated product at this size; the factorized implementation is intended
for truncated iterative solves whose dense assembly or storage dominates.

\subsection{Prospective line predictions and reproducibility}

The prediction record contains 80 explicit symmetry-channel components with
upper $J=13$--16, spanning 24.534--31.797~GHz. Selection uses the largest
constant unit-$a$-axis reduced strengths in ground-torsional R branches, without
constructing a dense Kronecker dipole operator; these are neither absolute
intensities nor necessarily 80 independent measured lines. The model,
parameter registry, complete development observation set, selection rule and
predictions are hash-bound before any new measurements are supplied. The
401/481-function comparison differs by at most 0.04331~Hz. The 80 components are predictions for future measurements. The 176
excluded lines provide a separate retrospective test.

A clean installation from source reproduces all frequencies and the
stationarity check for the reference fit. The archive specifies the
software dependencies used for this test.

\subsection{Assignment controls and contraction costs}

\subsubsection{Synthetic assignment and spectrum fitting}
A synthetic example illustrates this separation without adding another
molecular accuracy claim. For an asymmetric rotor with one periodic
coordinate, a catalogue through $J=3$ contains 72 allowed transitions.
Of 38 synthetic peaks, the coarse model identifies 30 correctly and leaves
eight ambiguous; their accepted transition network has 15 independent
cycles. The initial assignment RMS is $1.307\MHz$. Restoring the quartic
terms and refining first $A$, then $A$ and $B$, reduces it to
$0.494\MHz$ and $3.90\times10^{-5}\MHz$, respectively, while expanding
the retained LAM space from one to three states. The recovered shifts,
$0.500012\MHz$ and $0.200011\MHz$, reproduce the imposed
$0.5\MHz$ and $0.2\MHz$ shifts within the declared stopping tolerances.
The eight ambiguous peaks are not used in either fit. This noise-free,
known-Hamiltonian example demonstrates assignment transfer and progressive
parameter release; it does not establish performance for congested spectra
or experimental predictive accuracy. Inputs and assignment alternatives
are supplied in the Supporting Information.

The same progression includes native coupled-$F$ spin spectra and
unresolved blends. A blend remains one measured feature, with its centroid
and derivatives evaluated from its component frequencies and, when required,
parameter-dependent intensities. Measurement covariances follow persistent
peak identities when assignments are selected or reordered; correlated QM
predicates retain their original parameter space. Accepted-stage checkpoints
preserve assignments, eigenvector references, and fitted values. Resumption
therefore avoids repeating accepted stages, while a changed input is rejected.
Two additional noise-free spin examples recover imposed rotational and
spin--rotation shifts, including a correlated fit of 64 features with three
blends (Supporting Information). These diagnose implementation consistency;
they do not establish automatic assignment of arbitrary congested spectra.

When centroid extraction discards useful information, LOCK can instead fit
the sampled spectrum. Native component frequencies and intensities generate
a Voigt superposition convolved with a declared instrumental response;
Hamiltonian parameters, linewidths, signal amplitude, and baseline are refined
jointly. The complex-error-function implementation uses SciPy.\cite{Virtanen2020}
Analytic derivatives propagate both frequency and intensity changes,
while channel covariance and the QM predicates enter the same least-squares
objective. A five-line synthetic example recovers two rotational shifts and
three signal parameters from 246 training channels, with nine altered
validation channels excluded from fitting (Supporting Information).
This isolated-line model does not include saturation or collision-induced
line mixing. Its linear signal coefficients are separated by variable
projection:\cite{OLearyRust2013} amplitude and baseline coefficients are solved
at each nonlinear point, leaving Hamiltonian parameters, widths, and offsets
in the nonlinear optimization. Whitening and complete QM penalty blocks
precede this separation, preserving correlations between both parameter sets.
The reduced derivative includes the nonzero-residual response, and uncertainty
is recovered from the full joint Jacobian. In the five-parameter illustration,
the nonlinear dimension falls from five to three while retaining equivalent
spectral predictions and joint covariance within the declared tolerances.

Ambiguous assignments can also remain as competing complete maps during
bounded refinement. Each map uses the same measured features, parameter
schedule, and QM predicates. A declared gap between penalized objectives can
propose a choice only after all retained alternatives have been qualified;
unassigned alternatives, unfinished fits, and truncated searches preserve
ambiguity. The score is not a posterior assignment probability. In a native
31-feature illustration, one of two retained maps passes refinement and the
other violates measured combination differences. The calculation records preserve both alternatives and their residuals.

\subsubsection{Calculation stages and accepted-state records}
This separation is implemented as a content-addressed project rather than as
an informal change of input.  Promotion from exploration requires a selected
coordinate model, complete symmetry action, stable state table, qualified
surface, and complete parameter mapping.  Promotion from refinement to
validation additionally requires numerical convergence, full augmented rank,
an untouched holdout set, and physical-parameter guards.  State identities
cannot change between stages; parameter and assignment registries may only be
extended while preserving all existing entries.  Thus a more complete model
continues the accepted calculation instead of reconstructing its assignments
from the beginning.

\subsubsection{Compiled derivatives and molecular-symmetry controls}
The analytic multi-LAM response constructs independent parameter columns in
parallel and evaluates their Hellmann--Feynman diagonals as one compiled batch
per $J$. On the recorded Apple arm64 host, four workers reduce a representative
two-coordinate, ten-parameter Jacobian from 0.299 to 0.211 s (1.42-fold), with
zero serial--parallel difference. In the complete $J\le70$ RAM
benchmark with all 21 derivative columns, four workers reduce the solve from
50.966 to 30.951 s (1.65-fold), with zero serial--parallel energy and
derivative differences.  The compiled/fallback relative derivative error at
$J=20$ is $9.32\times10^{-13}$ and the Hermiticity defect is zero at printed
precision.

The product-symmetry test uses two coupled threefold rotors.  Kinetic,
potential, and rotational cross terms produce all nine $C_3\otimes C_3$
sectors.  Contracting anisotropic electron spin--rotation, zero-field
splitting, one quadrupolar and one spin-one-half nucleus, electron--nuclear and
nuclear--nuclear tensors gives 48 retained hyperfine levels and 688 nonzero
lines.  The maximum Hermiticity defect is $2.73\times10^{-11}\MHz$.

The ORACLE--SMITH--\LOCK{} PI path was qualified independently with synthetic
rigid-top geometries. A methyl rotor with a planar OH frame yields a
six-element PI group from an equilibrium $C_s$ structure. A staggered
two-top geometry yields a 36-element group with irreducible dimensions
$1,1,1,1,2,2,2,2,4$; the construction receives neither this order nor a
group label. Additional checks cover isotopic symmetry breaking, complex
$C_3$ characters, all six native rotational conventions, and the covariance
of the coupled action under coordinate-dependent changes of body frame.
The largest matrix-element covariance residual is
$4.01\times10^{-15}$. For the one-top model on a 15-point DVR grid, the
complete $J=0,1,2$ spectra obtained with and without PI block decomposition
differ by at most $1.05\times10^{-7}\MHz$, or
$2.03\times10^{-15}$ relative to the corresponding spectral scale.
The automatic-coordinate check also permutes the input scan rows before
constructing the surface. These are algebraic and numerical consistency
checks, distinct from comparisons with experimental spectra; their
machine-readable record is distributed with the validation data.

A further test uses two methyl tops attached to a noncollinear frame. The
geometry-derived order-36 action includes top exchange. On a $9\times9$ DVR
grid, the kinetic model includes $F_{12}$ and both rotation--torsion couplings.
An independent primitive-grid construction of
$\sum_{\mu\nu}Q_\mu^\dagger F_{\mu\nu}Q_\nu+\sum_{ab}J_a R_{ab}J_b+V$,
where $Q_\mu=p_\mu-\sum_a\rho_{a\mu}J_a$, agrees with the complete production
spectra for $J=0,1,2$ to $3.54\times10^{-8}\MHz$ (maximum relative error
$3.79\times10^{-15}$). A coordinate-dependent frame field gives the same
projected spectra for contractions retaining 9 and 81 LAM functions. For the
lowest nine $J=1$ levels, increasing the grid from $15\times15$ to
$21\times21$ at 25 retained functions changes energies by at most
$9.26\times10^{-9}\MHz$; increasing the contraction from 25 to 81 functions
on the $9\times9$ grid changes them by $4.63\times10^{-4}\MHz$.
A smooth, nonrigid top scan separately tests recovery of the cyclic
permutation when the equilibrium rigid-cycle test fails.

On this workload, batched Cartesian metric contractions are approximately
30 times faster than the equivalent pointwise Python loop, with maximum
tensor discrepancy $1.43\times10^{-14}$. Replacing a dense diagonal
multiplication by row scaling reduces the contraction cost by about 1.7.
Two workers accelerate the tested three-$J$ workload by about 1.3 with identical
energies. These measurements retain the compiled C++ Hamiltonian assembler
and give the time for matrix assembly separately from the total solution time.

\subsubsection{Retrospective residual calibration}
A three-way assessment with whole $J$ blocks estimates residual
discrepancy separately from the molecular fit. The calibration uses the two reduced-data fits that converge. The converged partitions
contain only two and three calibration blocks. Their conditional intervals
include 14/14 and 8/9 assessment frequencies, respectively, but only one
frequency in each partition lies inside the calibration support. The small number of in-domain frequencies limits the assessment of
95\% predictive coverage. The analysis uses frequencies throughout.

\subsubsection{Molecular contraction and optional tensor solver}
Direct sector assembly reduces the measured peak memory from
6.58 to 2.50~GiB for this control; the SI reports the paired timings.
With an archived frozen molecular dipole, the two contractions give
identical frequencies for 1,431 transitions; line strengths differ by
at most $1.4\times10^{-14}$ atomic units squared. The SI also checks
strengths summed over complete quasi-degenerate subspaces. A density-matrix renormalization-group
(DMRG)~\cite{White1992DMRG} check reproduces the three sector ground
energies within 0.3~Hz; the direct solver is faster for this
975-product, two-coordinate problem (SI). DMRG is available through
the shared vibrational library as an optional internal solver. Its
compressed wavefunction representation may become useful for larger
sets of coupled coordinates, with convergence assessed against the
original Hamiltonian.

\subsection{Reproducing the comparisons}

The accompanying archive contains worked commands in
\path{reproducibility/lock_commands.txt}. The following checks apply
to the reported molecular calculations and fits.

\begin{enumerate}
\item Select the archived molecular field, measured lines and
operator convention for the case. Verify the coordinate order, units,
body-fixed axes and isotope masses.
\item Fix the symmetry sectors, grid and retained basis used for the
comparison. Confirm the reported sensitivity to a basis enlargement
before comparing frequencies or term values.
\item Use the published assignments and preserve blends, weights
and fit and assessment partitions. Record which observations
informed the model choice.
\item For refinements with QM constraints, report the centers and
widths, the data-only parameter rank and the residuals on the same
lines with and without the constraints.
\item For a reference-Hamiltonian check, compare identical
operators and assignments. Report an experimental residual separately.
For the propanediol field and its coordinate conventions, see
\path{PES.tar.gz}. Source versions, file checksums and installation
instructions accompany the archived numerical records.
\end{enumerate}

\section{Data sources and scope}
\subsection{Primary data sources}

\begin{itemize}
 \item B. J. Drouin, \textit{J. Phys. Chem. A} \textbf{117}, 10076--10091 (2013), DOI: \href{https://doi.org/10.1021/jp400923z}{\nolinkurl{10.1021/jp400923z}}; JPL tag 17001 catalog.
 \item S. Saito, \textit{J. Mol. Spectrosc.} \textbf{65}, 229--238 (1977); JPL tag 33001 SPFIT/SPCAT archive line file.
 \item M. D. Allen \textit{et al.}, \textit{J. Mol. Spectrosc.} \textbf{201}, 18--29 (2000), DOI: \href{https://doi.org/10.1006/jmsp.2000.8075}{\nolinkurl{10.1006/jmsp.2000.8075}}.
 \item L. H. Coudert \textit{et al.}, \textit{Phys. Rev. Lett.} \textbf{134}, 173001 (2025), DOI: \href{https://doi.org/10.1103/PhysRevLett.134.173001}{\nolinkurl{10.1103/PhysRevLett.134.173001}}.
 \item M.-A. Martin-Drumel \textit{et al.}, \textit{J. Phys. Chem. A} \textbf{129}, 754--761 (2025), DOI: \href{https://doi.org/10.1021/acs.jpca.4c07638}{\nolinkurl{10.1021/acs.jpca.4c07638}}; Supporting Information DOI: \href{https://doi.org/10.1021/acs.jpca.4c07638.s001}{\nolinkurl{10.1021/acs.jpca.4c07638.s001}}.
 \item J. Bruckhuisen \textit{et al.}, \textit{Molecules} \textbf{27}, 3591 (2022), DOI: \href{https://doi.org/10.3390/molecules27113591}{\nolinkurl{10.3390/molecules27113591}}; the example records SHA-256 identities for the article and Supplementary Information.
\end{itemize}

\subsection{Scope of the represented molecular models}

Non-collinear external fields require blocks larger than fixed $M_F$.
The native CH$_3$O treatment uses a reduced Wigner-coupled $F$ Hamiltonian;
its complete fit and comparison with the established reference are given above.
The demonstrated BELGI equivalence uses the public 2-methylfuran BELGI-C$_s$
operator set. Non-Abelian symmetry, multiple LAM coordinates, hyperfine
intensities and rovibronic blocks have independent verification; their
combination in a complete experimental global fit remains a separate task.

\section{References for supplementary methods}

\input{bibliography/si_references.tex}

%% file: numerical_evidence/lock_final_controls_20261126/h2s/table.tex
\begin{table}[htbp]
\centering\small
\caption{Maximum absolute differences between the native H$_2$S path and the
standalone. Constant differences are in cm$^{-1}$; level differences are in Hz.}
\label{tab:h2s-native-pipeline}
\begin{tabular}{llrrrr}
\toprule
Coordinates & State & Quartics & Sextics & Octics & Levels\\
\midrule
Rectilinear & Ground & $8.24\times10^{-18}$ & $1.74\times10^{-18}$ & $1.34\times10^{-20}$ & 0.041\\
Rectilinear & Bending & $1.79\times10^{-17}$ & $4.65\times10^{-18}$ & $4.81\times10^{-20}$ & 0.019\\
Curvilinear & Ground & $1.04\times10^{-17}$ & $4.76\times10^{-20}$ & $7.91\times10^{-21}$ & 0.026\\
Curvilinear & Bending & $9.54\times10^{-18}$ & $2.93\times10^{-19}$ & $4.73\times10^{-20}$ & 0.048\\
\bottomrule
\end{tabular}
\end{table}

%% file: numerical_evidence/final_checkpoint_summary.tex
At the statistically converged parameter vector, the repeated numerical
qualification gives
\begin{center}
\begin{tabular}{lr}
\toprule
Check & Maximum change (Hz)\\
\midrule
Checkpoint reproduction & 0.00000\\
Remove the frozen $J,K$ contraction & 13.05947\\
Increase the LAM basis from 401 to 481 & 0.38324\\
Refine quadrature from $39^2$ to $45^2$ & 0.07264\\
\bottomrule
\end{tabular}
\end{center}
All six numerical gates pass. The largest central-difference error in a
whitened directional increment is $1.28\times10^{-6}$, below $10^{-3}$.
The smallest recorded principal overlap is 0.96006, above the 0.7 gate.
Removing the second contraction gives training/validation/all-line RMS
values of 4.77418/3.58237/4.56204~kHz. Quadrature refinement does not introduce
new QC surface points. The software regression passes 289 tests, including
Gaussian Cartesian/GIC consistency, general nonlinear restart, parameter-unit
covariance, analytic fragment gradients, and LOCK/MORPHEUS integration.

\subsection*{Residual structure and QM-to-fit shifts}
The mean residual over all 885 frequencies is 0.0993~kHz. The two training
lines beyond $3\sigma$ have residuals $-45.105$ and $-42.611$~kHz and belong
to the $E^+/E^-$ species; all lines remain in the objective. The species RMS
values are 3.838 ($A/A$), 3.044 ($E^+/A$), 4.365 ($A/E^+$), 4.672
($E^+/E^+$), and 6.394 ($E^+/E^-$)~kHz. Descriptive Spearman coefficients
between signed residual and upper-state $J$ are 0.0867 (training) and 0.0768
(validation); these are not independent-error significance tests.

The column-equilibrated condition numbers are $6.63\times10^5$ for training
and $2.08\times10^5$ for the augmented Jacobian. Fifty pairs have
$|\rho|>0.95$; the strongest is $dB$--$V_{31BC}$ with
$\rho=-0.999961$. The full rank therefore does not justify treating all
individual constants as separately precise. Singular directions, covariance,
and grouped residuals are preserved in the numerical evidence.

\begin{center}
\begin{tabular}{lrrrr}
\toprule
Correction & QM & Fitted & Conditional SE & Shift/$\sigma_{\rm QM}$\\
\midrule
$\delta A$ & -6 & -6.16978 & 5.676 & -0.028\\
$\delta B$ & -0.48 & -0.397813 & 1.448 & 0.032\\
$\delta C$ & -0.7679 & -0.00285217 & 0.005776 & 0.421\\
$\delta V_{31}$ & -914967 & -12970.1 & 17340 & 1.504\\
$\delta V_{32}$ & -142701 & 1909.18 & 2508 & 1.608\\
$\delta V_{12}$ & 14959.6 & 1407.11 & 1817 & -0.452\\
\bottomrule
\end{tabular}
\end{center}
All six entries are additive corrections to the archived reference
Hamiltonian, in MHz, rather than absolute rotational constants or barriers.
QM values are from B3LYP-D3BJ/6-311++G(d,p); the shift uses the declared QM
predicate width. Standard errors are conditional on the fitted Hamiltonian,
experimental weights, weak priors, and QM predicates. They do not propagate
unmodeled QC errors or remove the correlations above. No automatic term
removal or outlier rejection is performed.

%% file: numerical_evidence/lock_final_controls_20261126/sector_assembly/doublets.tex
\begin{table}[htbp]
\centering
\caption{Same-field Fourier--sine comparison of the resolved methyl doublets.
Separations are $|\nu_E-\nu_A|$ in MHz; differences are LOCK minus reference in Hz.}
\label{tab:methyl-sine-same-field}
\begin{tabular}{lrrr}
\toprule
Transition & Reference (MHz) & LOCK (MHz) & Difference (Hz)\\
\midrule
$3_{13}\leftarrow4_{04}$ & 0.460631264 & 0.460631233 & -0.032\\
$2_{12}\leftarrow3_{03}$ & 0.465714043 & 0.465714016 & -0.027\\
$1_{11}\leftarrow2_{02}$ & 0.481007216 & 0.481007178 & -0.038\\
\bottomrule
\end{tabular}
\end{table}

%% file: numerical_evidence/lock_final_controls_20261126/sector_assembly/timing.tex
\begin{table}[htbp]
\centering
\caption{Same-field assembly control for methoxyacetaldehyde. Peak resident
memory covers the complete calculation; times are for one paired execution.}
\label{tab:sector-assembly-cost}
\begin{tabular}{lrr}
\toprule
Quantity & Full product & Separate sectors\\
\midrule
Internal solve (s) & 15.35 & 12.59\\
Rotation and contraction (s) & 5.61 & 6.03\\
Peak resident memory (GiB) & 6.58 & 2.50\\
\bottomrule
\end{tabular}
\end{table}

%% file: numerical_evidence/lock_operator_intensity_20261126/table.tex
\begin{table}[htbp]
\centering
\caption{Rotational and dipole contraction control on the fixed molecular
basis. Projection times exclude the rotational solve and line construction.}
\label{tab:sector-operator-intensity}
\begin{tabular}{lrr}
\toprule
Quantity & Full projection & Separate sectors\\
\midrule
Rotational contraction, median (s) & 3.038 & 2.815\\
Dipole projection (s) & 0.506 & 0.327\\
Transitions & 1431 & 1431\\
\bottomrule
\end{tabular}
\end{table}

%% file: numerical_evidence/methyl_fourier_sine_same_field_20261126/residual_table.tex
\begin{table}[htbp]
\centering
\caption{Observed and predicted methyl doublets. Separations and residuals
are in kHz. The last column gives each contribution to the sum of
squared residuals.}
\label{tab:methyl-experimental-residuals}
\begin{tabular}{lrrrr}
\toprule
Transition & Observed & LOCK & LOCK minus observed & Squared error (\%)\\
\midrule
$3_{13}\leftarrow 4_{04}$ & 472.000 & 460.631 & -11.369 & 19.60\\
$2_{12}\leftarrow 3_{03}$ & 467.000 & 465.714 & -1.286 & 0.25\\
$1_{11}\leftarrow 2_{02}$ & 504.000 & 481.007 & -22.993 & 80.15\\
\bottomrule
\end{tabular}
\end{table}

%% file: numerical_evidence/methyl_fourier_sine_same_field_20261126/barrier_minus3p16/direct_table.tex
\begin{table}[htbp]
\centering
\caption{Finite barrier decrease of 3.16~cm$^{-1}$. All entries are in kHz.
The residual is direct calculation minus observed separation.}
\label{tab:methyl-barrier-direct}
\begin{tabular}{lrrrr}
\toprule
Transition & Observed & Linear estimate & Direct solve & Residual\\
\midrule
$3_{13}\leftarrow4_{04}$ & 472.000 & 472.330 & 472.490 & +0.490\\
$2_{12}\leftarrow3_{03}$ & 467.000 & 477.629 & 477.795 & +10.795\\
$1_{11}\leftarrow2_{02}$ & 504.000 & 493.663 & 493.848 & -10.152\\
\bottomrule
\end{tabular}
\end{table}

%% file: numerical_evidence/methyl_skeletal_2d_20261126/keymaker_summary.tex
\begin{table}[htbp]
\centering\small
\caption{Native LOCK changes from 375 to 320 products per sector on the
45-by-25 sampled DVR grid. All entries are absolute differences in Hz.
The last column compares rotational symmetry reuse with independent solves.}
\label{tab:methyl-keymaker}
\begin{tabular}{lrrrr}
\toprule
Platform & Resolved A/E & $J=0$ gap & Blended E--E & Symmetry reuse\\
\midrule
Linux, AMD EPYC 7543 & 0.908 & 69.419 & 4.949 & 0.096\\
macOS, Apple M3 Ultra & 0.875 & 69.432 & 4.984 & 0.129\\
\bottomrule
\end{tabular}
\end{table}

%% file: numerical_evidence/2methylfuran_2d_20261126/final_convergence_table.tex
\begin{table}[htbp]
\centering\footnotesize\setlength{\tabcolsep}{4pt}
\caption{Fixed-field numerical controls for all 53 assigned rotational targets. Changes are relative to the reference contraction and use common-state phases. The modal enlargement also tests the operator and dipole representations.}
\label{tab:2mf-native-convergence}
\begin{tabular}{@{}llrrr@{}}
\toprule
Model & Refinement & $\max|\Delta\nu|$ (MHz) & $\max|\Delta S|/S$ & $\max|\Delta M|/\sqrt S$\\
\midrule
One channel & Selected products: 15 to 12 & $3.24\times10^{-8}$ & $1.73\times10^{-11}$ & $9.23\times10^{-12}$\\
 & Periodic grid: 192 to 384 & $4.60\times10^{-8}$ & $2.54\times10^{-11}$ & $1.30\times10^{-11}$\\
 & Transverse grid: 96 to 128 & $1.86\times10^{-7}$ & $1.18\times10^{-11}$ & $6.31\times10^{-12}$\\
 & Domain: $\pm0.60$ to $\pm0.72$ rad & $4.56\times10^{-6}$ & $1.34\times10^{-9}$ & $6.72\times10^{-10}$\\
 & Modal/virtual enlargement & $4.40\times10^{-7}$ & $1.06\times10^{-10}$ & $5.31\times10^{-11}$\\
\midrule
Two coordinates & Selected products: 15 to 12 & $1.25\times10^{-5}$ & $8.45\times10^{-10}$ & $4.22\times10^{-10}$\\
 & Periodic grid: 192 to 384 & $3.92\times10^{-8}$ & $3.39\times10^{-12}$ & $6.61\times10^{-12}$\\
 & Transverse grid: 96 to 128 & $1.56\times10^{-7}$ & $5.86\times10^{-12}$ & $3.19\times10^{-11}$\\
 & Domain: $\pm0.60$ to $\pm0.72$ rad & $6.88\times10^{-6}$ & $1.27\times10^{-9}$ & $6.34\times10^{-10}$\\
 & Modal/virtual enlargement & $9.67\times10^{-6}$ & $2.17\times10^{-9}$ & $1.09\times10^{-9}$\\
\bottomrule
\end{tabular}
\end{table}

%% file: numerical_evidence/2methylfuran_2d_20261126/QM_fit_table.tex
\begin{table}[htbp]
\centering\small
\caption{Residuals against experiment on the same 53 assigned 2-methylfuran line centers. The two subsets are the training and excluded sets of the compact fit. All these lines belong to the global fit; its subset residuals are therefore fitted residuals.}
\label{tab:2mf-qm-fit-si}
\begin{tabular}{@{}lrrrr@{}}
\toprule
Model & All 53 RMS & Maximum & 34-line RMS & 19-line RMS\\
 & \multicolumn{4}{c}{MHz}\\
\midrule
QM, one channel & 260.09380 & 1013.45699 & 269.60333 & 242.14644\\
QM, two coordinates & 222.06837 & 844.68304 & 230.45684 & 206.20749\\
Compact seven-parameter fit & 3.72301 & 9.04556 & 3.91054 & 3.36143\\
LOCK global 21-parameter fit & 0.04705 & 0.20281 & 0.04289 & 0.05369\\
Published BELGI fit & 0.04725 & 0.20400 & 0.04310 & 0.05389\\
\bottomrule
\end{tabular}
\end{table}

%% file: sections/lock_2mf_vt1_si.tex
\paragraph{Adding rotational lines from the first excited torsional state.}
The original set comprises 31 lines in $v_t=0$ and 22 in $v_t=1$.
The 46 additional $v_t=1$ lines have both endpoints at $J\le15$ and
comprise 24 A and 22 E frequencies in Table~S3 of
Ref.~\cite{Bruckhuisen2022}. They are outside the 53-line molecular fit.
The published table provides no individual uncertainties. We assigned
0.1~MHz to each additional line, the same uncertainty used for the
original set. The frozen model is the prescribed 53-line fit of
Table~\ref{tab:2mf-two-sigma}.

Both refits vary the same twelve parameters of the two-coordinate
Hamiltonian. The torsional coefficient $F$ is positive and varies
without a predicate. The $V_3$ predicate retains its center of
416.97~cm$^{-1}$ and Gaussian scale of 5~cm$^{-1}$. The five quartic
predicates are centered at zero correction and have the scales
in Table~\ref{tab:2mf-extended-parameters}. The table reports
$V_3$ itself and the $V_6$ displacement from the same reference
Fourier field in all three columns.

\begin{table}[htbp]
\centering\small
\caption{Parameters of the frozen model and of the 53- and 99-line
refits with $F$ free. Quartic entries are additive corrections
to the calculated passive-mode tensor.}
\label{tab:2mf-extended-parameters}
\begin{tabular}{lrrrr}
\toprule
Parameter & Frozen & 53 lines & 99 lines & Gaussian scale in refits\\
\midrule
$\Delta A_e$ (MHz) & -2.79324 & -2.79128 & -3.13912 & ---\\
$\Delta B_e$ (MHz) & -0.58184 & -0.57800 & -0.68384 & ---\\
$\Delta C_e$ (MHz) & -1.79001 & -1.78969 & -1.88008 & ---\\
$F/F_{\rm QM}$ & 0.49479 & 0.48046 & 0.54136 & ---\\
$\rho/\rho_{\rm QM}$ & 1.00543 & 1.00400 & 1.00053 & ---\\
$V_3$ (cm$^{-1}$) & 172.24115 & 165.85767 & 192.67119 & 5.000\\
$\Delta V_6$ (cm$^{-1}$) & 5.65965 & 5.98677 & 3.66441 & ---\\
Correction to $\Delta_J$ (kHz) & -0.14172 & -0.14596 & 0.07187 & 0.08224\\
Correction to $\Delta_{JK}$ (kHz) & 0.39360 & 0.39050 & -1.57280 & 0.27755\\
Correction to $\Delta_K$ (kHz) & 0.04416 & 0.04074 & 0.12114 & 0.21091\\
Correction to $\delta_J$ (kHz) & 0.05230 & 0.06069 & 0.12169 & 0.05000\\
Correction to $\delta_K$ (kHz) & 0.00420 & 0.00532 & 0.75542 & 0.05206\\
\bottomrule
\end{tabular}
\end{table}

Table~\ref{tab:2mf-extended-fit-rms} gives the RMS errors on identical
subsets. At the 99-line optimum three quartic corrections
($\Delta_{JK}$, $\delta_J$ and $\delta_K$) exceed their prescribed
half-widths. The RMS on the expanded set is about ten times the
adopted line uncertainty.

\begin{table}[htbp]
\centering\small
\caption{Residual RMS (MHz) and data-only sensitivities for the
two-coordinate model. The first row predicts the additional lines
at fixed parameters.}
\label{tab:2mf-extended-fit-rms}
\begin{tabular}{lrrrr}
\toprule
Model & Original 53 & Added 46 & All 99 & Profiled cosine\\
\midrule
Frozen 53-line model & 1.046 & 3.501 & 2.506 & ---\\
Refit to 53 lines & 1.034 & --- & --- & $-0.999965$\\
Refit to 99 lines & 1.169 & 0.719 & 0.986 & $-0.999961$\\
\bottomrule
\end{tabular}
\end{table}

To quantify identifiability from the measured lines, we weight the
frequency Jacobian by their uncertainties and project the $\log F$
and $V_3$ columns off the other ten parameter directions. The
cosines in Table~\ref{tab:2mf-extended-fit-rms} are calculated from
these projected columns without the predicate rows. The ratio of
the smaller to the larger singular value after normalizing the
two columns is 0.00419 for 53 lines and 0.00441 for 99 lines.
The additional lines therefore leave one combination poorly
determined. The fitted frequencies are verified on the molecular
Hamiltonian through $J=15$ by tracking states by wavefunction
overlap. The maximum difference from the corrected contracted
frequencies is 0.11~Hz in the final 99-line fit.

Table~\ref{tab:2mf-extended-line-residuals} gives calculated minus
observed residuals for all 99 lines. The first 53 retain their
original fit order. The remaining 46 are in published line-list
order, and their indices in this table are consecutive.

{\small
\setlength{\tabcolsep}{6pt}
\begin{longtable}{@{}rrcllrrrr@{}}
\caption{Individual 2-methylfuran frequencies and calculated minus
observed residuals (MHz). Rows 54--99 were added to the 99-line fit.}
\label{tab:2mf-extended-line-residuals}\\
\toprule
No. & $v_t$ & Species & $J'_{K'_a K'_c}$ & $J''_{K''_a K''_c}$ &
Observed & Frozen & Refit 53 & Refit 99\\
\midrule
\endfirsthead
\multicolumn{9}{@{}l}{Table~\thetable\ continued}\\
\toprule
No. & $v_t$ & Species & $J'_{K'_a K'_c}$ & $J''_{K''_a K''_c}$ &
Observed & Frozen & Refit 53 & Refit 99\\
\midrule
\endhead
\bottomrule
\endfoot
1 & 0 & A & $2_{0,2}$ & $1_{0,1}$ & 12093.572 & -0.333 & -0.332 & -0.720\\
2 & 1 & A & $3_{1,2}$ & $3_{0,3}$ & 9141.224 & +0.380 & +0.360 & +0.606\\
3 & 0 & E & $3_{1,2}$ & $3_{0,3}$ & 9194.982 & -0.783 & -0.766 & -1.072\\
4 & 0 & A & $3_{1,2}$ & $3_{0,3}$ & 9197.058 & -0.668 & -0.655 & -0.928\\
5 & 1 & E & $3_{1,2}$ & $3_{0,3}$ & 9312.467 & +1.121 & +1.110 & +0.969\\
6 & 0 & A & $7_{2,6}$ & $6_{3,3}$ & 10347.064 & +0.095 & +0.093 & -0.456\\
7 & 0 & E & $7_{2,6}$ & $6_{3,3}$ & 10351.164 & +0.008 & -0.007 & -0.654\\
8 & 1 & A & $1_{1,1}$ & $0_{0,0}$ & 11303.654 & +0.357 & +0.360 & +0.312\\
9 & 0 & E & $1_{1,1}$ & $0_{0,0}$ & 11355.741 & -0.491 & -0.490 & -0.956\\
10 & 0 & A & $1_{1,1}$ & $0_{0,0}$ & 11358.701 & -0.330 & -0.333 & -0.730\\
11 & 0 & A & $4_{1,3}$ & $3_{2,2}$ & 11744.432 & -0.539 & -0.513 & -0.840\\
12 & 0 & E & $4_{1,3}$ & $3_{2,2}$ & 11754.971 & +0.142 & +0.156 & +0.113\\
13 & 1 & A & $4_{1,3}$ & $4_{0,4}$ & 11953.580 & +0.673 & +0.628 & +0.949\\
14 & 0 & E & $4_{1,3}$ & $4_{0,4}$ & 12008.040 & -1.151 & -1.123 & -1.486\\
15 & 0 & A & $4_{1,3}$ & $4_{0,4}$ & 12009.952 & -1.091 & -1.066 & -1.400\\
16 & 1 & E & $4_{1,3}$ & $4_{0,4}$ & 12083.049 & +1.737 & +1.719 & +1.581\\
17 & 0 & A & $6_{2,4}$ & $5_{3,3}$ & 13257.415 & -0.882 & -0.837 & -1.446\\
18 & 0 & A & $8_{2,7}$ & $7_{3,4}$ & 13418.087 & +0.220 & +0.209 & -0.500\\
19 & 0 & A & $3_{0,3}$ & $2_{1,2}$ & 13446.143 & -0.390 & -0.383 & -0.794\\
20 & 0 & E & $3_{0,3}$ & $2_{1,2}$ & 13448.462 & -0.255 & -0.251 & -0.618\\
21 & 1 & A & $3_{0,3}$ & $2_{1,2}$ & 13484.113 & +1.527 & +1.500 & +0.869\\
22 & 1 & E & $3_{0,3}$ & $2_{1,2}$ & 13596.449 & -1.115 & -1.170 & -0.820\\
23 & 1 & A & $5_{2,3}$ & $5_{1,4}$ & 14185.700 & +0.201 & +0.213 & +0.622\\
24 & 1 & A & $4_{2,2}$ & $4_{1,3}$ & 14200.428 & -0.002 & +0.023 & +0.412\\
25 & 0 & E & $5_{2,3}$ & $5_{1,4}$ & 14306.415 & -0.816 & -0.809 & -1.315\\
26 & 0 & A & $5_{2,3}$ & $5_{1,4}$ & 14311.508 & -0.584 & -0.586 & -1.015\\
27 & 0 & E & $4_{2,2}$ & $4_{1,3}$ & 14334.766 & -0.689 & -0.688 & -1.220\\
28 & 0 & A & $4_{2,2}$ & $4_{1,3}$ & 14339.955 & -0.485 & -0.494 & -0.965\\
29 & 1 & E & $5_{2,3}$ & $5_{1,4}$ & 14801.149 & +0.713 & +0.723 & +0.625\\
30 & 1 & A & $3_{2,1}$ & $3_{1,2}$ & 14825.255 & -0.046 & -0.018 & +0.354\\
31 & 0 & E & $3_{2,1}$ & $3_{1,2}$ & 14971.188 & -0.456 & -0.458 & -0.958\\
32 & 0 & A & $3_{2,1}$ & $3_{1,2}$ & 14974.537 & -0.463 & -0.475 & -1.009\\
33 & 1 & A & $6_{2,4}$ & $6_{1,5}$ & 15051.737 & +0.566 & +0.551 & +0.962\\
34 & 0 & E & $6_{2,4}$ & $6_{1,5}$ & 15156.518 & -1.034 & -1.018 & -1.526\\
35 & 0 & A & $6_{2,4}$ & $6_{1,5}$ & 15160.899 & -0.880 & -0.871 & -1.310\\
36 & 1 & E & $4_{2,2}$ & $4_{1,3}$ & 15176.867 & -0.450 & -0.438 & -0.287\\
37 & 1 & E & $6_{2,4}$ & $6_{1,5}$ & 15438.553 & +1.788 & +1.789 & +1.528\\
38 & 1 & A & $2_{2,0}$ & $2_{1,1}$ & 15718.657 & -0.024 & +0.002 & +0.367\\
39 & 1 & A & $5_{1,4}$ & $5_{0,5}$ & 15787.548 & +1.058 & +0.977 & +1.382\\
40 & 0 & E & $5_{1,4}$ & $5_{0,5}$ & 15844.731 & -1.692 & -1.653 & -2.116\\
41 & 0 & A & $5_{1,4}$ & $5_{0,5}$ & 15846.377 & -1.600 & -1.563 & -2.002\\
42 & 0 & A & $2_{2,0}$ & $2_{1,1}$ & 15873.604 & -0.511 & -0.523 & -1.115\\
43 & 0 & E & $2_{2,0}$ & $2_{1,1}$ & 15882.238 & +0.513 & +0.510 & +0.415\\
44 & 1 & E & $5_{1,4}$ & $5_{0,5}$ & 15894.624 & +2.323 & +2.289 & +2.186\\
45 & 1 & E & $3_{2,1}$ & $3_{1,2}$ & 16165.707 & -0.691 & -0.682 & -0.483\\
46 & 1 & E & $2_{1,2}$ & $1_{0,1}$ & 16326.308 & +3.245 & +3.248 & +2.059\\
47 & 1 & A & $2_{1,2}$ & $1_{0,1}$ & 16433.505 & +0.867 & +0.869 & +0.631\\
48 & 0 & E & $2_{1,2}$ & $1_{0,1}$ & 16487.376 & -0.574 & -0.575 & -1.193\\
49 & 0 & A & $2_{1,2}$ & $1_{0,1}$ & 16489.919 & -0.426 & -0.432 & -0.997\\
50 & 1 & A & $7_{2,5}$ & $7_{1,6}$ & 16994.087 & +1.117 & +1.062 & +1.430\\
51 & 0 & E & $7_{2,5}$ & $7_{1,6}$ & 17081.438 & -1.360 & -1.334 & -1.924\\
52 & 0 & A & $7_{2,5}$ & $7_{1,6}$ & 17084.659 & -1.204 & -1.184 & -1.723\\
53 & 1 & E & $7_{2,5}$ & $7_{1,6}$ & 17245.898 & +2.543 & +2.525 & +2.247\\
\midrule
54 & 1 & E & $12_{5,7}$ & $11_{5,6}$ & 75038.251 & +4.022 & --- & +1.644\\
55 & 1 & E & $12_{2,10}$ & $11_{2,9}$ & 75421.412 & +4.156 & --- & +1.159\\
56 & 1 & A & $14_{1,13}$ & $13_{2,12}$ & 79023.819 & +3.375 & --- & +0.347\\
57 & 1 & E & $14_{1,13}$ & $13_{2,12}$ & 79058.625 & +2.740 & --- & -0.336\\
58 & 1 & E & $14_{1,13}$ & $13_{1,12}$ & 79362.912 & +2.891 & --- & -0.183\\
59 & 1 & A & $15_{0,15}$ & $14_{1,14}$ & 79403.668 & +4.814 & --- & +1.154\\
60 & 1 & A & $15_{1,15}$ & $14_{1,14}$ & 79405.500 & +4.819 & --- & +1.160\\
61 & 1 & A & $15_{0,15}$ & $14_{0,14}$ & 79407.485 & +4.828 & --- & +1.171\\
62 & 1 & A & $15_{1,15}$ & $14_{0,14}$ & 79409.332 & +4.818 & --- & +1.162\\
63 & 1 & E & $15_{0,15}$ & $14_{1,14}$ & 79417.420 & +3.362 & --- & -0.109\\
64 & 1 & E & $15_{1,15}$ & $14_{1,14}$ & 79419.371 & +3.405 & --- & -0.066\\
65 & 1 & E & $15_{0,15}$ & $14_{0,14}$ & 79421.521 & +3.362 & --- & -0.109\\
66 & 1 & E & $15_{1,15}$ & $14_{0,14}$ & 79423.501 & +3.376 & --- & -0.095\\
67 & 1 & A & $14_{2,13}$ & $13_{1,12}$ & 79469.008 & +3.100 & --- & +0.333\\
68 & 1 & A & $14_{3,12}$ & $13_{3,11}$ & 83721.009 & +2.952 & --- & +0.026\\
69 & 1 & E & $14_{3,12}$ & $13_{3,11}$ & 83792.052 & +2.820 & --- & -0.314\\
70 & 1 & A & $15_{1,14}$ & $14_{2,13}$ & 84245.730 & +3.208 & --- & -0.066\\
71 & 1 & E & $15_{1,14}$ & $14_{2,13}$ & 84284.531 & +2.613 & --- & -0.752\\
72 & 1 & A & $15_{2,14}$ & $14_{2,13}$ & 84327.159 & +3.165 & --- & -0.042\\
73 & 1 & E & $15_{2,14}$ & $14_{2,13}$ & 84371.005 & +2.675 & --- & -0.673\\
74 & 1 & A & $15_{1,14}$ & $14_{1,13}$ & 84400.803 & +3.128 & --- & -0.041\\
75 & 1 & E & $15_{1,14}$ & $14_{1,13}$ & 84448.210 & +2.711 & --- & -0.638\\
76 & 1 & A & $15_{2,14}$ & $14_{1,13}$ & 84482.245 & +3.072 & --- & -0.030\\
77 & 1 & E & $15_{2,14}$ & $14_{1,13}$ & 84534.666 & +2.791 & --- & -0.541\\
78 & 1 & E & $13_{3,10}$ & $12_{3,9}$ & 85097.432 & +4.887 & --- & +1.036\\
79 & 1 & A & $13_{3,10}$ & $12_{3,9}$ & 85101.501 & +4.522 & --- & +1.003\\
80 & 1 & A & $14_{2,12}$ & $13_{2,11}$ & 85146.507 & +2.522 & --- & -0.101\\
81 & 1 & E & $14_{2,12}$ & $13_{2,11}$ & 85244.329 & +3.450 & --- & +0.124\\
82 & 1 & A & $14_{4,11}$ & $13_{4,10}$ & 86771.588 & +3.528 & --- & +0.271\\
83 & 1 & A & $14_{3,12}$ & $13_{2,11}$ & 87492.277 & +1.214 & --- & -0.071\\
84 & 1 & A & $15_{2,13}$ & $14_{3,12}$ & 87646.470 & +3.470 & --- & -0.699\\
85 & 1 & E & $15_{2,13}$ & $14_{3,12}$ & 87649.152 & +1.940 & --- & -1.796\\
86 & 1 & E & $14_{3,12}$ & $13_{2,11}$ & 87684.087 & +4.479 & --- & +1.391\\
87 & 1 & A & $15_{3,13}$ & $14_{3,12}$ & 89048.170 & +2.556 & --- & -0.598\\
88 & 1 & E & $15_{3,13}$ & $14_{3,12}$ & 89117.520 & +2.558 & --- & -0.879\\
89 & 1 & A & $15_{2,13}$ & $14_{2,12}$ & 89992.286 & +2.117 & --- & -0.716\\
90 & 1 & E & $15_{2,13}$ & $14_{2,12}$ & 90088.935 & +2.944 & --- & -0.555\\
91 & 1 & A & $14_{3,11}$ & $13_{3,10}$ & 90943.347 & +3.884 & --- & +0.254\\
92 & 1 & E & $14_{3,11}$ & $13_{3,10}$ & 90986.893 & +4.634 & --- & +0.456\\
93 & 1 & A & $15_{3,13}$ & $14_{2,12}$ & 91393.957 & +1.231 & --- & -0.586\\
94 & 1 & E & $15_{3,13}$ & $14_{2,12}$ & 91557.283 & +3.582 & --- & +0.382\\
95 & 1 & A & $14_{4,10}$ & $13_{4,9}$ & 91853.953 & +5.907 & --- & +1.031\\
96 & 1 & A & $15_{5,11}$ & $14_{5,10}$ & 94005.156 & +3.892 & --- & +0.020\\
97 & 1 & A & $15_{3,12}$ & $14_{3,11}$ & 96376.302 & +2.967 & --- & -0.613\\
98 & 1 & E & $15_{3,12}$ & $14_{3,11}$ & 96462.108 & +4.167 & --- & -0.202\\
99 & 1 & A & $15_{4,12}$ & $14_{3,11}$ & 106728.242 & -1.986 & --- & -0.316\\
\end{longtable}
}

%% file: lock_jcp_draft.bbl
\begin{thebibliography}{99}

\bibitem{Drouin2013}
B. J. Drouin, ``Isotopic spectra of the hydroxyl radical,''
J. Phys. Chem. A \textbf{117}, 10076--10091 (2013),
\href{https://doi.org/10.1021/jp400923z}{doi:10.1021/jp400923z}.

\bibitem{Chance1995}
K. V. Chance, K. Park, K. M. Evenson, L. R. Zink, and F. Stroh,
``Far-infrared spectrum of HO$_2$,'' J. Mol. Spectrosc. \textbf{172},
407--420 (1995),
\href{https://doi.org/10.1006/jmsp.1995.1188}{doi:10.1006/jmsp.1995.1188}.

\bibitem{Coudert2025}
L. H. Coudert, O. Pirali, M.-A. Martin-Drumel, R. Chahbazian, L. Zou,
R. A. Motiyenko, and L. Margul\`es, ``Evidence for electron spin-torsion
coupling in the rotational spectrum of the CH$_3$CO radical,''
Phys. Rev. Lett. \textbf{134}, 173001 (2025),
\href{https://doi.org/10.1103/PhysRevLett.134.173001}{doi:10.1103/PhysRevLett.134.173001}.

\bibitem{Allen2000}
M. D. Allen, K. M. Evenson, D. A. Gillett, and J. M. Brown,
``Far-infrared laser magnetic resonance spectroscopic study of the $\nu_2$
bending fundamental of the CCN radical in its $\widetilde X\,{}^2\Pi$ state,''
J. Mol. Spectrosc. \textbf{201}, 18--29 (2000),
\href{https://doi.org/10.1006/jmsp.2000.8075}{doi:10.1006/jmsp.2000.8075}.

\bibitem{Pickett1991}
H. M. Pickett, ``The fitting and prediction of vibration--rotation spectra with
spin interactions,'' J. Mol. Spectrosc. \textbf{148}, 371--377 (1991),
\href{https://doi.org/10.1016/0022-2852(91)90393-O}{doi:10.1016/0022-2852(91)90393-O}.

\bibitem{Groner2012}
P. Groner, ``Effective rotational Hamiltonian for molecules with internal
rotors: Principles, theory, applications and experiences,'' J. Mol. Spectrosc.
\textbf{278}, 52--67 (2012),
\href{https://doi.org/10.1016/j.jms.2012.06.006}{doi:10.1016/j.jms.2012.06.006}.

\bibitem{Western2017}
C. M. Western, ``PGOPHER: A program for simulating rotational, vibrational and
electronic spectra,'' J. Quant. Spectrosc. Radiat. Transfer \textbf{186},
221--242 (2017),
\href{https://doi.org/10.1016/j.jqsrt.2016.04.010}{doi:10.1016/j.jqsrt.2016.04.010}.

\bibitem{Yurchenko2007}
S. N. Yurchenko, W. Thiel, and P. Jensen, ``Theoretical ROVibrational Energies
(TROVE): A robust numerical approach to the calculation of rovibrational
energies for polyatomic molecules,'' J. Mol. Spectrosc. \textbf{245}, 126--140
(2007),
\href{https://doi.org/10.1016/j.jms.2007.07.009}{doi:10.1016/j.jms.2007.07.009}.

\bibitem{Yurchenko2011Refinement}
S. N. Yurchenko, R. J. Barber, J. Tennyson, W. Thiel, and P. Jensen,
``Towards efficient refinement of molecular potential energy surfaces:
Ammonia as a case study,'' J. Mol. Spectrosc. \textbf{268}, 123--129 (2011),
\href{https://doi.org/10.1016/j.jms.2011.04.005}{doi:10.1016/j.jms.2011.04.005}.

\bibitem{TROVEDocumentation}
TROVE developers, \textit{TROVE documentation: operator representations and potential refinement}, \url{https://docs.spectrove.org/en/latest/spar.html} and \url{https://docs.spectrove.org/en/latest/refinement.html} (accessed November 26, 2026).

\bibitem{Westerfield2024}
J. H. Westerfield, S. E. Worthington-Kirsch, and K. N. Crabtree, ``westerfit: A new program for spin--torsion--rotation spectra,'' J. Mol. Spectrosc. \textbf{404}, 111928 (2024), \href{https://doi.org/10.1016/j.jms.2024.111928}{doi:10.1016/j.jms.2024.111928}.

\bibitem{LazzariBaroneWMSRot2026}
F. Lazzari and V. Barone, \textit{WMS-Rot: From quantum-chemical predictions to
rotational spectral assignment and refinement}, J. Chem. Phys.
\textbf{164}, 224118 (2026),
\href{https://doi.org/10.1063/5.0339084}{doi:10.1063/5.0339084}.

\bibitem{Vogt2016MixedEstimation}
N. Vogt, J. Demaison, E. J. Cocinero, P. \'{E}cija, A. Lesarri, H. D. Rudolph,
and J. Vogt, \textit{The equilibrium molecular structures of 2-deoxyribose
and fructose by the semiexperimental mixed estimation method and
coupled-cluster computations}, Phys. Chem. Chem. Phys. \textbf{18},
15555--15563 (2016), \href{https://doi.org/10.1039/C6CP01842D}{doi:10.1039/C6CP01842D}.

\bibitem{BaroneMORPHEUS2026}
V. Barone, ``Algorithmic construction and exploitation of topology-constrained refinement models for semiexperimental equilibrium structures,'' J. Chem. Phys. \textbf{165}, 144201 (2026), \href{https://doi.org/10.1063/5.0353320}{doi:10.1063/5.0353320}.

\bibitem{Lattanzi2025HNSO}
V. Lattanzi, M. Sanz-Novo, V. M. Rivilla, I. Jim\'{e}nez-Serra, and P. Caselli,
\textit{Laboratory detection and rotational spectroscopy of trans-HNSO:
implications for astronomical observations}, Front. Chem. \textbf{13},
1720662 (2025), \href{https://doi.org/10.3389/fchem.2025.1720662}{doi:10.3389/fchem.2025.1720662}.

\bibitem{BaroneCeDiTT2026}
V. Barone, \textit{Tensor structure and transport of centrifugal distortion constants:
A representation-independent framework connecting spectroscopy and quantum chemistry beyond the linear regime},
J. Chem. Phys. \textbf{164}, 214121 (2026),
\href{https://doi.org/10.1063/5.0335122}{doi:10.1063/5.0335122}.

\bibitem{Dinu2022SpectroscopicConstants}
D. F. Dinu, M. Tsch\"ope, B. Schr\"oder, K. R. Liedl, and G. Rauhut, \textit{Determination of spectroscopic constants from rovibrational configuration interaction calculations}, J. Chem. Phys. \textbf{157}, 154107 (2022), \href{https://doi.org/10.1063/5.0116018}{doi:10.1063/5.0116018}.

\bibitem{BaroneORACLE2026}
V. Barone, ``ORACLE: A Persistent Chemical State for Reproducible Molecular Workflows,'' J. Chem. Theory Comput. \textbf{22}, 9857--9878 (2026), \href{https://doi.org/10.1021/acs.jctc.6c01539}{doi:10.1021/acs.jctc.6c01539}.

\bibitem{BaroneESALC2026}
V. Barone, ``Local, Non-Redundant Molecular Coordinates from Disjoint Primitive Families: Symmetry-Adapted Construction and Applications,'' J. Chem. Theory Comput. \textbf{22}, 12339--12354 (2026), \href{https://doi.org/10.1021/acs.jctc.6c01770}{doi:10.1021/acs.jctc.6c01770}.

\bibitem{BaroneLINK2026}
V. Barone, ``One Conductor and One Score to Rule Them All: A Backend Agnostic Optimizer Employing Nonredundant Symmetrized Coordinates for Exploring Accuracy Ladders,'' J. Phys. Chem. Lett. \textbf{17}, 12040--12048 (2026), \href{https://doi.org/10.1021/acs.jpclett.6c03071}{doi:10.1021/acs.jpclett.6c03071}.

\bibitem{BaroneTRINITY2026}
V. Barone, ``Cartesian and Curvilinear Anharmonic Frequencies and Intensities: Perturb-then-Diagonalize Polyad Transport and Adiabatic Discrete-Variable Representation,'' arXiv:2610.20488 (2026), \href{https://doi.org/10.48550/arXiv.2610.20488}{doi:10.48550/arXiv.2610.20488}.

\bibitem{Hartwig1996}
H. Hartwig and H. Dreizler, ``The microwave spectrum of trans-2,3-dimethyloxirane in torsional excited states,'' Z. Naturforsch. A \textbf{51}, 923--932 (1996), \href{https://doi.org/10.1515/zna-1996-0807}{doi:10.1515/zna-1996-0807}.

\bibitem{Kleiner2010}
I. Kleiner, ``Asymmetric-top molecules containing one methyl-like internal rotor: Methods and codes for fitting and predicting spectra,'' J. Mol. Spectrosc. \textbf{260}, 1--18 (2010), \href{https://doi.org/10.1016/j.jms.2009.12.011}{doi:10.1016/j.jms.2009.12.011}.

\bibitem{SPFITDocumentation}
H. M. Pickett, \textit{Documentation for SPFIT and SPCAT}, JPL Molecular Spectroscopy, \url{https://spec.jpl.nasa.gov/ftp/pub/calpgm/spinv.pdf} (accessed November 26, 2026).

\bibitem{Yachmenev2022Hyperfine}
A. Yachmenev, G. Yang, E. Zak, S. Yurchenko, and J. K\"upper, ``The nuclear-spin-forbidden rovibrational transitions of water from first principles,'' J. Chem. Phys. \textbf{156}, 204307 (2022), \href{https://doi.org/10.1063/5.0090771}{doi:10.1063/5.0090771}.

\bibitem{XIAM2NQ}
S. Herbers, \textit{XIAM-2NQ: spectral fitting with internal rotors, quadrupolar nuclei and tunneling}, source and documentation, \url{https://github.com/SvenHerbers/XIAM-2NQ} (accessed November 26, 2026).

\bibitem{Bowman1986}
J. M. Bowman, ``The self-consistent-field approach to polyatomic vibrations,''
Acc. Chem. Res. \textbf{19}, 202--208 (1986),
\href{https://doi.org/10.1021/ar00127a002}{doi:10.1021/ar00127a002}.

\bibitem{Watson1977}
J. K. G. Watson, ``Aspects of quartic and sextic centrifugal effects on
rotational energy levels,'' in \textit{Vibrational Spectra and Structure},
Vol. 6 (Elsevier, Amsterdam, 1977), pp. 1--89.

\bibitem{BrownCarrington2003}
J. M. Brown and A. Carrington, \textit{Rotational Spectroscopy of Diatomic
Molecules} (Cambridge University Press, Cambridge, 2003).

\bibitem{ColbertMiller1992}
D. T. Colbert and W. H. Miller, ``A novel discrete variable representation for
quantum mechanical reactive scattering via the $S$-matrix Kohn method,''
J. Chem. Phys. \textbf{96}, 1982--1991 (1992),
\href{https://doi.org/10.1063/1.462100}{doi:10.1063/1.462100}.

\bibitem{Becke1993}
A. D. Becke, \textit{Density-functional thermochemistry. III. The role of exact exchange}, J. Chem. Phys. \textbf{98}, 5648--5652 (1993), \href{https://doi.org/10.1063/1.464913}{doi:10.1063/1.464913}.

\bibitem{LeeYangParr1988}
C. Lee, W. Yang, and R. G. Parr, \textit{Development of the Colle--Salvetti correlation-energy formula into a functional of the electron density}, Phys. Rev. B \textbf{37}, 785--789 (1988), \href{https://doi.org/10.1103/PhysRevB.37.785}{doi:10.1103/PhysRevB.37.785}.

\bibitem{Santra2019revDSD}
G. Santra, N. Sylvetsky, and J. M. L. Martin, \textit{Minimally empirical double-hybrid functionals trained against the GMTKN55 database: revDSD-PBEP86-D4, revDOD-PBE-D4, and DOD-SCAN-D4}, J. Phys. Chem. A \textbf{123}, 5129--5143 (2019), \href{https://doi.org/10.1021/acs.jpca.9b03157}{doi:10.1021/acs.jpca.9b03157}.

\bibitem{BaroneLazzari2023BDPCS}
V. Barone and F. Lazzari, J. Phys. Chem. A \textbf{127}, 10517--10527 (2023).
\href{https://doi.org/10.1021/acs.jpca.3c06649}{doi:10.1021/acs.jpca.3c06649}.

\bibitem{Barone2023Rotational}
V. Barone, S. Di Grande, and C. Puzzarini,
``Toward accurate yet effective computations of rotational spectroscopy
parameters for biomolecule building blocks,'' Molecules \textbf{28}, 913
(2023),
\href{https://doi.org/10.3390/molecules28020913}{doi:10.3390/molecules28020913}.

\bibitem{Uribe2025Norcamphor}
L. Uribe, M. Mendolicchio, S. Municio, S. Mato, E. R. Alonso, J. L. Alonso,
I. Le\'on, and V. Barone, J. Phys. Chem. Lett. \textbf{16}, 6523--6532 (2025).
\href{https://doi.org/10.1021/acs.jpclett.5c01438}{doi:10.1021/acs.jpclett.5c01438}.

\bibitem{Mendolicchio2025FastDvib}
M. Mendolicchio \textit{et al.}, ``Computational Efficiency Meets Spectroscopic Accuracy: An Unsupervised Workflow for Equilibrium Geometries and Vibrational Effects in Gas-Phase Prebiotic Molecules,'' Phys. Chem. Chem. Phys. \textbf{27}, 16383--16397 (2025), \href{https://doi.org/10.1039/D5CP01611H}{doi:10.1039/D5CP01611H}.

\bibitem{Knizia2009F12}
G. Knizia, T. B. Adler, and H.-J. Werner, \textit{Simplified CCSD(T)-F12 methods: Theory and benchmarks}, J. Chem. Phys. \textbf{130}, 054104 (2009), \href{https://doi.org/10.1063/1.3054300}{doi:10.1063/1.3054300}.

\bibitem{Barone2005VPT2}
V. Barone, \textit{Anharmonic vibrational properties by a fully automated second-order perturbative approach}, J. Chem. Phys. \textbf{122}, 014108 (2005), \href{https://doi.org/10.1063/1.1824881}{doi:10.1063/1.1824881}.

\bibitem{Curtiss1998G3}
L. A. Curtiss, K. Raghavachari, P. C. Redfern, V. Rassolov, and J. A. Pople, \textit{Gaussian-3 (G3) theory for molecules containing first and second-row atoms}, J. Chem. Phys. \textbf{109}, 7764--7776 (1998), \href{https://doi.org/10.1063/1.477422}{doi:10.1063/1.477422}.

\bibitem{Barone2020QuarticBenchmark}
V. Barone, G. Ceselin, M. Fus\`e, and N. Tasinato,
\textit{Accuracy Meets Interpretability for Computational Spectroscopy
by Means of Hybrid and Double-Hybrid Functionals},
Front. Chem. \textbf{8}, 584203 (2020),
\href{https://doi.org/10.3389/fchem.2020.584203}{doi:10.3389/fchem.2020.584203}.

\bibitem{SNSDBasis}
SMART Chemistry, \textit{SNSD basis set}, \url{https://www.skies-village.it/smartdownload/download.php}.

\bibitem{Uribe2024Bicyclic}
L. Uribe, F. Lazzari, S. Di Grande, L. Crisci, M. Mendolicchio, and V. Barone,
\textit{Accurate structures and rotational constants of bicyclic monoterpenes at DFT cost by means of the bond-corrected Pisa composite scheme (BPCS)},
J. Chem. Phys. \textbf{161}, 014307 (2024),
\href{https://doi.org/10.1063/5.0216384}{doi:10.1063/5.0216384}.

\bibitem{Burkhardt2021Indene}
A. M. Burkhardt \textit{et al.}, ``Discovery of the Pure Polycyclic Aromatic Hydrocarbon Indene ($c$-C$_9$H$_8$) with GOTHAM Observations of TMC-1,'' Astrophys. J. Lett. \textbf{913}, L18 (2021), \href{https://doi.org/10.3847/2041-8213/abfd3a}{doi:10.3847/2041-8213/abfd3a}.

\bibitem{Cabezas2025Phenalene}
C. Cabezas \textit{et al.}, ``Discovery of interstellar phenalene ($c$-C$_{13}$H$_{10}$): A new piece in the chemical puzzle of PAHs in space,'' Astron. Astrophys. \textbf{701}, L8 (2025), \href{https://doi.org/10.1051/0004-6361/202556687}{doi:10.1051/0004-6361/202556687}.

\bibitem{Hanson2010Jmol}
R. M. Hanson, ``Jmol---a paradigm shift in crystallographic visualization,''
J. Appl. Crystallogr. \textbf{43}, 1250--1260 (2010),
\href{https://doi.org/10.1107/S0021889810030256}{doi:10.1107/S0021889810030256}.

\bibitem{Caldeweyher2019D4}
E. Caldeweyher \textit{et al.}, \textit{A generally applicable atomic-charge dependent London dispersion correction}, J. Chem. Phys. \textbf{150}, 154122 (2019), \href{https://doi.org/10.1063/1.5090222}{doi:10.1063/1.5090222}.

\bibitem{Uribe2024Azulene}
L. Uribe, S. Di Grande, M. Mendolicchio, N. Tasinato, and V. Barone,
\textit{Accurate Structure and Spectroscopic Properties of Azulene and Its Derivatives by Means of Pisa Composite Schemes and Vibrational Perturbation Theory to Second Order},
J. Phys. Chem. A \textbf{128}, 10474--10488 (2024),
\href{https://doi.org/10.1021/acs.jpca.4c05138}{doi:10.1021/acs.jpca.4c05138}.

\bibitem{Uribe2026AromaticNitriles}
L. Uribe, L. Crisci, F. Lazzari, M. Mendolicchio, and V. Barone,
\textit{Accurate yet Affordable Molecular Structures: Rotational and Vibrational Spectroscopic Parameters of Substituted Aromatic Nitriles},
J. Phys. Chem. A \textbf{130}, 2992--3005 (2026),
\href{https://doi.org/10.1021/acs.jpca.6c00388}{doi:10.1021/acs.jpca.6c00388}.

\bibitem{Cernicharo2021Indene}
J. Cernicharo \textit{et al.}, ``Pure hydrocarbon cycles in TMC-1: Discovery of ethynyl cyclopropenylidene, cyclopentadiene, and indene,'' Astron. Astrophys. \textbf{649}, L15 (2021), \href{https://doi.org/10.1051/0004-6361/202141156}{doi:10.1051/0004-6361/202141156}.

\bibitem{Krasnoshchekov2024Distortion}
S. V. Krasnoshchekov, I. M. Efremov, I. V. Polyakov, and D. V. Millionshchikov, ``Systematic ab initio calculation of spectroscopic constants for A-reduced rotational effective Hamiltonians of asymmetric top molecules using normal ordering of cylindrical angular momentum operators,''
J. Chem. Phys. \textbf{161}, 234105 (2024),
\href{https://doi.org/10.1063/5.0239949}{doi:10.1063/5.0239949}.

\bibitem{Furtenbacher2007MARVEL}
T. Furtenbacher, A. G. Cs'asz'ar, and J. Tennyson, \textit{MARVEL: Measured active rotational--vibrational energy levels}, J. Mol. Spectrosc. \textbf{245}, 115--125 (2007), \href{https://doi.org/10.1016/j.jms.2007.07.005}{doi:10.1016/j.jms.2007.07.005}.

\bibitem{Chubb2018H2SMARVELData}
K. L. Chubb \textit{et al.}, Data for the MARVEL analysis of the measured
high-resolution rovibrational spectra of H$_2{}^{32}$S, Mendeley Data,
V1 (2018), \href{https://doi.org/10.17632/mx6skzhxp4.1}{doi:10.17632/mx6skzhxp4.1}.

\bibitem{Cogley1979}
C. D. Cogley, H. A. Fry, and S. G. Kukolich,
``Measurement of Cl and N quadrupole coupling in ClCN,''
J. Mol. Spectrosc. \textbf{75}, 447--453 (1979),
\href{https://doi.org/10.1016/0022-2852(79)90088-2}{doi:10.1016/0022-2852(79)90088-2}.

\bibitem{Pickett1998JPL}
H. M. Pickett \textit{et al.}, \textit{Submillimeter, millimeter, and microwave spectral line catalog}, J. Quant. Spectrosc. Radiat. Transfer \textbf{60}, 883--890 (1998), \href{https://doi.org/10.1016/S0022-4073(98)00091-0}{doi:10.1016/S0022-4073(98)00091-0}.

\bibitem{Saito1977}
S. Saito, ``Microwave spectrum of the hydroperoxyl radical,''
J. Mol. Spectrosc. \textbf{65}, 229--238 (1977).

\bibitem{Grimme2011Damping}
S. Grimme, S. Ehrlich, and L. Goerigk, \textit{Effect of the damping function in dispersion corrected density functional theory}, J. Comput. Chem. \textbf{32}, 1456--1465 (2011), \href{https://doi.org/10.1002/jcc.21759}{doi:10.1002/jcc.21759}.

\bibitem{LazzariMendolicchioBarone2024}
F. Lazzari, M. Mendolicchio, and V. Barone, \textit{Accurate geometries of large molecules by integration of the Pisa composite scheme and the templating synthon approach}, J. Phys. Chem. A \textbf{128}, 1385--1395 (2024), \href{https://doi.org/10.1021/acs.jpca.3c08382}{doi:10.1021/acs.jpca.3c08382}.

\bibitem{LazzariBaroneRotTun2026}
F. Lazzari and V. Barone, \textit{Data for paper: ``A General Framework for Torsion--Rotation
Coupling and Molecular Tunneling in Rotational Spectra''}, dataset, Zenodo
(2026), \href{https://doi.org/10.5281/zenodo.23365308}{doi:10.5281/zenodo.23365308}.

\bibitem{Kolesnikova2018Methoxy}
L. Kolesn\'ikov\'a, I. Pe\~na, E. R. Alonso, B. Tercero, J. Cernicharo,
S. Mata, and J. L. Alonso, Laboratory rotational spectrum and astronomical
search for methoxyacetaldehyde, Astron. Astrophys. \textbf{619}, A67 (2018),
\href{https://doi.org/10.1051/0004-6361/201833773}{doi:10.1051/0004-6361/201833773}.

\bibitem{Bruckhuisen2022}
J. Bruckhuisen, S. Chawananon, I. Kleiner, A. Roucou, G. Dhont,
C. Bracquart, P. Asselin, and A. Cuisset, ``Millimeter-Wave Spectroscopy of
Methylfuran Isomers: Local vs. Global Treatments of the Internal Rotation,''
Molecules \textbf{27}, 3591 (2022),
\href{https://doi.org/10.3390/molecules27113591}{doi:10.3390/molecules27113591}.

\bibitem{WernerMolpro2020}
H.-J. Werner \textit{et al.}, \emph{The Molpro quantum chemistry package},
J. Chem. Phys. \textbf{152}, 144107 (2020),
\href{https://doi.org/10.1063/5.0005081}{doi:10.1063/5.0005081}.

\bibitem{NorrisKrisher1969}
W.~G. Norris and L.~C. Krisher, \emph{Microwave Spectrum of 2-Methylfuran},
J. Chem. Phys. \textbf{51}, 403--406 (1969),
\href{https://doi.org/10.1063/1.1671739}{doi:10.1063/1.1671739}.

\bibitem{Bunn2026Chloroethanol}
H. A. Bunn \textit{et al.}, \emph{A High-Resolution Rotational Analysis of
2-Chloroethanol (HOCH\textsubscript{2}CH\textsubscript{2}Cl) and Its First
Vibrationally Excited State}, ACS Earth Space Chem. \textbf{10},
2402--2410 (2026), \href{https://doi.org/10.1021/acsearthspacechem.6c00221}{doi:10.1021/acsearthspacechem.6c00221}.

\bibitem{Ferres2022}
L. Ferres \textit{et al.}, \textit{Skeletal Torsion Tunneling and Methyl Internal
Rotation: The Coupled Large Amplitude Motions in Phenyl Acetate},
Molecules \textbf{27}, 2730 (2022),
\href{https://doi.org/10.3390/molecules27092730}{doi:10.3390/molecules27092730}.

\bibitem{Smirnov2013}
I. A. Smirnov \textit{et al.}, \textit{1,3-Propanediol millimeter wave spectrum:
Conformers I and II}, J. Mol. Spectrosc. \textbf{293--294}, 33--37 (2013),
\href{https://doi.org/10.1016/j.jms.2013.10.001}{doi:10.1016/j.jms.2013.10.001}.

\bibitem{Carvajal2010}
M. Carvajal, I. Kleiner, and J. Demaison, ``Global assignment and extension of
the millimeter- and submillimeter-wave spectral database of
H$^{13}$COOCH$_3$ in the ground and first excited states,'' Astrophys. J.
Suppl. Ser. \textbf{190}, 315--321 (2010),
\href{https://doi.org/10.1088/0067-0049/190/2/315}{doi:10.1088/0067-0049/190/2/315}.

\bibitem{MollerPlesset1934}
C. M{\o}ller and M. S. Plesset, \textit{Note on an approximation treatment for many-electron systems}, Phys. Rev. \textbf{46}, 618--622 (1934), \href{https://doi.org/10.1103/PhysRev.46.618}{doi:10.1103/PhysRev.46.618}.

\bibitem{PapajakTruhlar2011}
E. Papajak and D. G. Truhlar, \textit{Convergent partially augmented basis sets for post-Hartree--Fock calculations of molecular properties and reaction barrier heights}, J. Chem. Theory Comput. \textbf{7}, 10--18 (2011), \href{https://doi.org/10.1021/ct1005533}{doi:10.1021/ct1005533}.

\bibitem{Plusquellic2009}
D. F. Plusquellic \textit{et al.}, \textit{Distinguishing Tunneling
Pathways for Two Chiral Conformer Pairs of 1,3-Propanediol from the
Microwave Spectrum}, J. Phys. Chem. A \textbf{113}, 12911--12918 (2009),
\href{https://doi.org/10.1021/jp907564y}{doi:10.1021/jp907564y}.

\bibitem{Khemissi2024}
S. Khemissi, M. Schwell, I. Kleiner, and H. V. L. Nguyen,
``Approaching the free rotor limit: extremely low methyl torsional barrier
observed in the microwave spectrum of 2,4-dimethylfluorobenzene,''
Phys. Chem. Chem. Phys. \textbf{26}, 402--411 (2024),
\href{https://doi.org/10.1039/D3CP04748B}{doi:10.1039/D3CP04748B}.

\bibitem{Van2015DMTP}
V. Van, W. Stahl, and H. V. L. Nguyen, ``Two equivalent methyl internal
rotations in 2,5-dimethylthiophene investigated by microwave spectroscopy,''
Phys. Chem. Chem. Phys. \textbf{17}, 32111--32114 (2015),
\href{https://doi.org/10.1039/C5CP03513A}{doi:10.1039/C5CP03513A}.

\bibitem{Dalbouha2021}
S. Dalbouha, M. M. Al-Mogren, and M. L. Senent,
``Rotational and torsional properties of various monosubstituted isotopologues
of acetone (CH$_3$--CO--CH$_3$) from explicitly correlated ab initio methods,''
\textit{ACS Earth Space Chem.} \textbf{5}, 890--899 (2021),
\href{https://doi.org/10.1021/acsearthspacechem.1c00010}{doi:10.1021/acsearthspacechem.1c00010}.

\bibitem{Endres2009}
C. P. Endres, B. J. Drouin, J. C. Pearson, H. S. P. M\"uller,
F. Lewen, S. Schlemmer, and T. F. Giesen,
``Dimethyl ether: laboratory spectra up to 2.1 THz,''
Astron. Astrophys. \textbf{504}, 635--640 (2009),
\href{https://doi.org/10.1051/0004-6361/200912409}{doi:10.1051/0004-6361/200912409}.

\bibitem{Mizukami2014}
W. Mizukami, S. Habershon, and D. P. Tew,
``A compact and accurate semi-global potential energy surface for
malonaldehyde from constrained least squares regression,''
J. Chem. Phys. \textbf{141}, 144310 (2014),
\href{https://doi.org/10.1063/1.4897486}{doi:10.1063/1.4897486}.

\bibitem{WangBowman2008}
Y. Wang and J. M. Bowman,
``One-dimensional tunneling calculations in the imaginary-frequency,
rectilinear saddle-point normal mode,''
J. Chem. Phys. \textbf{129}, 121103 (2008),
\href{https://doi.org/10.1063/1.2978230}{doi:10.1063/1.2978230}.

\bibitem{WangBowman2013}
Y. Wang and J. M. Bowman,
``Mode-specific tunneling using the $Q_{im}$ path: Theory and an application
to full-dimensional malonaldehyde,''
J. Chem. Phys. \textbf{139}, 154303 (2013),
\href{https://doi.org/10.1063/1.4824713}{doi:10.1063/1.4824713}.

\bibitem{Endres2016CDMS}
C. P. Endres, S. Schlemmer, P. Schilke, J. Stutzki, and H. S. P. M\"uller, \textit{The Cologne Database for Molecular Spectroscopy, CDMS, in the Virtual Atomic and Molecular Data Centre, VAMDC}, J. Mol. Spectrosc. \textbf{327}, 95--104 (2016), \href{https://doi.org/10.1016/j.jms.2016.03.005}{doi:10.1016/j.jms.2016.03.005}.

\bibitem{Muller2024}
H. S. P. M\"uller, A. Coutens, J. K. J\o rgensen, L. Margul\`es,
R. A. Motiyenko, and J.-C. Guillemin,
``The rotation-tunneling spectrum of 3-hydroxypropenal and confirmation of its
detection toward IRAS 16293$-$2422 B,''
Astron. Astrophys. \textbf{687}, A8 (2024),
\href{https://doi.org/10.1051/0004-6361/202450029}{doi:10.1051/0004-6361/202450029}.

\bibitem{Tanaka2025Malon}
K. Tanaka, T. Baba, K. Harada, I. Morino, and K. M. T. Yamada,
\textit{Detection of the tunneling-rotation transitions of malonaldehyde
in the submillimeter-wave region and proton tunneling dynamics},
J. Chem. Phys. \textbf{163}, 074305 (2025),
\href{https://doi.org/10.1063/5.0278646}{doi:10.1063/5.0278646}.

\bibitem{MartinDrumel2025}
M.-A. Martin-Drumel \textit{et al.}, ``Submillimeter-Wave Spectroscopy of the
CH$_3$O Radical,'' J. Phys. Chem. A \textbf{129}, 754--761 (2025),
\href{https://doi.org/10.1021/acs.jpca.4c07638}{doi:10.1021/acs.jpca.4c07638}.

\bibitem{BaroneLOCKSoftware2026}
V. Barone, \textit{LOCK: Source archive for rotational spectroscopy}, software, Zenodo (2026), \href{https://doi.org/10.5281/zenodo.24942385}{doi:10.5281/zenodo.24942385}.

\end{thebibliography}
